\documentclass[12pt]{article}
\usepackage{float}
\usepackage[utf8]{inputenc}
\usepackage{amsmath,amssymb,amsfonts,amsthm}
\usepackage{bm}
\usepackage{natbib}
\usepackage{graphicx}
\usepackage{geometry}
\usepackage{setspace}
\usepackage{booktabs}
\usepackage[hypertexnames=false]{hyperref}
\usepackage{verbatim,listings,tikz}
\usetikzlibrary{arrows.meta,positioning}
\usepackage{enumitem}
\usepackage{multirow}
\usepackage{xcolor}
\usepackage{siunitx}
\usepackage{tabularx}
\usepackage{longtable}
\newcolumntype{Y}{>{\centering\arraybackslash}X}

\hypersetup{
    colorlinks=true,
    linkcolor=blue,
    citecolor=blue,
    urlcolor=blue
}

\newtheorem{theorem}{Theorem}
\newtheorem{lemma}{Lemma}
\newtheorem{proposition}{Proposition}

\newtheorem{remark}{Remark}

\newcommand{\E}{\mathbb{E}}
\newcommand{\Prob}{\mathbb{P}}
\DeclareMathOperator{\Var}{Var}
\DeclareMathOperator{\Cov}{Cov}
\newcommand{\R}{\mathbb{R}}
\newcommand{\bs}[1]{\boldsymbol{#1}}
\newcommand{\Xto}[1]{\xrightarrow{\;#1\;}}

\title{\textbf{Weighted $U$-Statistics for Correlated Pairwise-Comparison Endpoints: Joint Covariance, Multiplicity Calibration, and Clinically Prioritized Testing}}
\author{%
    {\normalsize \textbf{Margaret Gamalo}\textsuperscript{1,*}, \textbf{Yuxi Zhao}\textsuperscript{1}, \textbf{Linxi Han}\textsuperscript{1}, and \textbf{Guoqing Diao}\textsuperscript{2}}\\[4pt]
    {\small \textsuperscript{1}Research and Development, Pfizer Inc., Collegeville, PA, USA}\\
    {\small \textsuperscript{2}Department of Biostatistics and Bioinformatics,}\\
    {\small The George Washington University, Washington, DC, USA}\\[2pt]
    {\small \textsuperscript{*}Corresponding author: Margaret Gamalo (\href{mailto:Margaret.Gamalo@pfizer.com}{Margaret.Gamalo@pfizer.com})}}
\date{}

\newtheorem{ubctheorem}{Theorem}

\begin{document}
\makeatletter
\let\appendixTitleLayout\@maketitle
\let\appendixAuthors\@author
\let\originalAfterIndentFalse\@afterindentfalse
\let\@afterindentfalse\@afterindenttrue
\@afterindenttrue
\makeatother
\maketitle

\begin{abstract}\footnotesize\leftskip=-1em\rightskip=-1em
Pairwise-comparison methods, including win statistics (net benefit, win odds, and win ratio) and the prioritized Finkelstein--Schoenfeld statistic, are increasingly used in clinical trials with multiple clinically relevant outcomes. Contemporary development programs often evaluate a collection of correlated pairwise-comparison estimands, including partially nested configurations in which a highest-priority endpoint $A$ is tested both separately and within a hierarchical pairwise-comparison endpoint that prioritizes $A$ before subsequent outcomes. If a single confirmatory efficacy claim requires superiority on both endpoints, an intersection--union test uses the full nominal level for each marginal test. If either endpoint can support the same or separate confirmatory efficacy claim, the analysis must control the family-wise error rate (FWER). In this setting, we develop a unified framework for inference and multiplicity control. First, we extend weighted two-sample $U$-statistics to vectors of correlated pairwise-comparison estimators. Using a multivariate H\'{a}jek projection with M-estimation nuisance corrections, we derive a consistent covariance estimator for two treatment arms under stated regularity conditions. For random treatment counts, we identify the contribution of variation in arm sizes to the marginal covariance and derive an unconditional second-order bias correction. We formalize the pairwise reach-and-resolution cascade, proving exact covariance singularity for net-benefit hierarchies with common weights under tie-exhaustion and bounding the departure of correlation from one under near-redundancy. For separate claims, correlation-aware Gaussian calibration provides asymptotic strong FWER control under prespecified allocation rules with stable cutoffs. We formulate alpha allocation as a constrained optimization problem that maximizes the local significance level for a prospectively designated clinically paramount hypothesis subject to a prespecified mean power constraint. In simulations, the unconditional bias-corrected estimator had lower mean absolute relative variance bias than the arm-centered first-order estimator. In a synthetic application to transthyretin amyloid cardiomyopathy, designed to approximate real-world clinical trial
data as closely as possible, the composite met its adjusted threshold, but a joint efficacy claim requiring mortality benefit failed. The \texttt{pnGPC} R package implementing the proposed methodology and its companion Shiny application are publicly available.
\end{abstract}


\newpage

\section{Introduction}
\label{sec:intro}

Generalized pairwise comparisons (GPC) provide a flexible framework for evaluating treatment effects in multiple clinically relevant outcomes while preserving their relative clinical importance. The framework encompasses the Finkelstein--Schoenfeld (FS) procedure and related effect measures, including win statistics (net benefit, win ratio [WR], and win odds [WO]) \citep{Finkelstein1999,Buyse2010,Pocock2012,Brunner2021,Dong2023}. These methods address an important limitation of conventional composite endpoints, which typically combine heterogeneous outcomes into an undifferentiated measure such as the time to the first event. Such analyses may be driven by frequent but less consequential events and may ignore clinically more important events that occur later in follow-up. In contrast, GPC methods compare patients from different treatment groups according to a prespecified clinical hierarchy. Each pair is first evaluated on the most important outcome, such as mortality, and the comparison progresses to a lower-priority outcome only when the higher-priority comparison is tied, censored before resolution, or otherwise inconclusive \citep{Buyse2010,Pocock2012,Pocock2024}. This sequential structure more closely reflects clinical decision-making by allowing mortality, irreversible organ damage, or major disease progression to take precedence over symptoms, functional measures, and biomarkers.

The clinical use of GPC has expanded substantially. For example, \citet{Pocock2012} illustrated the win ratio with cardiovascular death prioritized over hospitalization for heart failure. In EMPULSE, the sensitivity analyses omitted the number of heart failure events or the time to the first event, or varied the threshold for the difference between-patients in the change in the total symptom score of the Kansas City Cardiomyopathy Questionnaire \citep{Pocock2023}. Recurrent-event comparisons can also distinguish patients with the same time to first hospitalization but different subsequent histories \citep{MaoRecurrent2022,Parner2023}. Contemporary hierarchical analyses can therefore combine mortality and hospitalization with measures such as the Kansas City Cardiomyopathy Questionnaire, the New York Heart Association (NYHA) functional class, the six-minute walk distance (6MWD), and NT-proBNP. In infectious diseases, \citet{EvansFollmann2016} used an antibiotic trial example to illustrate how Desirability of Outcome Ranking (DOOR) combines treatment benefits and harms into a single ranking of each patient's overall clinical outcome. This evolution reflects a broader shift towards multidimensional and patient-centered assessments of treatment benefit. Consequently, GPC methods are attractive in therapeutic areas where no single endpoint adequately captures survival, morbidity, symptoms, functioning, quality of life, adverse events, and biological response \citep{Buyse2010,Verbeeck2023,Pocock2024}.

\subsection{Hierarchical Endpoints Across Therapeutic Domains}\label{subsec:therapeutic_domains}

Hierarchical pairwise-comparison endpoints combine information from multiple outcomes through a prespecified order of clinical importance. The highest-priority component defines the primary basis for the comparison of patients, while the lower-priority components are used only when higher-priority comparisons are not resolved. As a result, the treatment effect for the complete hierarchy encompasses the information contained in the leading component together with the incremental information contributed by lower-priority outcomes. The leading component and the overall hierarchy therefore represent related estimands that are generally distinct and may be strongly correlated because they are derived from overlapping patient comparisons. This relationship becomes particularly important when both quantities are of confirmatory interest, a setting that naturally arises in modern medicine development programs.

The potential use of GPC in regulatory acceptable pivotal trials for sickle cell disease illustrates this flexibility. A clinically motivated hierarchy might first compare patients according to the burden of the vaso-occlusive crisis and then use the hemoglobin response, a patient-reported outcome, or another clinically justified measure to resolve otherwise inconclusive pairs. The particular order would require careful clinical justification because vaso-occlusive crises and hemoglobin capture different manifestations of treatment benefit. Moreover, a lower-priority biomarker should not be interpreted as equivalent to a clinically consequential event only because both contribute to the overall summary in pairs.

The transthyretin amyloid cardiomyopathy (ATTR-CM)  development programs provide an established regulatory case study of progressively broader endpoint hierarchies. In ATTR-ACT, the primary FS analysis first compared all-cause mortality and then the frequency of cardiovascular-related hospitalizations among pairs not resolved by mortality \citep{Maurer2018}. ATTRibute-CM subsequently used a four-level hierarchy consisting of all-cause mortality, frequency of cardiovascular-related hospitalizations, change from baseline in NT-proBNP and change from baseline in six-minute walk distance \citep{Gillmore2024}. These examples demonstrate how hierarchical endpoints have evolved from mortality and hospitalization toward broader assessments that also incorporate biomarkers and functional capacity in regulatory applications.

When lower-priority components resolve additional pairs of patients, a hierarchical endpoint measures a broader concept of the benefit of treatment than its leading component alone, potentially supporting different regulatory claims. The complete hierarchy retains comparisons already resolved by the leading component, while adding information from lower levels. When treatment effects are directionally consistent across components and lower-priority outcomes provide reliable discriminatory information, this additional information may improve statistical efficiency and power. However, such an improvement is not automatic. Power depends on the frequency with which each level resolves pairs, the magnitude and direction of component-specific treatment effects, censoring, outcome variability, and the covariance induced by shared comparisons. A weak, noisy, or directionally discordant lower-priority component can provide little information and can complicate the interpretation of the overall effect \citep{Luo2017,Pocock2023,Pocock2024}.

\subsection{Partial Nesting and the Dual-Endpoint Problem}
\label{subsec:partial_nesting}

The distinction between the leading component and the entire hierarchy creates an important tension between clinical interpretability, regulatory acceptability, and statistical efficiency. Clinically, the leading component can remain the principal outcome of interest for a specific efficacy claim because it represents the most serious manifestation of the disease. Statistically, the complete hierarchy can provide a broader assessment of overall clinical benefit by combining information from the leading component with additional comparisons resolved by outcomes of lower priority. However, a significant result for the full hierarchy does not necessarily establish a beneficial treatment effect on its leading component or support a separate regulatory claim for that component. An overall favorable result can arise partly, or in some settings predominantly, from lower-priority outcomes. Therefore, we recommend reporting the wins and losses contributed by each component to show which levels drive the overall conclusion \citep{Luo2017,Pocock2024}.

In some confirmatory development programs, the evidentiary objective may require success in both the complete hierarchical endpoint and its leading component. In others, the protocol may allow for a separate claim for either endpoint even when the other test fails. The two hypotheses are structurally related because the leading-component comparisons are embedded within the full hierarchy. In general, the hypotheses are not logically nested. A treatment may improve survival, but worsen lower-priority outcomes sufficiently to offset that benefit in the full hierarchy, or it may improve the full hierarchy without improving survival. The resulting relationship may be described as \emph{partial nesting}: the leading component supplies a shared and clinically dominant portion of the pairwise information, whereas the full hierarchy can contain additional information contributed by lower-priority components.

The intended claims determine the testing rule \citep{FDA2022}. If the only claim requires success on both endpoints, an intersection--union test rejects the joint null hypothesis only when both marginal tests reject. Each endpoint can be tested at the full nominal level. The structural dependence between the endpoints still matters for the probability of joint success and hence for sample size \citep{Sozu2011}. If the protocol allows separate confirmatory claims, we seek strong control of the \textbf{family-wise error rate (FWER)}, the probability of rejecting at least one true null hypothesis across the family, under every configuration of true and false null hypotheses. Although a standard Bonferroni adjustment remains valid for controlling FWER (e.g., at a nominal one-sided level of $\alpha_{\mathrm{fam}} = 0.025$), it can be unnecessarily conservative when shared participants and shared pairwise comparisons induce a strong positive correlation.

To exploit this dependence, we establish the joint distribution of the \emph{test statistics} without specifying the full joint distribution of the mixed-type underlying endpoints. In a related regression setting, \citet{Marchese2018} used efficient scores to estimate joint covariate effects on correlated outcomes of different types without specifying their full joint distribution. For our pairwise comparisons, we follow the principle of simultaneous inference across marginal models, using subject-level contributions to estimate the dependence among test statistics \citep{Pipper2012}. For separate claims, we calibrate the rejection thresholds using the estimated correlation matrix under the actual data-generating law. For power planning, we specify the joint distribution of the test statistics under a planning alternative.

The same issue arises more broadly when a clinical program simultaneously evaluates several related pairwise-comparison estimands or hierarchies. For example, investigators may evaluate the leading endpoint alone, the leading endpoint followed by one lower-priority endpoint, or progressively expanded two-, three-, or multi-component hierarchies. They may also evaluate the win ratio, win odds, net benefit, and win probability derived from the same hierarchy or consider alternative clinically meaningful pairwise-comparison rules or thresholds. Multiple treatment comparisons that share a common control group raise a similar issue.

These analyses can be correlated through shared subjects, pairwise kernels, and endpoint components. We focus on comparisons between two treatment arms. Multiple treatment comparisons with a common control would require an extension of the covariance analysis. Within the two-arm setting, accounting for dependence can improve power for separate claims and allows investigators to plan for a joint claim.

\subsection{Objectives and Contributions}
\label{subsec:objectives_contributions}

This paper develops a unified inferential and multiplicity-calibration framework for vectors of correlated GPC-based estimators arising from partially nested endpoint hierarchies. We draw on the theory of $U$-statistics and its multisample extension \citep{Hoeffding1948,Lehmann1951}, single-step simultaneous inference \citep{Dunnett1955,Hothorn2008} and closed testing \citep{Marcus1976}. \citet{Bebu2016} used multivariate multisample $U$-statistics for win-ratio inference. The \texttt{BuyseMultComp} function in \texttt{BuyseTest} already provides simultaneous intervals and adjusted $p$-values for GPC analyses using a single-step max-test \citep{Ozenne2026}. We derive the covariance across hierarchies that share patients and estimated weights, identify when the later components cannot change a comparison, and use the resulting dependence to allocate error probabilities across separate claims.

Our four main contributions are as follows.
\begin{itemize}
\item \textbf{Joint covariance estimation.} We extend two-sample weighted $U$-statistic theory to vectors of GPC estimators. Using a multivariate H\'{a}jek projection adapted for estimated subject weights and the multivariate delta method, we derive the joint asymptotic covariance matrix. Under finite kernel second moments and the stated weight and nuisance conditions, the scaled covariance estimators converge in probability. The framework accommodates nested and partially nested hierarchies in two treatment arms and smooth transformations such as the win ratio, log win ratio, and win odds when well defined. We also study second-order pairing variance augmentation. For random treatment counts, Theorem~3U gives an unconditional second-order bias correction for the elementary covariance under stronger conditions.
\item \textbf{Reach, resolution, and redundancy.} We formalize the pairwise reach-and-resolution cascade ($\mathcal{R}_{l+1}=\mathcal{R}_l-\mathcal{D}_l$). When a tier exhausts all remaining ties ($\mathcal{R}_{l+1}=0$), deeper hierarchies have almost surely identical cumulative net-benefit kernels. Under common weights, the estimators then have a singular joint covariance matrix and, if their common asymptotic variance is positive, unit asymptotic correlation (Proposition~\ref{prop:exact_redundancy}). Under the uniform bounds in Proposition~\ref{prop:near_redundancy}, including an upstream variance bounded away from zero, small residual weighted reach $\epsilon_w=\mathcal R_{l+1}^w$ implies $1-\rho_{l,l+r}^*=O(\epsilon_w)$.
\item \textbf{Multiplicity calibration and error control.} For two endpoints, we prove the strict monotonicity of the correlation-aware multiplicity boundary for one-sided tests over $\rho\in(-1,1)$ and for two-sided centered-rectangle tests over $\rho\in(0,1)$ (Theorem~\ref{thm:monotonicity_frontier}). With consistent estimation of the correlation matrix under the actual data-generating law (Procedure A), we establish asymptotic strong FWER control for single-step calibration and closed testing without requiring subset pivotality (Theorem~\ref{thm:strong_fwer_control}). The result assumes prespecified allocation rules whose critical values converge to finite deterministic limits at each fixed law.
\item \textbf{Clinical priorities and sensitivity analyses.} For separate claims, we maximize the local significance level for a prospectively designated priority hypothesis (e.g., overall survival) while targeting a prespecified fraction (e.g., $\eta=0.99$) of the best mean marginal planning power found numerically on the calibrated multiplicity frontier. For a single claim requiring both endpoints, we instead calculate the probability that both marginal tests reject. We discuss stratum-preserving blinded relabeling and a correlation-shrinkage tipping-point diagnostic as exploratory sensitivity analyses. In supplementary simulations, changing the copula affected power more than null rejection rates, whereas omitting nonlinear treatment predictors could increase or decrease false positives. A synthetic application illustrates how the two testing rules can lead to different decisions on the same data.
\end{itemize}
Collectively, these advances provide a framework for confirmatory trials in which a clinically paramount standalone outcome and a broader hierarchical composite measure of clinical benefit are both of interest. The protocol should prespecify whether the efficacy of treatment must be demonstrated on both endpoints for a single claim or whether either endpoint can support the same or separate claims.

The methodological development proceeds from estimand definition to joint inference: Section~\ref{sec:framework} specifies the common-weight pairwise estimators, Section~\ref{sec:projection} establishes their joint covariance and the covariance of smooth transformations, Section~\ref{sec:reach_redundancy} explains how hierarchy construction induces dependence and redundancy, and Section~\ref{sec:calibration} uses the resulting correlation matrix for multiplicity control and power-oriented allocation. Sections~\ref{sec:simulation} and~\ref{sec:application} report the simulation results and illustrate the framework.

\section{Generalized Pairwise-Comparison Framework}
\label{sec:framework}

\subsection{Single Pairwise-Comparison Estimand}
\label{subsec:single_estimand}

Let $O_{Xi}=(X_i,Z_{Xi})$, $i=1,\ldots,m$, and $O_{Yj}=(Y_j,Z_{Yj})$, $j=1,\ldots,n$, be independent samples of full subject records from the treatment and control arms, with respective laws $P_X$ and $P_Y$. Here, $X_i,Y_j$ denote the outcome records (scalar or vector valued), and $Z_{Xi},Z_{Yj}$ contain the covariates or other variables used in the weight rules. Write $P=(P_X,P_Y)$ for the actual data-generating law and $F,G$ for its treatment and control outcome marginal laws. For independent labeled records with random arm sizes (Section~\ref{subsec:ubc}), $P$ denotes the joint law determined by these two conditional record laws and the treatment probability $p=P(D=1)$. We leave $p$ implicit in the pair notation. Let $N = m + n$ denote the total sample size, and assume that as $N \to \infty$, $m/N \to \lambda \in (0,1)$. Let $w_{X_i} > 0$ and $w_{Y_j} > 0$ denote the weights assigned to the $i$-th treated subject and the $j$-th control subject, respectively. We distinguish three types of weights: (i) constant or deterministic design weights; (ii) weights obtained by evaluating a prespecified weight function at the subject record; and (iii) weights obtained by evaluating a weight function that depends on an estimated nuisance parameter. In case (ii), the realized weights may be random even though the weight function is prespecified. In case (iii), we consider a $\sqrt{N}$-consistent nuisance parameter estimator $\hat{\bs{\eta}}$ (e.g., for propensity score or inverse-probability-of-censoring weights), with $\hat{w}_{X_i} = w_X(X_i, Z_{Xi}; \hat{\bs{\eta}})$ and $\hat{w}_{Y_j} = w_Y(Y_j, Z_{Yj}; \hat{\bs{\eta}})$, where $Z_{Xi}$ and $Z_{Yj}$ denote the subjects' baseline covariates.

Throughout, the notation $\hat w_{X_i}$ and $\hat w_{Y_j}$ denotes the weights actually used in the statistic in all three cases; for a prespecified weight function, these are the realized function values, not necessarily deterministic constants. We restrict our attention to multiplicatively separable pair weights $w_{ij}=\hat w_{X_i}\hat w_{Y_j}$. General pair-specific weights that cannot be factored into two subject-specific weights, such as certain censoring weights evaluated at a time determined by both subjects, are outside the scope of this paper.

To evaluate the efficacy of the treatment, we first define the generic weighted pairwise-comparison statistic
\begin{equation}
\label{eq:single_U}
U(\hat{\bs{\eta}}) = \frac{1}{\sum_{i=1}^m \sum_{j=1}^n \hat{w}_{X_i} \hat{w}_{Y_j}}
    \sum_{i=1}^m \sum_{j=1}^n \hat{w}_{X_i} \hat{w}_{Y_j}\, h(X_i, Y_j),
\end{equation}
where $h(x, y)$ is a generic bivariate comparison kernel (with the nuisance argument omitted when the weight function is prespecified and no parameters are estimated; for deterministic design weights, set the sample weights equal to the assigned weights).

The denominator factorizes as $\bigl(\sum_{i=1}^m\hat w_{X_i}\bigr)\bigl(\sum_{j=1}^n\hat w_{Y_j}\bigr)$. Define the normalized subject weights
\begin{equation*}
\tilde w_{Xi}=\frac{\hat w_{X_i}}{\sum_{r=1}^m\hat w_{X_r}},
\qquad
\tilde w_{Yj}=\frac{\hat w_{Y_j}}{\sum_{s=1}^n\hat w_{Y_s}}.
\end{equation*}
Then an equivalent representation of \eqref{eq:single_U} is
\begin{equation*}
U(\hat{\bs{\eta}})=
\sum_{i=1}^{m}\sum_{j=1}^{n}\tilde w_{Xi}\tilde w_{Yj}h(X_i,Y_j).
\end{equation*}
Thus $U$ is the comparison-kernel expectation under the product of two weighted empirical outcome distributions. Multiplying all weights within either arm by a common positive factor (even a sample-dependent factor) leaves $U$ unchanged.

To define the population estimand, consider independent draws $O_X=(X,Z_X)\sim P_X$ and $O_Y=(Y,Z_Y)\sim P_Y$ from their respective arms. Let $W_X=w_X(O_X;\bs{\eta}_0)$ and $W_Y=w_Y(O_Y;\bs{\eta}_0)$ denote the weights under the population rule, with the nuisance argument omitted for prespecified functions. We assume independent and identically distributed subject records within each arm and independence between arms. A design variable determining the weight may be included in the subject record; heterogeneous deterministic design weights not represented by a common population rule require a design-specific target and regularity conditions. Assume that $\mu_X=\E[W_X]$ and $\mu_Y=\E[W_Y]$ are finite and positive and that $\E[W_XW_Y|h(X,Y)|]<\infty$. The general target is
\begin{equation*}
\theta(h)=\frac{\E[W_XW_Yh(X,Y)]}{\mu_X\mu_Y}
=\iint h(x,y)\,dF_w(x)\,dG_w(y).
\end{equation*}
Define the normalized weighted full-record laws $P_{X,w}(d o)=W_X(o)P_X(d o)/\mu_X$ and $P_{Y,w}(d o)=W_Y(o)P_Y(d o)/\mu_Y$, where $W_a(o)=w_a(o;\bs\eta_0)$. Their product defines weighted expectation $\E_w[f]=\E[W_XW_Y f(O_X,O_Y)]/(\mu_X\mu_Y)$ for an integrable pair functional. The corresponding outcome marginals are $F_w(B)=\E[W_X I(X\in B)]/\mu_X$ and $G_w(B)=\E[W_Y I(Y\in B)]/\mu_Y$. Unless marked $w$, expectations refer to the original full-record laws. The population parameter $\bs{\eta}_0$ defines the target, whereas $\hat{\bs{\eta}}$ enters the sample statistic. The weighted laws reduce to the original marginal laws when weights are constant within each arm.

Two special cases are outcome-dependent weighting and baseline-covariate weighting. In the outcome-dependent case, $w_{X_i}=w_X(X_i;\bs{\eta}_0)$ and $w_{Y_j}=w_Y(Y_j;\bs{\eta}_0)$. Write $\mu_X=\E[w_X(X;\bs{\eta}_0)]$ and $\mu_Y=\E[w_Y(Y;\bs{\eta}_0)]$ for the arm-specific mean weights. The normalized weighted marginal laws are $dF_w(x)=w_X(x;\bs{\eta}_0)dF(x)/\mu_X$ and $dG_w(y)=w_Y(y;\bs{\eta}_0)dG(y)/\mu_Y$. In the baseline-covariate case, $w_{X_i}=w_X(Z_{Xi};\bs{\eta}_0)$ and $w_{Y_j}=w_Y(Z_{Yj};\bs{\eta}_0)$, where $Z_{Xi}$ and $Z_{Yj}$ are the subjects' baseline covariates. In this case $\mu_X=\E[w_X(Z_X;\bs{\eta}_0)]$ and $\mu_Y=\E[w_Y(Z_Y;\bs{\eta}_0)]$. The weighted outcome law in each arm averages its conditional outcome law over the weighted baseline-covariate distribution.

In these two special cases, the general estimand reduces, respectively, to
\begin{align*}
\theta(h)&=\frac{\iint h(x,y) w_X(x;\bs{\eta}_0)w_Y(y;\bs{\eta}_0)\,dF(x)\,dG(y)}{\mu_X\mu_Y},\\[3pt]
\theta(h)&=\frac{\E\!\left[w_X(Z_X;\bs{\eta}_0)w_Y(Z_Y;\bs{\eta}_0)\,\E\!\left[h(X,Y)\mid Z_X,Z_Y\right]\right]}{\mu_X\mu_Y}.
\end{align*}
In the second expression, the inner expectation integrates over $F(\cdot\mid Z_X)$ and $G(\cdot\mid Z_Y)$, and the outer expectation averages over independent draws of $Z_X$ and $Z_Y$ from their respective arms.

The interpretation of the weighted estimand depends on the weighting rule. Constant within-arm weights retain the original arm-specific populations, whereas outcome-dependent weights generally define reweighted outcome distributions. Inverse-probability-of-treatment weighting can identify the marginal counterfactual outcome distributions standardized to a common target population under consistency, conditional exchangeability, positivity, and an appropriate treatment-weighting rule. In that setting the target is a population-level comparison of independent draws from the two standardized distributions, rather than an average of same-covariate conditional comparisons. Similarly, when weighting is used to recover a full-data estimand in the presence of censoring or missing outcomes, identification requires additional assumptions and a weighting and kernel construction appropriate for that target. In particular, the weighted product-law definition alone does not establish identification of a full-data estimand.

The integrability conditions above define the population functional. For estimated weights, consistency of $\hat{\bs{\eta}}$ alone is insufficient to conclude consistency of $U(\hat{\bs{\eta}})$; the weight function and its empirical averages must satisfy appropriate regularity conditions so that replacing $\bs{\eta}_0$ by $\hat{\bs{\eta}}$ does not affect the probability limit. These conditions and the stronger conditions for asymptotic inference are considered in Section~\ref{sec:projection}.

Let $I(\cdot)$ denote the indicator function and suppose that larger outcome values are clinically preferable.
\begin{itemize}
    \item If $h(x, y) = I(x > y)$, then $U$ estimates the weighted win probability $\theta_W=\theta(h)$ for this kernel.
    \item If $h(x, y) = I(x < y)$, then $U$ estimates the weighted loss probability $\theta_L=\theta(h)$ for this kernel.
    \item If $h(x, y) = I(x > y) - I(x < y)$, then $U$ estimates the net benefit $\theta_{NB} = \theta_W - \theta_L$.
\end{itemize}

When applying the net-benefit kernel $h(x, y) = I(x > y) - I(x < y)$, the sum of the weighted scores,
\begin{equation*}
T  = \sum_{i=1}^m \sum_{j=1}^n \hat{w}_{X_i} \hat{w}_{Y_j}\, h(X_i, Y_j)
    = \left( \sum_{i=1}^m \sum_{j=1}^n \hat{w}_{X_i} \hat{w}_{Y_j} \right) U(\hat{\bs{\eta}}),
\end{equation*}
is a subject-weighted analogue of the Finkelstein--Schoenfeld (FS) score. Each treated--control pair receives the product of its two subject weights. The choice of weights depends on the target. \citet{Spritzler2008} weighted complete cases in pairwise comparisons of longitudinal areas under the curve. \citet{Satten2018} used subject weights to adjust multisample $U$-statistics for confounding. For the win ratio, \citet{Wang2025} developed inverse probability of treatment weighting for several target populations. Proportional win-fractions regression models how the win ratio varies with covariates \citep{Mao2021}. Its stratified extension compares patients within strata \citep{Wang2022}. With unit weights and the FS comparison rule, $T$ is the unstratified FS score, the number of treatment wins minus the number of treatment losses \citep{Finkelstein1999}.

Unlike the normalized statistic $U$, the unnormalized score $T$ is not invariant to rescaling the weights within an arm. We therefore use $U$ as the fundamental estimator throughout the subsequent development.

\subsection{Multivariate Extension to a Vector of Estimands}
\label{subsec:multivariate_extension}

We now extend the single weighted estimator in Section~\ref{subsec:single_estimand} to multiple related pairwise estimands evaluated on the same subjects, including partially nested hierarchical endpoints. Using the full-record laws of Section~\ref{subsec:single_estimand}, write $O_X=(\mathbf X,Z_X)\sim P_X$ and $O_Y=(\mathbf Y,Z_Y)\sim P_Y$ to emphasize vector-valued outcome records, with outcome marginals $\mathbf X\sim F$ and $\mathbf Y\sim G$. The observed records are $O_{Xi}=(\mathbf X_i,Z_{Xi})$, $i=1,\ldots,m$, and $O_{Yj}=(\mathbf Y_j,Z_{Yj})$, $j=1,\ldots,n$. Each of the $K$ comparison kernels may use any relevant subset of the outcome record; the dimension of that record need not equal $K$.

When discussing individual kernels, we use $X_{ik}$ and $Y_{jk}$ to denote the kernel-specific inputs extracted from the full outcome records, not necessarily their $k$th coordinates. These inputs may be scalar or vector valued, can overlap across kernels, and may be identical for different kernels. For example, a hierarchy can use several outcomes, including those used by a standalone endpoint.

Define the multivariate kernel vector $\mathbf h(\mathbf x,\mathbf y)=\bigl(h_1(\mathbf x,\mathbf y),\ldots,h_K(\mathbf x,\mathbf y)\bigr)^\top$. We also write $h_k(x_k,y_k)$ when explicitly referring to the selected inputs; this represents the same comparison as $h_k(\mathbf x,\mathbf y)$. This general formulation seamlessly encompasses three primary clinical trial scenarios:
\begin{enumerate}
    \item \textbf{Same scoring rule, distinct outcome inputs.} The same scoring rule is applied to different outcome inputs in the full records. For example, the same net-benefit kernel can be applied separately across $K$ distinct clinical endpoints (e.g., overall survival, hospitalization, and functional or symptom scores). Alternatively, for a collection of endpoints the win and loss probabilities (and, when needed, the uninformative-pair probability) can be estimated for each endpoint and subsequently transformed into the win odds as described in Section~\ref{subsec:smooth_functionals}; this uses multiple kernel components per endpoint. The visit-specific comparisons in the longitudinal DOOR analysis of \citet{Shu2025} illustrate Scenario~1, with visit-specific DOOR outcomes as distinct inputs and the same pairwise scoring rule at each visit.
    \item \textbf{Common outcome inputs, distinct scoring rules.} The kernels use the same outcome inputs but assign different comparison scores. For example, to estimate the win ratio for a single clinical outcome, we require $h_1(x, y) = I(x > y)$ and $h_2(x, y) = I(x < y)$ evaluated on common outcome inputs, where $x_1 = x_2$ and $y_1 = y_2$.
    \item \textbf{Distinct outcome inputs and scoring rules.} In partially nested hierarchies, both distinct outcomes and distinct comparison kernels (such as estimating win and loss probabilities separately across nested composite sequences) are evaluated simultaneously.
\end{enumerate}

We use the same subject weights for every kernel component, including the same nuisance parameter estimator when weights are estimated. This common-weight formulation yields a shared product of weighted empirical outcome distributions for all comparisons and preserves equality of the resulting estimates whenever two kernels coincide on the observed pairs. Endpoint- or kernel-specific weighting rules (for example, different censoring adjustments for different outcomes) are outside the current framework.

The vector of weighted estimators $\mathbf{U}(\hat{\bs{\eta}}) = (U_1(\hat{\bs{\eta}}), \dots, U_K(\hat{\bs{\eta}}))^{\top}$ is defined component-wise by
\begin{equation*}
U_k(\hat{\bs{\eta}})=
\sum_{i=1}^{m}\sum_{j=1}^{n}\tilde w_{Xi}\tilde w_{Yj}
h_k(\mathbf X_i,\mathbf Y_j),\qquad k=1,\ldots,K.
\end{equation*}

The vector of target parameters $\bs{\theta} = (\theta_1, \dots, \theta_K)^{\top}$ is defined as the expectation of each kernel under the product of the weighted treatment and control outcome laws:
\begin{equation*}
\begin{aligned}
\theta_k &= \iint h_k(\mathbf x,\mathbf y)\,dF_w(\mathbf x)\,dG_w(\mathbf y), \qquad k=1,\dots,K.
\end{aligned}
\end{equation*}
For the multivariate outcome records, define $W_X=w_X(\mathbf X,Z_X;\bs{\eta}_0)$ and $W_Y=w_Y(\mathbf Y,Z_Y;\bs{\eta}_0)$. With $\mu_X=\E[W_X]$ and $\mu_Y=\E[W_Y]$, the general target in Section~\ref{subsec:single_estimand} gives
\begin{equation*}
\theta_k=\frac{\E[W_XW_Yh_k(X_k,Y_k)]}{\mu_X\mu_Y},
\qquad k=1,\dots,K.
\end{equation*}
The weighted law of the full outcome record is $F_w(B)=\E[W_XI(\mathbf X\in B)]/\mu_X$, with $G_w$ defined analogously. In particular, the normalized weight on the marginal law of the kernel input $X_k$ is $\E[W_X\mid X_k]/\mu_X$, with an analogous expression for $Y_k$.

For outcome-dependent weighting, $dF_w(\mathbf{x})=w_X(\mathbf{x};\bs{\eta}_0)\,dF(\mathbf{x})/\E[w_X(\mathbf{X};\bs{\eta}_0)]$, with $dG_w$ defined analogously.  For baseline-covariate weighting, the numerator is the expectation of $w_X(Z_X;\bs{\eta}_0)\allowbreak w_Y(Z_Y;\bs{\eta}_0)\allowbreak\E[h_k(X_k,Y_k)\mid Z_X,Z_Y]$ over independent draws of the two baseline-covariate vectors. The denominator is $\E[w_X(Z_X;\bs{\eta}_0)]\,\E[w_Y(Z_Y;\bs{\eta}_0)]$, as in Section~\ref{subsec:single_estimand}.

For notational simplicity, in the subsequent sections we suppress boldface in $h_k(X_i,Y_j)$ when the full outcome records or relevant kernel-specific inputs are clear from context. Here $K$ is the number of elementary kernel components, not necessarily the number of hypotheses. We use $J$ for the dimension of a vector of transformed parameters (Section~\ref{subsec:smooth_transformations}) and $q$ for the number of hypotheses under simultaneous testing when distinguished from $K$ or $J$. For example, estimating win odds for three hierarchies using their respective win, loss, and uninformative probabilities entails $K=9$ elementary kernel components and $J=3$ transformed parameters; testing one hypothesis per transformed parameter gives $q=3$.

\subsection{Smooth Functionals of Pairwise Probabilities}
\label{subsec:smooth_functionals}

Many commonly used pairwise-comparison estimands are smooth transformations of the fundamental pairwise comparison probabilities under the weighted product distribution in Sections~\ref{subsec:single_estimand} and~\ref{subsec:multivariate_extension}. Under the prespecified hierarchical rule, let $\theta_W$, $\theta_L$, $\theta_T$, and $\theta_U$ denote the probabilities of a treatment win, a treatment loss, a tie, and an uninformative (unresolved) comparison, respectively:
\begin{equation*}
\theta_T = 1 - \theta_W - \theta_L -\theta_U = (1 - \theta_U) - \theta_W - \theta_L = C_U - \theta_W - \theta_L.
\end{equation*}
A pair is tied if the available outcomes allow classification as neutral under the prespecified rule. A pair is uninformative if censoring or missing data prevent classification as a win, loss, or tie after the rule has been applied. This classification records unresolved pairs explicitly. For censored time-to-event outcomes, \citet{Peron2018} instead use estimated survival probabilities to assign fractional contributions to comparisons that censoring leaves unresolved. Here, $C_U = 1 - \theta_U = \theta_W + \theta_L + \theta_T$ represents the informative (evaluable) pair fraction. Under this observed-record rule, changing follow-up can change which pairs are evaluable and hence the target itself \citep{Mao2024}. When censoring prevents observation through a common horizon, identifying the full-data contrast at that horizon generally requires assumptions about censoring. Related approaches include inverse censoring weights for the win ratio \citep{DongIPCW2020} and methods for net benefit under right censoring \citep{Ozenne2021}.

The weighted $U$-statistic vector framework encompasses not only the win probability ($\theta_W$), the loss probability ($\theta_L$), and the net benefit ($\theta_{NB} = \theta_W - \theta_L$), but also ratio-based effect measures such as the win ratio
\begin{equation*}
\theta_{WR} = \frac{\theta_W}{\theta_L}
\end{equation*}
when $\theta_L>0$, and the win odds, which incorporates tied matches when $\theta_L+\tfrac12\theta_T>0$:
\begin{equation*}
\theta_{WO} = \frac{\theta_W + \tfrac{1}{2}\theta_T}{\theta_L + \tfrac{1}{2}\theta_T}
= \frac{(1 - \theta_U) + (\theta_W - \theta_L)}{(1 - \theta_U) - (\theta_W - \theta_L)} = \frac{C_U + \theta_{NB}}{C_U - \theta_{NB}}.
\end{equation*}
Only pairs classified as ties contribute half credit to each side of the win odds. Uninformative pairs contribute to neither side of either ratio. When $\theta_U = 0$ ($C_U = 1$), $\theta_{WO} = (1 + \theta_{NB}) / (1 - \theta_{NB})$, recovering the classical tie-inclusive win odds \citep{Brunner2021,Dong2023}.

For $C_U>0$, define the net benefit conditional on an informative comparison as
\begin{equation*}
\theta_{NB}^{\mathrm{inf}}=\frac{\theta_{NB}}{C_U}
=\frac{\theta_W-\theta_L}{1-\theta_U}.
\end{equation*}
The win odds can equivalently be expressed as
\begin{equation*}
\theta_{WO}=\frac{1+\theta_{NB}^{\mathrm{inf}}}{1-\theta_{NB}^{\mathrm{inf}}},\qquad \theta_{NB}^{\mathrm{inf}}<1.
\end{equation*}
Thus the win odds is a transformation of net benefit among informative comparisons under the weighted product law, whereas the ordinary net benefit is defined across all pairs, with zero scores for ties and uninformative comparisons. This distinction is relevant when the proportion of uninformative comparisons differs across hierarchies.

A related functional is the tie-adjusted win probability (half credit for ties), $\theta_D=\theta_W+\tfrac12\theta_T=(C_U+\theta_{NB})/2$. When all comparisons are informative, it simplifies to $\theta_D=(1+\theta_{NB})/2$ and equals the DOOR probability when the comparison is based on a fully observed ordinal DOOR endpoint \citep{Evans2015}. With uninformative comparisons, the corresponding tie-adjusted win probability conditional on an informative comparison is
\begin{equation*}
\theta_D^{\mathrm{inf}}=
\frac{\theta_W+\tfrac12\theta_T}{C_U}
=\frac{1+\theta_{NB}^{\mathrm{inf}}}{2},\qquad
\theta_{WO}=\frac{\theta_D^{\mathrm{inf}}}{1-\theta_D^{\mathrm{inf}}},\quad \theta_D^{\mathrm{inf}}<1.
\end{equation*}
In particular, if all pairs are informative, $\theta_D^{\mathrm{inf}}=\theta_D$. These expressions describe the comparison rule actually used; conditioning on informative pairs need not recover the full-data DOOR probability when outcomes are incompletely observed.

The logarithmic transformations require both their numerators and denominators to be strictly positive: $\theta_W>0$ and $\theta_L>0$ for the log win ratio, and $C_U>|\theta_{NB}|$ for the log win odds. On their common domain,
\begin{equation*}
\theta_{NB}=0\quad\Longleftrightarrow\quad
\theta_{WR}=1\quad\Longleftrightarrow\quad
\theta_{WO}=1\quad\Longleftrightarrow\quad
\theta_D^{\mathrm{inf}}=\tfrac12.
\end{equation*}
These equivalences concern transformations of the same set of underlying pairwise probabilities. They apply to neutral-effect hypotheses; corresponding one-sided hypotheses also agree because the transformations preserve the sign of net benefit relative to their neutral values. Such transformations do not define distinct neutral-effect hypotheses, an observation relevant to the redundancy discussion in Section~\ref{sec:reach_redundancy}.

Under non-zero uninformative probability $\theta_U > 0$, the elementary parameter vector for tie-dependent ratio functionals is extended to $\bs{\theta} = (\theta_W, \theta_L, \theta_U)^\top \in \R^3$. Consequently, these GPC estimands can be viewed as smooth functionals of the fundamental pairwise probabilities on their respective domains, including the positivity requirements for logarithmic transformations. Thus the multivariate estimator $\mathbf U$ provides a common basis for these estimands; Section~\ref{sec:projection} quantifies their joint sampling variability by deriving the covariance of $\mathbf U$ and propagating it through the smooth transformations.

\section{Multivariate Projection, Covariance, and Estimation of Smooth Transformations}
\label{sec:projection}

We first derive the elementary vector's joint asymptotic distribution, then distinguish the finite-sample covariance from its leading term and construct consistent covariance estimators. The delta method in Section~\ref{subsec:smooth_transformations} transfers these results to the clinically relevant estimands defined in Section~\ref{subsec:smooth_functionals}.
Section~\ref{subsec:ubc} treats independent labeled subjects with random arm sizes separately and develops a signed correction for the bias of the pooled covariance estimator.

\subsection{Multivariate Projection Representation}\label{subsec:projection-representation}

Throughout this section, the two independent samples consist of full subject records $O_{Xi}=(\mathbf X_i,Z_{Xi})$, $i=1,\ldots,m$, and $O_{Yj}=(\mathbf Y_j,Z_{Yj})$, $j=1,\ldots,n$, as defined in Section~\ref{subsec:multivariate_extension}. We use the common population weights $W_{Xi}=w_X(O_{Xi};\bs{\eta}_0)$ and $W_{Yj}=w_Y(O_{Yj};\bs{\eta}_0)$ for all $K$ kernels, with $W_X,W_Y$ denoting their generic subject-level counterparts and $\mu_X=\E[W_X]$, $\mu_Y=\E[W_Y]$. All expectations over $O_X$ and $O_Y$ below refer to their original arm-specific distributions, unless a weighted law is explicitly indicated.

For each kernel, define the conditional expectations under the weighted marginal laws at the true nuisance parameter $\bs{\eta}_0$:
\begin{align*}
g_{k,1,0}(\mathbf x)
&=\E\!\left[\frac{W_Y}{\mu_Y}h_k(\mathbf x,\mathbf Y)\right]
=\int h_k(\mathbf x,\mathbf y)\,dG_w(\mathbf y),\\
g_{k,0,1}(\mathbf y)
&=\E\!\left[\frac{W_X}{\mu_X}h_k(\mathbf X,\mathbf y)\right]
=\int h_k(\mathbf x,\mathbf y)\,dF_w(\mathbf x).
\end{align*}
In the first expectation the integration is over the full record $O_Y$, and in the second it is over $O_X$, so the weights need not be functions of the outcomes alone. By construction,
\begin{equation*}
\E\!\left[\frac{W_X}{\mu_X}g_{k,1,0}(\mathbf X)\right]
=\E\!\left[\frac{W_Y}{\mu_Y}g_{k,0,1}(\mathbf Y)\right]=\theta_k.
\end{equation*}
The corresponding vectors of conditional expectations are
\begin{equation*}
\bs{g}_{1,0}(\mathbf x)=\bigl(g_{1,1,0}(\mathbf x),\ldots,g_{K,1,0}(\mathbf x)\bigr)^\top,
\qquad
\bs{g}_{0,1}(\mathbf y)=\bigl(g_{1,0,1}(\mathbf y),\ldots,g_{K,0,1}(\mathbf y)\bigr)^\top.
\end{equation*}

The first-order kernel contributions for the normalized weighted statistic with the weight functions evaluated at $\bs{\eta}_0$ are
\begin{align*}
\bs\phi_X(O_X)
&=\frac{W_X}{\mu_X}\{\bs g_{1,0}(\mathbf X)-\bs\theta\},\\
\bs\phi_Y(O_Y)
&=\frac{W_Y}{\mu_Y}\{\bs g_{0,1}(\mathbf Y)-\bs\theta\}.
\end{align*}
Both have mean zero under the original arm distributions. Centering the conditional kernel averages at $\bs\theta$ before multiplying by the normalized weights accounts for the stochastic normalization of the ratio estimator.

For estimated weights, let $\bs{\eta}_0\in\R^{d_\eta}$ denote the population nuisance parameter, with $\hat{\bs{\eta}}$ satisfying the asymptotically linear representation
\begin{equation}
\label{eq:nuisance_expansion_full_records}
\begin{aligned}
\sqrt N(\hat{\bs\eta}-\bs\eta_0)
={}&\frac1{\sqrt N}\sum_{i=1}^m\bs\psi_{\eta,X}(O_{Xi})
+\frac1{\sqrt N}\sum_{j=1}^n\bs\psi_{\eta,Y}(O_{Yj})+o_p(1),
\end{aligned}
\end{equation}
where $\E[\bs\psi_{\eta,X}(O_X)]=\E[\bs\psi_{\eta,Y}(O_Y)]=\mathbf 0$ and the contributions have finite second moments. This representation uses the pooled sample-size normalization $N=m+n$ and conditions on the two sample sizes. For prespecified weight functions, the nuisance contribution is omitted.

Taylor expansion yields
\begin{equation}
\label{eq:taylor_expansion_weights}
\mathbf U(\hat{\bs\eta})-\bs\theta
=\{\mathbf U(\bs\eta_0)-\bs\theta\}
+\mathbf D_{\bs\eta}(\hat{\bs\eta}-\bs\eta_0)+o_p(N^{-1/2}),
\end{equation}
where the $K\times d_\eta$ matrix $\mathbf D_{\bs\eta}$ is the derivative of the normalized population functional at $\bs\eta_0$, equivalently the probability limit of the sample Jacobian under the regularity conditions below. Write $\dot W_X=\partial w_X(O_X;\bs\eta)/\partial\bs\eta|_{\bs\eta_0}$ and define $\dot W_Y$ analogously as column vectors. Differentiating both numerator and denominator gives
\begin{equation}
\label{eq:population_weight_jacobian}
\begin{aligned}
\mathbf D_{\bs\eta}={}&
\frac1{\mu_X}\E\!\left[\{\bs g_{1,0}(\mathbf X)-\bs\theta\}\dot W_X^\top\right]\\
&+\frac1{\mu_Y}\E\!\left[\{\bs g_{0,1}(\mathbf Y)-\bs\theta\}\dot W_Y^\top\right].
\end{aligned}
\end{equation}
This accounts for the changes in both arm mean weights when nuisance parameters are estimated. In particular, a parameter entering only as a positive arm-specific multiplicative factor cancels identically in the normalized statistic and has zero derivative. Thus the marginal treatment prevalence need not be included as an additional nuisance parameter merely because stabilized inverse-probability-of-treatment weights have arm-specific prevalence factors. With fixed arm sizes, $m/N$ is deterministic and has no stochastic influence contribution.

We define the nuisance-adjusted subject contributions:
\begin{align*}
\tilde{\bs g}_{1,0}(O_{Xi})
&=\bs\phi_X(O_{Xi})+\lambda\mathbf D_{\bs\eta}\bs\psi_{\eta,X}(O_{Xi}),
\\
\tilde{\bs g}_{0,1}(O_{Yj})
&=\bs\phi_Y(O_{Yj})+(1-\lambda)\mathbf D_{\bs\eta}\bs\psi_{\eta,Y}(O_{Yj}).
\end{align*}
The factors $\lambda$ and $1-\lambda$ asymptotically convert the pooled normalization in \eqref{eq:nuisance_expansion_full_records} to the arm-specific sample means below. For prespecified weight functions, the second terms are absent even if the realized weights are random. If there are estimated weight parameters, write $\bs A_X=\lambda\mathbf D_{\bs\eta}\bs\psi_{\eta,X}(O_X)$ and $\bs A_Y=(1-\lambda)\mathbf D_{\bs\eta}\bs\psi_{\eta,Y}(O_Y)$. The covariance in each arm $a\in\{X,Y\}$ is
\begin{equation*}
\begin{aligned}
\Cov(\bs\phi_a+\bs A_a)
={}&\Cov(\bs\phi_a)+\Cov(\bs A_a)\\
&+\Cov(\bs\phi_a,\bs A_a)+\Cov(\bs A_a,\bs\phi_a).
\end{aligned}
\end{equation*}
The cross-covariances retain their signs. Estimation of the weights can therefore either increase or decrease the variance relative to evaluating the weights at their population values.

We define the joint first-order H\'{a}jek-type representation of $\mathbf U(\hat{\bs\eta})-\bs\theta$ by
\begin{equation}
\label{eq:hajek_projection}
\bs{\hat U}=\frac1m\sum_{i=1}^m\tilde{\bs g}_{1,0}(O_{Xi})
+\frac1n\sum_{j=1}^n\tilde{\bs g}_{0,1}(O_{Yj}).
\end{equation}
Both arm contributions have mean zero, so $\E[\bs{\hat U}]=\mathbf 0$. This is an asymptotically equivalent linear representation, not a claim that the nonlinear ratio estimator with estimated weights has this exact finite-sample orthogonal projection.

\begin{lemma}[Multivariate first-order projection under estimated weights]
\label{lem:hajek_projection}
Suppose that the subject records are independent and identically distributed within each arm, the two samples are independent, $K$ and $d_\eta$ are fixed, and $m/N\to\lambda\in(0,1)$. Assume for $k=1,\ldots,K$ that $\E[h_k(\mathbf X,\mathbf Y)^2]<\infty$. For both arms assume $0<c\le w_a(O_a;\bs\eta)\le C<\infty$ almost surely in a fixed neighborhood of $\bs\eta_0$ (or at the prespecified function when no nuisance parameters are estimated). In the estimated-weight case assume that the weight functions are continuously differentiable in that neighborhood with uniformly bounded first derivatives, the sample Jacobian converges uniformly in probability on a sufficiently small neighborhood to the continuous population Jacobian, and \eqref{eq:nuisance_expansion_full_records} holds with finite second moments. Then
\begin{equation*}
\mathbf U(\hat{\bs\eta})-\bs\theta=\bs{\hat U}+\mathbf R_N,
\qquad \sqrt N\,\mathbf R_N\Xto{p}\mathbf 0.
\end{equation*}
\end{lemma}

To see the representation, first consider the statistic in the population weight rule. Its numerator is a two-sample $U$-statistic and its denominator is the product of two sample mean weights. A first-order expansion of this ratio gives the two mean-zero kernel contributions above; the degenerate pair remainder has order $O_p((mn)^{-1/2})$ before the random-normalization remainder (Section~\ref{subsec:covariance_matrix}). The law of large numbers, finite second moments, and positive population mean weights justify the expansion. For estimated weights, uniform Jacobian convergence and \eqref{eq:nuisance_expansion_full_records} give \eqref{eq:taylor_expansion_weights}. Combining the expansions yields the lemma, because $m/N\to\lambda$ and $n/N\to 1-\lambda$. This also establishes consistency of the weighted estimator under the stated regularity conditions.

This joint representation captures the dependence arising from shared trial participants at different endpoints and propagates the first-order uncertainty associated with weight estimation. Define the two $K\times K$ arm-specific covariance matrices
\begin{equation*}
\tilde{\bs\xi}_{1,0}=\Cov\{\tilde{\bs g}_{1,0}(O_X)\},
\qquad
\tilde{\bs\xi}_{0,1}=\Cov\{\tilde{\bs g}_{0,1}(O_Y)\}.
\end{equation*}

\begin{theorem}[Joint Asymptotic Normality under Estimated Weights]
\label{thm:asymptotic_normality}
Define the asymptotic covariance matrix
\begin{equation*}
\bs\Sigma^*=\lambda^{-1}\tilde{\bs\xi}_{1,0}
+(1-\lambda)^{-1}\tilde{\bs\xi}_{0,1}.
\end{equation*}

We also write $\bs\Sigma_U^*\equiv\bs\Sigma^*$ to distinguish this $K\times K$ limiting covariance from the covariance of transformed estimands below. It depends on the actual full-record law $P$.
Under the conditions of Lemma~\ref{lem:hajek_projection},
\begin{equation*}
\sqrt N\{\mathbf U(\hat{\bs\eta})-\bs\theta\}
\Xto{d}\mathcal N_K(\mathbf 0,\bs\Sigma^*).
\end{equation*}
The limiting normal law may be singular when some kernels are redundant. The result follows from the multivariate central limit theorem applied to the two independent arm-specific sums and Slutsky's theorem.
\end{theorem}

\subsection{Finite-Sample Covariance Matrix and Second-Order Augmentation}

\label{subsec:covariance_matrix}

Let $\bs\Sigma_U\equiv\bs\Sigma=\Cov\{\mathbf U(\hat{\bs\eta})\}$ denote the elementary $K\times K$ finite-sample covariance of the full estimator, rather than the covariance of its first-order representation. Since the sums in \eqref{eq:hajek_projection} are independent, the covariance of that representation is exactly
\begin{equation*}
\Cov(\bs{\hat U})=
\frac{\tilde{\bs\xi}_{1,0}}{m}+\frac{\tilde{\bs\xi}_{0,1}}{n}.
\end{equation*}

The relevant second-order coefficient instead involves the residual left after subtracting both weighted arm-specific kernel averages. In the population weight rule, define the residual and the weighted degenerate pair kernel $\mathbf q$ (distinct from the scalar number of hypotheses $q$) by
\begin{align*}
\mathbf r(\mathbf X,\mathbf Y)
&=\mathbf h(\mathbf X,\mathbf Y)-\bs g_{1,0}(\mathbf X)
-\bs g_{0,1}(\mathbf Y)+\bs\theta,\\
\mathbf q(O_X,O_Y)
&=\frac{W_XW_Y}{\mu_X\mu_Y}\mathbf r(\mathbf X,\mathbf Y),\\
\bs\xi_{1,1}
&=\E[\mathbf q(O_X,O_Y)\mathbf q(O_X,O_Y)^\top].
\end{align*}
Integrating the residual against either weighted marginal law gives zero. Independence of the arm records therefore implies $\E[\mathbf q\mid O_X]=\E[\mathbf q\mid O_Y]=\mathbf 0$. For distinct pairs sharing one subject, conditional independence and degeneracy imply that their pair contributions are uncorrelated; pairs sharing neither subject are independent. Hence,
\begin{equation*}
\Cov\!\left\{\frac1{mn}\sum_{i=1}^m\sum_{j=1}^n
\mathbf q(O_{Xi},O_{Yj})\right\}=\frac{\bs\xi_{1,1}}{mn}.
\end{equation*}
This pair covariance involves squared population weight factors through the outer product of $\mathbf q$ and is not the covariance of the raw kernel under the weighted outcome laws.

For clarity, let $\bar W_X=m^{-1}\sum_i W_{Xi}$ and $\bar W_Y=n^{-1}\sum_j W_{Yj}$ be the realized sample means at the population weight rule. The decomposition of $\mathbf h-\bs\theta$ into the two centered kernel averages and $\mathbf r$ yields an exact algebraic identity for the statistic at that rule:
\begin{equation}
\label{eq:weighted_ratio_decomposition}
\begin{aligned}
\mathbf U(\bs\eta_0)-\bs\theta
={}&\frac{\mu_X}{\bar W_X}\frac1m\sum_{i=1}^m\bs\phi_X(O_{Xi})
+\frac{\mu_Y}{\bar W_Y}\frac1n\sum_{j=1}^n\bs\phi_Y(O_{Yj})\\
&+\frac{\mu_X\mu_Y}{\bar W_X\bar W_Y}\frac1{mn}
\sum_{i=1}^m\sum_{j=1}^n\mathbf q(O_{Xi},O_{Yj}).
\end{aligned}
\end{equation}
This identity explains both the first-order ratio expansion and the scope of the pairing term. In the unweighted case (or with prespecified constant weights within each arm), all mean-weight ratios are one, the first-order terms and the pair term are mutually uncorrelated, and $\mathbf q=\mathbf r$. Consequently, the full finite-sample covariance is exactly
\begin{equation}
\label{eq:sigma_kl}
\bs\Sigma=
\frac{\tilde{\bs\xi}_{1,0}}m+\frac{\tilde{\bs\xi}_{0,1}}n
+\frac{\bs\xi_{1,1}}{mn}\qquad\text{(prespecified constant within-arm weights).}
\end{equation}
For these weights, the nuisance effect is absent. With general random subject weights, the ratios in \eqref{eq:weighted_ratio_decomposition} are random; estimating the nuisance parameters can also introduce higher-order terms. Thus, adding $\bs\xi_{1,1}/(mn)$ to the covariance of the first-order representation does not generally give the exact covariance or establish second-order accuracy for the full normalized estimator. As a simple check, with unit weights and additive kernel $h(x,y)=x-y$, the residual $r$ is identically zero, and the covariance is entirely first order even though $\Var\{h(X,Y)\}$ can be positive.

For proportional arm growth the first-order covariance is $O(N^{-1})$ and the population-normalized degenerate-pair contribution is $O((mn)^{-1})=O(N^{-2})$. Its practical importance depends on the comparison rule, weight distribution and sample sizes. Moreover, convergence of the scaled first-order remainder to zero in probability is sufficient for Theorem~\ref{thm:asymptotic_normality}, but not by itself for convergence of the actual covariance. If the stronger second-moment condition $N\E\|\mathbf R_N\|^2\to0$ holds, the Cauchy--Schwarz inequality and \eqref{eq:hajek_projection} imply
\begin{equation*}
N\bs\Sigma\longrightarrow\bs\Sigma^*.
\end{equation*}
Without this additional control, $\bs\Sigma^*$ is the covariance of the limiting normal distribution and should not automatically be identified with the limit of the scaled finite-sample covariance.

\subsection{Influence-Function Estimation}\label{subsec:influence-estimation}

To estimate the asymptotic covariance, we use the common normalized subject weights $\tilde w_{Xi},\tilde w_{Yj}$ defined in Section~\ref{subsec:single_estimand}. All fitted kernels use the full outcome records, whereas the sample weights are allowed to depend on the full subject records. The empirical conditional kernel averages are
\begin{align*}
\hat g_{k,1,0}(\mathbf X_i)
&=\sum_{j=1}^{n}\tilde w_{Yj}h_k(\mathbf X_i,\mathbf Y_j),\\
\hat g_{k,0,1}(\mathbf Y_j)
&=\sum_{i=1}^{m}\tilde w_{Xi}h_k(\mathbf X_i,\mathbf Y_j).
\end{align*}
Let $\hat{\bs g}_{1,0}$ and $\hat{\bs g}_{0,1}$ denote the corresponding $K$-vectors, and $\bar w_X=m^{-1}\sum_i\hat w_{X_i}$ and $\bar w_Y=n^{-1}\sum_j\hat w_{Y_j}$ the fitted sample mean weights. In the estimated-weight case, the $K\times d_\eta$ sample Jacobian of the normalized statistic at $\hat{\bs\eta}$ is
\begin{equation*}
\begin{aligned}
\hat{\mathbf D}_{\bs\eta}
={}&\frac{1}{m\bar w_X}\sum_{i=1}^m
\{\hat{\bs g}_{1,0}(\mathbf X_i)-\mathbf U\}\hat{\dot w}_{Xi}^{\top}\\
&+\frac{1}{n\bar w_Y}\sum_{j=1}^n
\{\hat{\bs g}_{0,1}(\mathbf Y_j)-\mathbf U\}\hat{\dot w}_{Yj}^{\top},
\end{aligned}
\end{equation*}
where $\mathbf U=\mathbf U(\hat{\bs\eta})$, $\hat{\dot w}_{Xi}=\partial w_X(O_{Xi};\bs\eta)/\partial\bs\eta|_{\hat{\bs\eta}}$, and $\hat{\dot w}_{Yj}$ is defined analogously. This is the sample counterpart of \eqref{eq:population_weight_jacobian}; it includes the derivatives of the normalizing denominators. Let $\hat{\bs\psi}_{\eta,X}(O_{Xi})$ and $\hat{\bs\psi}_{\eta,Y}(O_{Yj})$ be consistent fitted contributions for the representation in \eqref{eq:nuisance_expansion_full_records}.

The adjusted empirical influence contributions are
\begin{align*}
\widehat{\tilde{\bs g}}_{1,0}(O_{Xi})
&=\frac{\hat w_{X_i}}{\bar w_X}\{\hat{\bs g}_{1,0}(\mathbf X_i)-\mathbf U\}
+\frac{m}{N}\hat{\mathbf D}_{\bs\eta}\hat{\bs\psi}_{\eta,X}(O_{Xi}),\\
\widehat{\tilde{\bs g}}_{0,1}(O_{Yj})
&=\frac{\hat w_{Y_j}}{\bar w_Y}\{\hat{\bs g}_{0,1}(\mathbf Y_j)-\mathbf U\}
+\frac{n}{N}\hat{\mathbf D}_{\bs\eta}\hat{\bs\psi}_{\eta,Y}(O_{Yj}).
\end{align*}
The nuisance terms are zero when weight functions are prespecified. For example, if a regular nuisance estimator admits \eqref{eq:nuisance_expansion_full_records} through pooled estimating equations with nonsingular limiting sensitivity matrix, its arm-specific influence contributions can be estimated using the negative inverse fitted sensitivity matrix times the estimating functions centered within each arm. The centering reflects the fixed arm-size sampling scheme.

Let $\overline{\tilde{\bs g}}_X$ and $\overline{\tilde{\bs g}}_Y$ be the empirical arm means of the adjusted contributions above. Using the usual sample covariance divisors for $m,n>1$, define
\begin{equation*}
\begin{aligned}
\widehat{\tilde{\bs\xi}}_{1,0}
&=\frac1{m-1}\sum_{i=1}^m
\{\widehat{\tilde{\bs g}}_{1,0}(O_{Xi})-\overline{\tilde{\bs g}}_X\}
\{\widehat{\tilde{\bs g}}_{1,0}(O_{Xi})-\overline{\tilde{\bs g}}_X\}^\top,\\
\widehat{\tilde{\bs\xi}}_{0,1}
&=\frac1{n-1}\sum_{j=1}^n
\{\widehat{\tilde{\bs g}}_{0,1}(O_{Yj})-\overline{\tilde{\bs g}}_Y\}
\{\widehat{\tilde{\bs g}}_{0,1}(O_{Yj})-\overline{\tilde{\bs g}}_Y\}^\top.
\end{aligned}
\end{equation*}
Taking the covariance after adding the kernel and nuisance contributions ensures that the two cross-covariances as well as the nuisance variance enter with the appropriate scaling.

For the pair term, restore the degenerate residual construction rather than centering only at the grand mean. Define
\begin{align*}
\hat{\mathbf r}_{ij}
&=\mathbf h(\mathbf X_i,\mathbf Y_j)-\hat{\bs g}_{1,0}(\mathbf X_i)
-\hat{\bs g}_{0,1}(\mathbf Y_j)+\mathbf U,\\
\hat{\mathbf q}_{ij}
&=\frac{\hat w_{X_i}\hat w_{Y_j}}{\bar w_X\bar w_Y}\hat{\mathbf r}_{ij}.
\end{align*}
The weighted row and column sums of $\hat{\mathbf r}_{ij}$ vanish, so $\sum_j\hat{\mathbf q}_{ij}=\mathbf 0$ and $\sum_i\hat{\mathbf q}_{ij}=\mathbf 0$. The plug-in estimator of the population pair covariance is
\begin{equation*}
\begin{aligned}
\hat{\bs\xi}_{1,1}
&=\frac1{mn}\sum_{i=1}^m\sum_{j=1}^n\hat{\mathbf q}_{ij}\hat{\mathbf q}_{ij}^{\top}\\
&=\frac1{mn}\sum_{i=1}^m\sum_{j=1}^n
\frac{\hat w_{X_i}^2\hat w_{Y_j}^2}{\bar w_X^2\bar w_Y^2}
\hat{\mathbf r}_{ij}\hat{\mathbf r}_{ij}^{\top}.
\end{aligned}
\end{equation*}
In particular, the squared weights apply to each residual outer product; replacing them by a separate aggregate weight factor multiplying a raw-kernel covariance does not estimate the degenerate pair coefficient in general.

The first-order covariance estimator and the optional pair-augmented version are
\begin{align}
\hat{\bs\Sigma}_{\mathrm{first}}
&=\frac{\widehat{\tilde{\bs\xi}}_{1,0}}m
+\frac{\widehat{\tilde{\bs\xi}}_{0,1}}n,\notag\\
\hat{\bs\Sigma}_{\mathrm{aug}}
&=\hat{\bs\Sigma}_{\mathrm{first}}+\frac{\hat{\bs\xi}_{1,1}}{mn}.
\label{eq:hat_sigma_kl}
\end{align}
For independent samples of fixed sizes, both estimators are positive semidefinite and target the same first-order covariance after scaling by $N$. For inference, denote the chosen elementary covariance estimator by $\hat{\bs\Sigma}_U$; the first-order estimator $\hat{\bs\Sigma}_{\mathrm{first}}$ is the default, and $\hat{\bs\Sigma}_{\mathrm{aug}}$ is an optional alternative. The notation $\hat{\bs\Sigma}\equiv\hat{\bs\Sigma}_{\mathrm{aug}}$ denotes the augmented estimator in the numerical comparisons. The augmented estimator includes the estimated degenerate pair coefficient but does not in general correct all second-order terms or eliminate finite-sample bias. Its finite-sample performance relative to the first-order estimator is an empirical question. For net benefit and the win ratio, \citet{Verbeeck2020} evaluated small-sample variance bias, type~I error and confidence interval coverage.

\paragraph{Exact unbiased covariance estimation in the unweighted special case.} The area under a receiver operating characteristic curve is a familiar two-sample rank functional. For correlated areas, \citet{DeLong1988} estimated the covariance from subject-level comparisons. \citet{Xu2024} showed that the expected DeLong covariance estimate minus the true covariance matrix is positive semidefinite. For a single Mann--Whitney effect, \citet{Brunner2025} derived an unbiased variance estimator allowing ties. We give the corresponding covariance calculation for a vector of general unweighted pairwise kernels.
Even when \eqref{eq:sigma_kl} is exact, the empirical row and column covariance estimators already include part of the pairing contribution. With prespecified constant within-arm weights and $m,n>1$, write $S_X$ and $S_Y$ for the usual sample covariance matrices of the unweighted row and column means of $\mathbf h$, respectively (equivalently, the arm covariance estimators above with no nuisance terms). By the two-sample decomposition,
\begin{equation*}
\E[S_X]=\tilde{\bs\xi}_{1,0}+\frac{\bs\xi_{1,1}}n,
\qquad
\E[S_Y]=\tilde{\bs\xi}_{0,1}+\frac{\bs\xi_{1,1}}m.
\end{equation*}
For double-centered pair residuals under unit weights, the unbiased estimator of the population residual covariance is
\begin{equation*}
\hat{\bs\xi}_{1,1}^{\mathrm u}
=\frac{1}{(m-1)(n-1)}\sum_{i=1}^m\sum_{j=1}^n
\hat{\mathbf r}_{ij}\hat{\mathbf r}_{ij}^{\top}.
\end{equation*}
Indeed, double centering annihilates the two additive projections and the mean; the remaining degenerate pair array has covariance zero between distinct pairs. Its two-way centering operator has rank $(m-1)(n-1)$, which gives the stated expectation of the residual outer-product sum. Therefore an exactly unbiased covariance estimator in this special case is
\begin{equation*}
\hat{\bs\Sigma}_{u}=\frac{S_X}{m}+\frac{S_Y}{n}
-\frac{\hat{\bs\xi}_{1,1}^{\mathrm u}}{mn}.
\end{equation*}
The subtraction, rather than addition, is necessary because the empirical row and column covariance contributions each already contain the pairing covariance once after scaling. This is an exact unbiasedness statement specific to the unweighted two-sample statistic, not to general normalized or estimated weights; the unbiased matrix need not be positive semidefinite in finite samples. In this special case $\E[\hat{\bs\Sigma}_{\mathrm{first}}]=\bs\Sigma_U+\bs\xi_{1,1}/(mn)$; adding the nonnegative pair covariance term increases the bias in positive-semidefinite order. This motivates the first-order default without assuming that it is unbiased or always more accurate under general weights.

\begin{theorem}[$L_2$-Based Consistency of the Covariance Estimator under Estimated Weights]
\label{thm:covariance_consistency}
Suppose the conditions of Lemma~\ref{lem:hajek_projection} hold. In the estimated-weight case, assume in addition that $\hat{\mathbf D}_{\bs\eta}\Xto{p}\mathbf D_{\bs\eta}$ and that the fitted nuisance contributions are empirically mean-square consistent within each arm, that is,
\begin{equation*}
\begin{aligned}
\frac1m\sum_{i=1}^m\|\hat{\bs\psi}_{\eta,X}(O_{Xi})-\bs\psi_{\eta,X}(O_{Xi})\|^2
&\Xto{p}0,\\
\frac1n\sum_{j=1}^n\|\hat{\bs\psi}_{\eta,Y}(O_{Yj})-\bs\psi_{\eta,Y}(O_{Yj})\|^2
&\Xto{p}0.
\end{aligned}
\end{equation*}
Then the first-order and pair-augmented covariance estimators satisfy
\begin{equation*}
N\hat{\bs\Sigma}_{\mathrm{first}}\Xto{p}\bs\Sigma_U^*,
\qquad N\hat{\bs\Sigma}_{\mathrm{aug}}\Xto{p}\bs\Sigma_U^*.
\end{equation*}
\end{theorem}

To justify the empirical mean-square step, at population weights the unnormalized row and column averages converge in empirical mean square to their population counterparts: conditional on a subject in one arm, the average over the opposite arm has conditional variance of order the inverse opposite-arm sample size, whose unconditional expectation is finite by the kernel second-moment and bounded-weight conditions. The random arm mean weights converge to their positive expectations. Replacement of the population weights by fitted weights preserves empirical mean-square convergence because the uniform derivative bound gives $\max_{a,i}|\hat w_{a_i}-W_{a_i}|=o_p(1)$ on the consistency neighborhood, and the empirical average of $\|\mathbf h\|^2$ over all pairs is $O_p(1)$ by the two-sample law of large numbers. These facts and the assumed nuisance-contribution convergence yield empirical mean-square consistency of the adjusted arm contributions. The sample covariance matrices consequently converge in probability to their population counterparts. The same row and column bounds, together with consistency of $\mathbf U$, give empirical mean-square consistency of $\hat{\mathbf q}_{ij}$ for $\mathbf q(O_{Xi},O_{Yj})$. Using the two-sample law of large numbers for the integrable outer products of $\mathbf q$ gives $\hat{\bs\xi}_{1,1}\Xto{p}\bs\xi_{1,1}$. Thus $N\hat{\bs\xi}_{1,1}/(mn)=o_p(1)$, and both scaled estimators have the asserted limit. Only finite kernel second moments, rather than uniformly bounded comparison kernels, are required for this argument, along with the stated weight and nuisance regularity conditions.

\begin{remark}[Prespecified weight functions and estimated nuisance weights]
\label{rem:weights_distinction}
The results apply to iid full subject records with prespecified weight functions or regular estimated weight functions satisfying the stated moment, smoothness and sampling conditions. The realized prespecified weights can be random. Heterogeneous deterministic design weights not generated by a common population rule require a separate design-specific argument. Under fitted weights, a nuisance adjustment is required unless its first-order contribution vanishes under the particular weight rule; a saturated model does not by itself establish that the contribution is zero. Combining the subject-specific kernel and nuisance contributions preserves their signed cross-covariances. First-order covariance consistency does not imply exact finite-sample variance calibration.
\end{remark}

For a positive-semidefinite matrix $\mathbf A$ with strictly positive diagonal entries, define $\operatorname{corr}(\mathbf A)=\operatorname{diag}(\mathbf A)^{-1/2}\mathbf A\operatorname{diag}(\mathbf A)^{-1/2}$, where $\operatorname{diag}(\mathbf A)$ denotes its diagonal matrix. In particular, when defined, the elementary correlations are $\mathbf R_U=\operatorname{corr}(\bs\Sigma_U^*)$ and $\widehat{\mathbf R}_U=\operatorname{corr}(\hat{\bs\Sigma}_U)$. Some elementary kernel components can have zero variance (e.g., an identically zero uninformative-pair indicator); the full elementary correlation matrix need not then be defined.

\begin{theorem}[Consistency of the Correlation Estimator]
\label{thm:correlation_consistency}
Under Theorem~\ref{thm:covariance_consistency}, let $\mathbf L\in\R^{d\times K}$ be fixed and $\widehat{\mathbf L}\Xto{p}\mathbf L$ for fixed $d$. If all diagonal elements of $\mathbf L\bs\Sigma_U^*\mathbf L^\top$ are strictly positive, then the corresponding empirical correlation matrix is well defined with probability tending to one and
\begin{equation*}
\operatorname{corr}(\widehat{\mathbf L}\hat{\bs\Sigma}_U\widehat{\mathbf L}^{\top})
\Xto{p}\operatorname{corr}(\mathbf L\bs\Sigma_U^*\mathbf L^\top).
\end{equation*}
This follows from Theorem~\ref{thm:covariance_consistency}, Slutsky's theorem and continuity of the correlation mapping on positive-semidefinite matrices with strictly positive diagonal. Taking $\mathbf L=\mathbf I_K$ recovers elementary correlation consistency when all elementary variances are positive. The general statement applies to selected smooth transformations by using the appropriate Jacobian rows in Section~\ref{subsec:smooth_transformations}, even if the elementary covariance or the transformed covariance is singular.
\end{theorem}

\subsection{Smooth Transformations}

\label{subsec:smooth_transformations}

Many clinically relevant estimands are smooth transformations of elementary pairwise probabilities. As distinguished in Section~\ref{subsec:multivariate_extension}, $K$ is the number of elementary kernel components, whereas $J$ is the dimension of the transformed parameter vector. Let $\bs\psi=\mathbf g(\bs\theta)$ denote a $J$-dimensional parameter of interest, where $\mathbf g:\mathcal D\subseteq\R^K\to\R^J$ is continuously differentiable on an open neighborhood of $\bs\theta$ in its domain with Jacobian matrix
\begin{equation*}
\mathbf J_{\mathbf g}(\bs\theta)
=\frac{\partial\mathbf g(\bs\theta)}{\partial\bs\theta^\top}
\in\R^{J\times K}.
\end{equation*}
Let $\hat{\bs\psi}=\mathbf g(\mathbf U)$ denote the corresponding plug-in estimator. By Theorem~\ref{thm:asymptotic_normality} and the multivariate delta method,
\begin{equation}
\label{eq:delta_asymptotic}
\sqrt N\{\mathbf g(\mathbf U)-\mathbf g(\bs\theta)\}
\Xto{d}\mathcal N_J(\mathbf 0,\bs\Sigma_{\bs\psi}^*),
\qquad
\bs\Sigma_{\bs\psi}^*=\mathbf J_{\mathbf g}(\bs\theta)
\bs\Sigma_U^*\mathbf J_{\mathbf g}(\bs\theta)^\top .
\end{equation}
Accordingly, the finite-sample covariance matrix of $\hat{\bs\psi}$ is approximated to first order, rather than given exactly, by
\begin{equation*}
\bs\Sigma_{\bs\psi}\approx
\mathbf J_{\mathbf g}(\bs\theta)\bs\Sigma_U
\mathbf J_{\mathbf g}(\bs\theta)^\top,
\end{equation*}
whenever the finite-sample covariances exist and the approximation is appropriate, and a plug-in estimator is
\begin{equation*}
\hat{\bs\Sigma}_{\bs\psi}=
\mathbf J_{\mathbf g}(\mathbf U)\hat{\bs\Sigma}_U
\mathbf J_{\mathbf g}(\mathbf U)^\top.
\end{equation*}
By Theorem~\ref{thm:covariance_consistency} and the continuous mapping theorem, $N\hat{\bs\Sigma}_{\bs\psi}\Xto{p}\bs\Sigma_{\bs\psi}^*$. This result holds for either choice of $\hat{\bs\Sigma}_U$ described in Section~\ref{subsec:influence-estimation}, equation~\eqref{eq:hat_sigma_kl}. For convergence of the scaled actual finite-sample covariance of the transformed estimator, an $L_2$ first-order expansion of the elementary estimator and $L_2$ control of the delta-method remainder are sufficient; convergence of the scaled plug-in estimator above does not require this stronger conclusion. Correlations for simultaneous tests of transformed estimands must be formed from their transformed covariance matrix, not from the elementary correlation matrix. When all $J$ resulting marginal variances are positive, write $\mathbf R_\psi=\operatorname{corr}(\bs\Sigma_{\bs\psi}^*)$ and $\widehat{\mathbf R}_\psi=\operatorname{corr}(\hat{\bs\Sigma}_{\bs\psi})$.

To specify a prespecified family of $q\le J$ tests, let $\mathbf S_{\mathcal Q}\in\R^{q\times J}$ be the matrix of coordinate-selection rows, with the chosen estimands reindexed by $\mathcal Q=\{1,\ldots,q\}$. Define the selected vector and its covariance matrices by
\begin{equation*}
\begin{aligned}
\bs\psi_{\mathcal Q}&=\mathbf S_{\mathcal Q}\bs\psi,
&\hat{\bs\psi}_{\mathcal Q}&=\mathbf S_{\mathcal Q}\hat{\bs\psi},\\
\bs\Sigma_{\mathcal Q}^*&=\mathbf S_{\mathcal Q}\bs\Sigma_{\bs\psi}^*\mathbf S_{\mathcal Q}^\top,
&\hat{\bs\Sigma}_{\mathcal Q}&=\mathbf S_{\mathcal Q}\hat{\bs\Sigma}_{\bs\psi}\mathbf S_{\mathcal Q}^\top.
\end{aligned}
\end{equation*}
If the selected marginal asymptotic variances are positive, Theorem~\ref{thm:correlation_consistency} with $\widehat{\mathbf L}=\mathbf S_{\mathcal Q}\mathbf J_{\mathbf g}(\mathbf U)$ gives
\begin{equation*}
\widehat{\mathbf R}_{\mathcal Q}=\operatorname{corr}(\hat{\bs\Sigma}_{\mathcal Q})
\Xto{p}\operatorname{corr}(\bs\Sigma_{\mathcal Q}^*)=\mathbf R_{\mathcal Q}(P).
\end{equation*}
The inference in Section~\ref{sec:calibration} uses these selected-family covariance and correlation matrices, without requiring the full elementary or transformed correlation matrices to be defined.

For a particular hierarchy, using the elementary vector $(\theta_W,\theta_L,\theta_U)^\top$ of Section~\ref{subsec:smooth_functionals}, let $b=\theta_W-\theta_L$ and $C_U=1-\theta_U$. The Jacobian rows for the win ratio and log win ratio are
\begin{align*}
\mathbf J_{WR}&=(1/\theta_L,-\theta_W/\theta_L^2,0),\\
\mathbf J_{\log WR}&=(1/\theta_W,-1/\theta_L,0).
\end{align*}
For the win odds $\theta_{WO}=(C_U+b)/(C_U-b)$ and log win odds, the corresponding Jacobian rows are
\begin{align*}
\mathbf J_{WO}
&=\frac{2}{(C_U-b)^2}(C_U,-C_U,b),\\
\mathbf J_{\log WO}
&=\frac{2}{C_U^2-b^2}(C_U,-C_U,b).
\end{align*}
For the tie-adjusted probability conditional on an informative comparison, $\theta_D^{\mathrm{inf}}=\tfrac12(1+b/C_U)$, the Jacobian row is $\mathbf J_D^{\mathrm{inf}}=(C_U^{-1},-C_U^{-1},b/C_U^2)/2$. All transformations require their corresponding positivity conditions in Section~\ref{subsec:smooth_functionals}; the rows can be embedded in the full $J\times K$ Jacobian when several hierarchies are considered.

\begin{proposition}[Null vanishing of uninformative sensitivity]
\label{prop:null_vanishing}
At the neutral-effect null $b=0$ with $C_U>0$, the partial derivative of win odds, log win odds and the tie-adjusted probability conditional on an informative comparison with respect to $\theta_U$, holding $\theta_W$ and $\theta_L$ fixed, is zero.
\end{proposition}
This is immediate from the Jacobian rows above. At that null the win odds and log win odds have row $(2/C_U,-2/C_U,0)$. Thus estimation of $\theta_U$ has no separate first-order contribution through its own derivative at the null, although the joint law and covariance of $\theta_W$ and $\theta_L$ and the scale $C_U$ may still depend on the uninformative fraction. Away from the null the full three-component Jacobian is generally needed.

\subsection{Unconditional covariance under random treatment counts}\label{subsec:ubc}

The sampling scheme determines which covariance to estimate. For propensity-weighted win ratios, the distinction between fixing and refitting estimated weights in resampling is also examined in a preprint by \citet{Liu2026}. Suppose the $N$ labeled records $O_i=(D_i,Z_i,Y_i)$ are independent draws from one law $P$. Here $D_i$ indicates treatment, $Z_i$ includes an intercept, and $Y_i$ is the full outcome record. The treated count $m=\sum_i D_i$ is random. For the empirical law $P_N$ and fitted statistic $T(P_N)$, the target is
\[
 \Sigma_{U,N}=\Cov_P\{T(P_N)\}
 =\E\{\Cov(T(P_N)\mid m)\}+\Cov\{\E(T(P_N)\mid m)\}.
\]
The second term can matter when the score equation uses the observed treatment fraction. We therefore differentiate with respect to the joint distribution of the label and record. For fixed arm sizes, the arm-specific analysis above remains appropriate.

For a law $Q$, write $Qf=\int f\,dQ$ and let $\beta(Q)$ solve
$Q[Z(D-e_\beta)]=0$, where $e_b=\{1+\exp(-Z^\top b)\}^{-1}$.
Define $q_X=D/e_b$, $q_Y=(1-D)/(1-e_b)$ and $w_s=q_s/(Qq_s)$ for $s=X,Y$. With the vector of elementary pair scores $\mathbf h$, set
\[
 f(Q,b)=\iint w_X(o)w_Y(o')\mathbf h(o,o')\,dQ(o)\,dQ(o'),
 \qquad T(Q)=f\{Q,\beta(Q)\}.
\]
The indicators exclude within-arm comparisons, so $T(P_N)=\mathbf U$ on regular samples. For prespecified weights replace the inverse probabilities by the chosen functions and omit the fitted parameter.

Put $d_{Q,o}=\delta_o-Q$, where $\delta_o$ denotes point mass. Define the centered influence and second derivative by
\[
 A_Q(o)=T'_Q[d_{Q,o}],\qquad
 B_Q(o,o')=T''_Q[d_{Q,o},d_{Q,o'}].
\]
Both derivatives include the two normalizing denominators and, when applicable, refitting the propensity model. Write $A_i=A_{P_N}(O_i)$ and $B_{ij}=B_{P_N}(O_i,O_j)$ as columns. Since $\sum_i A_i=0$, the pooled first-order covariance is $\widehat V_{1,U}=\sum_i A_i A_i^\top/\{N(N-1)\}$. Define $\operatorname{sym}(M)=(M+M^\top)/2$. Our unconditional bias-corrected estimator (UBC) is
\begin{equation*}
\boxed{\displaystyle
 \widehat V_{\rm UBC}=\widehat V_{1,U}
 -\frac{1}{N^3}\sum_i\operatorname{sym}(A_i B_{ii}^\top)
 -\frac{1}{2N^4}\sum_{i,j}B_{ij}B_{ij}^\top .}
\end{equation*}
The diagonal terms use one subject twice. The last sum includes all ordered pairs, even those with the same label. Two subjects in the same arm can jointly affect a denominator or the fitted propensity score. The residual-pair augmentation in Section~3.2 does not account for these effects.

\begin{ubctheorem}[Unconditional covariance bias]\label{thm:ubc}
Let the dimensions be fixed, the pair scores uniformly bounded and the two arm probabilities bounded away from zero. For untruncated logistic weights assume a bounded population root $\beta_0$, $\E\exp(c\|Z\|)<\infty$ for every fixed $c>0$, and
\[
 \lambda_{\min}\E[e_{\beta_0}(1-e_{\beta_0})ZZ^\top]\ge 2\kappa>0 .
\]
Alternatively, let the prespecified weights on their active arms be bounded below by a positive constant and have moments of every order. For sequences of laws take all bounds uniformly. Use the exact unique finite fitted root with minimum empirical information eigenvalue at least $N^{-2}$. For the mathematical statement set the statistic and covariance to zero if a required fit fails these conditions or either arm contains fewer than two subjects. Then, with $L=P[A_P A_P^\top]$,
\[
 N\widehat V_{\rm UBC}-L\xrightarrow{p}0,\qquad
 \big\|\E\widehat V_{\rm UBC}-\Sigma_{U,N}\big\|_F=O(N^{-5/2}).
\]
For any fixed linear contrast with variance at least $c_0/N$, $c_0>0$, the relative bias is $O(N^{-3/2})$.
\end{ubctheorem}

\noindent\textit{Proof outline.}
For independent $O,O'\sim P$, abbreviate $A=A_P$ and $B=B_P$. The leading bias of $\widehat V_{1,U}$ is
\[
 \frac{1}{N^2}\left[
 \E\operatorname{sym}\{A(O)B(O,O)^\top\}
 +\tfrac12\E\{B(O,O')B(O,O')^\top\}\right].
\]
The third derivative contributes equally to both covariance expansions and cancels in their difference. Replacing the two expectations by their empirical counterparts gives the displayed correction. Web Appendix~S1 proves the expansion and verifies the remainder bounds for the clinical model.

\paragraph{Interpretation and limits.}
The correction removes the order-$N^{-2}$ bias of the pooled first-order estimator. It is signed and can yield an indefinite matrix. The absolute bias result allows singular $L$ and concerns the matrix before any numerical repair. It gives neither exact unbiasedness nor a guarantee about test size. A plug-in Jacobian transfers first-order consistency to smooth transformations. To claim the higher-order rate for a nonlinear transformation one must differentiate the composite functional and check its remainder and boundary conditions separately. Section~6 evaluates the ordinary delta-method transformation empirically.

\paragraph{Choosing the covariance for inference.}
For two independent samples of fixed sizes, use the arm-specific covariance under Theorem~\ref{thm:covariance_consistency}. For independent labeled records and inference on the marginal target $T(P)$, use the pooled first-order covariance $\widehat V_{1,U}$ under Theorem~3U. UBC provides a higher-order alternative with the same first-order limit.

To see why the choice matters, put $A=A_P(O)$, $p=P(D=1)$ and $\mu_d=\E(A\mid D=d)$. The arm-centered first-order estimator $\widehat V_1$ of Web Appendix~S5.2 retains only the first term in
\[
 L=\underbrace{\E\{\Cov(A\mid D)\}}_{L_{\rm within}}
   +p(1-p)(\mu_1-\mu_0)(\mu_1-\mu_0)^\top .
\]
Specifically, $N\widehat V_1\to L_{\rm within}$ in probability. Its residual-pair augmentation is $O_p(N^{-2})$ on the covariance scale. For a differentiable estimand $g(T)$ with Jacobian $J$ at $T(P)$, the two first-order covariance limits agree after transformation exactly when $J(\mu_1-\mu_0)=0$. Prespecified weights satisfy this condition. A zero net benefit alone does not imply it.

Under a correctly specified logistic model, let $G$ be the derivative of $f(P,b)$ in $b$ at $\beta_0$ and let $e_0$ select the intercept. The omitted term in $L$ equals $(Ge_0)(Ge_0)^\top/\{p(1-p)\}$. Web Appendix~S1 derives this identity, gives a null example and proves the joint studentized limit for the pooled estimators.

\section{Reach, Resolution, and Hierarchy-Induced Redundancy}
\label{sec:reach_redundancy} \citet{Mao2026} considers a partial order on responses, which determines whether one patient outranks another. Partial nesting here describes how several hierarchies share comparison rules. Dependence among outcomes within a patient can change the net benefit of a single hierarchy \citep{Buyse2021}. We ask when two hierarchies applied to the same pairs can yield different scores.

Section~\ref{sec:projection} establishes the joint covariance for arbitrary comparison kernels. For partially nested hierarchies, the dependence has a particular structural origin: lower-priority components act only on pairs left unresolved at earlier tiers. We use reach and resolution probabilities to characterize when this shared information creates exact or near redundancy.

Consider an $L$-tier prioritized hierarchy with tier-specific comparison kernels $h^{(1)},\ldots,h^{(L)}$ acting on the full outcome records $\mathbf X,\mathbf Y$, as in Section~\ref{subsec:multivariate_extension}. Each $h^{(l)}(\mathbf x,\mathbf y)\in\{-1,0,1\}$ denotes the loss, zero score, or win at that tier.
We first consider the prespecified rule that every reached tier with a zero score passes the pair to the next tier, and a nonzero score terminates the comparison. A zero score may correspond to a tie or an uninformative comparison that the rule permits to advance; these classifications need not be clinically equivalent (Section~\ref{subsec:smooth_functionals}).
For any treated--control pair $(\mathbf X_i,\mathbf Y_j)$, define the tier-$l$ reach indicator $R_{ij,l}$, resolution indicator $D_{ij,l}$, and cumulative $l$-tier hierarchical comparison kernel $H^{(l)}$:
\begin{equation*}
\begin{aligned}
R_{ij,1}&=1,\qquad
R_{ij,l}=\prod_{s=1}^{l-1}I\{h^{(s)}(\mathbf X_i,\mathbf Y_j)=0\},\\
D_{ij,l}&=R_{ij,l}I\{h^{(l)}(\mathbf X_i,\mathbf Y_j)\ne0\},\\
H^{(l)}(\mathbf X_i,\mathbf Y_j)&=\sum_{s=1}^{l}R_{ij,s}h^{(s)}(\mathbf X_i,\mathbf Y_j).
\end{aligned}
\end{equation*}
For convenience, $R_l,D_l$ denote these indicators for a generic independent treated--control pair, and $R_{L+1}$ denotes the hypothetical reach after the final tier. Each pair can be resolved at most once; hence the cumulative kernel also takes values in $\{-1,0,1\}$.

Define the population reach and resolution probabilities at tier $l$ under the original arm distributions:
\begin{equation*}
\mathcal R_l=\Prob(R_l=1),\qquad \mathcal D_l=\Prob(D_l=1).
\end{equation*}
Because a pair reaches tier $l+1$ if and only if it reaches tier $l$ and is not resolved at tier $l$, $R_{l+1}=R_l(1-D_l)=R_l-D_l$, which yields the exact recursive cascade identity
\begin{equation*}
\mathcal R_{l+1}=\mathcal R_l-\mathcal D_l=1-\sum_{s=1}^l\mathcal D_s.
\end{equation*}
The conditional resolution probability is $\pi_l=\mathcal D_l/\mathcal R_l$ whenever $\mathcal R_l>0$, so $\mathcal R_{l+1}=\mathcal R_l(1-\pi_l)$.

To align these quantities with the weighted estimands of Section~\ref{sec:framework}, use the weighted full-record product law $P_{X,w}\otimes P_{Y,w}$ and its expectation $\E_w$ defined in Section~\ref{subsec:single_estimand}. In particular, for any integrable function $f$ of a pair of records,
\begin{equation*}
\E_w[f]=\frac{\E[W_XW_Y f(O_X,O_Y)]}{\mu_X\mu_Y},\qquad
\mathcal R_l^w=\E_w[R_l],\qquad \mathcal D_l^w=\E_w[D_l].
\end{equation*}
Taking weighted expectations of the same pointwise identity gives
\begin{equation*}
\mathcal R_{l+1}^w=\mathcal R_l^w-\mathcal D_l^w
=1-\sum_{s=1}^l\mathcal D_s^w.
\end{equation*}
Likewise, $\pi_l^w=\mathcal D_l^w/\mathcal R_l^w$ is the conditional resolution probability under the weighted law when $\mathcal R_l^w>0$. Using the normalized fitted subject weights $\tilde w_{Xi},\tilde w_{Yj}$ of Section~\ref{subsec:single_estimand}, define
\begin{equation*}
\begin{aligned}
\widehat{\mathcal R}_l^w&=\sum_{i=1}^m\sum_{j=1}^n\tilde w_{Xi}\tilde w_{Yj}R_{ij,l},\\
\widehat{\mathcal D}_l^w&=\sum_{i=1}^m\sum_{j=1}^n\tilde w_{Xi}\tilde w_{Yj}D_{ij,l}.
\end{aligned}
\end{equation*}
The empirical weighted recursion holds identically for every sample, including when these common weights are estimated. The weighted quantities describe the population underlying the weighted GPC estimands; the unweighted quantities remain useful descriptive diagnostics and coincide with the weighted ones when the weights are constant within arms.

If the prespecified rule allows a nondecisive comparison to terminate before the final tier, the reach indicator must instead encode actual continuation. With $S_l$ indicating such a reached, nondecisive terminal comparison, the corresponding pointwise recursion becomes $R_{l+1}=R_l-D_l-S_l$ for $S_lD_l=0$, and the unweighted and weighted recursions acquire the additional stopping probabilities. The following statements use the zero-score continuation rule above and compare hierarchies with identical rules and ordering through their common prefix.

\begin{proposition}[Exact Redundancy and Covariance Singularity Under Tie-Exhaustion]
\label{prop:exact_redundancy}
Suppose $\mathcal R_{l+1}=0$, or equivalently $\mathcal R_{l+1}^w=0$ under strictly positive population weights. Consider any $r$ with $1\le r\le L-l$.
\begin{enumerate}
    \item[(i)] $H^{(l+r)}(\mathbf X,\mathbf Y)=H^{(l)}(\mathbf X,\mathbf Y)$ almost surely.
    \item[(ii)] The corresponding net-benefit estimands are equal and, under the common-weight formulation of Section~\ref{subsec:multivariate_extension}, the weighted estimators $U^{(l+r)}$ and $U^{(l)}$ are identical almost surely for each finite sample with positive normalizing denominators, even when the common weights are estimated.
    \item[(iii)] Their joint finite-sample covariance (when it exists) and the asymptotic covariance matrix $\bs\Sigma^*$ are singular whenever both estimators are included. If their common marginal asymptotic variance is strictly positive, their asymptotic correlation equals one and any well-defined joint correlation matrix containing both components has a zero eigenvalue.
\end{enumerate}
\end{proposition}

The exact equality concerns the cumulative net-benefit kernels. Equal kernels give duplicate hypotheses when the same estimand, null value and testing direction are used. Equality extends to other functionals, such as win odds, when the elementary comparison indicators needed by those functionals also coincide. Equality of signed scores alone does not distinguish a tie from an uninformative comparison.

For near-redundancy, write the difference of the cumulative kernels and its incremental weighted resolution as
\begin{equation*}
\Delta_{l,r}=H^{(l+r)}(\mathbf X,\mathbf Y)-H^{(l)}(\mathbf X,\mathbf Y),
\qquad
d_w=\mathcal R_{l+1}^w-\mathcal R_{l+r+1}^w,\qquad
\epsilon_w=\mathcal R_{l+1}^w.
\end{equation*}
Use $\theta^{(j)}=\E_w[H^{(j)}]$ for the net benefit through tier $j$, let $\Delta\theta=\theta^{(l+r)}-\theta^{(l)}$, and denote the differences of the two kernel averages, full-record influence contributions, and nuisance Jacobian rows in Section~\ref{sec:projection} by $\Delta g_X,\Delta g_Y$, $\Delta\phi_X,\Delta\phi_Y$, $\Delta\tilde g_X,\Delta\tilde g_Y$, and $\Delta\mathbf D_{\bs\eta}$, respectively. Thus, for example,
\begin{equation*}
\begin{aligned}
\Delta g_X(\mathbf X)&=g_{l+r,1,0}(\mathbf X)-g_{l,1,0}(\mathbf X),\\
\Delta\phi_X(O_X)&=\frac{W_X}{\mu_X}\{\Delta g_X(\mathbf X)-\Delta\theta\},\\
\Delta\tilde g_X(O_X)&=\Delta\phi_X(O_X)+\lambda\Delta\mathbf D_{\bs\eta}\bs\psi_{\eta,X}(O_X).
\end{aligned}
\end{equation*}
The control-arm adjusted contribution is defined analogously with factor $1-\lambda$. These expressions use the same nuisance parameter estimator for both hierarchy depths.

\begin{proposition}[Quantitative Near-Redundancy Bound under Common Weights]
\label{prop:near_redundancy}
Consider $1\le r\le L-l$ and a family of population laws or comparison rules for which $\epsilon_w\to0$. Suppose the conditions of Section~\ref{sec:projection} hold for each member of the family, with the arm allocation proportion bounded away from zero and one, the common weights bounded above and away from zero uniformly, and, in the estimated-weight case, uniformly bounded weight derivatives and uniformly bounded second moments of the nuisance influence contributions. The following statements hold:
\begin{enumerate}
    \item[(i)] The incremental kernel difference has the exact squared-score identity
    \begin{equation*}
    \begin{aligned}
    \Delta_{l,r}^2&=\sum_{s=l+1}^{l+r}D_s,\\
    \E_w[\Delta_{l,r}^2]&=d_w\le\epsilon_w,\qquad
    |\Delta\theta|\le d_w.
    \end{aligned}
    \end{equation*}
    The corresponding unweighted second moment equals $\mathcal R_{l+1}-\mathcal R_{l+r+1}\le\mathcal R_{l+1}$.
    \item[(ii)] Let $M_X$ and $M_Y$ be uniform upper bounds for $W_X/\mu_X$ and $W_Y/\mu_Y$. The weighted arm averages and subject projections satisfy
    \begin{equation*}
    \begin{aligned}
    \Var_{F_w}(\Delta g_X)&\le d_w,&
    \Var_{G_w}(\Delta g_Y)&\le d_w,\\
    \E[(\Delta\phi_X)^2]&\le M_Xd_w,&
    \E[(\Delta\phi_Y)^2]&\le M_Yd_w.
    \end{aligned}
    \end{equation*}
    In the estimated-weight case, $\|\Delta\mathbf D_{\bs\eta}\|=O(d_w)$; consequently both nuisance-adjusted difference contributions have second moments $O(d_w)$. In particular, the asymptotic variance of the difference of the two estimators is
    \begin{equation*}
    \begin{aligned}
    V_\Delta^*
    &=\lambda^{-1}\Var(\Delta\tilde g_X)
       +(1-\lambda)^{-1}\Var(\Delta\tilde g_Y)\\
    &=\sigma_{ll}^*+\sigma_{l+r,l+r}^*-2\sigma_{l,l+r}^*
    =O(d_w).
    \end{aligned}
    \end{equation*}
    \item[(iii)] 
    Assume additionally that the upstream asymptotic variance is uniformly bounded away from zero as $\epsilon_w\to0$; that is, $\sigma_{ll}^*\ge v_0>0$ for all sufficiently small $\epsilon_w$. Then the downstream asymptotic variance is also bounded away from zero, and the asymptotic correlation $\rho_{l,l+r}^*=\sigma_{l,l+r}^*/\sqrt{\sigma_{ll}^*\sigma_{l+r,l+r}^*}$ satisfies
    \begin{equation*}
    1-\rho_{l,l+r}^*=O(d_w),\quad\text{and hence }1-\rho_{l,l+r}^*=O(\epsilon_w).
    \end{equation*}
    For any well-defined elementary asymptotic correlation matrix (or submatrix) $\mathbf R_U$ containing both estimators,
    \begin{equation*}
    0\le\lambda_{\min}(\mathbf R_U)\le1-\rho_{l,l+r}^*=O(\epsilon_w).
    \end{equation*}
\end{enumerate}
\end{proposition}

The additional lower bound on the upstream variance is essential: a small reach probability controls the absolute difference of the influence contributions, but need not force correlation toward one if their variances also vanish. For completeness, Web Appendix~S5.1 gives the estimated-weight proof and an unweighted counterexample to the weaker, pointwise positive-variance condition. Under the uniformly bounded weight conditions, $\epsilon_w\le M_XM_Y\mathcal R_{l+1}$, so the $O(\epsilon_w)$ upper bound also yields the original unweighted-reach rate $O(\mathcal R_{l+1})$ under the stated nondegeneracy conditions. The correlation in the proposition is that of the limiting distribution in Theorem~\ref{thm:asymptotic_normality}; convergence of actual finite-sample correlations to this quantity additionally requires second-moment control as discussed in Section~\ref{subsec:covariance_matrix}.

Propositions~\ref{prop:exact_redundancy} and~\ref{prop:near_redundancy} (proved in Web Appendix~S5.1) provide the theoretical foundation for our empirical diagnostics in Section~\ref{sec:application}.
A fully observed continuous outcome compared with zero tie margin exhausts the remaining reach if the probability of equality for pairs reaching that tier is zero and no other reason for an unresolved comparison exists. Under those conditions, the deeper tiers have no effect on the cumulative net-benefit kernel. Missingness, censoring, rounding, and point masses can invalidate automatic tie exhaustion. A sample with no pairs reaching a tier demonstrates empirical equality of the relevant kernels for that sample, but does not alone establish that the population reach probability is zero.

These results distinguish a design issue from a numerical issue. Exact duplicate hypotheses with the same estimand, null and testing direction can be consolidated; distinct, nearly redundant hypotheses may be retained. The elementary redundancy results directly apply when cumulative net benefits are the selected estimands, and apply more generally when the requisite kernel or transformation identities hold. Near-singularity of the selected-family correlation matrix may complicate numerical integration but need not invalidate joint asymptotic inference. Section~\ref{sec:calibration} uses this dependence for calibrated testing; Remark~\ref{rem:student_t_calibration} discusses numerical stabilization when needed.

\section{Simultaneous Inference, Multiplicity Frontiers, and Strong FWER Control}
\label{sec:calibration}

Having obtained the covariance of the selected estimands in Section~\ref{subsec:smooth_transformations} and identified structural redundancy in Section~\ref{sec:reach_redundancy}, we now distinguish a single claim requiring success on every designated endpoint from separate confirmatory claims. For separate claims, we calibrate joint rejection regions without treating the remaining hypotheses as independent or logically nested. Both designs use the joint distribution for power calculations. For the separate claims, we characterize admissible allocations, then establish error control and consider power-based allocation.

Use the prespecified selected family $\bs\psi_{\mathcal Q}=\mathbf S_{\mathcal Q}\bs\psi$ and estimator $\hat{\bs\psi}_{\mathcal Q}$ from Section~\ref{subsec:smooth_transformations}, where $\mathcal Q=\{1,\ldots,q\}$ after reindexing the $q\le J$ selected estimands. In this section write $\psi_k,\hat\psi_k$ for their reindexed coordinates and $\mathbf R,\widehat{\mathbf R}$ for $\mathbf R_{\mathcal Q}(P),\widehat{\mathbf R}_{\mathcal Q}$, respectively; a generic reference matrix $\mathbf R$ in a calibration equation is understood to be of dimension $q$. Suppose that we test $q$ null hypotheses simultaneously,
\begin{equation*}
H_{0,k}: \psi_k = \psi_{0,k}, \qquad k = 1, \dots, q,
\end{equation*}
for two-sided tests, or $H_{0,k}:\psi_k\le\psi_{0,k}$ for one-sided upper-tail tests, against $\psi_k\ne\psi_{0,k}$ or $\psi_k>\psi_{0,k}$, respectively. Let $\mathbf{Z} = (Z_1, \dots, Z_q)^{\top}$ denote the vector of standardized test statistics
\begin{equation*}
Z_k = \frac{\hat\psi_k - \psi_{0,k}}{\hat{\sigma}_k},
\qquad \hat{\sigma}_k = \sqrt{\hat{\sigma}_{kk}}.
\end{equation*}
Here $\hat\sigma_{kl}$ and $\sigma_{kl}^*$ denote the $(k,l)$ entries of $\hat{\bs\Sigma}_{\mathcal Q}$ and $\bs\Sigma_{\mathcal Q}^*$, respectively. Assume that the selected marginal asymptotic variances are positive; no positivity of the unselected elementary variances is required. For independent arms of fixed sizes the following argument uses the arm-specific projection.
Under the global equality null $H_0=\bigcap_{k=1}^{q}\{\psi_k=\psi_{0,k}\}$ (the joint boundary of the one-sided global null), Theorems~\ref{thm:asymptotic_normality}--\ref{thm:correlation_consistency}, the delta method in \eqref{eq:delta_asymptotic}, and Slutsky's theorem yield
\begin{equation}
\label{eq:Z_limit}
\mathbf{Z} \Xto{d} \mathbf{Z}_0 \sim \mathcal{N}(\mathbf{0}, \mathbf{R}),
\end{equation}
Here $R_{kl}=\sigma_{kl}^*/(\sigma_k^*\sigma_l^*)$, with $\sigma_k^*=\sqrt{\sigma_{kk}^*}$; $\widehat R_{kl}=\hat\sigma_{kl}/(\hat\sigma_k\hat\sigma_l)$. The correlations are precisely the selected-family correlations of Section~\ref{subsec:smooth_transformations}, so their consistency follows from Theorem~\ref{thm:correlation_consistency} applied to the selected Jacobian. For independent labeled records with random arm sizes, use the marginal target and the pooled first-order estimator or UBC under Theorem~3U. The joint limit in \eqref{eq:Z_limit} and correlation consistency then follow from the pooled expansion and studentization in Web Appendix~S1. These are the two inputs to Theorems~5 and~6 under their respective calibration assumptions. Arm centering for this target requires the projected between-arm term to vanish or a separate justification.

\paragraph{A single claim requiring all endpoints.}\label{par:jointclaim}
Suppose a protocol permits a single superiority claim only if every endpoint in a prespecified set $\mathcal C\subseteq\mathcal Q$ shows benefit. The hypotheses for that claim are
\[
 H_0^{\mathrm{joint}}=\bigcup_{k\in\mathcal C}\{\psi_k\le\psi_{0,k}\},
 \qquad
 H_1^{\mathrm{joint}}=\bigcap_{k\in\mathcal C}\{\psi_k>\psi_{0,k}\}.
\]
For valid one-sided marginal $p$-values $p_k$, the intersection--union test (IUT) rejects when $p_{\mathrm{joint}}=\max_{k\in\mathcal C}p_k\le\alpha$ \citep{BergerHsu1996}. At any law $P$ in the union null, at least one required null, say $H_{0,j}$, is true. Hence
\[
 \Pr_P(p_{\mathrm{joint}}\le\alpha)
 \le \Pr_P(p_j\le\alpha)\le\alpha .
\]
No dependence assumption or alpha split is needed. With the asymptotic marginal tests above, the last bound holds for the limit superior at each fixed null law. The global equality null alone need not give the largest error probability. If all required endpoints except one have fixed positive effects and the remaining endpoint is on its null boundary, the rejection probability approaches $\alpha$ under consistent tests with asymptotically exact boundary size.

\paragraph{Separate confirmatory claims.}
When a rejection may support an individual claim even if another endpoint fails, the error event is the union of rejection events over the true nulls. For two independent continuous uniform null $p$-values, testing both separately at $0.025$ gives $1-(1-0.025)^2=0.049375$ probability of at least one false rejection. We calibrate this union probability below. The intersection null tested in a closed procedure requires all its members to be null and differs from the union null of the IUT. A protocol allowing both joint and standalone claims must specify the complete decision rule and justify error control for all permitted claims.

For a two-sided procedure, let $\alpha_k$ denote the marginal significance level assigned to $H_{0,k}$, with critical value $c_k = z_{1-\alpha_k/2}$; for a one-sided procedure, $c_k = z_{1-\alpha_k}$. For a cutoff vector $\mathbf{c} = (c_1, \dots, c_q)^{\top}$ and correlation matrix $\mathbf{R}$, we define the two-sided centered-rectangle acceptance probability under the null as
\begin{equation*}
\Phi_{q}^{\pm}(\mathbf{c}; \mathbf{R})
:= \Prob_{\mathbf{Z}_0 \sim \mathcal{N}(\mathbf{0}, \mathbf{R})}
   \bigl(|Z_{0,k}| \le c_k,\ k = 1, \dots, q\bigr).
\end{equation*}
The exact two-sided Gaussian-reference family-wise error rate (FWER) under the global null, defined previously as the probability of making at least one false-positive claim across the hypothesis family, is then
\begin{equation*}
\mathrm{FWER}^{\pm}(\mathbf R,\bs\alpha)
= 1 - \Phi_{q}^{\pm}(\mathbf{c}; \mathbf{R}).
\end{equation*}
For a one-sided upper-tail procedure, the corresponding Gaussian-reference acceptance probability is $\Phi_q(\mathbf c;\mathbf R)=\Prob_{\mathbf Z_0\sim\mathcal N(\mathbf 0,\mathbf R)}(Z_{0,k}\le c_k,\ k=1,\ldots,q)$, and $\mathrm{FWER}^+(\mathbf R,\bs\alpha)=1-\Phi_q(\mathbf c;\mathbf R)$, with $c_k=z_{1-\alpha_k}$.

\subsection{The Multiplicity Frontier}

For a designated FWER level $\alpha$ (e.g., $\alpha = 0.05$), the generalized multiplicity problem is characterized by the boundary surface of admissible allocations under the Gaussian reference distribution, with separate frontiers for two-sided and one-sided upper-tail tests:
\begin{equation*}
\begin{aligned}
\mathcal F^{\pm} &= \bigl\{(\mathbf R,\bs\alpha):
 1-\Phi_q^{\pm}(\mathbf c^{\pm};\mathbf R)=\alpha\bigr\},
 & c_k^{\pm}&=z_{1-\alpha_k/2},\\
\mathcal F^{+} &= \bigl\{(\mathbf R,\bs\alpha):
 1-\Phi_q(\mathbf c^{+};\mathbf R)=\alpha\bigr\},
 & c_k^{+}&=z_{1-\alpha_k}.
\end{aligned}
\end{equation*}
For concreteness, we work out the two-hypothesis case ($q=2$) with correlation $\rho$ for both one-sided upper-tail and two-sided tests. The corresponding bivariate frontiers are
\begin{equation}
\label{eq:frontier2}
\begin{aligned}
\mathcal F_2^{+}&=\bigl\{(\rho,\alpha_1,\alpha_2):
1-\Phi_2\!\left(z_{1-\alpha_1},z_{1-\alpha_2};\rho\right)=\alpha\bigr\},\\
\mathcal F_2^{\pm}&=\bigl\{(\rho,\alpha_1,\alpha_2):
1-\Phi_2^{\pm}\!\left(z_{1-\alpha_1/2},z_{1-\alpha_2/2};\rho\right)=\alpha\bigr\}.
\end{aligned}
\end{equation}
The following theorem characterizes how the admissible secondary significance level changes with the correlation for each frontier. The numerical illustration in Section~\ref{subsec:admissible_frontiers} uses the one-sided formulation.

\begin{theorem}[Monotonicity of the Multiplicity Frontier]
\label{thm:monotonicity_frontier}
Fix target FWER $\alpha \in (0,1)$ and primary significance level $\alpha_1 \in (0, \alpha)$:
\begin{enumerate}
    \item[(a)] \textbf{(One-Sided Frontier):} On the one-sided two-endpoint frontier \eqref{eq:frontier2}, the calibrated maximum secondary significance level $\alpha_2^{\max}(\rho)$ that exactly reaches $\mathrm{FWER} = \alpha$ is a strictly increasing function of correlation $\rho$ across the entire domain:
    \begin{equation*}
    \frac{\partial \alpha_2^{\max}(\rho)}{\partial \rho} > 0
    \qquad \text{for all } \rho \in (-1, 1).
    \end{equation*}
    \item[(b)] \textbf{(Two-Sided Centered-Rectangle Frontier):} For the two-sided frontier $1 - \Phi_2^{\pm}(z_{1-\alpha_1/2},\allowbreak z_{1-\alpha_2/2}; \rho) = \alpha$, the four-corner derivative from \citet{Plackett1954} is $\partial \Phi_2^{\pm}(c_1, c_2; \rho)/\partial \rho = 2\phi_2(c_1, c_2; \rho)\allowbreak[1 - \exp(-2\rho c_1 c_2/(1-\rho^2))]$, so $\alpha_2^{\max}(\rho)$ is strictly increasing in $|\rho|$: $\partial \alpha_2^{\max}(\rho)/\partial \rho > 0$ for all $\rho \in (0, 1)$, $\partial \alpha_2^{\max}(\rho)/\partial \rho = 0$ at $\rho = 0$, and $\partial \alpha_2^{\max}(\rho)/\partial \rho < 0$ for all $\rho \in (-1, 0)$.
\end{enumerate}
\end{theorem}

\begin{remark}[Why monotonicity matters]
\label{rem:why_monotonicity}
For two endpoints and a fixed primary level, Theorem~\ref{thm:monotonicity_frontier} establishes how the admissible secondary level varies beyond the specific correlations tabulated. At $\rho=0$, the exact independent (\v{S}id\'{a}k) allocation already gives $\alpha_2^{\max}(0)=(\alpha-\alpha_1)/(1-\alpha_1)$, which exceeds the Bonferroni residual $\alpha-\alpha_1$. Strict monotonicity for $\rho>0$ shows that this gain increases with positive correlation. For one-sided tests, $\alpha_2^{\max}(\rho)\to\alpha-\alpha_1$ as $\rho\to-1$ and $\alpha_2^{\max}(\rho)\to\alpha$ as $\rho\to1$. For two-sided tests, $\alpha_2^{\max}(\rho)\to\alpha$ as $|\rho|\to1$. General multivariate calibration uses the joint reference distribution directly.
\end{remark}

The proof is provided in Web Appendix~S1.

\subsection{Equal-Cutoff Alpha Calibration and Finite-Sample Student-\texorpdfstring{$t$}{t} Correction}
\label{subsec:equal_cutoff}

As a practical special case of the generalized framework, consider equal-cutoff calibration for $q$ hypotheses with a common family-wise target $\alpha=\alpha_{\mathrm{fam}}$. Let $\widehat c_\alpha^{\pm}$ and $\widehat c_\alpha^{+}$ denote the estimated common critical values for two-sided and one-sided upper-tail tests, respectively, defined by
\begin{equation}
\label{eq:equal_cutoff_both}
\begin{aligned}
\Prob_{\mathbf Z_0\sim\mathcal N(\mathbf 0,\widehat{\mathbf R})}
\bigl(\max_{1\le k\le q}|Z_{0,k}|>\widehat c_\alpha^{\pm}\bigr)&=\alpha,\\
\Prob_{\mathbf Z_0\sim\mathcal N(\mathbf 0,\widehat{\mathbf R})}
\bigl(\max_{1\le k\le q}Z_{0,k}>\widehat c_\alpha^{+}\bigr)&=\alpha.
\end{aligned}
\end{equation}
Equivalently,
\begin{equation*}
\begin{aligned}
\Phi_q^{\pm}\!\left(\widehat c_\alpha^{\pm}\mathbf 1;\widehat{\mathbf R}\right)&=1-\alpha,\\
\Phi_q\!\left(\widehat c_\alpha^{+}\mathbf 1;\widehat{\mathbf R}\right)&=1-\alpha,
\end{aligned}
\end{equation*}
where $\mathbf 1$ is the $q$-vector of ones. The corresponding common marginal levels are $2\{1-\Phi(\widehat c_\alpha^{\pm})\}$ and $1-\Phi(\widehat c_\alpha^{+})$, respectively.

\begin{theorem}[Asymptotic FWER Control under the Global Null]
\label{thm:fwer_control}
Assume the regularity conditions of Section~\ref{sec:projection}, fixed $q$, positive marginal asymptotic variances, and $0<\alpha<1$. Under the global equality null $H_0=\bigcap_{k=1}^q\{\psi_k=\psi_{0,k}\}$, let $\widehat c_\alpha^{\pm}$ and $\widehat c_\alpha^{+}$ solve \eqref{eq:equal_cutoff_both}. For the two-sided procedure, reject $H_{0,k}$ if $|Z_k|>\widehat c_\alpha^{\pm}$; for the one-sided upper-tail procedure, reject $H_{0,k}$ if $Z_k>\widehat c_\alpha^{+}$. Then, for either procedure,
\begin{equation*}
\lim_{N\to\infty}\Prob\!\left(\text{reject at least one } H_{0,k}\mid H_0\right)=\alpha.
\end{equation*}
For the one-sided composite global null $\bigcap_{k=1}^q\{\psi_k\le\psi_{0,k}\}$, the corresponding asymptotic FWER is at most $\alpha$.
\end{theorem}

The proof is given in Web Appendix~S1. The application (Section~\ref{sec:app-calibration}) uses the one-sided formulation at $\alpha=\alpha_{\mathrm{fam}}=0.025$. The weighted allocation of Section~\ref{subsec:planning_power_allocations} extends this calibration to hypothesis-specific cutoffs $z_{1-\alpha_k}$.

\begin{remark}[Numerical Regularization and Working Student-$t$ Calibration]
\label{rem:student_t_calibration}
\label{subsec:regularization}\leavevmode\par
The near-singularity described in Section~\ref{sec:reach_redundancy} can create numerical difficulties for integration algorithms requiring a positive definite correlation matrix. A singular correlation matrix with positive marginal variances is not in itself an estimation error. If numerical stabilization is needed, we use the following regularization of the selected-family correlation matrix:
\begin{equation}
\label{eq:boundary_shrinkage}
\widehat{\mathbf R}(\delta_N)
=(1-\delta_N)\Pi_{\mathrm{corr}}(\widehat{\mathbf R})
+\delta_N\mathbf I_q,\qquad
\delta_N=\min\{q/N,0.15\}.
\end{equation}
Here $\Pi_{\mathrm{corr}}$ projects onto the closed convex set of positive-semidefinite matrices with unit diagonal (see \citealp{Higham2002} for the Frobenius norm projection) and is the identity for a valid correlation matrix. The regularized matrix has unit diagonal and minimum eigenvalue at least $\delta_N>0$. For fixed $q$, continuity of the projection and $\delta_N=O(N^{-1})$ imply $\widehat{\mathbf R}(\delta_N)\Xto{p}\mathbf R$ whenever $\widehat{\mathbf R}\Xto{p}\mathbf R$, even if $\mathbf R$ is singular. A fixed positive eigenvalue floor would not in general preserve this consistency.

Under the Gaussian reference, letting a generic shrinkage coefficient tend to one gives independence calibration, with common marginal level $1-(1-\alpha_{\mathrm{fam}})^{1/q}$. In contrast, for fixed $q$ the proposed $\delta_N$ tends to zero, so calibration approaches that based on the limiting correlation $\mathbf R$. For a multivariate Student-$t$ reference with finite degrees of freedom, the coordinates share a random denominator even when the scale matrix is the identity. Calibration then uses the joint $t$ distribution. Neither projection nor shrinkage guarantees conservative cutoffs in finite samples; for example, shrinking a negative correlation toward zero can be liberal for one-sided tests. There is also no general convexity argument ensuring a directional bias in cutoffs derived from estimated correlations. Bonferroni or closed Bonferroni calibration is a dependence-robust alternative when the marginal tests are valid.

Separately, multivariate Student-$t$ calibration may be used as a finite-sample working approximation with a prespecified degrees-of-freedom rule such as $\nu=N-d_\eta-1$ when positive, taking $d_\eta=0$ if no nuisance parameters are estimated. Use $\widehat{\mathbf R}_{\mathrm{work}}=\widehat{\mathbf R}(\delta_N)$ if regularization is applied and $\widehat{\mathbf R}_{\mathrm{work}}=\widehat{\mathbf R}$ otherwise. For one-sided upper-tail tests, the common working critical value solves
\begin{equation*}
\Prob_{\mathbf T\sim t_\nu(\mathbf0,\widehat{\mathbf R}_{\mathrm{work}})}
\bigl(\max_{1\le k\le q}T_k>\widehat c_\alpha^{+,t}\bigr)=\alpha.
\end{equation*}
For two-sided tests, replace $T_k$ by $|T_k|$ and use $\widehat c_\alpha^{\pm,t}$. Nuisance estimation uncertainty is propagated through the influence contributions of Section~\ref{sec:projection}, not through the degrees-of-freedom rule. For fixed $q$ and $d_\eta$, $\nu\to\infty$ and the working correlation is consistent; both modifications preserve the limiting Gaussian calibration under the conditions of Theorem~\ref{thm:fwer_control} and, subject to the cutoff convergence conditions, Theorem~\ref{thm:strong_fwer_control}. Neither modification establishes exact finite-sample FWER control; its finite-sample performance must be assessed empirically.
\end{remark}

\subsection{Admissible Alpha Frontiers under Nesting}\label{subsec:admissible_frontiers}

To translate the calibration into concrete clinical development planning, specialize to the two-endpoint system ($q = 2$) with induced endpoint correlation $\rho = \hat{R}_{12}$ and target FWER $\alpha = 0.05$. Under the one-sided upper-tail formulation, the family-wise error takes the closed bivariate form
\begin{equation}
\label{eq:bivariate_fwer}
\mathrm{FWER}(\rho, \alpha_1, \alpha_2)
= 1 - \Phi_2\!\left(z_{1-\alpha_1},\, z_{1-\alpha_2};\, \rho\right)
= \alpha,
\end{equation}
which we solve numerically for two allocations. For the \emph{equal-split} allocation, we set $\alpha_1=\alpha_2=a$ and solve for the common level $a$, giving $c_1=c_2$. For the \emph{fixed-primary} allocation, we hold the primary win-ratio test at $\alpha_1=0.025$ and solve for the maximum admissible secondary level $\alpha_2^{\max}$.

For comparison, the \emph{heuristic} Šidák benchmark assigns both tests the common level $\alpha_{\mathrm{eff}}=1-(1-\alpha)^{1/M_{\mathrm{eff}}}$, where $M_{\mathrm{eff}}=2-\rho$ decreases from two to one as $\rho$ increases from zero to one. We evaluate the FWER at this unrounded level using the bivariate normal integral in \eqref{eq:bivariate_fwer}. The heuristic need not attain the target FWER.

Table~\ref{tab:alpha_frontier} compares the two calibrated allocations with the heuristic benchmark. An independent quadrature calculation confirmed the numerical entries to four decimal places. Web Appendix~S5.4 provides the R code for reproducing the table.

\begin{table}[htbp]
\centering
\caption{\textbf{Bivariate Multiplicity Frontier}: Mapping of the exact one-sided bivariate significance boundary $\alpha_2^{\max}$ as a function of test-statistic correlation $\rho$, with primary level fixed at $\alpha_1 = 0.025$ and family-wise target $\alpha_{\mathrm{fam}} = 0.05$. Boldface highlights the rows where the exact boundary meets or exceeds the Šidák heuristic benchmark. The heuristic FWER is evaluated at its common marginal level.}
\label{tab:alpha_frontier}
\small
\setlength{\tabcolsep}{4pt} %
\renewcommand{\arraystretch}{1.12}
\begin{tabular*}{\textwidth}{@{\extracolsep{\fill}}cccccc@{}}
\toprule
\shortstack{\textbf{Correlation}\\($\rho$)} & \shortstack{\textbf{Eff. Tests}\\($M_{\mathrm{eff}}$)} & \shortstack{\textbf{Heuristic}\\$\alpha_{\mathrm{eff}}$} & \shortstack{\textbf{Heuristic}\\\textbf{FWER}} & \shortstack{\textbf{Equal Split}\\$a$} & \shortstack{\textbf{Fixed Primary}\\$\alpha_2^{\max}$} \\
\midrule
$0.00$ & $2.00$ & $0.0253$ & $0.0500$ & $0.0253$ & $\mathbf{0.0256}$ \\
$0.50$ & $1.50$ & $0.0336$ & $0.0602$ & $0.0277$ & $0.0303$ \\
$0.80$ & $1.20$ & $0.0418$ & $0.0636$ & $0.0324$ & $0.0390$ \\
$0.90$ & $1.10$ & $0.0456$ & $0.0624$ & $0.0361$ & $0.0443$ \\
$0.95$ & $1.05$ & $0.0477$ & $0.0601$ & $0.0394$ & $\mathbf{0.0477}$ \\
$0.98$ & $1.02$ & $0.0490$ & $0.0571$ & $0.0428$ & $\mathbf{0.0496}$ \\
\bottomrule
\end{tabular*}
\vspace{1ex}
\begin{minipage}{\textwidth}
\scriptsize
\textbf{Abbreviations:} Eff.\ Tests ($M_{\mathrm{eff}}$), effective number of independent hypothesis tests defined by the dimension-deflation index $M_{\mathrm{eff}} = 2 - \rho$; Equal Split $a$, symmetric common significance level satisfying $\Prob(Z_1 \le c_a, Z_2 \le c_a; \rho) = 1 - \alpha_{\mathrm{fam}}$ with $c_a = \Phi^{-1}(1 - a)$; Fixed Primary $\alpha_2^{\max}$, maximum admissible secondary significance level satisfying $\Phi_2(\Phi^{-1}(1 - \alpha_1), \Phi^{-1}(1 - \alpha_2^{\max}); \rho) = 1 - \alpha_{\mathrm{fam}}$ with $\alpha_1 = 0.025$; Heuristic $\alpha_{\mathrm{eff}}$, Šidák effective alpha threshold $\alpha_{\mathrm{eff}} = 1 - (1 - \alpha_{\mathrm{fam}})^{1/M_{\mathrm{eff}}}$; Heuristic FWER, $1-\Phi_2(c_{\mathrm{eff}},c_{\mathrm{eff}};\rho)$ with $c_{\mathrm{eff}}=\Phi^{-1}(1-\alpha_{\mathrm{eff}})$, evaluated using the unrounded heuristic level for both tests; $\rho$, asymptotic correlation between standardized pairwise comparison statistics $Z_1$ and $Z_2$.\\
\textbf{Note:} All probabilities are one-sided upper-tail tests at nominal family-wise level $\alpha_{\mathrm{fam}} = 0.05$. Bold values mark the tabulated cases where $\alpha_2^{\max}\ge\alpha_{\mathrm{eff}}$ before rounding ($\rho=0,0.95,0.98$). The heuristic exceeds the family-wise target at every positive correlation shown, whereas both exact allocations attain the target under the bivariate Gaussian reference distribution.
\end{minipage}
\end{table}

Table~\ref{tab:alpha_frontier} illustrates the main advantage of exact joint-distribution calibration over heuristic effective-test adjustments: validity of the Gaussian-reference FWER, rather than uniformly larger marginal significance levels. Both exact allocations attain the target $\alpha_{\mathrm{fam}}=0.05$, whereas assigning the heuristic common level to both tests yields an FWER between $0.0571$ and $0.0636$ for the positive correlations tabulated. In particular, the heuristic common level can exceed the exact admissible common level. The table also illustrates Theorem~\ref{thm:monotonicity_frontier}: with the primary level fixed at $\alpha_1=0.025$, the maximum admissible secondary level increases with $\rho$; at $\rho=0.90$, $\alpha_2^{\max}=0.0443$ compared with the Bonferroni residual of $0.025$, without changing the primary level. As $\rho\to1$, $\alpha_2^{\max}\to\alpha_{\mathrm{fam}}$. Thus, the exact calibration exploits dependence to recover admissible significance while maintaining the prescribed Gaussian-reference FWER.

\subsection{Strong FWER Control under Single-Step and Closed Testing}
\label{subsec:strong_fwer}

The preceding equal-cutoff result establishes control under the global null. For separate confirmatory claims, strong FWER control requires protection of the true null hypotheses even when some other null hypotheses are false. Let $P=(P_X,P_Y)$ denote the actual fixed full-record law defined in Section~\ref{subsec:single_estimand} (including $p$ for random arm sizes), and let $\mathcal Q=\{1,\ldots,q\}$ and $\mathcal T(P)=\{k\in\mathcal Q:H_{0,k}\text{ is true under }P\}$. For the centered standardized statistics $Z_k^c=(\hat\psi_k-\psi_k)/\hat\sigma_k$, the results of Section~\ref{sec:projection} imply
\[
\mathbf Z^c\Xto{d}\mathbf G_P\sim\mathcal N_q(\mathbf0,\mathbf R(P)),
\qquad \widehat{\mathbf R}\Xto{p}\mathbf R(P).
\]
These results hold under the actual law $P$, not only under the global null. Let $r_{\pm}(z)=|z|$ for two-sided tests and $r_+(z)=z$ for one-sided upper-tail tests. For either $b\in\{\pm,+\}$, consider the following calibration based on the empirical correlation matrix (\textbf{Procedure A: Unblinded Empirical Covariance}).

For a nonempty subset $\mathcal I\subseteq\mathcal Q$, let $H_{0,\mathcal I}=\bigcap_{k\in\mathcal I}H_{0,k}$ and $\widehat{\mathbf R}_{\mathcal I}$ be the corresponding principal submatrix of $\widehat{\mathbf R}_{\mathcal Q}$, with limit $\mathbf R_{\mathcal I}(P)$. Choose a local critical vector $\widehat{\mathbf c}^{\,b}(\mathcal I)$ by a prespecified allocation rule, satisfying the Gaussian-reference calibration
\begin{equation}
\label{eq:local_strong_calibration}
\Prob_{\mathbf G\sim\mathcal N_{|\mathcal I|}(\mathbf0,\widehat{\mathbf R}_{\mathcal I})}
\Bigl(\bigcup_{k\in\mathcal I}\{r_b(G_k)>\widehat c_k^{\,b}(\mathcal I)\}\Bigr)\le\alpha,
\end{equation}
with equality for exact frontier allocations. For the single-step procedure, use only $\mathcal I=\mathcal Q$ and reject $H_{0,k}$ if $r_b(Z_k)>\widehat c_k^{\,b}(\mathcal Q)$. Equal-cutoff calibration in Theorem~\ref{thm:fwer_control} is a special case.

For an optional closed-testing extension \citep{Marcus1976}, calibrate each nonempty intersection using Eq.~\eqref{eq:local_strong_calibration} and reject $H_{0,\mathcal I}$ if at least one $r_b(Z_k)>\widehat c_k^{\,b}(\mathcal I)$, $k\in\mathcal I$. Reject an elementary hypothesis $H_{0,k}$ if and only if every local intersection test containing $k$ rejects. For unequal cutoffs, the allocation rule must be specified for every intersection used.

\begin{theorem}[Asymptotic Strong Control under Single-Step and Closed Testing]
\label{thm:strong_fwer_control}
Assume the regularity conditions of Section~\ref{sec:projection} at a fixed law $P$, fixed $q$, and positive marginal asymptotic variances for the selected estimands. For either $b\in\{\pm,+\}$, suppose that each critical vector used in \eqref{eq:local_strong_calibration} converges in probability to a finite deterministic vector $\mathbf c^{\,b}(\mathcal I;P)$. Then:
\begin{enumerate}
\item[(a)] The single-step procedure calibrated with the full empirical correlation matrix $\widehat{\mathbf R}$ controls the FWER in the strong sense asymptotically. This includes equal cutoffs and prespecified unequal-cutoff allocations satisfying the stated convergence condition.
\item[(b)] The closed-testing procedure based on the empirical sub-correlation matrices also controls the FWER in the strong sense asymptotically, under the same conditions for each local test.
\end{enumerate}
For both procedures,
\begin{equation*}
\limsup_{N\to\infty}\Prob_P\!\left(\text{reject at least one } H_{0,k},\ k\in\mathcal T(P)\right)\le\alpha
\end{equation*}
for every fixed law $P$ satisfying the conditions, without requiring subset pivotality.
\end{theorem}

The proof is given in Web Appendix~S1. The equal-cutoff critical values meet the convergence requirement by the argument for Theorem~\ref{thm:fwer_control}.

\begin{remark}[Zero allocations]
\label{rem:zero_allocations}
Suppose a prespecified allocation rule assigns level zero to every hypothesis outside a fixed active set $\mathcal A$. In a single-step test, these hypotheses can never be rejected, so restricting calibration to $\mathcal A$ leaves the FWER unchanged. Theorem~\ref{thm:strong_fwer_control}(a) applies to this reduced family provided its critical values converge to finite deterministic limits and the other assumptions hold. For closed testing, apply the same argument separately to the fixed active set of each local intersection test. A coordinate assigned zero level cannot trigger that local rejection. All intersections remain in the closure.
\end{remark}

\begin{remark}
The essential distinction is between estimating the correlation of the centered statistics under the actual law $P$ and calibrating from a correlation matrix fixed under a complete-null law. Theorem~\ref{thm:strong_fwer_control}(a) uses the former and hence does not require invariance of the true-null distribution to the parameters of the false null hypotheses. If a complete-null correlation is instead imposed (e.g., via a blinded approximation), validity under partial nulls requires separate justification. The result is pointwise asymptotic strong control across fixed configurations, not a finite-sample or uniform-in-$P$ guarantee. Moreover, reference calibration of candidate allocations alone does not justify arbitrary selection of cutoffs in response to the observed test statistics. Closed testing is not needed for strong control here, but may enhance power through intersection-specific calibration.
\end{remark}

\subsection{Worked Closed-Testing Example for Three Endpoints}
\label{subsec:closed-testing-example}

To illustrate the optional closed-testing procedure in Theorem~\ref{thm:strong_fwer_control}, consider three elementary null hypotheses $H_1$, $H_2$, and $H_3$. The procedure requires valid local tests for the seven nonempty intersections
\[
H_{123}=H_1\cap H_2\cap H_3,\quad
H_{12},\ H_{13},\ H_{23},\quad
H_1,\ H_2,\ H_3.
\]
For each intersection $H_{\mathcal I}$, form the statistic vector $\mathbf Z_{\mathcal I}$ and extract the corresponding submatrix $\widehat{\mathbf R}_{\mathcal I}$. To specify the local allocation, let $\bm w=(w_1,w_2,w_3)^\top$ be positive prospectively designated alpha-allocation weights, normalized by $\sum_{k=1}^3 w_k=1$ across the full family and held fixed (without renormalization) across intersections. These weights differ from the subject weights of Section~\ref{sec:framework}. For one-sided testing, set
\[
\alpha_k(\mathcal I;\bm w)=s_{\mathcal I}^*(\bm w)w_k,\qquad k\in\mathcal I,
\]
where $s_{\mathcal I}^*(\bm w)=s_{\mathcal I}^*(\bm w;\widehat{\mathbf R}_{\mathcal I})$ is the calibrated scale satisfying
\[
1-\Phi_{|\mathcal I|}\!\left(\{z_{1-s_{\mathcal I}^*(\bm w)w_k}\}_{k\in\mathcal I};\,\widehat{\mathbf R}_{\mathcal I}\right)=\alpha.
\]
Thus the relative priority weights are preserved within each intersection, while the overall scale is recalibrated at its own family level. The dependence of $s_{\mathcal I}^*$ on the reference correlation and choice of test sidedness is implicit when fixed. Equal weights recover equal-cutoff calibration, and a singleton receives local level $\alpha$. For two-sided tests, the analogous calibration uses the Gaussian probability of at least one $|G_k|>z_{1-s_{\mathcal I}^*(\bm w)w_k/2}$. In either case, the local intersection is rejected if at least one statistic exceeds its corresponding boundary (in absolute value for two-sided tests).

Let $L_{\mathcal I}=1$ if the local test rejects $H_{\mathcal I}$ and $L_{\mathcal I}=0$ otherwise. In particular, $L_k$ records the level-$\alpha$ singleton test. The closure rule gives
\begin{align*}
H_1\text{ is rejected by closure} &\Longleftrightarrow L_{123}=L_{12}=L_{13}=L_1=1,\\
H_2\text{ is rejected by closure} &\Longleftrightarrow L_{123}=L_{12}=L_{23}=L_2=1,\\
H_3\text{ is rejected by closure} &\Longleftrightarrow L_{123}=L_{13}=L_{23}=L_3=1.
\end{align*}
A practical implementation proceeds from the largest to the smallest intersections:
\begin{enumerate}
\item Test $H_{123}$. If it is not rejected, no elementary hypothesis can be rejected and the procedure stops.
\item Test the three pairwise intersections $H_{12}$, $H_{13}$, and $H_{23}$ using their two-dimensional sub-correlation matrices.
\item Test the three elementary hypotheses at their local one-dimensional levels.
\item For each $H_k$, reject only if every intersection containing $H_k$ has been rejected. For example, rejection of $H_{12}$ but failure to reject $H_{13}$ blocks rejection of $H_1$, even if its elementary test is significant.
\end{enumerate}
For these exact calibrations, $s_{\mathcal I}^*(\bm w)\ge s_{\mathcal Q}^*(\bm w)$, where $\mathcal Q=\{1,2,3\}$: at the full-family scale, the Gaussian rejection event for any subfamily is contained in that for the full family, using the same Gaussian reference law and its submatrices. Recalibrating the scale for the subfamily to exhaust the level-$\alpha$ budget therefore yields local levels $\alpha_k(\mathcal I;\bm w)\ge\alpha_k(\mathcal Q;\bm w)$ for $k\in\mathcal I$. Consequently, if the corresponding single-step procedure rejects $H_k$, then the statistic for $k$ also crosses its boundary in every intersection containing $k$, so closed testing rejects $H_k$ as well. Thus closed testing with these fixed relative weights and exact calibrations weakly dominates the corresponding single-step rule in terms of elementary rejections.

This example illustrates the optional closed-testing extension of Theorem~\ref{thm:strong_fwer_control}; single-step calibration based on the actual-law correlation already provides asymptotic strong FWER control, and intersection-specific tests may offer additional power.

\subsection{Planning Power and Constrained Local-Alpha Allocations}
\label{subsec:planning_power_allocations} Sample size calculations for a single win ratio or hierarchical win statistic use the anticipated effect and variability of that statistic \citep{Mao2022,Barnhart2025}. Planning for several claims also requires their correlation and a specification of which combinations of rejections constitute success.

The preceding closed-testing example uses fixed relative alpha-allocation weights. We now use the same calibration frontier to choose relative weights at the design stage for single-step testing: how should the family-wise type I error budget be distributed across endpoints? The equal cutoff rule of Section~\ref{subsec:equal_cutoff} distributes the family level symmetrically. In practice, one often wishes either to maximize the expected number of rejections, maximize the probability of rejecting at least one hypothesis, or protect a prospectively designated, clinically paramount hypothesis. We formalize these objectives as constrained allocations on the one-sided calibration frontier for the single-step procedure and define its planning-power criteria. The power of closed testing instead depends on the joint rejection decisions across the intersections in Section~\ref{subsec:closed-testing-example}.

\paragraph{Weighted allocation on the frontier.}
For the full family $\mathcal Q=\{1,\ldots,q\}$, using the same alpha-allocation notation as in Section~\ref{subsec:closed-testing-example}, let $\bm{w} = (w_1,\dots,w_q)^{\top}$ lie on the closed unit simplex $\Delta_{q-1}=\{\bm w:w_k\ge0,\ \sum_k w_k=1\}$. In the full-family single-step test, a zero weight precludes rejection of the corresponding hypothesis ($\alpha_k=0$, $z_{1-\alpha_k}=+\infty$). Calibration uses the positive-weight coordinates. Under closure, a hypothesis with zero full-family weight can still be rejected if all required intersections reject under their prespecified local rules (Web Appendix~S3). For target one-sided FWER $\alpha_{\mathrm{fam}}$ and a calibration correlation matrix $\mathbf R_{\mathrm{cal}}$ (e.g., $\widehat{\mathbf R}$ for actual-law empirical calibration), define the full-family scale $s_{\mathcal Q}^*(\bm w)=s_{\mathcal Q}^*(\bm w;\mathbf R_{\mathrm{cal}})$ as the unique root of
\begin{equation}
\label{eq:weighted_root}
\mathrm{FWER}^+(\mathbf R_{\mathrm{cal}},s\bm w)
=1-\Phi_q\!\bigl(z_{1-sw_1},\ldots,z_{1-sw_q};\mathbf R_{\mathrm{cal}}\bigr)
=\alpha_{\mathrm{fam}},
\end{equation}
and set the induced local levels:
\begin{equation}
\label{eq:alpha_of_w}
\bm\alpha(\bm w)=s_{\mathcal Q}^*(\bm w)\bm w,
\qquad \alpha_k(\bm w)=\alpha_k(\mathcal Q;\bm w)=s_{\mathcal Q}^*(\bm w)w_k.
\end{equation}
The left-hand side of \eqref{eq:weighted_root} is the Gaussian-reference rejection probability. Let $\mathbf G\sim\mathcal N_q(\mathbf0,\mathbf R_{\mathrm{cal}})$ and $V=\min_{k:w_k>0}\{(1-\Phi(G_k))/w_k\}$. The reference rejection probability is $\Pr(V<s)$. It is continuous because each marginal is continuous, and strictly increasing in the interior of its support because $V$, a continuous function of $\mathbf G$, has interval support (also for a singular correlation matrix). The union bound at $s=\alpha_{\mathrm{fam}}$ and the largest marginal level at $s=\alpha_{\mathrm{fam}}/\max_k w_k$ bracket the target. Thus the root is unique and satisfies
\[
\alpha_{\mathrm{fam}}\le s_{\mathcal Q}^*(\bm w)\le
\frac{\alpha_{\mathrm{fam}}}{\max_k w_k}.
\]
The calibrated levels in \eqref{eq:alpha_of_w} vary continuously over the closed simplex (by continuity of the reference probabilities and uniqueness of the bounded root). The equal-cutoff rule corresponds to $\bm w=(1/q,\dots,1/q)^\top$. The closed simplex also admits boundary allocations; if strictly positive weights are required, the open simplex need not attain the optimum, and a compact restriction $w_k\ge\varepsilon>0$ with $q\varepsilon\le1$ is an alternative.
If numerical integration or root-finding fails, for example with a nearly singular correlation matrix, use the conservative weighted-Bonferroni fallback $\alpha_k=\alpha_{\mathrm{fam}}w_k$. This is valid without assuming independence and need not lie on the exact frontier. This fallback requires prespecified relative weights and valid marginal tests. If optimization fails before weights have been chosen, the protocol must specify a separate allocation rule (Web Appendix~S3).

\paragraph{Planning power.}
For a prespecified planning alternative $A$ with estimand value $\psi_{k,A}$, define the signed standardized planning effect $\delta_k=\sqrt N(\psi_{k,A}-\psi_{0,k})/\sigma_{k,A}^{*}$, where $\sigma_{k,A}^{*}$ is the asymptotic standard deviation of $\sqrt N(\widehat\psi_k-\psi_{k,A})$ under $A$. Under the working Gaussian planning approximation $\mathbf Z^{\mathrm{alt}}\sim\mathcal N_q(\bs\delta,\mathbf R_{\mathrm{alt}})$, the marginal single-step rejection probability at level $\alpha_k$ is
\begin{equation}
\label{eq:planning_power}
\pi_k(\alpha_k) = \Phi\!\bigl(\delta_k - z_{1-\alpha_k}\bigr),
\end{equation}
and the mean planning power of an allocation is
\begin{equation*}
\bar{\pi}(\bm{\alpha})
= \frac{1}{q}\sum_{k=1}^{q}\pi_k(\alpha_k)
= \frac{1}{q}\sum_{k=1}^{q}\Phi\!\bigl(\delta_k - z_{1-\alpha_k}\bigr).
\end{equation*}
Here $\mathbf R_{\mathrm{alt}}$ is the correlation matrix under the planning alternative and need not equal $\mathbf R_{\mathrm{cal}}$. The Gaussian power model is a design approximation (supported by the centered CLT and Slutsky's theorem under suitable local alternatives); for fixed alternatives it is a working approximation rather than an exact distributional identity. The mean criterion is the expected proportion of single-step rejections, and has the usual mean power interpretation when all hypotheses are false. In our empirical application (Section~\ref{sec:application}), we use the exploratory, truncated plug-in $\hat\delta_k=\max(Z_k,0)$ and $\mathbf R_{\mathrm{alt}}=\mathbf R_{\mathrm{cal}}=\widehat{\mathbf R}$ for illustration. The truncation is not part of the signed prospective definition.

\paragraph{Confirmatory versus exploratory allocation.}
Exact Gaussian-reference calibration for every candidate allocation does not establish FWER control for a cutoff vector selected using the same unblinded test statistics. For example, under two independent true nulls, selecting the smaller of two valid uniform $p$-values and allocating the entire level $\alpha_{\mathrm{fam}}$ to that hypothesis gives FWER $1-(1-\alpha_{\mathrm{fam}})^2=0.0975$ at $\alpha_{\mathrm{fam}}=0.05$, although each of the two candidate allocations is individually calibrated. The confirmatory weights should instead be fixed prospectively from design alternatives or independent pilot data (conditional on the pilot), or selected by a rule justified to yield stable cutoffs satisfying Theorem~\ref{thm:strong_fwer_control}. With actual-law covariance calibration and fixed positive weights, that theorem applies; fixed zero-weight hypotheses can be omitted from the tested family. The exploratory allocations based on the observed statistics are therefore not themselves confirmatory tests, and their model-based Gaussian-reference FWER must not be interpreted as actual FWER control of the adaptive selection procedure (Section~\ref{sec:disc-blinded}).

\paragraph{Allocation 1: maximum mean planning power.}
The maximum-mean-power allocation solves
\begin{equation}
\label{eq:max_power}
\bm{w}^{\mathrm{pow}}
= \operatorname*{arg\,max}_{\bm{w}\in\Delta_{q-1}}\;
  \bar{\pi}\bigl(\bm{\alpha}(\bm{w})\bigr),
\qquad
\bar{\pi}^{\max} = \bar{\pi}\bigl(\bm{\alpha}(\bm{w}^{\mathrm{pow}})\bigr),
\end{equation}
with $\bm{\alpha}(\cdot)$ given by \eqref{eq:alpha_of_w}. One approach to numerical maximization uses $\bm w=\operatorname{softmax}(\bm\vartheta)$, $\vartheta_q\equiv0$, and derivative-free (Nelder--Mead) search. This parameterization explores the interior and approaches the boundary only in the limit; the theoretical optimum on the closed simplex need not be attained by a finite softmax vector. Each candidate is recalibrated through \eqref{eq:weighted_root}; successful recalibration achieves the Gaussian-reference target up to integration and root-solver tolerance, whereas the Bonferroni fallback is conservative. We denote the best mean planning power obtained numerically by $\bar\pi^{\max}_{\mathrm{num}}$, distinguishing it from a certified global optimum $\bar\pi^{\max}$. Multiple starts improve the search but do not certify global optimality. In Section~6 we supplemented this interior search with a boundary search over calibrated local levels, including edges and vertices (Web Appendix~S5). Section~7 uses a separate constrained optimization over local levels (Web Appendix~S3).

\paragraph{Allocation 2: clinically prioritized, power-retaining.}
Let $p\in\{1,\dots,q\}$ index the prospectively designated clinically prioritized hypothesis and let $\eta\in(0,1]$ be a prespecified power-retention fraction. The clinically prioritized allocation maximizes the local level assigned to hypothesis $p$ subject to retaining a fraction $\eta$ of the maximum achievable mean planning power:
\begin{equation}
\label{eq:clinical_priority}
\bm{w}^{\mathrm{clin}}
= \operatorname*{arg\,max}_{\bm{w}\in\Delta_{q-1}}\;
  \alpha_p(\bm{w})
\quad\text{subject to}\quad
\bar{\pi}\bigl(\bm{\alpha}(\bm{w})\bigr)\;\ge\;\eta\,\bar{\pi}^{\max},
\end{equation}
with calibrated clinically prioritized level $\alpha^{\mathrm{clin}}=\alpha_p(\bm w^{\mathrm{clin}})=s_{\mathcal Q}^*(\bm w^{\mathrm{clin}})w_p^{\mathrm{clin}}$. In numerical implementations, the constraint uses the numerical reference $\bar\pi^{\max}_{\mathrm{num}}$. A finite exterior penalty and multistart search do not guarantee exact feasibility or global optimality; report convergence, the achieved power-retention ratio $\bar\pi(\bm\alpha(\bm w^{\mathrm{clin}}))/\bar\pi^{\max}_{\mathrm{num}}$, and any feasibility tolerance or violation (Web Appendix~S3). In the application, we target $\eta=0.99$; the reported ratios are $0.98999$--$0.99000$, i.e., approximately $99\%$ of the numerical reference, at a calibrated Gaussian-reference family level of $\alpha_{\mathrm{fam}}$.

\paragraph{Allocation 3: maximum disjunctive planning power.}
When trial success is defined as rejecting \emph{any one} of the $q$ null hypotheses, one may alternatively choose $\bm w^{\mathrm{disj}}$ to maximize the single-step disjunctive planning probability under the working alternative law $\mathbf Z^{\mathrm{alt}}\sim\mathcal N_q(\bs\delta,\mathbf R_{\mathrm{alt}})$:
\begin{equation}
\label{eq:disjunctive_power}
\bm{w}^{\mathrm{disj}}
= \operatorname*{arg\,max}_{\bm{w}\in\Delta_{q-1}}\;
  \pi_{\mathrm{any}}\bigl(\bm{\alpha}(\bm{w})\bigr),
\qquad
\pi_{\mathrm{any}}(\bm{\alpha})
= 1 - \Phi_q\!\Bigl(z_{1-\alpha_1} - \delta_1, \dots, z_{1-\alpha_q} - \delta_q;\,\mathbf R_{\mathrm{alt}}\Bigr).
\end{equation}
Allocations \eqref{eq:max_power}--\eqref{eq:disjunctive_power} make explicit the trade-off between statistical efficiency (maximizing $\bar\pi$ or $\pi_{\mathrm{any}}$) and clinical priority (maximizing $\alpha_p$): the former ignore which hypothesis is clinically paramount, whereas the latter targets a loss of at most $1-\eta$ of the attainable mean power (up to numerical feasibility and optimization error). These are single-step planning objectives. Closed-testing power requires evaluating the intersection-specific rejection decisions jointly under the planning alternative, rather than using the marginal formula \eqref{eq:planning_power} or the disjunctive formula \eqref{eq:disjunctive_power} directly. With successful exact-reference calibration, the candidate allocations are comparable at the same Gaussian-reference family level; strong confirmatory FWER control additionally requires the conditions discussed above.

\paragraph{Conjunctive planning power.}
For a sole joint claim, take $\mathcal C$ as above and write $\boldsymbol\delta_{\mathcal C}$ and $\mathbf R_{\mathrm{alt},\mathcal C}$ for the corresponding planning means and correlation submatrix. Under the working Gaussian alternative, the one-sided IUT has planning power
\[
 \Pr\{Z_k^{\mathrm{alt}}>z_{1-\alpha}\text{ for every }k\in\mathcal C\}
 =\Phi_{|\mathcal C|}\!\left(\boldsymbol\delta_{\mathcal C}
       -z_{1-\alpha}\mathbf 1\,;\,\mathbf R_{\mathrm{alt},\mathcal C}\right).
\]
This follows by symmetry of the centered Gaussian vector. The event increases with each marginal level, so the full level on every required endpoint maximizes conjunctive power among rules requiring all marginal tests to pass with levels at most $\alpha$. One can vary $N$ in the planning means to find the sample size for a desired joint power. For separate claims, the probability of rejecting all hypotheses instead uses the procedure's adjusted decisions. Maximizing mean marginal power need not maximize either probability.

\section{Simulation studies}\label{sec:simulation}
\begingroup
We examined how covariance estimation and allocation of the family-wise level affect inference for partially nested hierarchies (Table~\ref{tab:protocol}). We compared estimators on the same clinical records and testing procedures on the same Gaussian vectors. The 18.5 million units in the primary study comprised 1.8 million planning cohorts, 450,000 clinical evaluation cohorts and 16.25 million Gaussian vectors. A separate sensitivity study added 510,000 trials (Section~\ref{subsec:fullsens}). We excluded all pilot replicates. Unless otherwise indicated, averages weight settings equally.

\textbf{Decision rule.} The multiplicity experiments allow separate claims for the cumulative hierarchies. We count a family-wise error when any true null is rejected and a detection when any genuinely beneficial hierarchy is declared superior. Both events can occur in one trial. Under a sole co-primary claim, success would require every designated endpoint to pass its marginal test at the full one-sided level. We did not evaluate that rule in these simulations.

\begin{table}[H]\centering\small
\caption{Experiments and primary comparisons. Counts refer to independent trials per setting.}\label{tab:protocol}
\begin{tabularx}{\linewidth}{@{}lXrX@{}}\toprule
Experiment & Random unit & Trials & Primary comparison\\\midrule
1A & Clinical cohort & 10,000 & Variance bias and joint coverage across covariance estimators\\
1B & Same null cohort & 10,000 & Incremental resolution and variance of the hierarchy contrast\\
2 & Gaussian vector & 50,000 & Family-wise error and priority power under fixed design weights\\
Validation & Same clinical cohort as 1A & 10,000 & Change in error and power with estimated calibration\\\bottomrule
\end{tabularx}
\end{table}
We used $N\in\{100,200,500\}$. Clinical scenarios S2 and S4 use fixed effects. S3 uses a local alternative with $c_N=\sqrt{200/N}$, so the two nonzero coefficients decrease as the sample size increases. S1 and S5 remain global nulls. In the Gaussian experiment $d$ denotes a standardized mean at $N=200$, with mean $\sqrt{N/200}\,d$ at size $N$. This distinction matters because a log hazard ratio and a shift in a test statistic have different units.

\subsection{Clinical outcomes and partially nested comparisons}\label{subsec:dgm_details}
\paragraph{Baseline variables and treatment assignment.}
For each independent subject draw $Z_1,Z_3\sim N(0,1)$ and $Z_2\sim\mathrm{Bernoulli}(0.4)$ mutually independently. Conditional on $Z=(Z_1,Z_2,Z_3)$ draw the treatment indicator $A$ from a Bernoulli law with probability
\[
 e(Z)=\{1+\exp[-(0.1+0.4Z_1-0.3Z_2+0.5Z_3)]\}^{-1}.
\]
Both arm sizes are random. The first two covariates also affect clinical outcomes, inducing confounding in an unweighted comparison.

\paragraph{Dependence and clinical outcomes.}
Independently of $(Z,A)$, draw $L\sim N_3(0,R_{\rm lat})$, where
\[
 R_{\rm lat}=(1-\rho_{\rm lat})I_3+\rho_{\rm lat}\mathbf 1\mathbf 1^\top,
 \qquad \rho_{\rm lat}\in\{0,0.6,0.9\}.
\]
Set $U_j=\Phi(L_j)$. The Gaussian copula couples death time $T_D$, latent time to first cardiovascular hospitalization $T_H$ and six-minute walk distance $Y_W$. With times in years and distance in metres, the generating equations are
\begin{align*}
T_D&=\{-\log(1-U_1)/\exp(-1.5-0.3Z_1+0.4Z_2-b_D A)\}^{1/1.2},\\
T_H&=\{-\log(1-U_2)/\exp(-0.8-0.4Z_1+0.5Z_2-b_H A)\}^{1/1.1},\\
Y_W&=350+25Z_1-30Z_2+20b_W A+40L_3 .
\end{align*}
The two event times have conditional Weibull shapes 1.2 and 1.1. Their marginal treatment hazard ratios at fixed covariates are $\exp(-b_D)$ and $\exp(-b_H)$ before observation is curtailed. The walking coefficient gives a $20b_W$ metre shift before the penalty for death. Set $Y_W=-\infty$ when $T_D<1$.

\paragraph{Semi-competing risks and censoring.}
Death precludes a subsequent hospitalization. A hospitalization leaves the patient at risk of death. Independent administrative censoring $C\sim\mathrm{Uniform}(1.5,4)$ yields
\[
\begin{aligned}
 X_D&=\min(T_D,C),& \Delta_D&=I(T_D\le C),\\
 X_H&=\min(T_H,T_D,C),& \Delta_H&=I(T_H\le T_D,\ T_H\le C).
\end{aligned}
\]
Thus a death preceding hospitalization ends hospitalization follow-up without counting as a hospitalization event. Every participant surviving one year has an observed walk measurement under this design.

\paragraph{Prioritized comparisons.}
For each treated--control pair, an earlier observed event loses if the other participant has strictly longer follow-up. A tie or an inconclusive comparison passes the pair to the next tier. Compare mortality first, then hospitalization, then walking distance. At the final tier the larger distance wins only if it exceeds the other by more than 10 m. Two penalized distances tie. A decisive earlier comparison fixes the score at every greater depth. At each reporting depth we count all remaining zero scores as ties, including unresolved comparisons at that depth. Thus $\theta_U=0$ under the classification in Section~2. Web Appendix~S5.2 gives the precise kernel and its weighting.

The three endpoints stop after death, hospitalization and walking distance, respectively. We target treatment-standardized comparisons of the observed records, including the censoring rule. For each depth, write $\theta=P_w(\mathrm{win})-P_w(\mathrm{loss})$ and evaluate both $\theta$ and log win odds $\log\{(1+\theta)/(1-\theta)\}$ in separate families. The latent correlation governs clinical outcomes. We estimated the induced correlation of the three statistics from independent planning cohorts.
\paragraph{Target population and estimation.}
Fit the treatment model by pooled logistic regression with an intercept and the three baseline covariates. Normalize $1/\widehat e(Z_i)$ among treated subjects and $1/\{1-\widehat e(Z_j)\}$ among controls to obtain $p_i$ and $q_j$. With no propensity clipping, the same weights apply at all depths,
\[
 \widehat\theta_k=\sum_{i:A_i=1}\sum_{j:A_j=0}p_iq_jH^{(k)}_{ij},
 \qquad k=1,2,3 .
\]
Weighting standardizes each arm to the marginal baseline distribution. The target retains the recorded follow-up and tie rules. Independent treated and control records drawn directly from that baseline distribution provide reference values for bias and coverage.

\subsection{Tier 1A: covariance and interval estimation}\label{subsec:subject_level_validation}\label{subsec:tier1_results}
Building on the simulation comparisons of \citet{Verbeeck2020}, we assess how accurately the estimated covariance captures dependence across hierarchies and how often the intervals cover all three effects simultaneously.

\paragraph{Clinical scenarios.}
Table~\ref{tab:clinicalcoeff} specifies the clinical effects at each latent correlation. We chose the S2 and S4 coefficients after pilot comparisons. In S2, the conditional hazard ratios for death and hospitalization are approximately 0.67 and 0.61, respectively, and the walking shift is 20~m before the death penalty. These effects allow comparisons of power at smaller sample sizes. In S4 a modest increase in mortality risk competes with a lower hospitalization rate and a 40~m walking gain. The walking comparison margin remains 10~m in the primary S1--S4 scenarios. S5 varies this margin and also considers disabling the walking tier.

In S3, the hospitalization hazard ratio is $\exp(-2.5c_N)$ and its walking shift is $40c_N$~m. Changes in power across sample sizes in S3 therefore reflect both the increase in sample size and the decrease in treatment effects. At $N=200$ we also evaluate alternative effect sizes for S2 and S4 and independently repeat S3 (Web Appendix~S5.2).

\begin{table}[H]\centering\small
\caption{Clinical coefficients and study questions. In S3, $c_N=\sqrt{200/N}$. S5 reuses S1 records.}\label{tab:clinicalcoeff}
\begin{tabularx}{\linewidth}{@{}lrrrX@{}}\toprule
Scenario &$b_D$&$b_H$&$b_W$&Question\\\midrule
S1 Global null&0&0&0&Does the probability of any false rejection approach the family level?\\
S2 Concordant&0.40&0.50&1.00&How accurate are standard errors and coverage under benefit?\\
S3 Partial null&0&$2.50c_N$&$2.00c_N$&Is the mortality null protected when later outcomes improve?\\
S4 Discordant&$-0.05$&1.50&2.00&Can gains on lower tiers offset adverse survival?\\
S5 Redundancy&0&0&0&How much information does the walking tier add?\\\bottomrule
\end{tabularx}
\end{table}
For the one-sided null $H_{0k}\colon\theta_k\le0$, a positive coefficient on a late component need not imply a positive cumulative effect. Mortality is null by construction in S3. In S4 the sign at each depth depends on the frequency and direction of earlier decisions. We classified hypotheses by the cumulative population effects using the sign checks in Web Appendix~S5.2.

Using common normalized inverse treatment weights from the fitted logistic model, we compared the nuisance-adjusted first-order covariance, its residual-pair augmentation from Section~\ref{sec:projection}, and the unconditional bias correction (UBC) for random treatment counts. The prespecified reference in the primary simulations was the arm-centered first-order estimator. We evaluated pooled first order separately in the supplementary study. Theorem~3U concerns the signed exact-root estimator. We also evaluated the naive fixed-weight covariance on the same cohorts.
The first comparison holds the estimated propensity scores and their influence adjustment fixed while adding the covariance of the residual pair scores. UBC instead differentiates the estimator under the pooled law of treatment and outcomes. Appendix~S5.2 specifies all four calculations, including the naive benchmark. To compare covariance estimates on the same scale, let $V$ denote the empirical covariance of the estimated vector across contributing trials and $\bar V$ the average estimated covariance. We report
\[
 \mathrm{RVB}_k=100(\bar V_{kk}/V_{kk}-1),\qquad
 \mathrm{relative\ matrix\ bias}=\|\bar V-V\|_F/\|V\|_F.
\]
We also examined covariance root mean squared error, the smallest correlation eigenvalue, the condition number and the frequency of numerical repairs. A small average signed bias can conceal errors of opposite sign across outcomes.

For both scales we estimated variance bias, covariance error and coverage. The two-sided simultaneous intervals are
\begin{equation*}
\widehat\psi_k\ \pm\ c\,\widehat{\mathrm{se}}(\widehat\psi_k),
\end{equation*}
where the primary critical value satisfies
\begin{equation*}
\Pr\{\max_k |G_k|\le c\}=0.95,\qquad G\sim N_3(0,\widehat{\mathbf R}).
\end{equation*}
For the working Student approximation, we solved the same absolute-maximum equation with $T\sim t_{N-5}(0,\widehat{\mathbf R})$, using $N-5$ as a working degrees-of-freedom choice motivated by the four fitted propensity coefficients. We do not assume an exact Student law. Marginal intervals use the 0.975 quantile of the corresponding univariate reference. We record coverage for each component and the frequency with which all three intervals cover their targets together. The two-sided intervals and one-sided family tests at level 0.025 answer distinct questions.

\paragraph{Covariance accuracy.}
UBC reduced the mean absolute relative variance bias from 3.89\% to 1.95\% (Table~\ref{tab:rescov}). Relative matrix bias fell from 3.95\% to 1.98\% (Web Appendix, Table~S1, averaged over sample sizes). These comparisons reflect both the change from arm-specific to pooled influence contributions and the bias correction. They do not isolate the second-order correction. We first took absolute values within each setting and endpoint, and then averaged with equal weights. At $N=100$ the absolute bias fell from 7.38\% to 3.66\%. The residual-pair augmentation alone reduced it to 6.40\%. UBC had lower bias but slightly greater covariance root mean squared error than the residual-pair estimator at this size (0.0076 versus 0.0072). The naive estimator overestimated variance by 8.72\% on average.
\begin{table}[H]\centering\small\setlength{\tabcolsep}{3pt}\renewcommand{\arraystretch}{1.08}
\caption{Variance bias and simultaneous coverage (\%) over 36 clinical settings. Signed and absolute relative variance bias (RVB) average the endpoint-specific values. The last column uses log win odds. Other columns use net benefit. Both $t$ columns use the fitted correlation.}\label{tab:rescov}
\begin{tabular*}{\linewidth}{@{\extracolsep{\fill}}lrrrrr@{}}\toprule
Estimator & RVB & $|\mathrm{RVB}|$ & Gaussian & $t$ & Log win odds $t$\\\midrule
Naive & $8.72$ & $8.72$ & $95.39$ & $95.57$ & $96.12$\\
First order & $-3.82$ & $3.89$ & $93.90$ & $94.10$ & $94.71$\\
Residual-pair augmentation & $-3.26$ & $3.36$ & $93.99$ & $94.20$ & $94.81$\\
UBC & $-1.44$ & $1.95$ & $94.16$ & $94.36$ & $94.97$\\
\bottomrule\end{tabular*}\end{table}
Better variance estimates did not fully restore nominal coverage. At $N=100$, Gaussian net-benefit intervals using UBC covered all three effects in 93.32\% of the trials. For log win odds, UBC with the working $t$ reference achieved 94.97\% simultaneous coverage averaged over all sizes and correlations. The Web Appendix~S5.3 separates the contributions of sample size, covariance estimation, and calibration.
\subsection{Tier 1B: resolution and redundancy}
In S5 we rescored each S1 cohort at walking margins $0,5,10,25,50,100$ m and with the walking tier disabled. We also shortened the earlier follow-up as specified in the Web Appendix~S5. Increasing the margin changes the resolution conditional on reaching the walking distance. Shortening follow-up changes the opportunity to reach it.
The shortened regime caps both observed times at 1.25 years, after the one-year walk assessment. At each cap, we separated the probability of arriving at the walk comparison from its chance of resolving an eligible pair. For weighted reach $\mathcal R_3^w$ and conditional resolution $\pi_3^w$, the incremental resolution is $\mathcal D_3^w=\mathcal R_3^w\pi_3^w$ when reach is positive. Changing only the final margin preserves the reach in a given cohort.

For common weights, the weighted average of $(H^{(3)}-H^{(2)})^2$ equals the weighted fraction of pairs resolved at tier three. We examine the variance of $\widehat\theta_3-\widehat\theta_2$, the correlation between the two estimates, the smallest correlation eigenvalue, and the common critical value. With walking disabled, we checked kernel equality before regularization and merged the identical hypotheses for equal-cutoff inference.
This experiment evaluates Section~\ref{sec:reach_redundancy} at two levels. The pair identity holds exactly. The behavior of the estimator contrast also depends on the subject projections and fitted weights. Interpreting a small contrast variance as a correlation near one requires the upstream variance to remain bounded away from zero on the scale used in that section.

\paragraph{Contribution of walking.}
At the 10~m margin under standard follow-up, 5.63\% of weighted pairs reached walking and 4.72\% of all pairs were resolved there. The mean fitted correlation between depths two and three was 0.993. Capping follow-up at 1.25 years increased the fraction resolved by walking to 15.42\% and reduced the correlation to 0.958. The common critical value increased from 2.101 to 2.194 (Figure~\ref{fig:resresolution}). Disabling walking made the contrast identically zero in all 90,000 S1 cohorts. Even at a finite margin, the last two scores coincided whenever walking resolved no additional pairs in a cohort. We count these realized correlation matrices as singular.
\begin{figure}[H]\centering
\includegraphics[width=.98\linewidth]{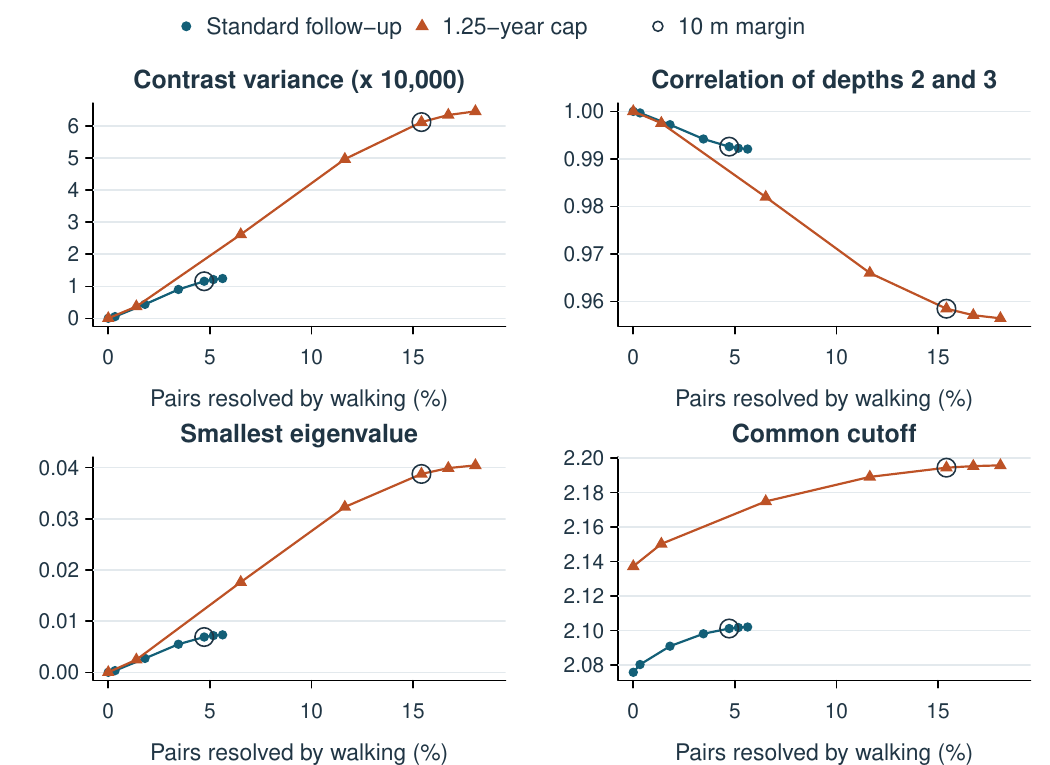}
\caption{Incremental resolution in S5. Each point averages nine settings at a given walking margin. Moving from left to right enables walking and lowers the margin from 100 to 0~m. The leftmost point disables walking. The panels show the mean estimated variance of the depth-three minus depth-two contrast, the fitted correlation, the smallest eigenvalue of the three-dimensional correlation matrix and the one-sided equal cutoff.}\label{fig:resresolution}\end{figure}
\subsection{Tier 2: Gaussian multiplicity benchmark}\label{subsec:tier2_results}
Here, the experimental unit is a vector of test statistics,
\[
 Z\sim N_3(\sqrt{N/200}\,d,\mathbf R_{\rm alt}).
\]
The entries of $d$ are standardized effects at $N=200$. For each sample size above, the primary experiment uses $\mathbf R_{\rm alt}=\mathbf R_{\rm cal}$ with a common correlation $0,0.6,0.9$ or $0.99$. This includes a strong dependence typical of overlapping hierarchies. The Web Appendix~S5 specifies the alternatives, including every nonempty true-null subset, and separate experiments on planning uncertainty.
M1 sets $d=(0,0,0)$, M2 sets $d=(2.4,2.8,2.2)$, and M3 sets $d=(0,2.5,2.0)$. These anchor global error, concordant power, and protection of a null priority endpoint. M4--M7 examine priority-only benefit, adverse priority effects, equal effects and heterogeneous benefits. Eighteen further configurations vary which coordinates are null and the strength of the remaining effects. At $N=200$ we also evaluate $R_{ij}=0.8^{|i-j|}$. Even at $\rho_{\rm lat}=0$, shared early comparisons can induce strongly dependent clinical test statistics. Gaussian independence is a separate benchmark.

We compared Holm, truncated Hochberg, single-step Dunnett, equal calibrated testing, maximum mean-power allocation, and clinically prioritized allocation. Throughout, Dunnett denotes a common-cutoff max-test using the correlation of the statistics under study \citep{Hothorn2008}. The original procedure compared several treatments with one control \citep{Dunnett1955}. We used the step-down rule of \citet{Holm1979} and capped the step-up thresholds of \citet{Hochberg1988} at half the family level for the truncated comparator. Dunnett and equal calibration must give identical decisions under the same continuous reference distribution. We used this equality to check the implementation. A separate closed-testing analysis isolated the effect of recalibrating intersections.
In each calibrated single-step design, let $a_k$ be the local one-sided level obtained from the common scale in Section~\ref{sec:calibration}. For a planning mean $\mu=\sqrt{N/200}\,d$, the objective is
\[
 \bar\pi(a;\mu)=\frac13\sum_{k=1}^3
 \Phi\{\mu_k-\Phi^{-1}(1-a_k)\}.
\]
A zero local level contributes zero power. The numerical optimum applies to the calibrated single-step class. Holm and the other stepwise procedures can have different mean power because their decisions use the other ordered test statistics.

At each planning size and correlation, we optimized using the fixed design vector $d=(2.4,2.8,2.2)$, with endpoint one prioritized. We froze the relative weights across the evaluation alternatives. The clinical design maximizes the local level for endpoint one subject to retaining at least 99\% of the optimum mean marginal planning power. We compared this constraint with realized power retention under other alternatives. We estimated global and partial-null family-wise error, priority power, mean and minimum marginal power, and probabilities of detecting at least one and all active endpoints. A rejection of a true priority null contributes to error.
The retention fractions $0.90,0.95,0.99,1.00$ trace the trade-off between first-endpoint power and mean power. Planning averages all three marginal powers. In independent evaluation trials, we average the power over active endpoints and compare it with the maximum power under the same planning design. For the Gaussian oracle analysis we also use the fixed M2 design as a common reference, matching the correlation and closure rule in each comparison. In particular, rejection of any hypothesis in M3 may include a false rejection. We report detection of at least one active endpoint separately from family-wise error.

For example, in M3 the two active endpoints can both be detected while the null priority endpoint remains unrejected. This counts as detection of all active endpoints. A sole claim requiring all three endpoints would fail in that trial if the priority endpoint also failed its full-level marginal test. Under M3, rejection of that joint null would be a Type~I error.

\paragraph{Error control and allocation.}
Under M1 the four correlation-calibrated rules had average family-wise error between 2.50\% and 2.52\% (Table~\ref{tab:resgauss}). Dunnett and equal allocation agreed throughout. Across all primary Gaussian configurations with true nulls, the highest error observed among the six procedures was 2.67\%. The Monte Carlo standard error near 2.5\% was 0.07 percentage points per setting. These comparisons describe the tested configurations.
\begin{table}[H]\centering\small\setlength{\tabcolsep}{3pt}\renewcommand{\arraystretch}{1.08}
\caption{Gaussian benchmark (\%). Each entry averages 12 exchangeable settings with 50,000 trials each. First denotes priority power, mean averages active marginal powers, and any counts at least one true discovery. Priority uses 99\% planned retention.}\label{tab:resgauss}
\begin{tabular*}{\linewidth}{@{\extracolsep{\fill}}lrrrrrr@{}}\toprule
Procedure & M1 FWER & M2 first & M2 mean & M2 any & M3 FWER & M3 mean\\\midrule
Holm & $1.80$ & $60.53$ & $61.88$ & $72.77$ & $2.22$ & $52.87$\\
Trunc. Hochberg & $1.89$ & $59.20$ & $60.06$ & $73.13$ & $1.23$ & $53.06$\\
Dunnett & $2.52$ & $60.04$ & $61.39$ & $76.84$ & $1.34$ & $55.29$\\
Equal & $2.52$ & $60.04$ & $61.39$ & $76.84$ & $1.34$ & $55.29$\\
Max. power & $2.52$ & $60.15$ & $61.52$ & $76.83$ & $1.36$ & $55.36$\\
Priority & $2.50$ & $63.04$ & $60.90$ & $76.23$ & $1.77$ & $52.62$\\
\bottomrule\end{tabular*}\end{table}
In M2, prioritization increased first-endpoint power by 2.89 percentage points relative to the maximum mean power, with a loss of 0.61 points in mean power. The equal and maximum-power allocations had similar average performance. Holm had a higher M2 mean power than the optimized single-step rule but a lower probability of detecting any active endpoint. When the priority endpoint was null (M3), directing more level to it reduced the mean active power from 55.36\% to 52.62\%.
\subsection{Validation in patient-level trials}
In the same S1--S4 trials, we compared calibration with the scenario-specific correlation estimated from 50,000 independent planning cohorts, the fitted correlation, a working Student-$t$ reference with and without regularization in equation~\eqref{eq:boundary_shrinkage}, and a correlation frozen under S1. We held the records and the relative weights fixed. The Web Appendix~S5.3 gives the calibration rules and paired Monte Carlo calculations.
We fixed the relative weights using independent S2 planning cohorts before evaluating S1--S4 at each size and latent correlation. Comparing the scenario-specific and frozen S1 matrices isolates sensitivity to the planning law.

\paragraph{Patient-level error and power.}
In S1, the fitted Gaussian calibration with first-order covariance exceeded the nominal 2.5\% family-wise level at small sample sizes (Table~\ref{tab:resclin}). At $N=100$ the three error rates were 3.45\%, 3.51\% and 3.27\%. Each pointwise 95\% Wilson interval excluded 2.5\%. Replacing the fitted correlation with the independent planning estimate changed the average from 3.41\% to 3.39\%. Thus, correlation estimation alone explained little of the excess.

In S1 the standardized record distributions coincide and the pair scores are antisymmetric. Consequently $Ge_0=0$ for all three net benefits (Web Appendix~S1). The two first-order limits therefore agree in S1. The missing count term cannot explain the observed excess through a difference in the limiting variances. Finite-sample differences can persist.
\begin{table}[H]\centering\small\setlength{\tabcolsep}{3pt}\renewcommand{\arraystretch}{1.08}
\caption{Clinical rejection rates (\%) with first-order covariance, fitted Gaussian calibration and equal allocation. Family-wise error (FWER) counts any false rejection. Power counts detection of at least one active hierarchy. Each entry averages three latent correlations with 10,000 trials each.}\label{tab:resclin}
\begin{tabular*}{\linewidth}{@{\extracolsep{\fill}}lrrrrrr@{}}\toprule
$N$ & S1 FWER & S3 FWER & S4 FWER & S2 power & S3 power & S4 power\\\midrule
100 & $3.41$ & $2.30$ & $1.61$ & $37.16$ & $32.30$ & $16.93$\\
200 & $2.84$ & $1.92$ & $1.11$ & $61.33$ & $43.53$ & $27.90$\\
500 & $2.53$ & $1.81$ & $0.64$ & $95.17$ & $61.40$ & $59.80$\\
\bottomrule\end{tabular*}\end{table}
At $N=100$, regularized $t$ calibration reduced average S1 error to 2.84\% with first-order covariance and to 2.59\% with UBC (Figure~\ref{fig:reserror}). The latter combination also reduced S2 detection from 37.16\% under the reference analysis to 33.45\%. At $N=500$ the corresponding detection probabilities were 95.17\% and 94.91\%.
\begin{figure}[H]\centering
\includegraphics[width=.98\linewidth]{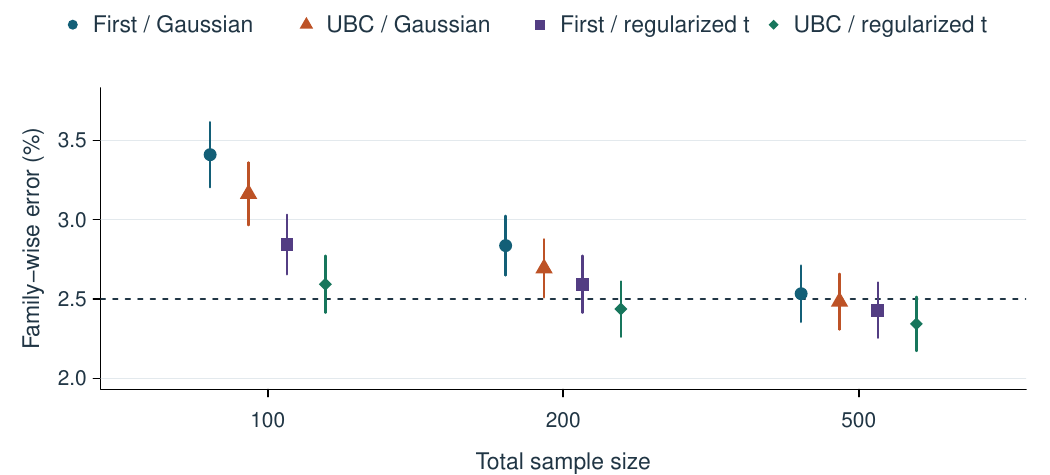}
\caption{Global-null family-wise error under equal allocation. First denotes nuisance-adjusted first order. Points average the three latent correlations. Bars show pointwise 95\% Monte Carlo intervals using independent strata. The dashed line marks 2.5\%.}\label{fig:reserror}\end{figure}
In S2, clinical priority increased the mortality power from 42.84\% to 45.57\% relative to maximum power. The paired gain was 2.73 percentage points (95\% Monte Carlo interval 2.62 to 2.84). The mean marginal power fell by 0.49 points and the probability of any detection by 1.73 points. In S3 and S4 the priority hypothesis was true. The lowest realized ratios of the mean active power to that of the maximum-power rule were 86.87\% and 82.77\%, respectively. The 99\% constraint applies in the planning alternative. It does not provide a lower bound for other alternatives.

Accordingly, the S2 gain concerns a separate mortality claim. The probability of detecting at least one active hierarchy in Table~\ref{tab:resclin} cannot establish power for a claim that requires both mortality and the full hierarchy. Such a design would use conjunctive power as described in Section~5.

\subsection{Dependence and propensity-score misspecification}\label{subsec:fullsens}
We generated 10,000 independent trials in each of 51 supplementary settings (Web Appendix~S5.5). We compared Gaussian and Clayton copulas in the matched Kendall's $\tau$ and compared the correctly specified expanded propensity model with a main-effects model fitted to the same nonlinear treatment cohorts. We also included pooled first order to isolate the effect of the unconditional bias correction. The following results use regularized Student-$t$ calibration for separate claims. In the primary study, only this calibration used positive semidefinite projection when needed. In the supplementary study, we applied the same projection rule before all three calibrations, with shrinkage restricted to regularized Student-$t$ calibration.

With correctly specified propensities, UBC gave mean S1 family-wise error rates of 2.66\% under Gaussian dependence and 2.48\% under Clayton dependence. The probability of detecting at least one beneficial hierarchy increased from 62.34\% to 65.99\% in S2 and from 43.40\% to 48.56\% in S3. The corresponding mortality error rates for S3 were 1.80\% and 1.78\%. The copula also changed the net benefit of the broader hierarchies, which helps to explain the power differences.

In the 36 supplementary clinical settings, the estimated absolute shifts in net benefit from omitting nonlinear terms were below 0.002. We then added a centered quadratic function of $\tanh Z_1$ to the mortality log rate in both arms, with coefficient $\gamma=\pm0.5$, while retaining the global null. In $N=500$, the omission increased FWER from 2.21\% to 3.25\% for $\gamma=-0.5$ and decreased it from 2.35\% to 1.60\% for $\gamma=+0.5$ (Web Appendix, Table~S10). Both patterns occurred under both copulas.

Across the 12 supplementary clinical S1 settings with correctly specified propensities, UBC reduced the mean absolute relative variance bias from 5.24\% with pooled first order to 3.06\%. The mean FWER fell from 2.77\% to 2.57\%. The paired reduction was 0.20 percentage points (95\% Monte Carlo interval 0.17 to 0.23). At $N=100$, however, mean UBC error with the correctly specified expanded model was 3.03\%.

\paragraph{Implications for analysis.}
For new analyses under the random-count model of Section~3.5, we recommend the pooled first order as a reference for the marginal target. This choice follows from the covariance decomposition. For testing cumulative net benefits in designs similar to those studied, we favor UBC with regularized $t$ calibration. We recommend checking error rates and the frequency of unusable variance estimates in the intended design, particularly in small trials. For simultaneous intervals, log win odds with UBC and a fitted $t$ reference merits consideration when the transformation is finite. These recommendations follow from the simulations. The bias bound in Theorem~3U applies to the elementary covariance under the stated conditions. It does not imply exact finite-sample error control. We recommend prioritizing mortality when the clinical objective justifies a potential loss in subsequent outcomes, with sensitivity analyses that allow mortality to be null or adverse.
\endgroup

\section{Application}
\label{sec:application}
The ATTR-CM programs discussed in the Introduction illustrate the endpoint structure that motivates this framework. We consider a synthetic trial designed to closely approximate
real-world clinical trial data of ATTRibute-CM in terms of patient characteristics, endpoint structure, and treatment effects. The use of synthetic data reflects restrictions on the disclosure and transfer of individual patient-level clinical trial data under applicable government privacy regulations,
including the Health Insurance Portability and Accountability Act (HIPAA) Privacy Rule (45 CFR Parts 160 and 164), as well as institutional data governance and confidentiality policies.
These restrictions can preclude unrestricted publication or transfer of actual trial data without appropriate authorization, de-identification, or other permitted safeguards. We assess separate confirmatory claims through generalized
pairwise comparisons in an ATTRibute-CM-style hierarchy \citep{Gillmore2024}. We also illustrate how the decision would change if the protocol required a single confirmatory efficacy claim of superiority on both all-cause mortality (ACM) and the full hierarchy.

The synthetic cohort comprises 611 participants (409 active, 202 placebo). The R package \texttt{pnGPC} includes these records as \texttt{synthetic\_attribute}. All observations are simulated. The analysis uses these synthetic records and does not estimate treatment effects in actual trial participants. Among 82,618 active--placebo pairs, we first compare survival. An earlier observed death loses. When both participants remain alive at 30 months, we compare their cardiovascular hospitalization (CVH) counts, favoring fewer episodes. Lower NT-proBNP (NT) and greater six-minute walk distance (WALK) are favorable. We used the recorded values with zero comparison margins. Each lower tier is reached only if the preceding comparisons remain unresolved.

We evaluated four hierarchical endpoint strategies, each treated as a separate multiplicity family (Table~\ref{tab:designs}). A positive pairwise score denotes a win for the active arm, a negative score a loss, and zero a tie or unresolved comparison. The family level is one-sided $\alpha_{\rm fam}=0.025$.

\begin{table}[htbp]
\centering\small
\caption{Hierarchical endpoint strategies and priority hypotheses. A is ACM alone. B adds CVH to A. C adds NT to B and C$^+$ adds WALK to C. D adds WALK directly to B. H1 through H4 index the hypotheses from left to right within a strategy.}\label{tab:designs}
\setlength{\tabcolsep}{5pt}
\begin{tabular}{crll}\toprule
Strategy & $q$ & Ordered hypotheses & Priority \\\midrule
1 & 4 & A,\ B,\ C,\ C$^+$ & H2 (B) \\
2 & 3 & B,\ C,\ C$^+$ & H1 (B) \\
3 & 3 & B,\ D,\ C$^+$ & H2 (D) \\
4 & 2 & B,\ C$^+$ & H1 (B) \\
\bottomrule\end{tabular}
\end{table}

\subsection{Descriptive and Component-Level Findings}\label{sec:application-descriptive}
\begin{figure}[htbp]
\centering
\includegraphics[width=.98\linewidth]{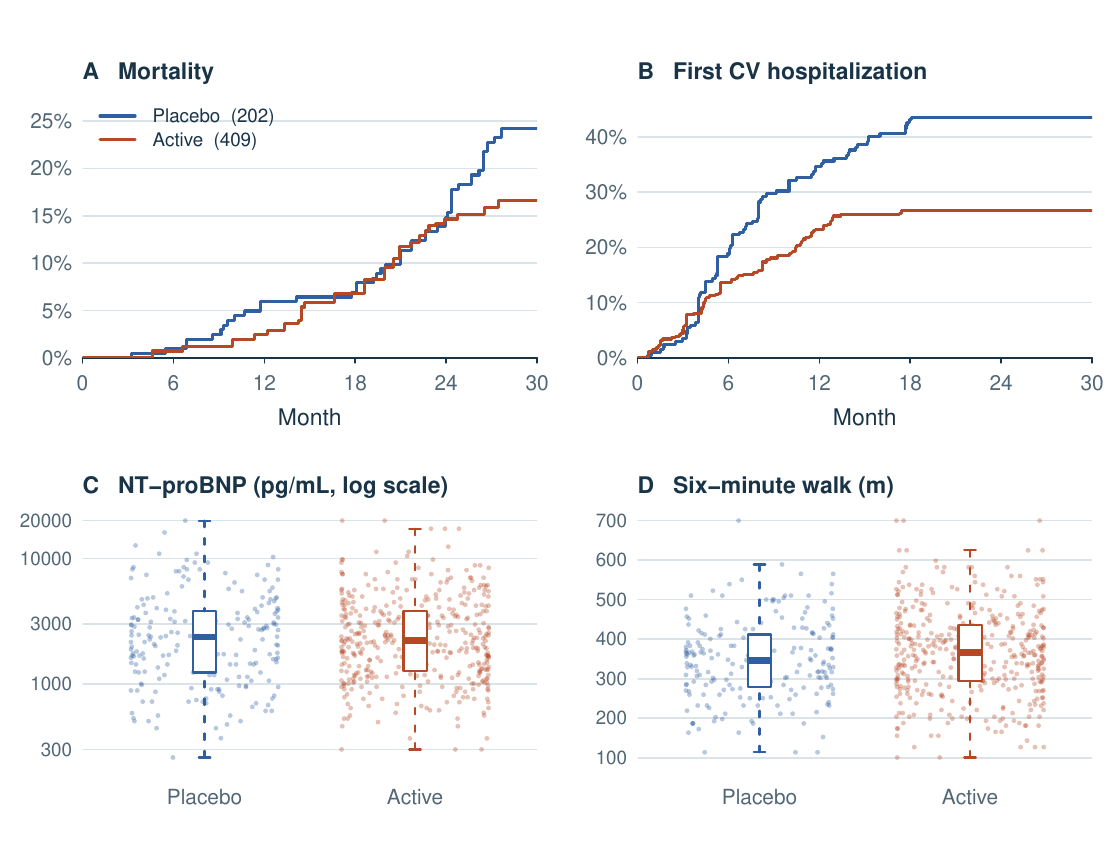}
\caption{Synthetic marginal outcomes by arm. Panels A and B show mortality and the cumulative incidence of first CVH with death as a competing event. Complete follow-up to death or month 30 permits direct empirical incidence estimates. Panels C and D show individual values with medians and interquartile ranges.}\label{fig:marginal}
\end{figure}

There were 68 deaths in the active arm and 49 in the placebo arm ($16.6\%$ and $24.3\%$, two-sided log-rank $p=0.0332$). First hospitalization occurred in 109 and 88 participants ($26.7\%$ and $43.6\%$). The 201 and 193 hospitalizations correspond to 0.21 and 0.42 events per patient-year. Figure~\ref{fig:marginal} shows the time to first hospitalization for description. The hierarchical comparison uses the total count. The mean NT-proBNP was 3053 versus 3135~pg/ ml and the mean walking distance was 366 versus 348~m.

\begin{figure}[htbp]
\centering
\includegraphics[width=.98\linewidth]{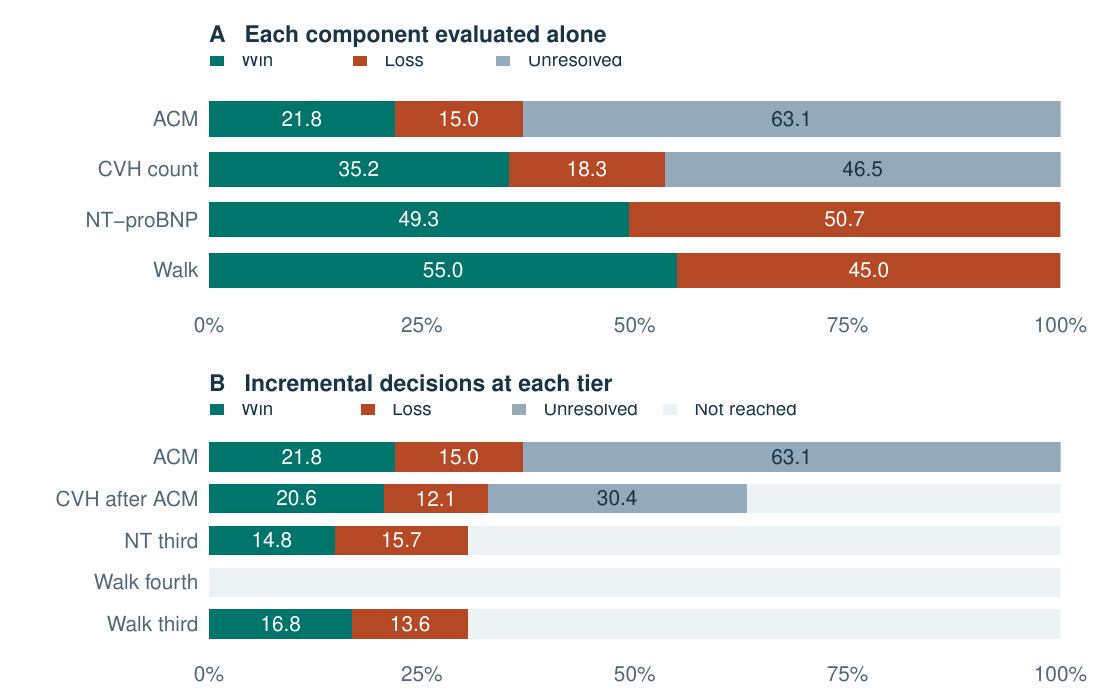}
\caption{Outcomes of individual pairwise comparisons and contributions within the hierarchy, as percentages of all 82,618 pairs. In panel B the last row replaces NT at tier three. Light shading identifies pairs already resolved at a higher tier.}\label{fig:component}
\end{figure}

When we analyzed the components separately, CVH count yielded the largest net benefit ($0.169$), followed by WALK ($0.100$), ACM ($0.068$) and NT ($-0.014$). Their contributions within a hierarchy depend on the pairs that reach them (Figure~\ref{fig:component}).

\paragraph{Estimands and calibration.}
For each active--control pair the hierarchical score was the first nonzero component score in the specified order. The net benefit is estimated by $\widehat{\Delta}=\widehat P(\text{active wins})-\widehat P(\text{active loses})$. We used unit subject weights and the joint first-order covariance from Section~3, calculated once in \texttt{pnGPC} 0.6.17 for all constructions. Each family uses the corresponding submatrix. We independently verified the covariance from the row and column means of the pair scores. The standard errors from the exact empirical within-arm bootstrap covariance differed by less than $0.2\%$ in relative terms (Web Appendix~S3). The same projection standard errors determine the intervals, test statistics and marginal $p$-values displayed.

For a strategy with $q$ hypotheses, the equal allocation solves

\begin{equation*}
\Prob_0\Bigl\{\textstyle\bigcup_{k=1}^{q}\bigl(Z_{k}>\Phi^{-1}(1-a)\bigr)\Bigr\}=0.025
\end{equation*}
under the centered Gaussian reference with the fitted correlation matrix. Unequal allocations follow \eqref{eq:max_power} and \eqref{eq:clinical_priority}. The planning means use the positive parts of the observed standardized effects. We optimized directly over scaled local levels by sequential quadratic programming with analytic gradients and checked the boundary faces. The resulting optimized allocations and power comparisons are exploratory.

\subsection{Treatment Separation Across Hierarchical Constructions}
\label{sec:sep}
\begin{figure}[htbp]
\centering
\includegraphics[width=.98\linewidth]{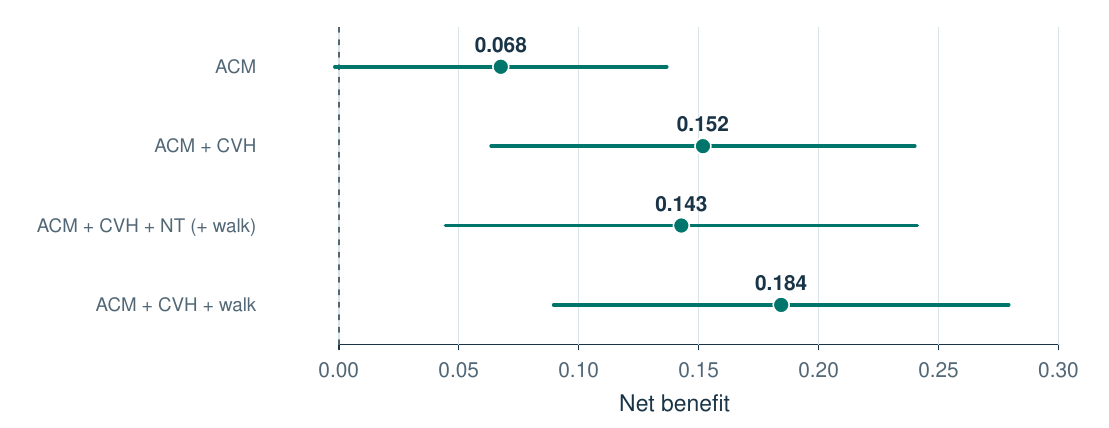}
\caption{Net benefits and pointwise 95\% Wald intervals using the joint first-order covariance. The third row represents both C and C$^+$, whose scores agree for every observed pair.}\label{fig:netbenefit}
\end{figure}

Mortality alone gave a net benefit of $0.06755$ ($Z=1.913$). Adding CVH increased it to $0.15181$ ($Z=3.369$) in every strategy. Adding NT next reduced it to $0.14280$ ($Z=2.846$). The strongest separation arose when WALK followed ACM and CVH directly, giving $0.18442$ ($Z=3.811$). Figure~\ref{fig:netbenefit} displays the four distinct estimates.

\paragraph{Two decisions from the same observations.}
Consider Strategy~1. For a hypothetical sole claim requiring superiority in both ACM (H1) and the entire hierarchy (H4), the one-sided Gaussian $p$-values are $0.02785$ and $0.00221$. The intersection--union test uses the larger value $0.02785$, so the joint claim fails at $0.025$. This calculation uses the pairwise mortality statistic. The log-rank test in the marginal analysis uses a different statistic and is two-sided.

Under the separate-claim rule, the common local level is $0.01215$ (Table~\ref{tab:summary}). The entire hierarchy passes this threshold, and ACM alone does not. A favorable composite result therefore does not establish a mortality benefit. These are alternative prospective protocols. Choosing between them after seeing the data would require a separate error-control argument.

\begin{remark}[Why reach and resolution explain redundancy]
\label{rem:why_resolution_redundancy}
In this sample NT resolved the last $30.4\%$ of the pairs, so WALK did not contribute additional information after NT. Proposition~\ref{prop:exact_redundancy} establishes equality of cumulative net-benefit kernels when the population probability of reaching the next level is zero. The zero observed reach alone does not establish that condition.
\end{remark}

\subsection{Reach and Resolution of Lower-Priority Components}
\label{sec:resolution}
At each tier, we recorded how many pairs entered unresolved and how many that tier resolved (Table~\ref{tab:resolution}). Mortality left $63.1\%$ of all pairs unresolved. Cardiovascular hospitalization resolved a further $32.7\%$ of all pairs. Among the remaining 25,136 pairs, NT produced 744 more losses than wins. WALK in the same position produced 2,694 more wins than losses and left six pairs unresolved. Similar resolution rates can therefore yield quite different net benefits.

\begin{table}[htbp]
\centering\small
\caption{Component reach and resolution. Counts refer to pairs. Wins and losses are incremental. Net benefit is cumulative. The final row gives a separate continuation after CVH.}\label{tab:resolution}
\setlength{\tabcolsep}{5pt}
\begin{tabular}{lrrrrr}\toprule
Tier & Reached & Wins & Losses & Left & Net benefit \\\midrule
ACM & 82,618 & 18,013 & 12,432 & 52,173 & 0.06755 \\
CVH & 52,173 & 16,999 & 10,038 & 25,136 & 0.15181 \\
NT & 25,136 & 12,196 & 12,940 & 0 & 0.14280 \\
WALK after NT & 0 & 0 & 0 & 0 & 0.14280 \\
WALK third & 25,136 & 13,912 & 11,218 & 6 & 0.18442 \\
\bottomrule\end{tabular}
\end{table}

\subsection{Equal and Unequal Local-Alpha Calibration}
\label{sec:app-calibration}
Within each family, we calibrated three allocations. Equal calibration (EC) uses a common level. The maximum-mean-power allocation (MPU) uses the best numerical solution found. Clinically prioritized allocation (CPU) targets the largest designated local level while retaining $99\%$ of the MPU reference mean power. We retained the original $q$ hypotheses in each mean. C and C$^+$ share a common cutoff when both occur. We integrate over their single observed score coordinate without adding numerical noise. We also repeated the optimization counting this coordinate once.

\begin{figure}[htbp]
\centering
\includegraphics[width=.98\linewidth]{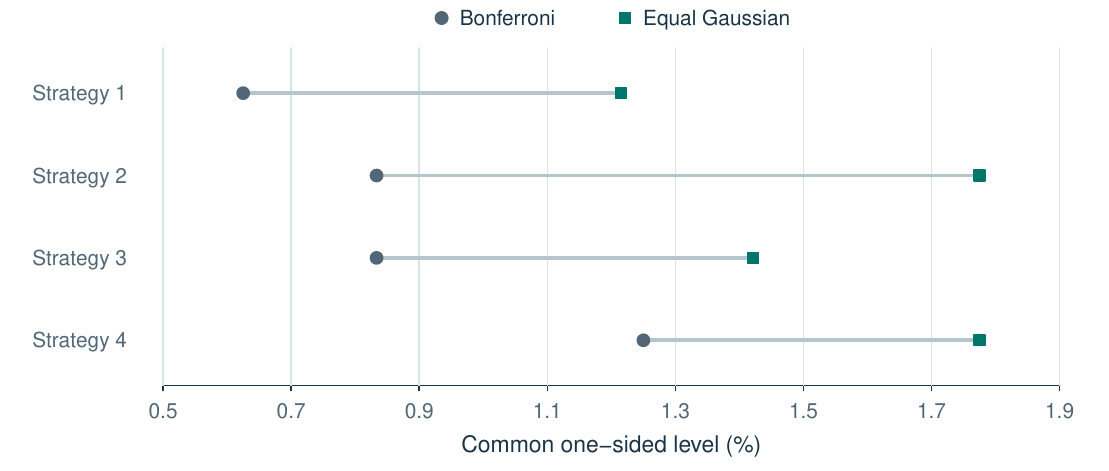}
\caption{Bonferroni and equal Gaussian local levels for the original families. Strategies~2 and 4 share the same distinct scores.}\label{fig:equalalpha}
\end{figure}

\paragraph{Recovery above the Bonferroni floor.}
The common local level was $1.42$ to $2.13$ times the Bonferroni level (Table~\ref{tab:summary}, Figure~\ref{fig:equalalpha}). Strategies~2 and 4 have identical equal cutoffs. Strategy~2 counts an additional hypothesis in its Bonferroni denominator, so its larger recovery factor partially reflects duplication.

\begin{table}[htbp]
\centering\small
\caption{One-sided calibration by family. $d$ counts distinct score vectors. Gain divides the common level by $0.025/q$. Retention divides the CPU mean planning power by its MPU reference before rounding.}\label{tab:summary}
\setlength{\tabcolsep}{5pt}
\begin{tabular}{crrrrrrr}\toprule
Strategy & $q$ & $d$ & Bonferroni & EC & Gain & CPU priority & Retention \\\midrule
1 & 4 & 3 & 0.00625 & 0.01215 & 1.94 & 0.01514 & 0.9900 \\
2 & 3 & 2 & 0.00833 & 0.01775 & 2.13 & 0.01797 & 0.9900 \\
3 & 3 & 3 & 0.00833 & 0.01421 & 1.71 & 0.01650 & 0.9900 \\
4 & 2 & 2 & 0.01250 & 0.01775 & 1.42 & 0.02035 & 0.9900 \\
\bottomrule\end{tabular}
\end{table}

\subsection{Conventional Multiplicity Benchmarks}
\label{sec:application-benchmarks}

Alongside the correlation-calibrated allocations, we applied the Holm, truncated Hochberg, and Dunnett procedures directly to the observed one-sided $p$-values within each of the four strategy-specific multiplicity families. No separate simulation study was used for this comparison. All procedures were evaluated at the one-sided family-wise level $\alpha_{\mathrm{fam}}=0.025$.

For Holm's procedure, let $P_{(1)}\leq\cdots\leq P_{(q)}$ denote the ordered $p$-values. Beginning with $P_{(1)}$, hypothesis $H_{(i)}$ was rejected, while
\begin{equation*}
    P_{(i)} \leq \frac{\alpha_{\mathrm{fam}}}{q-i+1};
\end{equation*}
testing stopped at the first failed inequality.

For the truncated Hochberg benchmark, the ordered $p$-values were compared using the step-up constants
\begin{equation*}
    c_i(\tau)
      =
      \min\left\{
          \frac{\alpha_{\mathrm{fam}}}{q-i+1},
          \tau\alpha_{\mathrm{fam}}
      \right\},
      \qquad i=1,\ldots,q,
\end{equation*} with $\tau=0.50$. We rejected through the highest rank satisfying $P_{(i)}\le c_i(\tau)$ and we rejected none if no rank passed. We use truncated Hochberg as a benchmark without assuming validity under arbitrary dependence.

The Dunnett calculation used the strategy-specific estimated null correlation matrix $\widehat{\mathbf R}_s$ for the vector of standardized GPC statistics. For strategy $s$ with $q_s$ hypotheses, the common one-sided Dunnett critical value $d_s$ was defined by
\begin{equation*}
    \Pr\!\left(
       \max_{1\leq k\leq q_s} Z_{sk} > d_s
       \;\middle|\;
       \mathbf Z_s\sim
       \mathcal N_{q_s}(\mathbf 0,\widehat{\mathbf R}_s)
    \right)
    =\alpha_{\mathrm{fam}}.
\end{equation*}
Hypothesis $H_{sk}$ was rejected when $Z_{sk}>d_s$. Thus, unlike Holm and the truncated Hochberg, the Dunnett benchmark explicitly used the estimated dependence among the partially nested endpoint statistics.

Dunnett and EC solve the same equation for the same family. Their cutoffs and decisions agreed throughout. All six procedures gave identical observed rejection sets (Table~\ref{tab:benchmark-rejections}).

\begin{table}[htbp]
\centering\small
\caption{Observed rejections by procedure. TH denotes truncated Hochberg. In Strategy~1 only H1 failed. All hypotheses passed in each of the other strategies.}\label{tab:benchmark-rejections}
\setlength{\tabcolsep}{5pt}
\begin{tabular}{crrrrrrr}\toprule
Strategy & $q$ & Holm & TH & Dunnett & EC & MPU & CPU \\\midrule
1 & 4 & 3 & 3 & 3 & 3 & 3 & 3 \\
2 & 3 & 3 & 3 & 3 & 3 & 3 & 3 \\
3 & 3 & 3 & 3 & 3 & 3 & 3 & 3 \\
4 & 2 & 2 & 2 & 2 & 2 & 2 & 2 \\
\bottomrule\end{tabular}
\end{table}

\paragraph{Power comparison of the benchmark procedures.}
Because procedures can yield the same observed rejection count while imposing different rejection boundaries, we additionally compare their planning power under a common multivariate-normal alternative. Consistent with the exploratory power calculations above, the alternative mean vector for strategy $s$ is
\[
    \boldsymbol{\delta}_s
      = \bigl(\max\{Z_{s1},0\},\ldots,
               \max\{Z_{sq_s},0\}\bigr)^\top,
\]
and
\[
    \mathbf Z_s^{\mathrm{alt}}
      \sim
      \mathcal N_{q_s}(\boldsymbol{\delta}_s,
                       \widehat{\mathbf R}_s).
\]

For each procedure we integrated the relevant Gaussian rejection regions. For fixed cutoffs, marginal power follows from \eqref{eq:planning_power}. For Holm and truncated Hochberg we partitioned the marginal $p$-value axes at their critical levels (Web Appendix~S3). As an independent check on these integrals, we applied the complete decision rules to $M=500{,}000$ common Gaussian draws, with the marginal estimates

\begin{equation*}
    \widehat\pi_{sk}^{(m)}
      = \frac{1}{M}\sum_{b=1}^{M}
          I\!\left\{H_{sk}\text{ is rejected by procedure }m
          \text{ in draw }b\right\}.
\end{equation*}

Mean marginal power averages over the listed hypotheses. Disjunctive and conjunctive power are the probabilities of rejecting at least one and all members, respectively. The latter differs from power for the hypothetical two-endpoint intersection--union test. The largest absolute difference between simulated and integrated mean, priority, disjunctive or conjunctive power was below $0.0015$.

\begin{table}[htbp]
\centering\footnotesize
\caption{Exploratory Gaussian planning power. Mean, priority and minimum summarize marginal power. Any and all refer to the complete family. The same unrounded estimates and correlation matrix were used for every procedure.}\label{tab:benchmark-power}
\setlength{\tabcolsep}{5pt}
\begin{tabular}{clrrrrr}\toprule
Strategy & Method & Mean & Priority & Minimum & Any & All \\\midrule
1 & Holm & 0.6539 & 0.8149 & 0.4469 & 0.8180 & 0.4333 \\
 & TH & 0.6591 & 0.8239 & 0.3642 & 0.8283 & 0.3504 \\
 & Dunnett & 0.6707 & 0.8680 & 0.3673 & 0.8762 & 0.3462 \\
 & EC & 0.6707 & 0.8680 & 0.3673 & 0.8762 & 0.3462 \\
 & MPU & 0.6773 & 0.8528 & 0.3320 & 0.8687 & 0.3197 \\
 & CPU & 0.6705 & 0.8855 & 0.2984 & 0.8918 & 0.2879 \\
\midrule
2 & Holm & 0.7613 & 0.8419 & 0.7211 & 0.8424 & 0.7206 \\
 & TH & 0.7657 & 0.8424 & 0.7273 & 0.8486 & 0.7211 \\
 & Dunnett & 0.8134 & 0.8973 & 0.7714 & 0.9028 & 0.7659 \\
 & EC & 0.8134 & 0.8973 & 0.7714 & 0.9028 & 0.7659 \\
 & MPU & 0.8208 & 0.8713 & 0.7956 & 0.8859 & 0.7810 \\
 & CPU & 0.8126 & 0.8982 & 0.7698 & 0.9034 & 0.7646 \\
\midrule
3 & Holm & 0.8648 & 0.9265 & 0.7974 & 0.9287 & 0.7961 \\
 & TH & 0.8410 & 0.9279 & 0.7268 & 0.9312 & 0.7199 \\
 & Dunnett & 0.8572 & 0.9473 & 0.7437 & 0.9526 & 0.7366 \\
 & EC & 0.8572 & 0.9473 & 0.7437 & 0.9526 & 0.7366 \\
 & MPU & 0.8607 & 0.9325 & 0.7670 & 0.9431 & 0.7564 \\
 & CPU & 0.8521 & 0.9534 & 0.7336 & 0.9566 & 0.7261 \\
\midrule
4 & Holm & 0.8378 & 0.8754 & 0.8002 & 0.8766 & 0.7990 \\
 & TH & 0.7988 & 0.8703 & 0.7273 & 0.8766 & 0.7211 \\
 & Dunnett & 0.8344 & 0.8973 & 0.7714 & 0.9028 & 0.7659 \\
 & EC & 0.8344 & 0.8973 & 0.7714 & 0.9028 & 0.7659 \\
 & MPU & 0.8358 & 0.8877 & 0.7840 & 0.8962 & 0.7754 \\
 & CPU & 0.8275 & 0.9070 & 0.7479 & 0.9098 & 0.7451 \\
\bottomrule\end{tabular}
\end{table}

\paragraph{The clinically prioritized allocation.}
Table~\ref{tab:benchmark-power} shows why equal rejection counts can conceal differences in planning power. In Strategy~1, priority power was $0.8680$ for EC, $0.8528$ for MPU and $0.8855$ for CPU. Moving from MPU to CPU raised priority power by 3.27 percentage points while reducing mean power by 0.68 points. The corresponding probability of rejecting all four hypotheses decreased from $0.3197$ to $0.2879$.

\begin{figure}[htbp]
\centering
\includegraphics[width=.98\linewidth]{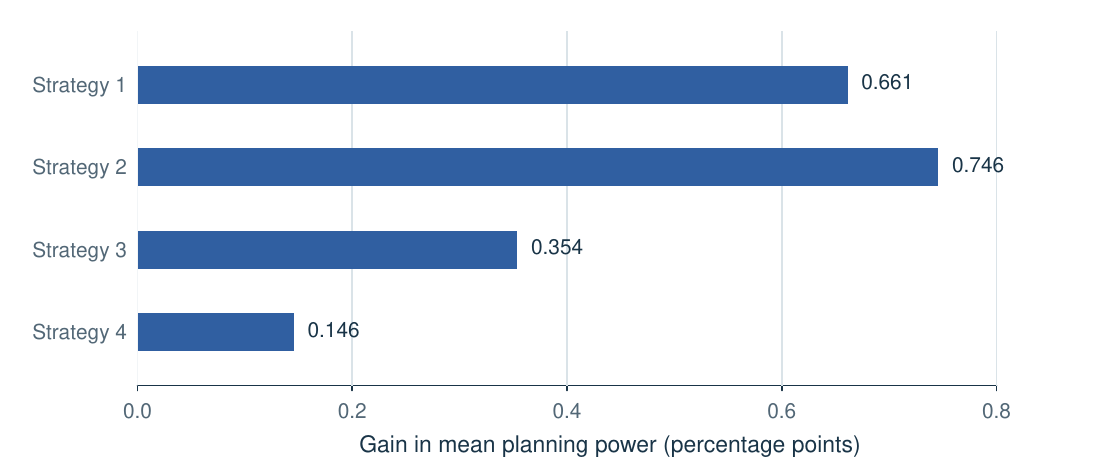}
\caption{Increase in mean marginal planning power from EC to MPU. The objective counts every hypothesis listed in Table~\ref{tab:designs}.}\label{fig:powergain}
\end{figure}

\begin{figure}[htbp]
\centering
\includegraphics[width=.98\linewidth]{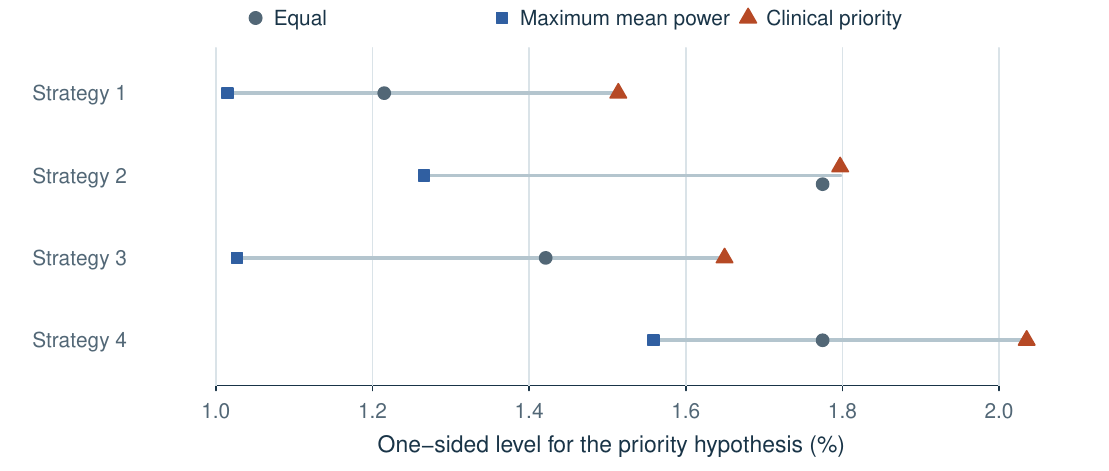}
\caption{Local levels for the designated hypothesis under EC, MPU and CPU. The nearly coincident Strategy~2 symbols are offset vertically for readability.}\label{fig:clinical}
\end{figure}

MPU gained 0.15 to 0.75 percentage points of mean planning power over EC (Figure~\ref{fig:powergain}). CPU increased the priority level by $1.3\%$ to $24.6\%$ relative to EC and $30.6\%$ to $60.6\%$ relative to MPU (Table~\ref{tab:priority}, Figure~\ref{fig:clinical}). Counting each distinct score once made the optimized priority levels identical for Strategies~2 and 4.

\begin{table}[htbp]
\centering\small
\caption{Local levels for the priority hypothesis. The two percentage changes compare CPU with EC and MPU, respectively. The final column repeats CPU with each distinct score counted once in the mean.}\label{tab:priority}
\setlength{\tabcolsep}{5pt}
\begin{tabular}{clrrrrrr}\toprule
Strategy & Priority & EC & MPU & CPU & vs.\ EC & vs.\ MPU & Once \\\midrule
1 & B & 0.01215 & 0.01015 & 0.01514 & 24.6\% & 49.2\% & 0.01565 \\
2 & B & 0.01775 & 0.01266 & 0.01797 & 1.3\% & 42.0\% & 0.02035 \\
3 & D & 0.01421 & 0.01027 & 0.01650 & 16.1\% & 60.6\% & 0.01650 \\
4 & B & 0.01775 & 0.01559 & 0.02035 & 14.7\% & 30.6\% & 0.02035 \\
\bottomrule\end{tabular}
\end{table}

\paragraph{Correlation sensitivity and the Bonferroni comparison.}
Let $q$ count the hypothesis labels and $d$ count the distinct score vectors. Strategies~1--4 have $(q,d)=(4,3),(3,2),(3,3),(2,2)$, respectively. We used $(1-\lambda)\widehat{\mathbf R}_d+\lambda\mathbf I_d$ for $\lambda=0,0.01,\ldots,1$, holding the relative CPU levels fixed and recalibrating their common scale. Labels with identical scores share a cutoff throughout. At $\lambda=1$ the $d$ distinct scores are independent under the Gaussian reference. The separate Bonferroni comparison uses $0.025/q$ for the original family.

For example, Strategies~2 and~4 both have two distinct scores. An equal allocation under independence would give $1-0.975^{1/2}=0.01258$ in both. Table~\ref{tab:sensitivity} gives priority levels of $0.01274$ and $0.01461$ instead because CPU retains the relative levels optimized for each original family. Strategy~2 counts the repeated score twice in the mean planning power. The designated hypothesis passed at all 101 grid points in every strategy.

\begin{table}[htbp]
\centering\small
\caption{Priority decisions along the fixed-weight shrinkage path. Minimum refers to the smallest local level on the grid. The Bonferroni comparison is independent of the path.}\label{tab:sensitivity}
\setlength{\tabcolsep}{5pt}
\begin{tabular}{crrrrr}\toprule
Strategy & One-sided $p$ & $\lambda=0$ & $\lambda=1$ & Minimum & Bonferroni \\\midrule
1 & 0.0003769 & 0.01514 & 0.01024 & 0.01024 & 0.00625 \\
2 & 0.0003769 & 0.01797 & 0.01274 & 0.01274 & 0.00833 \\
3 & 0.0000693 & 0.01650 & 0.00991 & 0.00991 & 0.00833 \\
4 & 0.0003769 & 0.02035 & 0.01461 & 0.01461 & 0.01250 \\
\bottomrule\end{tabular}
\end{table}

\subsection{Redundant Hierarchies and Numerical Validation}
\label{sec:redundancy}
The twelve labels yielded four distinct score vectors. The two-component ACM$\succ$CVH comparison was identical wherever it appeared. Six labels included NT after CVH and had identical scores with or without WALK. We retained the separate labels C and C$^+$ when making reporting decisions and used their common score once in Gaussian integration. Only ACM alone and ACM$\succ$CVH$\succ$WALK occurred once. The original Strategy~1 and 2 correlation matrices were singular. The smallest eigenvalue of the joint matrix of four distinct scores was $0.0602$, and no eigenvalue repair was needed.

For every allocation, direct Gaussian integration and independent conditioning on one coordinate gave a fixed-cutoff global-null rejection probability within $10^{-8}$ of $0.025$. The corresponding Monte Carlo estimates ranged from $0.02448$ to $0.02479$. These checks validate calibration at the selected cutoffs. They do not establish FWER control for weights selected using the same observed treatment effects.

\subsection{Summary of the Application}
\label{sec:results-summary}
In this synthetic example, Strategy~1 supported a separate claim for the full hierarchy under equal calibration. ACM alone did not meet the common local level of $0.01215$ or the one-sided level of $0.025$ required for the joint claim. The evidence for the hierarchy therefore did not establish a mortality benefit.

The endpoint ordering determined whether WALK contributed at all. NT resolved all 25,136 pairs still tied after ACM and CVH, so C and C$^+$ yielded identical scores. When WALK followed CVH directly, it resolved all but six of those pairs and produced 2,694 more wins than losses for the active arm. Thus, the choice of the third component affected the estimated net benefit, although either component resolved nearly every remaining pair.

The calibration results illustrate a planning trade-off. MPU offered small gains in mean power over EC. CPU increased the local level for the priority hypothesis while retaining $99\%$ of the MPU reference mean power. Counting both C and C$^+$ in the mean gave their shared score twice the weight of a single entry. Counting each distinct score once gave Strategies~2 and~4 the same optimized priority level.

A confirmation protocol should specify the hierarchy, treatment of redundant hypotheses, planning alternatives, and decision rules prospectively. Each strategy was evaluated as a separate family. Selecting a strategy after inspecting all four would require an additional error-control argument.

\section{Discussion}
\label{sec:discussion}

We have presented a unified semiparametric framework for weighted $U$-statistics on correlated pairwise-comparison endpoints, addressing the joint inferential and multiplicity challenges that arise when clinical hierarchies test overlapping patient pairs in two treatment arms with common, possibly estimated subject weights. A priority rule specifies how the outcomes of two patients contribute to an estimand. A trial success rule specifies what evidence is required for a treatment claim.

\subsection{A Unifying Framework Bridging Clinical Priority and Statistical Optimality}
\label{sec:disc-framework}

We use a common weighted $U$-statistic representation to determine how shared comparisons affect inference across partially nested hierarchies. Elementary kernels yield win and loss probabilities and net benefits. Smooth transformations of these probabilities yield measures such as the win ratio when the loss probability is positive. The multivariate H\'{a}jek projection of Section~\ref{subsec:projection-representation} accounts for estimated weights through nuisance influence contributions. Once the joint covariance matrix is estimated, multiplicity adjustment for separate claims becomes a correlated max-test problem. For a sole joint claim, the same covariance enters the calculation of conjunctive planning power.

For separate claims, the practical consequence of this unification is a principled bridge between two objectives usually treated as competing. One is the \emph{clinical} preference for testing a particular, interpretable comparison at the highest defensible level. The other is the \emph{statistical} objective of maximizing the power under error control. The Gaussian or working Student-$t$ integral gives the reference rejection probability as a function of the local levels. This turns alpha allocation into an explicit constrained optimization. One can maximize the mean planning power \eqref{eq:max_power}, maximize the level assigned to a designated hypothesis, or do the latter subject to retaining a prespecified fraction of the former \eqref{eq:clinical_priority}. In our exploratory application (Section~\ref{sec:app-calibration}), the clinically prioritized allocation assigned $1.3\%$ to $24.6\%$ more local level to the designated hypothesis than equal weighting and $30.6\%$ to $60.6\%$ more than the maximum-mean-power allocation. The S3 and S4 simulations illustrate why a constraint imposed on one planning alternative must also be examined under other effect patterns.

We developed the R package \texttt{pnGPC} to implement the methods described in this article. Given a set of endpoint hierarchies or user-supplied pairwise scores, the package estimates net benefits, win ratios, and win odds together with their joint covariance. It accounts for uncertainty in estimated inverse probability weights and provides first-order covariance estimators, pairwise variance augmentation, and an unconditional bias correction for random treatment counts. For three endpoints, the package calibrates single-step and closed tests and selects local significance levels to favor a prespecified priority endpoint while targeting a specified fraction of the best mean marginal planning power found numerically. Version 0.6.17 of \texttt{pnGPC} uses a C++ engine by default for computationally intensive operations and retains an R reference engine. The package reproduces Tables~7--13 and Figures~3--8 directly from synthetic records (Web Appendix~S3.4). The companion Shiny application calls the same functions for this example and lets users analyze their own data with user-defined endpoint hierarchies and multiplicity procedures. We used this version for the primary and supplementary simulations and the synthetic application.

\subsection{Why Construct a Prioritized Composite Rather Than Test the Components Separately?}
\label{sec:disc-hierarchy-vs-components}

The role of a prioritized composite is fundamentally different from the role of a multiplicity procedure applied to its components. A multiplicity procedure such as Holm, truncated Hochberg, Dunnett, or the correlation-calibrated method answers the question, \emph{which component hypotheses can be declared positive while controlling the family-wise type I error?} A prioritized composite instead defines a different clinical estimand: for each patient pair, the hierarchy asks first about the outcome of greatest clinical importance and allows a lower-ranked outcome to determine the comparison only when the higher-ranked outcome is unresolved. Thus, multiplicity adjustment governs the error rate across several claims, whereas the hierarchy governs how multiple outcomes are integrated into one clinically ordered claim. Neither is a statistical substitute for the other.

This distinction has direct implications for the success of the trial. If a program tests the components separately, a successful trial must satisfy the prespecified decision rule for these individual hypotheses. Requiring several components to be individually significant can reduce the probability of success when clinically important effects are distributed across outcomes, particularly when the higher-priority component is uncommon or leaves many comparisons unresolved. Conversely, defining success as the significance of any component can produce a positive study driven by a lower-priority outcome without demonstrating the benefit on the outcome that motivated the program. When the only claim requires benefit on every designated component, the intersection--union test uses the full nominal level for each. Allowing separate claims requires control of the probability of any false claim in the family.

A well-specified hierarchy can address that problem by prospectively encoding the desired clinical ordering. In the synthetic ATTR-CM application, the observed $Z$ statistic was $1.913$ for ACM alone and $3.369$ for ACM$\succ$CVH. Among the constructions examined, ACM$\succ$CVH$\succ$WALK had the largest observed $Z$ statistic ($3.811$). Adding a component changes the estimand and can change both the estimated net benefit and its standard error. A larger observed $Z$ in one sample does not establish higher power in future trials. If a lower-priority component is allowed to resolve most comparisons, the positive composite conclusion may be driven primarily by that component. Reach, resolution, and component-contribution summaries are therefore essential to show what generated the treatment effect.

For regulatory interpretation, a statistically significant prioritized composite supports the claim represented by the \emph{prespecified composite estimand}. It does not automatically establish a statistically significant benefit on every component. If a particular component is independently important for the intended efficacy claim, product labeling, benefit--risk assessment, or a program-level success criterion, it should remain a prospectively specified hypothesis. Whether it can support a separate claim determines the testing rule. In the synthetic example, the full hierarchy cleared its adjusted threshold, whereas mortality narrowly missed even the unadjusted threshold. The joint test failed, leaving open whether mortality improves.

Accordingly, the probability of trial success should be defined in relation to the intended clinical decision. At least three success rules are possible. (i) Composite success alone uses the marginal power of its prespecified test. (ii) A single claim requiring success on both the composite and a designated key component uses the conjunctive power of the intersection--union test. (iii) Success on either member of a multiplicity-controlled family permits separate claims. In this case, report each endpoint's adjusted power and the probability of detecting at least one true benefit. When some nulls are true, the probability of any rejection can exceed the probability of a true discovery. These rules can have materially different operating characteristics even when they use the same data.

The practical design implication is that hierarchy construction should precede alpha optimization. The endpoint hierarchy should first be justified by the biology of the disease, the clinical importance, and the intended treatment claim. Component analyses should then verify that lower rungs contribute coherent rather than contradictory evidence. If separate claims remain possible after the joint test fails, the protocol must take into account these opportunities. Only after those estimands and success criteria are fixed should multiplicity methods be used to allocate alpha across the composite and any separately confirmatory components. This ordering prevents the hierarchy from being chosen merely because it maximizes statistical significance and makes explicit the distinction between \emph{defining a composite estimand} and \emph{reallocating type I error across estimands}. For confirmatory development, both the hierarchy and the multiplicity strategy, therefore, belong in the prospective statistical analysis plan, with the component-specific results retained to support interpretation of the overall benefit--risk profile.

\subsection{Learnings from the Application}
\label{sec:disc-application}

Three lessons emerged from the four multiplicity strategies in Table~\ref{tab:designs}. The five endpoint hierarchies yielded four distinct scores in this sample because C and C$^+$ gave identical pairwise scores.

First, \emph{correlation calibration increased the common local level in this application} for separate claims. The equal Gaussian local level was $1.42$ to $2.13$ times the Bonferroni level for the original labels. These ratios reflect both the dependence among distinct scores and, in Strategies~1 and~2, the inclusion of repeated scores in the Bonferroni denominator. This comparison does not apply to a sole joint claim, for which no alpha split is required.

Second, \emph{the contribution of a component depends on which pairs reach it}. In this sample, $25{,}136$ pairs remained unresolved after ACM and CVH (Table~\ref{tab:resolution}). As the third component, NT resolved all of them, with $12{,}196$ wins and $12{,}940$ losses for active treatment. The net benefit fell from $0.152$ to $0.143$, and no pair reached WALK. When WALK was third, it yielded $13{,}912$ wins and $11{,}218$ losses, increasing the net benefit to $0.184$. These comparisons illustrate how the balance of wins and losses matters even at the same depth. They do not establish a general ranking of endpoint orderings or separate the effect of ordering from the choice of components.

Third, \emph{redundancy is both a design and a numerical concern}. In the synthetic sample, ten of the twelve entries fell into two groups of repeated scores, leaving four distinct score patterns (Section~\ref{sec:redundancy}). This duplication rendered two of the four strategy correlation matrices singular before reduction to distinct scores. The Proposition~\ref{prop:exact_redundancy} gives a population condition to prospectively remove exact duplicates. When duplicate scores occur only in the sample, investigators should examine the reach of the lower tiers before interpreting an ill-conditioned covariance matrix.

\subsection{Methodological Robustness and Regulatory Defensibility}
\label{sec:disc-regulatory-robustness}

The comparisons in Web Appendix~S5 vary calibration at a given covariance estimate and compare covariance methods at a given calibration. The contrast between arm-centered first order and UBC combines a change of centering with a second-order correction. The supplementary comparison with pooled first order isolates the correction and supports its use for random treatment counts in the designs studied. Regularization of the correlation cannot restore a missing component of marginal variance. Neither correlation regularization nor the choice of reference distribution corrects the systematic bias of a misspecified treatment or censoring model.

Web Appendix Table~S2 illustrates the trade-off. In the smallest trials with UBC, equal allocation, and the same working Student-$t$ reference, correlation regularization reduced the observed global-null FWER but also reduced the probability of detecting at least one active hierarchy under concordant benefit. The global-null error rate remained above the nominal level. The direction and magnitude of these changes may differ under other dependence structures.

In small cohorts ($N<100$), the parametric quantile approximation may be inaccurate. An exact randomization test requires a null hypothesis and assignment mechanism that justify the proposed relabeling. The equality of a pairwise effect to its null value alone does not provide that justification. A bootstrap calibration would also need separate validation. Correlation sensitivity analyses can help assess how the selected cutoffs depend on the estimated correlation.

\subsection{Theoretically Guaranteed Core Procedure vs.\ Blinded Operational Approximation}
\label{sec:disc-framework_vs_blinded}
\label{sec:disc-blinded}
\label{sec:blinded-correlation}

\noindent\textbf{Procedure A (Unblinded Empirical Covariance).} Match the covariance to the sampling design and include the influence of estimated weights. For independent arms of fixed sizes, use the arm-specific estimator under Theorem~\ref{thm:covariance_consistency}, with optional residual-pair augmentation. For independent labeled records with random counts, use pooled first order or UBC under Theorem~3U for the marginal target. Arm centering requires separate justification in this setting. For either design, require positive limiting marginal variances and convergence in probability of each critical vector to a finite deterministic limit, as specified in Theorem~\ref{thm:strong_fwer_control}. With the delta method for the tested estimands, $\widehat{\mathbf R}\Xto{p}\mathbf R(P)$ under the actual law $P$ satisfying the regularity conditions. Theorem~\ref{thm:strong_fwer_control} establishes an asymptotic strong FWER control for single-step calibration using the full matrix or closed testing using its submatrices, without subset pivotality.

\noindent \textbf{Procedure B (Blinded Relabeling Permutation Covariance $\widehat{\mathbf R}_{\mathrm{relab}}$).} Draw independent pseudo-assignments from the trial randomization design using the pooled records with treatment labels removed. For each draw, refit the weights and recompute the standardized test statistics. Estimate their correlation across draws and freeze the calibration matrix before unblinding. With fixed arm counts, participants’ labels are dependent within each draw. The resulting covariance need not be equal to that of two independent samples from the pooled mixture. Under a sharp null with assignment-invariant records, relabeling reproduces the conditional distribution of the labels. Under partial nulls, it may fail to recover the correlation among true-null statistics. We therefore treat Procedure B as exploratory. Neither freezing nor shrinkage alone establishes strong FWER control. The Web Appendix~S4.1 gives the seven-step algorithm and the fallback rule. The Web Appendix~S4.3 describes an optional blinded mixture sensitivity analysis using EM.

\subsection{Operationalization: Sensitivity and Tipping-Point Analysis}
\label{sec:disc-sensitivity}

Practical caveats remain: the efficiency gains depend on accurate estimation of $\rho$, which may be imprecise in small samples or under heavy censoring, and a directionally discordant lower-priority component can reduce rather than increase power. Sensitivity analyses over a range of plausible $\rho$ values, together with component-level win/loss reporting, are therefore recommended companions to the calibrated procedure. In this application, every clinically prioritized hypothesis passed the separate Bonferroni check (Table~\ref{tab:sensitivity}). The same decisions held at all 101 examined grid points when we froze relative levels and recalibrated the common scale on the distinct score coordinates.

We recommend two complementary analyses. The first is a \emph{correlation-sensitivity} analysis that recomputes calibrated local levels and rejection decisions across a prespecified grid on $\mathbf R(\lambda)=(1-\lambda)\widehat{\mathbf R}+\lambda\mathbf I$. For this diagnostic, hold the allocation weights fixed and recalibrate the common scale at each grid point. If reoptimization is of interest, report it separately. The second is a \emph{tipping-point} analysis. Starting from rejection at $\lambda=0$, record the first grid interval in which the designated hypothesis loses significance and any subsequent reversals. Refine the grid near each change. If the decision remains unchanged, report the range and resolution examined. The two-endpoint frontier of Theorem~\ref{thm:monotonicity_frontier} holds one local level fixed and gives no general monotonicity guarantee for reoptimized allocations. At $\lambda=1$ the Gaussian reference represents the independence among the coordinates used for calibration. In Section~7 these are the distinct scores, with repeated labels sharing a cutoff. A Bonferroni comparison separately assesses whether a rejection can be supported under arbitrary dependence.

Report the number of pairs reaching each component and the wins, losses, and ties among those pairs. These counts explain the change in net benefit. Assess precision separately through the joint covariance, since pairs sharing a participant can be dependent. Exact duplication implies singularity, whereas an opposing component effect alone need not imply poor conditioning.

\subsection{Limitations and Outlook}
\label{sec:disc-limitations}

Several limitations frame the interpretation. In the synthetic application, we used the positive parts of the observed standardized effects to plan the power-optimal and clinically prioritized allocations. These allocations are exploratory. For confirmatory use, $\delta_k$ must be prospectively specified from design alternatives or pilot data before unblinding. The multivariate Student-$t$ reference is a working approximation. Its finite-sample accuracy can depend on sample size and censoring. The numerical regularization in \eqref{eq:boundary_shrinkage} projects the estimated correlation onto the set of correlation matrices and shrinks it toward the identity by $\delta_N=\min\{q/N,0.15\}$. This ensures a minimum eigenvalue of at least $\delta_N$. For fixed $q$, the shrinkage vanishes as $N$ grows and preserves consistency when the initial estimate is consistent. It cannot guarantee conservative critical values or finite-sample FWER control. The sensitivity grid in Section~7 examines separately how decisions change across assumed correlations. Extending the kernel representation to time-varying weights, recurrent-event kernels, and covariate-adjusted projections via semiparametric efficiency theory, and pairing the calibration with graphical or e-value multiplicity procedures for dependence-free fallback, are natural directions that the common $U$-statistic framework makes readily accessible.

A further limitation is that the present framework focuses on weighted GPC estimators and does not develop doubly robust estimators. For causal comparisons based on inverse-probability-of-treatment weighting, consistency generally requires a correctly specified propensity-score model under the relevant identification assumptions. Neither the choice of testing rule nor a covariance correction can remove bias in the target estimate caused by residual confounding. In the supplementary global-null experiments, a change in the direction of the association between an omitted predictor and mortality reversed the direction of the error distortion. As sampling variability decreases, a persistent shift can become more consequential. We recommend prespecifying clinically plausible nonlinear terms and interactions, examining overlap and weighted balance on these features, and comparing conclusions across plausible propensity models. A low one-sided error rate alone can conceal poor coverage (Web Appendix, Table~S12).

\section*{Disclosure of Generative AI Assistance}
The authors used Google Gemini 4.0 to assist in drafting the manuscript and Web Appendix and developing the simulation code. They used Anthropic Claude Opus 5.5 primarily to help create the original R scripts. The authors used OpenAI GPT-6.3 Astra through the Codex desktop application primarily to critically review and revise the manuscript and the Web Appendix, including the mathematical arguments, and to develop and test the \texttt{pnGPC} R package and its accompanying Shiny application. This work included adapting existing R scripts for use in the package. GPT-6.3 Astra also assisted in the running of simulations and in confirming the reproducibility of the numerical results. The authors conceived the methodological framework, specified the scientific and statistical requirements, selected the analyses, and reviewed, edited, tested, and verified the resulting text, code, simulations, and numerical outputs. The authors take responsibility for the methods, code, results, and interpretations presented here.

\section*{Data and Code Availability Statement}
The open-source R package \texttt{pnGPC} is publicly available at \url{https://github.com/diaogq/pnGPC}. Its companion Shiny application is publicly available at \url{https://01a2baa1-eea7-dc00-300c-78f9e0e87b93.share.connect.posit.cloud/}. The Supplementary Reproducibility Materials (\texttt{Reproducibility.zip}) include the source code for \texttt{pnGPC} version 0.6.17, used throughout this study. The package reproduces Tables~7--13 and Figures~3--8 directly from the bundled synthetic records. The archive includes the separate Monte Carlo validation reported in Section~7.6. The archive contains the R programs and supporting scripts for the primary simulations, supplementary sensitivity analyses, software validation, and synthetic application. It also includes the synthetic subject-level data used in Section~7, compact input and summary files, random-number seeds and stream assignments, software versions, and instructions for reproducing the tables and figures. The supplied programs can regenerate the large intermediate simulation files omitted from the archive.

\section*{Supplementary Materials}

\begin{description}
\item[Web Appendix:] The standalone Web Appendix (Sections~S1--S5) contains the proofs of Lemma~\ref{lem:hajek_projection}, Theorems~\ref{thm:asymptotic_normality}--\ref{thm:strong_fwer_control} (including Theorem~3U), and Propositions~\ref{prop:exact_redundancy}--\ref{prop:near_redundancy} (Sections~S1 and S5), explicit delta-method derivations for win-ratio, log win-ratio, and win-odds estimands accounting for uninformative pairs and null vanishing of uninformative sensitivity (Proposition~\ref{prop:null_vanishing}) (Section~S2), numerical optimization details for unequal alpha allocations (Section~S3), the blinded mixture/EM sensitivity analysis (Section~S4), and simulation methods, primary and supplementary results and the bivariate frontier listing (Section~S5).
\end{description}

\bibliographystyle{apalike}

\clearpage
\setcounter{page}{1}
\setcounter{section}{0}
\setcounter{equation}{0}
\setcounter{table}{0}
\setcounter{figure}{0}
\setcounter{footnote}{0}
\setlength{\emergencystretch}{0pt}
\renewcommand{\thesection}{S\arabic{section}}
\renewcommand{\thesubsection}{S\arabic{section}.\arabic{subsection}}
\renewcommand{\theequation}{S.\arabic{equation}}
\renewcommand{\thetable}{S\arabic{table}}
\renewcommand{\thefigure}{S\arabic{figure}}

\counterwithin{proposition}{section}
\pdfbookmark[0]{Web Appendix}{web-appendix}
\makeatletter
\let\@afterindentfalse\originalAfterIndentFalse
\@afterindentfalse
\begingroup
\let\@author\appendixAuthors
\def\@date{}
\def\@title{\textbf{Web-Based Supplementary Material for\\ ``Weighted $U$-Statistics for Correlated Pairwise-Comparison Endpoints: Joint Covariance, Multiplicity Calibration, and Clinically Prioritized Testing''}}
\appendixTitleLayout
\thispagestyle{plain}
\endgroup
\makeatother

\section{Proofs of Lemma 1 and Theorems 1--6 under Estimated Nuisance Weights}
\label{app:proofs}

{
Throughout the proofs, let $O_{Xi}=(\mathbf X_i,Z_{Xi})\sim P_X$,
$i=1,\ldots,m$, and $O_{Yj}=(\mathbf Y_j,Z_{Yj})\sim P_Y$,
$j=1,\ldots,n$, be independent samples of iid full subject records. Write $P=(P_X,P_Y)$,
$N=m+n$, and $\lambda_N=m/N\to\lambda\in(0,1)$. The outcome marginals of $P_X,P_Y$
are $F,G$. All unmarked expectations are under the original arm laws (or their
independent product), not under the weighted laws. We use the same weight rule in each arm
for all $K$ elementary kernel components; $J$ is the number of transformed estimands and
$q$ the number of selected hypotheses.

For $a=X,Y$, write $W_a=w_a(O_a;\bs\eta_0)$, $\mu_a=\E[W_a]$,
and $\hat w_{a_i}=w_a(O_{a_i};\hat{\bs\eta})$. The population weighted
full-record law is $P_{a,w}(do)=w_a(o;\bs\eta_0)P_a(do)/\mu_a$, with weighted outcome
marginals $F_w,G_w$. Thus
\[
\bs\theta=\E\left[\frac{W_XW_Y}{\mu_X\mu_Y}\mathbf h(\mathbf X,\mathbf Y)\right]
=\iint\mathbf h(\mathbf x,\mathbf y)\,dF_w(\mathbf x)\,dG_w(\mathbf y).
\]
We impose the conditions of Lemma~1 in the main manuscript: fixed $K,d_\eta$,
$\E\|\mathbf h(\mathbf X,\mathbf Y)\|^2<\infty$, and the stated uniformly positive
and bounded weight functions. In the estimated-weight case,
$\bs\eta_0\in\R^{d_\eta}$, the weight derivatives are uniformly bounded in the
consistency neighborhood, the sample Jacobian has the stated uniform probability
limit, and the nuisance estimator admits the pooled-normalization expansion
\begin{equation}
\label{eq:S_nuisance_expansion}
\begin{aligned}
\sqrt N(\hat{\bs\eta}-\bs\eta_0)
={}&\frac1{\sqrt N}\sum_{i=1}^m\bs\psi_{\eta,X}(O_{Xi})
+\frac1{\sqrt N}\sum_{j=1}^n\bs\psi_{\eta,Y}(O_{Yj})+o_p(1),
\end{aligned}
\end{equation}
with zero means within each arm and finite second moments. For prespecified
weight functions, omit the nuisance terms, even if the realized weights are random.
The arm sample sizes are conditioned upon; $\lambda_N$ is not an additional stochastic
nuisance estimator. A positive arm-specific multiplicative weight factor cancels from
the normalized statistic. For Theorem~2 we also impose its stated empirical mean-square
consistency conditions on the fitted nuisance contributions and the consistent fitted
Jacobian. The notation $\bs\Sigma_U^*=\bs\Sigma^*$ denotes the elementary limiting
covariance; $\hat{\bs\Sigma}_U$ denotes either of the two covariance estimators considered
in Section~3.3.
\par}

\subsection{Proof of Lemma 1 (Multivariate first-order projection under estimated weights)}\label{app:projection}
{
\paragraph{Population weight rule and exact decomposition.}
Define the $K$-vectors
\begin{align*}
\bs g_{1,0}(\mathbf x)&=\E\{W_Y\mathbf h(\mathbf x,\mathbf Y)\}/\mu_Y,\\
\bs g_{0,1}(\mathbf y)&=\E\{W_X\mathbf h(\mathbf X,\mathbf y)\}/\mu_X,\\
\bs\phi_X(O_X)&=\frac{W_X}{\mu_X}\{\bs g_{1,0}(\mathbf X)-\bs\theta\},\\
\bs\phi_Y(O_Y)&=\frac{W_Y}{\mu_Y}\{\bs g_{0,1}(\mathbf Y)-\bs\theta\}.
\end{align*}
Here the integrals defining the conditional kernel averages are over the full
opposite-arm record, regardless of whether its weight is outcome- or covariate-dependent.
Both $\bs\phi_X$ and $\bs\phi_Y$ have mean zero and finite second moments, by the
weighted target identity, the bounds on weights, and Jensen's inequality. Set
\begin{align*}
\mathbf r(\mathbf X,\mathbf Y)
&=\mathbf h(\mathbf X,\mathbf Y)-\bs g_{1,0}(\mathbf X)
-\bs g_{0,1}(\mathbf Y)+\bs\theta,\\
\mathbf q(O_X,O_Y)&=\frac{W_X W_Y}{\mu_X\mu_Y}\mathbf r(\mathbf X,\mathbf Y),\qquad
\bs\xi_{1,1}=\E[\mathbf q\mathbf q^\top].
\end{align*}
The residual is degenerate against the \emph{weighted} marginal laws, so that
$\E[W_Y\mathbf r\mid O_X]=\mathbf0$ and $\E[W_X\mathbf r\mid O_Y]=\mathbf0$.
Consequently $\E[\mathbf q\mid O_X]=\E[\mathbf q\mid O_Y]=\mathbf0$ under
the original full-record laws. In general $\E[\mathbf r\mid O_X]$ need not vanish.
The second moment of $\mathbf q$ is finite. For two distinct pairs the cross-covariance
of their $\mathbf q$ contributions is zero: if they share one record, condition on that
record and use conditional independence and degeneracy; if they share neither record,
use independence. In particular, writing $Q_{mn}=(mn)^{-1}\sum_{ij}\mathbf q(O_{Xi},O_{Yj})$,
\begin{equation}
\label{eq:S_degenerate_cov}
\E[Q_{mn}]=\mathbf0,\qquad \Cov(Q_{mn})=\frac{\bs\xi_{1,1}}{mn}.
\end{equation}

Let $\bar W_X=m^{-1}\sum_i W_{Xi}$ and $\bar W_Y=n^{-1}\sum_j W_{Yj}$
be sample means evaluated at $\bs\eta_0$. Substituting the decomposition of
$\mathbf h-\bs\theta$ into the normalized statistic and factoring its two arm
denominators gives the exact identity
\begin{equation}
\label{eq:S_weighted_ratio_decomposition}
\begin{aligned}
\mathbf U(\bs\eta_0)-\bs\theta
={}&\frac{\mu_X}{\bar W_X}\frac1m\sum_{i=1}^m\bs\phi_X(O_{Xi})
+\frac{\mu_Y}{\bar W_Y}\frac1n\sum_{j=1}^n\bs\phi_Y(O_{Yj})\\
&+\frac{\mu_X\mu_Y}{\bar W_X\bar W_Y}Q_{mn}.
\end{aligned}
\end{equation}
This is the ratio decomposition in Section~3.2 of the main manuscript.
By finite second moments and the positive mean weights,
$\mu_X/\bar W_X=1+O_p(m^{-1/2})$ and $\mu_Y/\bar W_Y=1+O_p(n^{-1/2})$.
The arm means of the $\bs\phi_a$ are $O_p(m^{-1/2})$, $O_p(n^{-1/2})$,
respectively. Equation~\eqref{eq:S_degenerate_cov} implies
$Q_{mn}=O_p((mn)^{-1/2})$. Thus random normalization in
\eqref{eq:S_weighted_ratio_decomposition} contributes only $O_p(N^{-1})$
beyond the leading arm means for proportional arm growth:
\[
\mathbf U(\bs\eta_0)-\bs\theta
=\frac1m\sum_i\bs\phi_X(O_{Xi})+\frac1n\sum_j\bs\phi_Y(O_{Yj})
+O_p(N^{-1}).
\]
This calculation does not factor the variance of a randomly normalized
pair sum as if its random denominators were fixed.

\paragraph{Estimated weights and numerator--denominator differentiation.}
For fixed $\bs\eta$ near $\bs\eta_0$, the normalized population functional is
\[
\bs\theta(\bs\eta)=
\frac{\E[w_X(O_X;\bs\eta)w_Y(O_Y;\bs\eta)\mathbf h(\mathbf X,\mathbf Y)]}
{\E[w_X(O_X;\bs\eta)]\E[w_Y(O_Y;\bs\eta)]}.
\]
Bounded weights and derivatives and kernel integrability justify differentiation
under the expectation. Let $\dot W_a$ be the column gradient of
$w_a(O_a;\bs\eta)$ at $\bs\eta_0$. The quotient rule gives
\begin{equation*}
\begin{aligned}
\mathbf D_{\bs\eta}
={}&\frac1{\mu_X}\E[\{\bs g_{1,0}(\mathbf X)-\bs\theta\}\dot W_X^\top]
+\frac1{\mu_Y}\E[\{\bs g_{0,1}(\mathbf Y)-\bs\theta\}\dot W_Y^\top].
\end{aligned}
\end{equation*}
For example, the derivative of the numerator with respect to the $X$-arm
weight factor is $\mu_Y\E[\bs g_{1,0}(\mathbf X)\dot W_X^\top]$;
differentiating the denominator subtracts the same term with
$\bs g_{1,0}(\mathbf X)$ replaced by $\bs\theta$ after normalization.
This establishes the population Jacobian in Section~3.1; the $Y$-arm
contribution follows identically. Applying the quotient rule to the
sample statistic at $\hat{\bs\eta}$ gives
\begin{equation*}
\begin{aligned}
\hat{\mathbf D}_{\bs\eta}
={}&\frac1{m\bar w_X}\sum_i
 \{\hat{\bs g}_{1,0}(\mathbf X_i)-\mathbf U\}\hat{\dot w}_{Xi}^\top\\
 &+\frac1{n\bar w_Y}\sum_j
 \{\hat{\bs g}_{0,1}(\mathbf Y_j)-\mathbf U\}\hat{\dot w}_{Yj}^\top,
\end{aligned}
\end{equation*}
where $\bar w_a$ denotes the arm mean of the fitted weights, $\mathbf U=\mathbf U(\hat{\bs\eta})$,
and the fitted kernel averages use the normalized fitted weights of the opposite arm.
In particular, a derivative through a common multiplicative factor is zero because
the normalized statistic is invariant to that factor.

By \eqref{eq:S_nuisance_expansion}, $\hat{\bs\eta}-\bs\eta_0=O_p(N^{-1/2})$.
Integration of the sample Jacobian along the line segment from $\bs\eta_0$ to
$\hat{\bs\eta}$, uniform convergence of that Jacobian, and continuity of the
population Jacobian at $\bs\eta_0$ give
\begin{equation}
\label{eq:S_taylor_step}
\mathbf U(\hat{\bs\eta})-\mathbf U(\bs\eta_0)
=\mathbf D_{\bs\eta}(\hat{\bs\eta}-\bs\eta_0)+o_p(N^{-1/2}).
\end{equation}
No bounded second-derivative assumption or quadratic Taylor-remainder rate is needed.
Substituting \eqref{eq:S_nuisance_expansion} and the ratio expansion into
\eqref{eq:S_taylor_step}, the nuisance term can be written as arm means with factors
$\lambda_N$ and $1-\lambda_N$. Replacing these by $\lambda$ and $1-\lambda$ changes
the expression by $o_p(N^{-1/2})$, because the nuisance arm means are centered and
$O_p(N^{-1/2})$. Hence, defining the adjusted full-record contributions
\begin{align*}
\tilde{\bs g}_{1,0}(O_X)&=\bs\phi_X(O_X)+\lambda\mathbf D_{\bs\eta}\bs\psi_{\eta,X}(O_X),\\
\tilde{\bs g}_{0,1}(O_Y)&=\bs\phi_Y(O_Y)+(1-\lambda)\mathbf D_{\bs\eta}\bs\psi_{\eta,Y}(O_Y),
\end{align*}
we have
\begin{equation*}
\mathbf U(\hat{\bs\eta})-\bs\theta
=\underbrace{\frac1m\sum_i\tilde{\bs g}_{1,0}(O_{Xi})
+\frac1n\sum_j\tilde{\bs g}_{0,1}(O_{Yj})}_{\hat{\bs U}}
+\mathbf R_N,\qquad \sqrt N\,\mathbf R_N\Xto{p}\mathbf0.
\end{equation*}
For prespecified weights the same result follows directly from the ratio
decomposition with the nuisance terms absent. This also proves consistency,
and proves Lemma~1. \hfill $\blacksquare$
\par}

\subsection{Proof of Theorem 1 (Joint Asymptotic Normality under Estimated Weights)}\label{app:normality}
{
By Lemma~1, the leading terms are two independent sample means of
mean-zero, finite-second-moment $K$-vectors. Set
$\tilde{\bs\xi}_{1,0}=\Cov\{\tilde{\bs g}_{1,0}(O_X)\}$ and
$\tilde{\bs\xi}_{0,1}=\Cov\{\tilde{\bs g}_{0,1}(O_Y)\}$.
Within each arm the true contributions are iid. The two separate multivariate
central limit theorems, together with independence of the arms, give
\begin{equation*}
\begin{pmatrix}
m^{-1/2}\sum_i\tilde{\bs g}_{1,0}(O_{Xi})\\
n^{-1/2}\sum_j\tilde{\bs g}_{0,1}(O_{Yj})
\end{pmatrix}\Xto{d}
\mathcal N_{2K}\left(\mathbf0,
\begin{pmatrix}\tilde{\bs\xi}_{1,0}&0\\0&\tilde{\bs\xi}_{0,1}\end{pmatrix}\right).
\end{equation*}
Multiplication of the first block by $\sqrt{N/m}$ and the second by
$\sqrt{N/n}$, and Slutsky's theorem applied to Lemma~1, yield
\begin{equation*}
\begin{aligned}
\sqrt N\{\mathbf U(\hat{\bs\eta})-\bs\theta\}
&\Xto{d}\mathcal N_K(\mathbf0,\bs\Sigma_U^*),\\
\bs\Sigma_U^*&=\lambda^{-1}\tilde{\bs\xi}_{1,0}
+(1-\lambda)^{-1}\tilde{\bs\xi}_{0,1}.
\end{aligned}
\end{equation*}
No iid pooled treatment-indicator representation is required. This argument
also allows singular limiting covariances: a direction with zero asymptotic
variance has a degenerate limiting distribution.

The kernel and nuisance contributions within an arm use the same record.
Writing $\bs A_X=\lambda\mathbf D_{\bs\eta}\bs\psi_{\eta,X}$ and
$\bs A_Y=(1-\lambda)\mathbf D_{\bs\eta}\bs\psi_{\eta,Y}$, their covariance is
\[
\Cov(\bs\phi_a+\bs A_a)=\Cov(\bs\phi_a)+\Cov(\bs A_a)
+\Cov(\bs\phi_a,\bs A_a)+\Cov(\bs A_a,\bs\phi_a),\quad a=X,Y.
\]
The signed cross-covariances must be retained.

For the finite-sample covariance of the leading representation,
$\Cov(\hat{\bs U})=\tilde{\bs\xi}_{1,0}/m+\tilde{\bs\xi}_{0,1}/n$
holds exactly by independence. Consequently $N\Cov(\hat{\bs U})\to\bs\Sigma_U^*$.
If in addition $N\E\|\mathbf R_N\|^2\to0$, the Cauchy--Schwarz inequality bounds
each entry of $N\Cov(\hat{\bs U},\mathbf R_N)$ by a product of a bounded factor
and a factor converging to zero. Also $N\Cov(\mathbf R_N)\to0$. Thus
$N\Cov\{\mathbf U(\hat{\bs\eta})\}\to\bs\Sigma_U^*$ under this stronger
second-moment condition. Convergence of $\sqrt N\mathbf R_N$ in probability
alone does not establish convergence of the actual finite-sample covariance.
\hfill $\blacksquare$
\par}

\subsection{Supporting derivation for Section 3.2: pair covariance and exact unweighted correction}\label{app:pair-covariance}
{
At the population weight rule, \eqref{eq:S_degenerate_cov} is the exact
covariance of the population-normalized degenerate pair term, not of the
randomly normalized term or the whole ratio statistic. The covariance
coefficient is $\bs\xi_{1,1}=\E[W_X^2W_Y^2\mathbf r\mathbf r^\top]/(\mu_X^2\mu_Y^2)$.
With prespecified constant within-arm weights, every mean-weight ratio in
\eqref{eq:S_weighted_ratio_decomposition} is one, $\mathbf q=\mathbf r$,
and there is no nuisance term. The two additive terms and the pair term are
mutually uncorrelated, since the pair term has zero conditional mean given
either record. It follows that the exact finite-sample covariance is
\[
\bs\Sigma_U=\frac{\tilde{\bs\xi}_{1,0}}{m}
+\frac{\tilde{\bs\xi}_{0,1}}{n}+\frac{\bs\xi_{1,1}}{mn}.
\]
For random weights the ratio factors in \eqref{eq:S_weighted_ratio_decomposition}
produce additional second-order contributions, and fitted weights can introduce
further terms. The displayed exact finite-sample formula therefore does not
extend to general normalized or estimated weights.

The calculation below separates pairs of comparisons by their shared indices. For correlated areas under receiver operating characteristic curves, \citet{supp-Xu2024} characterized the bias of the DeLong covariance estimator. For a single Mann--Whitney effect with ties, \citet{supp-Brunner2025} gave an unbiased variance estimator. To verify the unbiased unweighted covariance estimator in Section~3.3, let
$S_X,S_Y$ be the usual sample covariance matrices of the unweighted row and
column means, respectively, with denominators $m-1,n-1$. With constant weights,
the row means decompose as $\bs\theta+\bs\phi_X(O_{Xi})+\bar{\bs\phi}_Y+
n^{-1}\sum_j\mathbf r(\mathbf X_i,\mathbf Y_j)$. The common term
$\bar{\bs\phi}_Y=n^{-1}\sum_j\bs\phi_Y(O_{Yj})$ cancels upon centering across rows.
The remaining vectors have covariance $\tilde{\bs\xi}_{1,0}+\bs\xi_{1,1}/n$
and zero cross-covariance for distinct rows, by degeneracy. The same argument
applies to columns; the usual sample covariance identity yields
\[
\E[S_X]=\tilde{\bs\xi}_{1,0}+\frac{\bs\xi_{1,1}}{n},
\qquad
\E[S_Y]=\tilde{\bs\xi}_{0,1}+\frac{\bs\xi_{1,1}}{m}.
\]
Let $C_m=I_m-\mathbf1_m\mathbf1_m^\top/m$ and
$C_n=I_n-\mathbf1_n\mathbf1_n^\top/n$. With unit weights, the empirical
double-centered residual array equals the population residual array centered by $C_m$
and $C_n$; double centering annihilates the two additive components and grand mean.
For each pair, the residual after double centering is
$\hat{\mathbf r}_{ij}=\sum_{u,v}(C_m)_{iu}(C_n)_{jv}\mathbf r(\mathbf X_u,\mathbf Y_v)$.
As distinct population residuals are uncorrelated, summing its outer-product
expectation over $i,j$ gives
\[
\E\left[\sum_{ij}\hat{\mathbf r}_{ij}\hat{\mathbf r}_{ij}^\top\right]
=\operatorname{tr}(C_m^\top C_m)\operatorname{tr}(C_n^\top C_n)\bs\xi_{1,1}
=(m-1)(n-1)\bs\xi_{1,1}.
\]
It follows that $\hat{\bs\xi}^{\mathrm u}_{1,1}
=\sum_{ij}\hat{\mathbf r}_{ij}\hat{\mathbf r}_{ij}^\top/\{(m-1)(n-1)\}$
is unbiased and that
\[
\E\left[\frac{S_X}{m}+\frac{S_Y}{n}
-\frac{\hat{\bs\xi}^{\mathrm u}_{1,1}}{mn}\right]=\bs\Sigma_U.
\]
In particular $\E[\hat{\bs\Sigma}_{\mathrm{first}}]-\bs\Sigma_U
=\bs\xi_{1,1}/(mn)$; the optional augmentation adds another positive-semidefinite
term rather than removing this bias. Exact unbiasedness of the subtractive
estimator is specific to the constant-weight case and it need not be positive
semidefinite in finite samples. These arguments do not imply that either
the first-order or augmented estimator has smaller error in every weighted setting.
\hfill $\blacksquare$
\par}

\subsection{\texorpdfstring{Proof of Theorem 2 ($L_2$-Based Consistency of the Covariance Estimator under Estimated Weights)}{Proof of Theorem 2 (L2-Based Consistency of the Covariance Estimator under Estimated Weights)}}\label{app:covariance}
{
\paragraph{Empirical mean-square convergence of opposite-arm averages.}
We first recall the two-sample weak law for an integrable kernel under independent
samples, iid within each arm. For a bounded kernel, the variance of its complete pair average
is $O(m^{-1}+n^{-1})$ by counting pairs with at least one shared record.
For an integrable kernel, truncation at a fixed bound followed by Markov's
inequality for the average absolute truncation error extends the conclusion.
The same argument applies entrywise to an integrable matrix-valued kernel.
In particular,
$(mn)^{-1}\sum_{ij}\|\mathbf h(\mathbf X_i,\mathbf Y_j)\|^2=O_p(1)$;
a fourth-moment assumption is not required.

Define the unnormalized population-weight row average
$B_i^0=n^{-1}\sum_j W_{Yj}\mathbf h(\mathbf X_i,\mathbf Y_j)$.
Conditional on $O_{Xi}$ the summands are iid, with mean
$\mu_Y\bs g_{1,0}(\mathbf X_i)$. By the conditional variance formula and the
upper weight bound $C$,
\begin{equation*}
\begin{aligned}
\E\left[\frac1m\sum_i\|B_i^0-\mu_Y\bs g_{1,0}(\mathbf X_i)\|^2\right]
&\le \frac{C^2}{n}\E\|\mathbf h(\mathbf X,\mathbf Y)\|^2.
\end{aligned}
\end{equation*}
Although different rows share the same control records, this bound needs
only linearity of expectation, not independence between row estimates.
By Markov's inequality the empirical mean-square discrepancy is $o_p(1)$.
The analogous column bound is $C^2\E\|\mathbf h\|^2/m$.

In the estimated-weight case, the uniform derivative bound implies
$\Delta_a=\max_i|\hat w_{a_i}-W_{a_i}|=o_p(1)$ on the consistency neighborhood
(which contains $\hat{\bs\eta}$ with probability tending to one).
With prespecified weight functions, $\Delta_a=0$. For
$\hat B_i=n^{-1}\sum_j\hat w_{Y_j}\mathbf h(\mathbf X_i,\mathbf Y_j)$,
Jensen's inequality gives
\[
\frac1m\sum_i\|\hat B_i-B_i^0\|^2
\le \Delta_Y^2\frac1{mn}\sum_{ij}\|\mathbf h(\mathbf X_i,\mathbf Y_j)\|^2=o_p(1).
\]
The corresponding column result holds with $\Delta_X$. Moreover
$|\bar w_a-\bar W_a|\le\Delta_a$, so $\bar w_a\Xto{p}\mu_a>0$.
The sample means of $\|\bs g_{1,0}(\mathbf X_i)\|^2$
and $\|\bs g_{0,1}(\mathbf Y_j)\|^2$ are bounded in probability by the law
of large numbers and Jensen's inequality. Dividing each unnormalized average
by the opposite-arm fitted mean weight therefore gives
\begin{equation}
\label{eq:S_row_column_ms}
\begin{aligned}
\frac1m\sum_i\|\hat{\bs g}_{1,0}(\mathbf X_i)-\bs g_{1,0}(\mathbf X_i)\|^2&\Xto{p}0,\\
\frac1n\sum_j\|\hat{\bs g}_{0,1}(\mathbf Y_j)-\bs g_{0,1}(\mathbf Y_j)\|^2&\Xto{p}0.
\end{aligned}
\end{equation}
The argument avoids conditioning on the fitted weights or replacing weighted
conditional expectations by unweighted conditional expectations.

\paragraph{Adjusted contributions and centered arm covariance estimators.}
Use the uniform normalized-weight bound
\[
\sup_i|\hat w_{X_i}/\bar w_X-W_{Xi}/\mu_X|=o_p(1),
\]
boundedness in probability of the normalized fitted weights,
\eqref{eq:S_row_column_ms}, and $\mathbf U\Xto{p}\bs\theta$ from Lemma~1.
Splitting the difference into its weight, row-average and centering parts
then gives
\[
\frac1m\sum_i\left\|
\frac{\hat w_{X_i}}{\bar w_X}(\hat{\bs g}_{1,0}(\mathbf X_i)-\mathbf U)
-\bs\phi_X(O_{Xi})\right\|^2\Xto{p}0.
\]
For the nuisance part, let $\hat B_X=(m/N)\hat{\mathbf D}_{\bs\eta}$ and
$B_X=\lambda\mathbf D_{\bs\eta}$. By assumption $\hat B_X\Xto{p}B_X$,
and
\begin{align*}
&\frac1m\sum_i\|\hat B_X\hat{\bs\psi}_{\eta,X}(O_{Xi})
 - B_X\bs\psi_{\eta,X}(O_{Xi})\|^2\\
&\qquad\le 2\|\hat B_X\|^2\frac1m\sum_i
   \|\hat{\bs\psi}_{\eta,X}(O_{Xi})-\bs\psi_{\eta,X}(O_{Xi})\|^2\\
&\qquad\quad+2\|\hat B_X-B_X\|^2\frac1m\sum_i\|\bs\psi_{\eta,X}(O_{Xi})\|^2
\Xto{p}0.
\end{align*}
This uses exactly the empirical mean-square nuisance-contribution condition
in Theorem~2, not just consistency of the nuisance parameter estimator.
Together, these bounds prove
\[
\frac1m\sum_i\|\widehat{\tilde{\bs g}}_{1,0}(O_{Xi})-\tilde{\bs g}_{1,0}(O_{Xi})\|^2\Xto{p}0,
\]
and the analogous $Y$-arm conclusion follows with $n/N$ in its fitted
nuisance contribution. If no parameters are estimated, the nuisance
difference is absent.

For vectors $a_i,b_i$, the norm of the difference of their empirical
second-moment matrices is bounded by
\[
\left(\frac1m\sum_i\|a_i-b_i\|^2\right)^{1/2}
\left\{\left(\frac1m\sum_i\|a_i\|^2\right)^{1/2}
+\left(\frac1m\sum_i\|b_i\|^2\right)^{1/2}\right\}.
\]
Using the established mean-square convergence and the iid law of large
numbers for the true adjusted contributions, the fitted empirical
second moments converge to the true population second moments.
Their fitted arm means converge to zero by Cauchy--Schwarz and the zero
population means. Subtracting the fitted arm mean outer products and
accounting for the divisors $m-1,n-1$ proves
\[
\widehat{\tilde{\bs\xi}}_{1,0}\Xto{p}\tilde{\bs\xi}_{1,0},
\qquad\widehat{\tilde{\bs\xi}}_{0,1}\Xto{p}\tilde{\bs\xi}_{0,1}.
\]
These are the sample covariances of the \emph{combined} adjusted
contributions; in particular their limits include the signed cross terms
derived in Theorem~1.

\paragraph{Consistency of the degenerate-pair coefficient.}
As in Section~3.3, set
\begin{align*}
\hat{\mathbf r}_{ij}&=\mathbf h(\mathbf X_i,\mathbf Y_j)
-\hat{\bs g}_{1,0}(\mathbf X_i)-\hat{\bs g}_{0,1}(\mathbf Y_j)+\mathbf U,\\
\hat{\mathbf q}_{ij}&=\frac{\hat w_{X_i}\hat w_{Y_j}}{\bar w_X\bar w_Y}\hat{\mathbf r}_{ij}.
\end{align*}
The residual has zero weighted row and column sums, so the weighted
$\hat{\mathbf q}_{ij}$ has zero ordinary row and column sums.
From \eqref{eq:S_row_column_ms} and consistency of $\mathbf U$,
\begin{align*}
\frac1{mn}\sum_{ij}\|\hat{\mathbf r}_{ij}-\mathbf r(\mathbf X_i,\mathbf Y_j)\|^2
\le 3\bigg\{&\frac1m\sum_i\|\hat{\bs g}_{1,0}(\mathbf X_i)-\bs g_{1,0}(\mathbf X_i)\|^2\\
&+\frac1n\sum_j\|\hat{\bs g}_{0,1}(\mathbf Y_j)-\bs g_{0,1}(\mathbf Y_j)\|^2
+\|\mathbf U-\bs\theta\|^2\bigg\}\Xto{p}0.
\end{align*}
The normalized product weight factors converge uniformly in probability
over the observed pairs to $W_{Xi}W_{Yj}/(\mu_X\mu_Y)$
and are bounded in probability. The two-sample weak law applied to
$\|\mathbf r\|^2$ gives a bounded empirical second moment.
The same difference bound therefore shows that
\[
\frac1{mn}\sum_{ij}\|\hat{\mathbf q}_{ij}-\mathbf q(O_{Xi},O_{Yj})\|^2\Xto{p}0.
\]
By Cauchy--Schwarz as for the arm covariance estimators and the
two-sample weak law for the integrable outer-product kernel,
\begin{equation*}
\hat{\bs\xi}_{1,1}=\frac1{mn}\sum_{ij}\hat{\mathbf q}_{ij}\hat{\mathbf q}_{ij}^\top
\Xto{p}\E[\mathbf q(O_X,O_Y)\mathbf q(O_X,O_Y)^\top]=\bs\xi_{1,1}.
\end{equation*}
The squared normalized weight factors operate on the residual outer
products inside this sum; the limit is not the raw-kernel covariance.

\paragraph{Scaling the two covariance estimators.}
By the preceding arm covariance limits,
\[
N\hat{\bs\Sigma}_{\mathrm{first}}
=\frac N m\widehat{\tilde{\bs\xi}}_{1,0}
+\frac N n\widehat{\tilde{\bs\xi}}_{0,1}\Xto{p}\bs\Sigma_U^*.
\]
The additional term in the optional augmented estimator satisfies
$N\hat{\bs\xi}_{1,1}/(mn)=O_p(N^{-1})=o_p(1)$, whence
$N\hat{\bs\Sigma}_{\mathrm{aug}}\Xto{p}\bs\Sigma_U^*$ as well.
Both are positive semidefinite; this proves the common first-order
consistency asserted in Theorem~2, not exact finite-sample variance
unbiasedness or convergence of $N\Cov(\mathbf U)$ without the stronger
second-moment control discussed in Theorem~1.
\hfill $\blacksquare$
\par}

\subsection{Proof of Theorem 3 (Consistency of the Correlation Estimator)}\label{app:correlation}
Use the elementary covariance notation of Section~3 of the main manuscript: $\bs\Sigma_U^*=\bs\Sigma^*$ and $\hat{\bs\Sigma}_U$ denotes either the first-order estimator or the pair-augmented estimator. Theorem~2 gives $N\hat{\bs\Sigma}_U\Xto{p}\bs\Sigma_U^*$. For fixed $\mathbf L$ and $\widehat{\mathbf L}\Xto{p}\mathbf L$, matrix multiplication and Slutsky's theorem imply
\[
N\widehat{\mathbf L}\hat{\bs\Sigma}_U\widehat{\mathbf L}^\top
\Xto{p}\mathbf L\bs\Sigma_U^*\mathbf L^\top.
\]
The limiting matrix is positive semidefinite, and by the positivity assumption its diagonal entries are strictly positive. Since the estimated matrix is positive semidefinite, its diagonal entries are positive with probability tending to one. For any such matrix $\mathbf A$, $\operatorname{corr}(\mathbf A)_{kl}=A_{kl}/\sqrt{A_{kk}A_{ll}}$ is continuous, including at singular matrices, and is unchanged by multiplication of $\mathbf A$ by a positive scalar. The continuous mapping theorem yields
\begin{equation*}
\operatorname{corr}(\widehat{\mathbf L}\hat{\bs\Sigma}_U\widehat{\mathbf L}^\top)
\Xto{p}\operatorname{corr}(\mathbf L\bs\Sigma_U^*\mathbf L^\top).
\end{equation*}
For a continuously differentiable transformation $\bs\psi=\mathbf g(\bs\theta)$ of dimension $J$, Lemma~1 and Theorem~1 give the delta-method expansion
\[
\sqrt N(\hat{\bs\psi}-\bs\psi)
=\mathbf J_{\mathbf g}(\bs\theta)\sqrt N(\mathbf U-\bs\theta)+o_p(1).
\]
Consequently the limiting and plug-in transformed covariances are
\[
\begin{aligned}
\bs\Sigma_{\bs\psi}^*&=\mathbf J_{\mathbf g}(\bs\theta)\bs\Sigma_U^*\mathbf J_{\mathbf g}(\bs\theta)^\top,\\
\hat{\bs\Sigma}_{\bs\psi}&=\mathbf J_{\mathbf g}(\mathbf U)\hat{\bs\Sigma}_U\mathbf J_{\mathbf g}(\mathbf U)^\top.
\end{aligned}
\]
Theorem~2 and continuity of the Jacobian give $N\hat{\bs\Sigma}_{\bs\psi}\Xto{p}\bs\Sigma_{\bs\psi}^*$. For a fixed selection matrix $\mathbf S_{\mathcal Q}\in\R^{q\times J}$, the same expansion implies
\[
\sqrt N(\hat{\bs\psi}_{\mathcal Q}-\bs\psi_{\mathcal Q})
\Xto{d}\mathcal N_q(\mathbf0,\bs\Sigma_{\mathcal Q}^*),\qquad
N\hat{\bs\Sigma}_{\mathcal Q}\Xto{p}\bs\Sigma_{\mathcal Q}^*.
\]
Here both covariance matrices are obtained by premultiplying and postmultiplying the corresponding transformed covariance by $\mathbf S_{\mathcal Q}$ and its transpose. With $\widehat{\mathbf L}=\mathbf S_{\mathcal Q}\mathbf J_{\mathbf g}(\mathbf U)$ and $\mathbf L=\mathbf S_{\mathcal Q}\mathbf J_{\mathbf g}(\bs\theta)$, consistency of $\mathbf U$ and continuous differentiability give the required Jacobian convergence. Theorem~3 thus establishes $\widehat{\mathbf R}_{\mathcal Q}\Xto{p}\mathbf R_{\mathcal Q}(P)$ under positivity only of the selected marginal asymptotic variances. Neither the elementary nor the full transformed correlation matrix needs to be defined. These plug-in covariance limits do not require convergence of the scaled actual finite-sample covariance of the transformed estimator.\hfill $\blacksquare$

\subsection{Proof of Theorem 3U (unconditional covariance bias)}\label{app:ubc}
We use the labeled law and notation of Section~3.5. All derivatives act on signed measures of total mass zero. A repeated observation in a derivative kernel denotes the same random draw in both slots. In particular, substituting independent draws for repeated arguments would change the bias.

\paragraph{1. Derivatives of the fitted statistic.}
Consider a scalar coordinate $h$ of $\mathbf h$ and the corresponding coordinate $f$. All quantities in this paragraph are evaluated at a regular law $Q$ and $b=\beta(Q)$. Write
\[
 \begin{aligned}
 g_X(o)&=\int w_Y(v)h(o,v)\,dQ(v),&
 g_Y(o)&=\int w_X(v)h(v,o)\,dQ(v),\\
 a_s(o)&=w_s(o)\{g_s(o)-f\},&
 a(o)&=a_X(o)+a_Y(o).
 \end{aligned}
\]
Evaluate each $g_s$ only on its active arm and take $a_s=0$ elsewhere. For a treated--control pair put
\[
 R(o,v)=w_X(o)w_Y(v)\{h(o,v)-g_X(o)-g_Y(v)+f\}.
\]
Set $R=0$ for all other label combinations. At fixed $b$ the first derivative is $a(o)$. Indeed the derivative of the normalized measure $w_s Q$ in direction $d_{Q,o}$ is $w_s(o)(\delta_o-w_s Q)$. Its second derivative in directions $d_{Q,o},d_{Q,v}$ equals the sum of the two first derivatives multiplied respectively by $-(w_s(v)-1)$ and $-(w_s(o)-1)$, by the quotient rule. Applying the product rule to the two measures gives
\[
 \begin{aligned}
 B^0(o,v)={}&R(o,v)+R(v,o)\\
 &-\sum_{s=X,Y}\{(w_s(o)-1)a_s(v)+(w_s(v)-1)a_s(o)\}.
 \end{aligned}
\]
For opposite labels the second line adds $a(o)+a(v)$. This term comes from normalizing over the labeled population.

For fitted weights set $S=Z(D-e_b)$, $v_b=e_b(1-e_b)$, $J=v_bZZ^\top$ and $I=QJ$. Let $u_o=I^{-1}\{S(o)-QS\}$, $d=I^{-1}\nabla_b f$. The first derivative of the logistic root is $u_o$. Differentiating $QS=0$ twice in the two fixed directions gives
\[
 \begin{aligned}
 I\beta''_Q[d_{Q,o},d_{Q,v}]
   ={}&-(J(o)-I)u_v-(J(v)-I)u_o\\
   &-Q[v_b(1-2e_b)Z(Z^\top u_o)(Z^\top u_v)] .
 \end{aligned}
\]
Here $\partial_b S=-J$. Applying the chain rule, with gradients taken at fixed $Q$, yields
\[
 \begin{aligned}
 A_Q(o)&=a(o)+(\nabla_b f)^\top u_o,\\
 V(o)&=\nabla_b a(o)-(J(o)-I)d,\\
 M&=\nabla_b^2 f-Q[v_b(1-2e_b)(Z^\top d)ZZ^\top],\\
 B_Q(o,v)&=B^0(o,v)+V(o)^\top u_v+u_o^\top V(v)+u_o^\top M u_v .
 \end{aligned}
\]
Thus the Hessian accounts for both normalized weights and the implicit fit. For prespecified weights retain $a$ and $B^0$ alone. Stack these coordinates to recover vector derivatives. At the empirical law the active $w_s$ equal $N$ times the normalized within-arm masses. In particular the logistic score and its derivative are centered over all subjects.

To see the effect of pooling, let $\bar A_s$ denote the empirical mean of the influence columns in arm $s$. The numerator of $\widehat V_{1,U}$ decomposes as
\[
 \sum_{s=X,Y}\sum_{i\in s}(A_i-\bar A_s)(A_i-\bar A_s)^\top
 +\frac{mn}{N}(\bar A_X-\bar A_Y)(\bar A_X-\bar A_Y)^\top .
\]
Centering within each arm removes the second term. The first-order baseline and its scaling must therefore be specified before applying the correction.

\paragraph{2. Expansion of the sampling covariance.}
Write $\Delta=P_N-P$, $d_o=\delta_o-P$ and $C(o,v,z)=T'''_P[d_o,d_v,d_z]$. In this and the next paragraph $A=A_P$, $B=B_P$. All kernels are symmetric in their arguments where applicable and centered in each argument under $P$, by multilinearity. Define
\[
 \begin{aligned}
 L&=P[AA^\top],&
 K_2&=\E[B(O,O')B(O,O')^\top],\\
 H_2&=\E\operatorname{sym}\{A(O)B(O,O)^\top\},&
 F_3&=\E\operatorname{sym}\{A(O)C(O,O',O')^\top\},
 \end{aligned}
\]
where $O,O'$ are independent and $\operatorname{sym}(M)=(M+M^\top)/2$. The definitions of $K_2(Q),H_2(Q)$ replace $P$ throughout by $Q$, including the centering law.

For a deterministic kernel $k$ in $r$ slots with finite even $q$th moments under all identifications of its arguments, including partially integrated kernels,
\[
 \|\Delta^{\otimes r} k\|_{L^q}=O(N^{-r/2}).
\]
Center $k$ separately in every slot, which leaves the integral unchanged. In the expansion of its $q$th power, an index occurring once integrates to zero conditional on the remaining observations. Thus at most $rq/2$ distinct indices occur in a nonzero term. The denominator is $N^{rq}$, and H\"older's inequality bounds each expectation. This proves the bound coordinatewise, also for uniformly bounded families of such moments.

Let $U=\Delta A$, $W=\Delta^{\otimes 2}B$ and $D_3=\Delta^{\otimes 3}C$. Parts 4--5 below justify the moments and the remainder
\[
 T(P_N)=T(P)+U+W/2+D_3/6+R_T,\qquad \|R_T\|_{L^2}=O(N^{-2}).
\]
The three derivative terms have $L^2$ orders $N^{-1/2},N^{-1},N^{-3/2}$. Since $\E U=0$, Cauchy--Schwarz gives
\[
 \begin{aligned}
 \Sigma_{U,N}={}& L/N+\operatorname{sym}\E[UW^\top]
       +\tfrac14\Cov(W)\\
 &+\tfrac13\operatorname{sym}\E[U D_3^\top]+O(N^{-5/2}).
 \end{aligned}
\]
In $UW^\top$ only three equal indices survive, giving $H_2/N^2$ after symmetrization. In $\Cov(W)$ the within-factor pairing cancels the product of means up to $O(N^{-3})$. Each of the two cross-pairings contributes $N(N-1)K_2/N^4$. In $UD_3^\top$ the linear index can pair with any of three slots. Each pairing contributes $N(N-1)F_3/N^4$ after symmetrization. The all-equal four-index terms are $O(N^{-3})$. Consequently
\[
 \Sigma_{U,N}=\frac{L}{N}+\frac{H_2+K_2/2+F_3}{N^2}+O(N^{-5/2}).
\]

\paragraph{3. Expansion of the pooled first-order estimate.}
Write $\mathcal J(Q)=Q[A_Q A_Q^\top]$, $Q_t=P+t\Delta$, and $a_t(o)=T'_{Q_t}[d_o]$. The exact identity $A_{Q_t}=a_t-Q_t a_t$ keeps track of the moving center. Set $b_1(o)=T''_P[d_o,\Delta]$ and $c_2(o)=T'''_P[d_o,\Delta,\Delta]$. These are the first two path derivatives of $a_t$ at zero. Since $P a_t=0$,
\[
 \begin{aligned}
 \mathcal J(P_N)={}& L+\Delta[AA^\top]+2P\operatorname{sym}(A b_1^\top)\\
 &+P[b_1 b_1^\top]+2\Delta\operatorname{sym}(A b_1^\top)
      +P\operatorname{sym}(A c_2^\top)\\
 &-(\Delta A)(\Delta A)^\top+R_J,\qquad
 \|R_J\|_{L^1}=O(N^{-3/2}).
 \end{aligned}
\]
The two linear terms have expectation zero. For any integrable two-slot kernel $k$ with integrable diagonal,
$\E\Delta^{\otimes2}k=\{\E k(O,O)-\E k(O,O')\}/N$.
By centering, the four quadratic terms have expectations $K_2/N$, $2H_2/N$, $F_3/N$ and $-L/N$, respectively. Thus $\widehat V_{1,U}=\mathcal J(P_N)/(N-1)$ satisfies
\[
 \E\widehat V_{1,U}=\frac L N+\frac{K_2+2H_2+F_3}{N^2}+O(N^{-5/2}).
\]
In particular $(1-1/N)L/(N-1)=L/N$. Subtracting the expansion in part 2 cancels $F_3$. The empirical correction is exactly $\{H_2(P_N)+K_2(P_N)/2\}/N^2$, with the diagonal included in the empirical product measure. The $L^1$ rates in part 5 therefore give the asserted bias. The same bounds give $\mathcal J(P_N)=L+O_p(N^{-1/2})$ and an $O_p(N^{-2})$ correction, proving first-order consistency on the $N$ scale. Applying a fixed contrast on both sides and dividing by its variance gives the stated relative rate.

\paragraph{4. A regular path with untruncated weights.}
We now justify the expansions under the stated assumptions. Put $b_0=\beta(P)$, $G(Q,b)=Q S_b$ and $I(Q,b)=QJ_b$. Fix a constant $p_*>0$ below both arm probabilities. Require both empirical fractions to exceed $p_*/2$. On $\|b-b_0\|\le1$ a constant times $1+\|Z\|^3$ bounds the Lipschitz coefficient of $J_b$. Require its empirical mean to be below a fixed $M_0$ exceeding twice the uniform population bound. Also require
\[
 \|I(P_N,b_0)-I(P,b_0)\|_{\rm op}<\kappa/2,\qquad
 \|G(P_N,b_0)\|<\kappa r/2 ,
\]
where $0<r<1$ is fixed with $M_0r<\kappa/2$. Call this event $\mathcal G_N$. The one-slot moment bound with arbitrarily large even powers and Markov's inequality give $\Pr(\mathcal G_N^c)=O(N^{-a})$ for every fixed $a>0$.

For all $0\le t\le1$ and $\|b-b_0\|\le r$, the information is at least $\kappa I_d$ in matrix order, with $I_d$ the identity of the parameter dimension. On the sphere, integrating the score derivative along the radius gives
$(b-b_0)^\top G(Q_t,b)\le -\kappa r^2/2$.
The concave logistic criterion thus attains its maximum inside the ball. Local strict concavity and global concavity give a unique root $b_t$, smooth in $t$ by the implicit function theorem. Each $Q_t q_s$ is bounded below by $p_*/2$ because the inverse probabilities dominate one on their active arms. For fixed weights the same argument for the denominators uses their positive lower bound and needs no logistic fit.

\paragraph{5. Uniform moment and remainder bounds.}
On a fixed compact parameter box containing these balls, every fixed finite order of the derivatives of $q_s$ has an envelope of the form
$C(1+\|Z\|^j)\exp(C\|Z\|)$. This follows from $1/e_b=1+\exp(-Z^\top b)$ and $1/(1-e_b)=1+\exp(Z^\top b)$. Score derivatives have polynomial envelopes. The moment assumption gives every finite moment of each finite product, including when several slots are evaluated at one observation. Bounded comparison kernels introduce no additional moment requirement. Differentiation acts on weights, estimating equations and measures, leaving the pair scores fixed. The resulting integrable envelopes justify differentiation under the integrals and give the required moments of $A,B,C$ at $P$.

More explicitly, for a kernel $k_b$ with these bounds, integrate $j$ slots against $\Delta$ and the remaining slots against $Q_t$. The supremum of the resulting integral in absolute value over $t,b$ is $O_{L^q}(N^{-j/2})$ for every finite $q\ge1$. Expand $Q_t=P+t\Delta$ and integrate the $P$ slots. The moment bound of part 2 applies to each coefficient at a fixed $b$ and to each mixed derivative in distinct parameter coordinates. To pass to the supremum on a box with lower corner $\ell$, iterated integration gives
\[
 \sup_b|u(b)|\le
 \sum_{J\subseteq\{1,\ldots,d\}}
 \int_{\mathrm{box}_J}|\partial_J u(b_J,\ell_{-J})|\,db_J ,
\]
where the empty term is $|u(\ell)|$. Minkowski's inequality proves the claim, using a larger even moment when needed. This step permits evaluation at the random root without assuming that the empirical law converges in total variation.

On $\mathcal G_N$, measure a path quantity by the $L^q$ norm of its supremum over $t$ multiplied by the event indicator. The first derivative $b'_t=I(Q_t,b_t)^{-1}\Delta S_{b_t}$ has order $N^{-1/2}$. In the $j$th derivative of the score equation isolate $-I(Q_t,b_t)b_t^{(j)}$. Every other term contains $k=0$ or $1$ explicit $\Delta$ slots times lower root derivatives of total order $j-k$. The preceding uniform bound, H\"older's inequality and induction give order $N^{-j/2}$ through $j=4$.

By the formulas in part 1, $T,\mathcal J,H_2,K_2$ are finite sums of products of integrals, reciprocal arm masses and inverse information entries. Each repeated argument in $H_2$ uses a single integration slot. The derivative of an inverse matrix $M^{-1}$ is $-M^{-1}M'M^{-1}$. The inverse factors are bounded on the path, and each explicit measure derivative contributes a $\Delta$ slot. The same product argument bounds path derivatives of order $j$ by $O_{L^q}(N^{-j/2})$ on $\mathcal G_N$. This applies through order four for $T$, three for $\mathcal J$ and one for $H_2,K_2$. For fixed weights simply drop parameter derivatives. Taylor's integral remainder proves the two claimed remainder bounds on this event and gives
\[
 \E\left[\mathbf1_{\mathcal G_N}
  \left\{\|H_2(P_N)-H_2\|_F+\|K_2(P_N)-K_2\|_F\right\}\right]
  =O(N^{-1/2}).
\]

Off $\mathcal G_N$ the path itself need not exist. On any retained empirical sample the normalized weights at sample points are at most $N$ and the inverse information norm is at most $N^2$. The first two derivatives of each active log weight are bounded by $\|Z\|$ and $\|Z\|^2$, respectively. Differentiating normalized masses expresses their derivatives in terms of those masses and centered log-weight derivatives. Consequently the endpoint formulas in part 1 are bounded by fixed polynomials in $N$ and $1+\max_i\|Z_i\|$, whose fixed moments grow at most polynomially. For fixed weights the normalized mass bound alone suffices. On failed samples take the zero extension also for all empirical ingredients. The Taylor polynomials at $P$ have bounded fixed moments by part 2. H\"older's inequality and the arbitrarily high probability bound in part 4 therefore make contributions from $\mathcal G_N^c$ smaller than any inverse power required above. This completes the proof. \hfill$\square$

\paragraph{A check using a random denominator.}
With unit arm weights and a bounded scalar kernel $h(o,v)=Y(o)$ depending only on the treated record, $T(P_N)$ is the treated sample mean. Put $\hat p=m/N$, $\hat L=N^{-1}\sum_i A_i^2$. Here $A_i=D_i(Y_i-\bar Y_X)/\hat p$ and
$B_{ij}=-(D_i/\hat p-1)A_j-(D_j/\hat p-1)A_i$.
Because $\sum_i(D_i/\hat p-1)A_i=0$, the empirical contractions are
$H_2(P_N)=-2(n/m)\hat L$ and $K_2(P_N)=2(n/m)\hat L$. UBC therefore \emph{adds} $(n/m)\hat L/N^2$ in this case. Given $m,n\ge2$ and treated variance $\sigma_X^2$, $\E(\hat L\mid m)=N(m-1)\sigma_X^2/m^2$. Direct substitution gives
\[
 \E(\widehat V_{1,U}\mid m)-\frac{\sigma_X^2}{m}
   =-\frac{n\sigma_X^2}{(N-1)m^2},\qquad
 \E(\widehat V_{\rm UBC}\mid m)-\frac{\sigma_X^2}{m}
   =-\frac{n(N+m-1)\sigma_X^2}{N(N-1)m^3}.
\]
For fractions bounded away from zero the latter is of order $N^{-3}$. This special case illustrates why the correction need not decrease variance and why exact unbiasedness does not follow.

\paragraph{Application to the clinical design and software.}
The intercept, independent Gaussian covariates and Bernoulli covariate in Section~6 give the stated exponential moments. The logistic root in the primary clinical study is the generating coefficient vector. For any nonzero $u$, $P[v_{\beta_0}(u^\top Z)^2]>0$ because $v_{\beta_0}>0$ and the design has full population rank. The covariate and treatment law is common across scenarios in the primary study, so the information and arm probability bounds are uniform. The elementary pair scores are bounded even with death penalties, ties, censoring or size-dependent effects. No uniform lower bound on the individual treatment probability is needed. These conditions concern covariance of the fitted statistic. Interpretation as a treatment-standardized causal effect requires the corresponding identification assumptions.

For the supplementary clinical designs in Section~S5.5, the population score root equals the generating coefficient vector under law L with main effects and under law Q with the expanded fit. The main-effects fits under law Q and in design B instead target their respective population logistic risk minimizers. Let $W$ denote the baseline covariates, $e(W)=P(D=1\mid W)$ and $Z=Z(W)$ the fitted design vector. The fitted regressors have all the required exponential moments. In particular, the additional regressors under Q are bounded, and the quadratic term in design B enters only the generating model. The designs have full population rank. For the expanded design, varying the Bernoulli covariate first eliminates its coefficient in any linear identity. Continuity extends the remaining identity to all real $Z_1,Z_3$. Boundedness of the nonlinear terms forces both linear coefficients to vanish. Setting $Z_3=0$ and then $Z_1=0$ eliminates the intercept, square and sine terms, leaving only the interaction, whose coefficient must also vanish.

For $t\ge0$ and $\|u\|=1$, the population logistic risk satisfies
\[
 L(tu)=\E\!\left[\log\{1+\exp(tu^\top Z)\}-e(W)tu^\top Z\right]
 \ge t\,\E\!\left[\min\{e(W),1-e(W)\}|u^\top Z|\right].
\]
The expectation on the right is positive by full rank and $0<e(W)<1$ almost surely. It is continuous in $u$ by integrability of $\|Z\|$, so its minimum on the unit sphere is positive. Thus the risk attains a finite minimum. The logistic Hessian is positive definite at every finite coefficient vector, giving a unique score root and nonsingular information. The finite set of designs permits common bounds on root norms, information eigenvalues and arm probabilities. Under misspecification, Theorem~3U concerns covariance about the fitted statistic's own mean. The working target can still differ from the standardized effect.

The routine \texttt{gpc\_unconditional\_bc} evaluates the two within-arm blocks and one mixed block of $B$. Symmetry doubles the mixed Gram contribution. Complete or quasi-complete separation precludes a finite logistic maximum likelihood estimate \citep{supp-Albert1984}. The implementation screens for separation, boundary probabilities and ill conditioning. In \texttt{pnGPC} 0.6.17 an additional overlap check uses the signed design $M$ with rows $(2D_i-1)Z_i^\top$. If $M^\top w=0$ for some strictly positive $w$, no direction $b$ can have $Mb\geq0$ with any strict inequality, since this would imply $w^\top Mb>0$. The routine projects the absolute logistic residuals onto the orthogonal complement of the columns of $M$ and stops if strict positivity cannot be verified numerically. This conservative check can reject a near-boundary fit. The implementation flags failures rather than returning the theoretical zero extension. The exact-root proof does not bound floating-point error. For example, the same bias rate would follow if the numerical statistic differed from the exact one by $O_{L^2}(N^{-2})$ and the signed covariance differed by $O_{L^1}(N^{-5/2})$, by Cauchy--Schwarz and the $O(N^{-1})$ sampling variance. No such rate is assumed for a fixed solver tolerance. The clinical simulations also flag arm sizes below five. A fixed minimum of five instead of two makes no difference to the asymptotic proof because both counts exceed five on $\mathcal G_N$ for large $N$. The clinical evaluation retained all planned denominators.

For a smooth mapping $g$, the Hessian of $g\circ T$ in two centered directions is
\[
 B_{g\circ T}(o,v)=g'(T)B_T(o,v)+g''(T)[A_T(o),A_T(v)].
\]
Jacobian propagation alone omits the curvature term. Thus the log win odds coverage in Section~6 is empirical evidence for the delta-method implementation. The theorem directly covers the net-benefit vector and its fixed linear contrasts.

\paragraph{The covariance targeted by arm centering.}
Let $p=P(D=1)$, $A=A_P(O)$, $\mu_d=\E(A\mid D=d)$ and $L_{\rm within}=\E\{\Cov(A\mid D)\}$. Since $PA=0$, total covariance gives
\[
 L=L_{\rm within}+p(1-p)(\mu_1-\mu_0)(\mu_1-\mu_0)^\top .
\]
The distinction can occur at first order. Write $G=\partial f(P,b)/\partial b^\top$ at $b=\beta_0$, with one row per estimand, and let $e_0$ select the intercept. The direct contribution $a$ has mean zero in each arm by normalization. Under a correctly specified logistic model,
\[
 \E(DS)=\E\{Z e_{\beta_0}(1-e_{\beta_0})\}=I e_0,
 \qquad \E(DA)=G e_0 .
\]
Consequently $\mu_1=G e_0/p$ and $\mu_0=-G e_0/(1-p)$. It follows that
\[
 L-L_{\rm within}=\frac{(G e_0)(G e_0)^\top}{p(1-p)} .
\] The difference vanishes for fixed weights or when the intercept derivative is zero. The total covariance identity itself does not require correct model specification.

For the arm-centered reference in S5.2 let $\widehat S_d$ denote the sample covariance of the pooled derivative columns $A_i$ within arm $d$, using divisor $n_d-1$, with $n_1=m$ and $n_0=n$. Within each arm the reference contributions equal $(n_d/N)A_i$ up to an arm-specific constant, which centering removes. Thus
\[
 N\widehat V_1=\sum_{d=0}^1(n_d/N)\widehat S_d
 \xrightarrow{p} L_{\rm within}.
\]
For the exact root, the convergence follows by applying the moment bounds in part 5 to the empirical first and second moments of $A_{P_N}$ multiplied by the arm indicators. These are products of the same integrals with bounded indicator factors. Their errors are $O_p(N^{-1/2})$, and the arm fractions converge to positive probabilities. The residual-pair term in S5.2 is $O_p(N^{-2})$ because the residuals are bounded and each arm's sum of squared normalized weights is $O_p(N^{-1})$ by the same bounds. Both arm-centered estimates therefore have the same scaled limit.

For independent labeled sampling, part 2 gives
\[
 T(P_N)-T(P)=N^{-1}\sum_i\{A_P(O_i)-\mu_{D_i}\}
       +(m/N-p)(\mu_1-\mu_0)+O_{L^2}(N^{-1}).
\]
The first sum after division by $N$ has covariance $L_{\rm within}/N$ and is uncorrelated with the count term. Hence inference centered at the marginal target $T(P)$ generally needs both terms. The fixed-arm results of Section~3 use their own sampling and regularity conditions. In particular, the bounded-weight argument there does not establish unconditional validity for untruncated logistic weights. Under Theorem~3U the pooled first-order and signed corrected estimators both estimate $L/N$ to first order. The comparison that isolates the second-order correction holds the pooled first-order term fixed.

\paragraph{Consequences for transformed estimands and studentization.}
Fix a law satisfying Theorem~3U. For a continuously differentiable map $g$ near $T(P)$, put $\psi=g(T(P))$, $\widehat\psi=g(T(P_N))$, $J=g'(T(P))$ and $\widehat J=g'(T(P_N))$. Write $\Omega=JLJ^\top$. The difference between $\Omega$ and $JL_{\rm within}J^\top$ is $p(1-p)vv^\top$ with $v=J(\mu_1-\mu_0)$. Since $0<p<1$, equality holds exactly when $v=0$. For a single contrast this requires only its own projected difference to vanish.

The linear expansion above and the multivariate central limit theorem give $\sqrt N\{T(P_N)-T(P)\}\xrightarrow{d}\mathcal N(0,L)$. The exact-root moment bounds give $N\widehat V_{1,U}\xrightarrow{p}L$ and Theorem~3U gives the same limit for UBC. Thus for either choice $\widehat V$, the delta method and continuous mapping yield
\[
 \sqrt N(\widehat\psi-\psi)\xrightarrow{d}\mathcal N(0,\Omega),
 \qquad \widehat\Omega=N\widehat J\widehat V\widehat J^\top
 \xrightarrow{p}\Omega .
\]
Suppose $\Omega$ has positive diagonal and define $D(M)=\operatorname{diag}(M)$ as a diagonal matrix. With probability tending to one the estimated diagonal is positive. Slutsky's theorem gives
\[
 D(\widehat\Omega)^{-1/2}\sqrt N(\widehat\psi-\psi)
 \xrightarrow{d}\mathcal N(0,R),\qquad
 R=D(\Omega)^{-1/2}\Omega D(\Omega)^{-1/2}.
\]
The corresponding diagonal standardization of $\widehat\Omega$ converges to $R$, even if $R$ is singular. If the signed estimate is indefinite, projection to a nearest correlation matrix in Frobenius norm preserves this limit. Indeed the projection distance is bounded by the distance to $R$, so the triangle inequality gives convergence. Subsequent shrinkage toward the identity by a fraction tending to zero also preserves the limit. These arguments establish first-order validity only. For numerical fits the same conclusions hold if changes from the exact-root statistic and covariance are $o_p(N^{-1/2})$ and $o_p(N^{-1})$, respectively.

\paragraph{A null example with unequal variance limits.}
Let $X$ be Bernoulli with probability $1/2$, $Z=(1,X)^\top$, and let $P(D=1\mid X)$ be $1/4$ at zero and $3/4$ at one. Set $Y(1)=2X-1$, $Y(0)=0$ and use the sign of the treated minus control outcome. The marginal net benefit is zero. The logistic fit is saturated. When all four cells are occupied, each fitted probability equals the treated fraction within its covariate stratum. Thus normalized inverse weighting recovers the pooled stratum proportions and the statistic is $2\bar X-1$. The probability of an empty cell decreases exponentially. The same identity holds for the functional in a neighborhood of the population cell probabilities, giving $A=2X-1$. Hence $p=1/2$, $\mu_1=1/2$, $\mu_0=-1/2$, $L=1$ and $L_{\rm within}=3/4$. The limiting rejection probability for the upper one-sided arm-centered Wald test at level $0.025$ is
\[
 1-\Phi\{z_{0.975}\sqrt{3/4}\}\simeq 0.04481 .
\]

\paragraph{Why the count term vanishes in S1.}
Write $e=e_{\beta_0}(Z)$. In S1 the observed outcome and censoring law conditional on $Z$ is the same in both arms. Correct inverse weighting gives both arms the same joint law $H$ of covariates and recorded outcomes. The log derivatives of the unnormalized treated and control weights in the intercept direction are $e-1$ and $e$. Normalization subtracts the corresponding weighted means, leaving $e-p$ in each arm. For independent $U,U'$ with law $H$, each hierarchical score changes sign when the two records are exchanged. Accordingly
\[
 Ge_0=\E\!\left[\mathbf h(U,U')\{e(U)+e(U')-2p\}\right]=0,
\]
where $e(U)$ uses the covariates in $U$. The multiplier is symmetric. This argument uses equality of the standardized record laws including covariates, a stronger condition than zero marginal net benefit.

\subsection{\texorpdfstring{Proof of Theorem 4\newline (One-Sided and Two-Sided Frontier Monotonicity)}{Proof of Theorem 4 (One-Sided and Two-Sided Frontier Monotonicity)}}\label{app:frontier-monotonicity}
Here $\rho$ refers to the correlation between two selected standardized estimands, not necessarily two elementary kernel coordinates. For fixed $\rho\in(-1,1)$ and $0<\alpha_1<\alpha<1$, the Gaussian-reference FWER is continuous and strictly increasing in the secondary marginal level on $(0,1)$ for either sidedness, since the bivariate density is strictly positive. Its endpoint values are $\alpha_1$ and $1$, so the calibrated secondary level exists uniquely in $(0,1)$.
\paragraph{Part (a): One-Sided Frontier.}
The one-sided two-hypothesis frontier satisfies $1 - \Phi_2(c_1, c_2(\rho); \rho) = \alpha$, where $c_1 = z_{1-\alpha_1}$ is fixed and $c_2(\rho) = z_{1-\alpha_2^{\max}(\rho)}$. Applying implicit differentiation gives:
\begin{equation*}
\frac{\partial c_2(\rho)}{\partial \rho} = -\frac{\partial \Phi_2(c_1, c_2; \rho) / \partial \rho}{\partial \Phi_2(c_1, c_2; \rho) / \partial c_2}.
\end{equation*}
By Plackett's reduction identity \citep{supp-Plackett1954}, $\partial \Phi_2(c_1, c_2; \rho)/\partial \rho = \phi_2(c_1, c_2; \rho) > 0$. By the Leibniz integral rule,
\begin{equation*}
\frac{\partial \Phi_2(c_1, c_2; \rho)}{\partial c_2} = \phi(c_2)\,\Phi\left(\frac{c_1 - \rho c_2}{\sqrt{1 - \rho^2}}\right) > 0.
\end{equation*}
Because $\alpha_2^{\max}(\rho) = 1 - \Phi(c_2(\rho))$, the chain rule establishes strict positivity across the entire open interval:
\begin{equation*}
\frac{\partial \alpha_2^{\max}(\rho)}{\partial \rho} = -\phi(c_2)\frac{\partial c_2(\rho)}{\partial \rho} = \frac{\phi_2(c_1, c_2; \rho)}{\Phi\bigl((c_1 - \rho c_2)/\sqrt{1 - \rho^2}\bigr)} > 0 \qquad \text{for all } \rho \in (-1, 1).
\end{equation*}

\paragraph{Part (b): Two-Sided Centered-Rectangle Frontier.}
For the two-sided centered rectangle $\Phi_2^{\pm}(c_1, c_2; \rho) = \Prob(|Z_1| \le c_1, |Z_2| \le c_2) = 1 - \alpha$, we expand the joint probability over its four boundary vertices:
\begin{equation*}
\Phi_2^{\pm}(c_1, c_2; \rho) = \Phi_2(c_1, c_2; \rho) - \Phi_2(-c_1, c_2; \rho) - \Phi_2(c_1, -c_2; \rho) + \Phi_2(-c_1, -c_2; \rho).
\end{equation*}
Differentiating with respect to $\rho$ using Plackett's identity on each corner and utilizing the bivariate normal symmetry $\phi_2(-c_1, -c_2; \rho) = \phi_2(c_1, c_2; \rho)$ and $\phi_2(-c_1, c_2; \rho) = \phi_2(c_1, -c_2; \rho) = \phi_2(c_1, c_2; \rho)\exp\bigl(-\frac{2\rho c_1 c_2}{1 - \rho^2}\bigr)$ gives:
\begin{equation*}
\frac{\partial \Phi_2^{\pm}(c_1, c_2; \rho)}{\partial \rho} = 2\,\phi_2(c_1, c_2; \rho)\left[1 - \exp\left(-\frac{2\rho c_1 c_2}{1 - \rho^2}\right)\right].
\end{equation*}
Because cutoffs $c_1, c_2 > 0$, the exponent $-\frac{2\rho c_1 c_2}{1 - \rho^2}$ is strictly negative when $\rho > 0$, rendering the bracket strictly positive. It equals zero when $\rho = 0$, and is strictly negative when $\rho < 0$. Differentiating with respect to $c_2$ confirms that $\partial \Phi_2^{\pm} / \partial c_2 > 0$. Implicit differentiation then establishes:
\begin{equation*}
\frac{\partial \alpha_2^{\max}(\rho)}{\partial \rho} = 2\,\phi(c_2)\,\frac{\partial \Phi_2^{\pm}/\partial \rho}{\partial \Phi_2^{\pm}/\partial c_2} > 0 \quad \text{for all } \rho \in (0, 1).
\end{equation*}

For $\rho\in(-1,0)$ the same derivative is negative, and at $\rho=0$ it is zero, since the denominator is strictly positive and the four-corner derivative has precisely these signs. Equivalently, the centered rectangle is invariant in law under a sign change of one Gaussian component, so the secondary level is an even function of $\rho$, strictly increasing in $|\rho|$. This completes both assertions.\hfill $\blacksquare$

\subsection{Proof of Theorems 5 and 6 (Equal-Cutoff Calibration and Strong FWER Control)}\label{app:fwer}
For fixed arm sizes, use the arm-specific projection in Section~3. For independent labeled records with random arm sizes, use the pooled studentization result above under Theorem~3U, with the Jacobian restricted to the tested effects. Both arguments give the following inputs to Theorems~5 and~6. At the actual full-record law $P$ the selected covariance estimator satisfies $N\hat{\bs\Sigma}_{\mathcal Q}\Xto{p}\bs\Sigma_{\mathcal Q}^*$. With $\hat\sigma_k=\sqrt{(\hat{\bs\Sigma}_{\mathcal Q})_{kk}}$ and positive selected marginal limiting variances, Slutsky's theorem gives $\mathbf Z^c\Xto{d}\mathcal N_q(\mathbf0,\mathbf R_{\mathcal Q}(P))$ for the centered selected statistics $Z_k^c=(\hat\psi_k-\psi_k)/\hat\sigma_k$, where coordinates are reindexed within the selected family. This requires neither a nonsingular covariance nor the complete-null law.

For Theorem~5, the joint CLT and delta method for the $q$ selected estimands, together with covariance consistency, yield $\mathbf Z\Xto{d}\mathbf G\sim\mathcal N_q(\mathbf 0,\mathbf R)$ under the global equality null, and $\widehat{\mathbf R}\Xto{p}\mathbf R$. Define $M_{\pm}(\mathbf z)=\max_{1\le k\le q}|z_k|$ and $M_{+}(\mathbf z)=\max_{1\le k\le q}z_k$. For either $b\in\{\pm,+\}$, let $c_\alpha^b(\mathbf R)$ be the $(1-\alpha)$ quantile of $M_b(\mathbf G)$. Its distribution is continuous even when $\mathbf R$ is singular: the event $M_b(\mathbf G)=t$ is contained in a finite union of events that a marginal standard normal variable (or its absolute value) equals $t$. The maximum has a distribution strictly increasing on the interior of its support, since the Gaussian law has full support on its supporting linear subspace and the continuous maximum maps that subspace to an interval. Hence its $(1-\alpha)$ quantile is uniquely determined for $0<\alpha<1$.

Weak convergence of Gaussian laws as the correlation matrices converge, followed by quantile convergence, gives $\widehat c_\alpha^b=c_\alpha^b(\widehat{\mathbf R})\Xto{p}c_\alpha^b(\mathbf R)$ for each $b$. The continuous mapping theorem and Slutsky's theorem then yield
\[
\lim_{N\to\infty}\Prob\{M_b(\mathbf Z)>\widehat c_\alpha^b\mid H_0\}=\alpha,\qquad b\in\{\pm,+\}.
\]
For the one-sided composite global null, write $Z_k^c=(\widehat\psi_k-\psi_k)/\hat\sigma_k$ for the centered statistic. Since $\psi_k\le\psi_{0,k}$ implies $Z_k\le Z_k^c$, we have $M_+(\mathbf Z)\le M_+(\mathbf Z^c)$. The same joint convergence and consistent calibration under the actual data-generating law give $\limsup_{N\to\infty}\Prob\{M_+(\mathbf Z)>\widehat c_\alpha^+\}\le\alpha$. This establishes both assertions of Theorem~5.\hfill $\blacksquare$

For Theorem~6, let $P=(P_X,P_Y)$ (with the treatment probability $p=P(D=1)$ implicit for random arm sizes) be any fixed full-record law satisfying the regularity conditions, with true-null index set $\mathcal T=\mathcal T(P)\subseteq\mathcal Q=\{1,\ldots,q\}$. As in Section~5 of the main manuscript, $\mathbf R(P)=\mathbf R_{\mathcal Q}(P)$ and $\widehat{\mathbf R}=\widehat{\mathbf R}_{\mathcal Q}$ refer to selected, transformed estimands. If $\mathcal T$ is empty, the FWER is zero. Otherwise the joint CLT, delta method, and covariance consistency give
\[
\mathbf Z^c\Xto{d}\mathbf G_P\sim\mathcal N_q(\mathbf0,\mathbf R(P)),\qquad
\widehat{\mathbf R}\Xto{p}\mathbf R(P),
\]
where $Z_k^c=(\hat\psi_k-\psi_k)/\hat\sigma_k$. This joint centered convergence holds without imposing the global null. In particular, for each true two-sided null $Z_k=Z_k^c$, and for each true one-sided null $Z_k\le Z_k^c$. Thus $r_b(Z_k)\le r_b(Z_k^c)$ for $k\in\mathcal T$, where $r_{\pm}(z)=|z|$ and $r_+(z)=z$.

For independent labeled observations with random treatment counts, take $P$ to be the joint law of label and record. The studentization argument in S1 above supplies these same two convergences for the marginal target with pooled first order or UBC under its stated conditions. The remainder of this proof applies verbatim under the same calibration and cutoff assumptions. An arm-centered estimate requires equality of the projected limits or a separate argument.

By the assumed probability convergence of each calibrated cutoff vector to a deterministic finite vector and consistency of $\widehat{\mathbf R}_{\mathcal I}$, the joint Gaussian-reference rejection probability converges to its value at $\mathbf R_{\mathcal I}(P)$ and $\mathbf c^{\,b}(\mathcal I;P)$. This follows from weak convergence of the corresponding Gaussian laws and the fact that the boundary of the rejection event is contained in a finite union of marginal cutoff events of probability zero, even for a singular correlation matrix. Consequently, for each calibrated subset,
\[
\Prob\Bigl(\bigcup_{k\in\mathcal I}\{r_b(G_{P,k})>c_k^{\,b}(\mathcal I;P)\}\Bigr)\le\alpha.
\]
\paragraph{(a) Single-step calibration.}
An erroneous elementary rejection implies that at least one centered statistic for a true null exceeds its full-family reference cutoff. By Slutsky's theorem and the zero-probability boundary property,
\begin{equation*}
\begin{aligned}
\limsup_{N\to\infty}\mathrm{FWER}_P
&\le\Prob\Bigl(\bigcup_{k\in\mathcal T}
 \{r_b(G_{P,k})>c_k^{\,b}(\mathcal Q;P)\}\Bigr)\\
&\le\Prob\Bigl(\bigcup_{k\in\mathcal Q}
 \{r_b(G_{P,k})>c_k^{\,b}(\mathcal Q;P)\}\Bigr)\le\alpha.
\end{aligned}
\end{equation*}
The second inequality uses inclusion of the events under the same centered Gaussian law at $P$. No assertion about the distribution of the true-null subvector being invariant across configurations is needed.

\paragraph{(b) Closed testing.}
Under the closure principle, rejecting any true elementary null requires rejecting the true intersection $H_{0,\mathcal T}=\bigcap_{k\in\mathcal T}H_{0,k}$. Its local test uses $\widehat{\mathbf R}_{\mathcal T}$ and $\widehat{\mathbf c}^{\,b}(\mathcal T)$. By the same argument applied to the true-null subvector,
\begin{equation*}
\begin{aligned}
\limsup_{N\to\infty}\mathrm{FWER}_P
&\le\limsup_{N\to\infty}\Prob_P(\text{reject }H_{0,\mathcal T})\\
&\le\Prob\Bigl(\bigcup_{k\in\mathcal T}
 \{r_b(G_{P,k})>c_k^{\,b}(\mathcal T;P)\}\Bigr)\le\alpha.
\end{aligned}
\end{equation*}
This establishes both parts of Theorem~6 pointwise at every fixed law $P$ satisfying the stated regularity and cutoff conditions, without imposing subset pivotality.\hfill $\blacksquare$

\paragraph{A sole joint claim.}
For the one-sided claim in Section~5, the null is the union of the required marginal nulls. At any fixed law in that union, select one true member $j$. The event $\{\max_{k\in\mathcal C}p_k\le\alpha\}$ is contained in $\{p_j\le\alpha\}$, giving a limiting upper bound of $\alpha$ for asymptotically valid marginal tests. No correlation estimate is needed for this inequality. Under the working Gaussian alternative, symmetry of the centered vector gives the probability of joint success as
\[
 \Phi_{|\mathcal C|}\bigl(\boldsymbol\delta_{\mathcal C}
       -z_{1-\alpha}\mathbf 1\,;\,\mathbf R_{\rm alt,\mathcal C}\bigr).
\]
The closure argument above concerns the intersection of true nulls for separately reportable claims. Requiring rejection of all adjusted tests is a different decision rule.

\section[Delta-Method Derivations for Smooth GPC Estimands]{\texorpdfstring{Delta-Method Derivations for Smooth GPC Estimands}{Delta-Method Derivations for Smooth GPC Estimands}}
\label{app:delta-examples}

{
\subsection{Elementary probabilities and covariance notation}\label{app:elementary-probabilities}

As in Sections~2.3 and~3.4 of the main manuscript, all probabilities below
are defined under the common weighted product law $P_{X,w}\otimes P_{Y,w}$
for a prespecified comparison hierarchy. The four comparison outcomes
(win, loss, tie, and uninformative) are mutually exclusive and exhaustive.
In particular, a tie is a neutral but informative comparison, whereas an
uninformative pair cannot be classified under the specified rule. Write
$\theta_W$, $\theta_L$, $\theta_T$, and $\theta_U$ for their respective
probabilities, and let
\begin{equation}
\label{eq:S_tie_decomposition}
b=\theta_W-\theta_L=\theta_{NB},\qquad
C_U=1-\theta_U,\qquad
\theta_T=C_U-\theta_W-\theta_L.
\end{equation}
Here $C_U$ is the informative-pair fraction. Since
$\theta_W+\theta_L\le C_U$, $|b|\le C_U$. For brevity, set $C=C_U$ below.
We use the three elementary probabilities $(\theta_W,\theta_L,\theta_U)^\top$;
the tie probability is determined by \eqref{eq:S_tie_decomposition}, not an
independent fourth input.

To align with Section~3.4, let $\mathbf U$ be the full $K$-vector of elementary
estimators from Sections~2--3 and S1, $\bs\theta$ its target, and
$\mathbf B\in\R^{3\times K}$ the fixed coordinate-selection matrix for this hierarchy.
Write $\mathbf U_B=\mathbf B\mathbf U=(U_W,U_L,U_U)^\top$,
$\bs\theta_B=\mathbf B\bs\theta=(\theta_W,\theta_L,\theta_U)^\top$, and
\begin{equation*}
\bs\Sigma_B^*=\mathbf B\bs\Sigma_U^*\mathbf B^\top
=(\sigma_{ab}^*)_{a,b\in\{W,L,U\}},\qquad
\hat{\bs\Sigma}_B=\mathbf B\hat{\bs\Sigma}_U\mathbf B^\top.
\end{equation*}
If $K=3$ and only these probabilities are estimated, $\mathbf B=I_3$.
By Theorems~1--2, proved in S1,
\[
\sqrt N(\mathbf U_B-\bs\theta_B)\Xto{d}\mathcal N_3(\mathbf0,\bs\Sigma_B^*),
\qquad N\hat{\bs\Sigma}_B\Xto{p}\bs\Sigma_B^*.
\]
The covariance $\hat{\bs\Sigma}_U$ may be the first-order estimator or its
pair-augmented version described in Section~3.3, both on the estimator
covariance scale. For independent labeled records with random arm sizes, use the pooled first-order or UBC covariance of Section~3.5 and the studentization argument in Section~S1. The Jacobians below are unchanged. The bias bound in Theorem~3U for the elementary covariance does not automatically extend to nonlinear transformations.

For any scalar smooth functional $f(\bs\theta_B)$ defined on an open
neighborhood of the target, let $\mathbf J_f=\partial f/\partial\bs\theta_B^\top$
denote its $1\times3$ Jacobian row. The delta method gives
\begin{equation}
\label{eq:S_delta_scalar}
\begin{aligned}
\sqrt N\{f(\mathbf U_B)-f(\bs\theta_B)\}
&=\mathbf J_f(\bs\theta_B)\sqrt N(\mathbf U_B-\bs\theta_B)+o_p(1),\\
\sigma_f^{*2}&=\mathbf J_f(\bs\theta_B)\bs\Sigma_B^*\mathbf J_f(\bs\theta_B)^\top,\\
\hat\sigma_f^2&=\mathbf J_f(\mathbf U_B)\hat{\bs\Sigma}_B\mathbf J_f(\mathbf U_B)^\top,
\qquad N\hat\sigma_f^2\Xto{p}\sigma_f^{*2}.
\end{aligned}
\end{equation}
Here $\sigma_f^{*2}$ is the variance of the limiting $\sqrt N$-scaled
normal law; $\hat\sigma_f^2$ estimates the leading covariance of the
unscaled estimator. In particular, a Wald statistic uses $\hat\sigma_f$,
not $\sqrt{\sigma_f^{*2}}$ without the factor $N^{-1/2}$. These plug-in
limits do not imply that the actual finite-sample variance always exists
or converges after scaling; the additional $L_2$ control described in
Section~3.4 is needed for that stronger conclusion. The Gaussian limit
may be degenerate, in which case a usual standardized Wald statistic is
not justified by this first-order argument. The strict domain conditions below
ensure that the plug-in functional is well defined with probability tending to
one by consistency; they exclude zero denominators and boundary logarithms.
These are pointwise approximations, not uniform approximations as a denominator
approaches zero.

\subsection{Win ratio and log win ratio}\label{app:win-ratio}

For $\theta_L>0$, the quotient rule for
$\theta_{WR}=\theta_W/\theta_L$ yields
\[
\mathbf J_{WR}(\bs\theta_B)=
\left(\frac1{\theta_L},-\frac{\theta_W}{\theta_L^2},0\right).
\]
Expanding \eqref{eq:S_delta_scalar},
\begin{equation*}
\sigma_{WR}^{*2}=
\frac{\sigma_{WW}^*}{\theta_L^2}
-\frac{2\theta_W\sigma_{WL}^*}{\theta_L^3}
+\frac{\theta_W^2\sigma_{LL}^*}{\theta_L^4}.
\end{equation*}
The log win ratio is defined when both $\theta_W>0$ and $\theta_L>0$.
Differentiating $\log\theta_W-\log\theta_L$ gives
\[
\mathbf J_{\log WR}(\bs\theta_B)=
\left(\frac1{\theta_W},-\frac1{\theta_L},0\right),
\]
and hence
\begin{equation*}
\sigma_{\log WR}^{*2}=
\frac{\sigma_{WW}^*}{\theta_W^2}
-\frac{2\sigma_{WL}^*}{\theta_W\theta_L}
+\frac{\sigma_{LL}^*}{\theta_L^2}.
\end{equation*}
The derivatives with respect to $\theta_U$ are zero identically because
the two estimands depend only on the win and loss probabilities, holding
those probabilities fixed. Their joint sampling variability may nonetheless
depend on the underlying uninformative fraction.

\subsection{Win odds and log win odds}\label{app:win-odds}

Only informative ties contribute half credit to the numerator and denominator
of the win odds. In particular,
\begin{equation*}
\theta_{WO}=g_{WO}(\bs\theta_B)
=\frac{\theta_W+\theta_T/2}{\theta_L+\theta_T/2}
=\frac{C+b}{C-b}.
\end{equation*}
This ratio is defined when $\theta_L+\theta_T/2>0$, equivalently $C-b>0$.
The two partial derivatives with respect to $b$ and $C$, holding the other
fixed, are
\[
\frac{\partial g_{WO}}{\partial b}=\frac{2C}{(C-b)^2},
\qquad
\frac{\partial g_{WO}}{\partial C}=-\frac{2b}{(C-b)^2}.
\]
Since $\partial b/\partial\theta_W=1$,
$\partial b/\partial\theta_L=-1$, and $\partial C/\partial\theta_U=-1$,
the chain rule (with the other elementary coordinates held fixed) yields
\begin{align*}
\frac{\partial g_{WO}}{\partial\theta_W}
&=\frac{2C}{(C-b)^2},\\
\frac{\partial g_{WO}}{\partial\theta_L}
&=-\frac{2C}{(C-b)^2},\\
\frac{\partial g_{WO}}{\partial\theta_U}
&=\frac{2b}{(C-b)^2}.
\end{align*}
Thus $\mathbf J_{WO}=2(C,-C,b)/(C-b)^2$, as in Section~3.4.
The $\theta_U$ derivative incorporates the dependence of the tie
probability on $\theta_U$ through \eqref{eq:S_tie_decomposition}.

For the log win odds, both $C+b>0$ and $C-b>0$ are required, equivalently
$C>|b|$. Since $\log\theta_{WO}=\log(C+b)-\log(C-b)$, its
derivatives with respect to $b$ and $C$ are
\[
\frac{2C}{C^2-b^2},\qquad -\frac{2b}{C^2-b^2},
\]
respectively. The same chain rule gives
\[
\mathbf J_{\log WO}=\frac{2}{C^2-b^2}(C,-C,b).
\]

For clarity in expanding the two quadratic forms, define the limiting
covariance of the net-benefit and uninformative-probability estimators by
\[
v_b^*=\sigma_{WW}^*+\sigma_{LL}^*-2\sigma_{WL}^*,\qquad
s_{bU}^*=\sigma_{WU}^*-\sigma_{LU}^*.
\]
Here $v_b^*$ is the limiting variance of $\sqrt N(\hat b-b)$ and $s_{bU}^*$
is its limiting covariance with $\sqrt N(U_U-\theta_U)$.
Set
\begin{equation*}
A^*(C,b)=(C,-C,b)\bs\Sigma_B^*(C,-C,b)^\top
=C^2v_b^*+2Cb\,s_{bU}^*+b^2\sigma_{UU}^*.
\end{equation*}
The positive sign in the cross term follows from using the uninformative
probability $\theta_U$, not the informative fraction $C$ as the third
coordinate. Then
\begin{equation*}
\sigma_{WO}^{*2}=\frac{4 A^*(C,b)}{(C-b)^4},
\qquad
\sigma_{\log WO}^{*2}=\frac{4 A^*(C,b)}{(C^2-b^2)^2}.
\end{equation*}
For both estimators the cross-covariances with $U_U$ are generally nonzero
and must be retained away from the neutral-effect null.

\subsection{Net benefit and tie-adjusted win probabilities}\label{app:net-benefit}

The ordinary net benefit $\theta_{NB}=b$ is defined over all pairs,
assigning zero to ties and uninformative comparisons. Its Jacobian and limiting
variance are $(1,-1,0)$ and $v_b^*$, respectively. When $C>0$, net benefit
conditional on an informative comparison is
$\theta_{NB}^{\mathrm{inf}}=b/C$. Its Jacobian and limiting variance are
\begin{equation*}
\mathbf J_{NB}^{\mathrm{inf}}=
\left(\frac1C,-\frac1C,\frac{b}{C^2}\right),
\qquad
\sigma_{NB,\mathrm{inf}}^{*2}=\frac{A^*(C,b)}{C^4}.
\end{equation*}
Indeed, $\partial(b/C)/\partial C=-b/C^2$ and
$\partial C/\partial\theta_U=-1$.

For the unconditional tie-adjusted win probability
$\theta_D=\theta_W+\theta_T/2=(C+b)/2$, the Jacobian and limiting variance are
\begin{equation*}
\mathbf J_D=\tfrac12(1,-1,-1),
\qquad
\sigma_D^{*2}=\tfrac14(v_b^*+\sigma_{UU}^*-2s_{bU}^*).
\end{equation*}
This is an all-pair probability with uninformative pairs receiving no credit.
The tie-adjusted win probability conditional on an informative comparison,
defined when $C>0$, is
$\theta_D^{\mathrm{inf}}=\tfrac12(1+b/C)$. Its Jacobian and limiting variance
are
\begin{equation*}
\mathbf J_D^{\mathrm{inf}}=\tfrac12\left(\frac1C,-\frac1C,\frac{b}{C^2}\right),
\qquad
\sigma_{D,\mathrm{inf}}^{*2}=\frac{A^*(C,b)}{4C^4}.
\end{equation*}
Neither of the conditional quantities is necessarily a full-data effect
when uninformative comparisons depend on censoring or missingness.
When all comparisons are informative, $C=1$ and the conditional and
unconditional quantities coincide; the tie-adjusted win probability
equals the DOOR probability for a fully observed ordinal DOOR endpoint \citep{supp-Evans2015}.
If $U_U$ is identically zero, the corresponding local covariance has a
zero third row and column, which is permitted by the multivariate delta method.
The observed absence of uninformative pairs in a particular finite sample
alone does not establish this population structure.

\subsection{Neutral-effect null and proof of Proposition 1}\label{app:neutral-null}

\begin{proposition}[Null vanishing of uninformative sensitivity; restatement of Proposition 1]
\label{app:null_vanishing}
At the neutral-effect null $H_0:b=0$ with $C>0$, the partial derivatives
of win odds, log win odds and the tie-adjusted win probability conditional on
an informative comparison with respect to $\theta_U$, holding $\theta_W$
and $\theta_L$ fixed, are zero.
\end{proposition}

\noindent\emph{Proof.}
At $b=0$, the preceding Jacobian rows reduce to
\begin{equation*}
\begin{aligned}
\mathbf J_{WO}\big|_{H_0}=\mathbf J_{\log WO}\big|_{H_0}
&=\frac{2}{C}(1,-1,0),\\
\mathbf J_{NB}^{\mathrm{inf}}\big|_{H_0}&=\frac1C(1,-1,0),\qquad
\mathbf J_D^{\mathrm{inf}}\big|_{H_0}=\frac1{2C}(1,-1,0).
\end{aligned}
\end{equation*}
All four derivatives with respect to $\theta_U$ vanish. Equivalently,
$A^*(C,0)=C^2v_b^*$ so their limiting variances under the null are
\begin{equation*}
\begin{aligned}
\left.\sigma_{WO}^{*2}\right|_{H_0}
=\left.\sigma_{\log WO}^{*2}\right|_{H_0}
&=\frac{4}{C^2}v_b^*,\\
\left.\sigma_{NB,\mathrm{inf}}^{*2}\right|_{H_0}
&=\frac1{C^2}v_b^*,\qquad
\left.\sigma_{D,\mathrm{inf}}^{*2}\right|_{H_0}=\frac1{4C^2}v_b^* .
\end{aligned}
\end{equation*}
Thus the variance of the uninformative-probability estimator and its
cross-covariances with the win and loss estimators do not enter
\emph{directly through its own derivative} at the neutral null.
The covariance of the two win/loss estimators, including nuisance-weight
estimation effects, and the factor $C$ can still depend on the uninformative
fraction. This proves the proposition; it is not a claim of exact
finite-sample null Gaussianity, absence of bias, or Type I error control
without the additional large-sample conditions of Sections~3--5.
\hfill $\blacksquare$

On their common domains, $b=0$, $\theta_{WR}=1$, $\theta_{WO}=1$,
$\theta_{\log WR}=0$, $\theta_{\log WO}=0$,
$\theta_{NB}^{\mathrm{inf}}=0$, and $\theta_D^{\mathrm{inf}}=1/2$
are equivalent neutral-effect hypotheses for the same hierarchy.
The corresponding upper-tail or lower-tail hypotheses also agree in
direction. By contrast, at $b=0$ the unconditional $\theta_D=C/2$, not
necessarily $1/2$; if uninformative comparisons occur, the fixed
null $\theta_D=1/2$ is not a neutral-effect null. The contrast
$\theta_D-C/2=b/2$ restores neutrality, accounting for estimation of
both terms in that contrast rather than treating $C$ as known.

If $\theta_W=\theta_L>0$, the win ratio and log win ratio have the common
null Jacobian $(1,-1,0)/\theta_L$. Thus, for each of the preceding
equivalent neutral-effect estimands $f$ on its valid domain, its Jacobian
at the null is a positive multiple $a_f(1,-1,0)$ with $a_f>0$.
Assume $v_b^*>0$, and that the same consistent elementary covariance estimator
is propagated for all estimands. Let $\hat\sigma_b^2=(1,-1,0)
\hat{\bs\Sigma}_B(1,-1,0)^\top$. Under the neutral-effect null,
the delta method and covariance consistency imply
\[
\frac{f(\mathbf U_B)-f(\bs\theta_B)}{\hat\sigma_f}
=\frac{U_W-U_L}{\hat\sigma_b}+o_p(1)\Xto{d}\mathcal N(0,1).
\]
This is first-order equivalence of Wald statistics for transformations
of the same hierarchy at a neutral-effect null, not necessarily equality
of their finite-sample Wald statistics or p-values. In particular, such
transformations need not be treated as distinct neutral-effect hypotheses,
as discussed in Sections~2.3 and~4. There is no analogous implication
for transformations of different hierarchy kernels. In a direction of zero limiting variance, normal studentization is not justified.

\subsection{Embedding in the joint delta-method covariance}\label{app:joint-delta}

For the clinical convention in S5.2, every terminal zero is a tie, so $\theta_U=0$ and $C=1$. With $b=\theta_W-\theta_L$ and $|b|<1$, log win odds are $\log\{(1+b)/(1-b)\}$ with derivative $2/(1-b^2)$. Reclassifying some zeros as uninformative leaves $b$ unchanged but changes the scale $C$ and generally the odds. The covariance calculation must follow the prespecified scoring convention.

For several hierarchies or transformations, let $\mathbf B_k$ select the
three probabilities used by the $k$th local transformation $f_k$
($k=1,\ldots,J$; a row can also use fewer coordinates).
The corresponding row of the full $J\times K$ Jacobian is
$\mathbf J_{f_k}(\mathbf B_k\bs\theta)\mathbf B_k$.
For two rows $k,l$, their limiting cross-covariance is
\[
\mathbf J_{f_k}(\mathbf B_k\bs\theta)\mathbf B_k
\bs\Sigma_U^*\mathbf B_l^\top\mathbf J_{f_l}(\mathbf B_l\bs\theta)^\top.
\]
This includes shared elementary probabilities and cross-hierarchy covariance
from the full-record influence contributions in S1. Stack the rows into
$\mathbf J_{\mathbf g}(\bs\theta)$ and use the common elementary covariance:
\[
\bs\Sigma_{\bs\psi}^*=
\mathbf J_{\mathbf g}(\bs\theta)\bs\Sigma_U^*\mathbf J_{\mathbf g}(\bs\theta)^\top.
\]
Its plug-in estimator on the unscaled estimator covariance scale is
\[
\hat{\bs\Sigma}_{\bs\psi}=
\mathbf J_{\mathbf g}(\mathbf U)\hat{\bs\Sigma}_U\mathbf J_{\mathbf g}(\mathbf U)^\top.
\]
For the prespecified family of $q$ tests, with selection matrix
$\mathbf S_{\mathcal Q}$ as in Section~3.4, use
$\hat{\bs\Sigma}_{\mathcal Q}=
\mathbf S_{\mathcal Q}\hat{\bs\Sigma}_{\bs\psi}\mathbf S_{\mathcal Q}^\top$.
By Theorem~3, when the selected marginal limiting variances are strictly
positive, correlations formed from $\hat{\bs\Sigma}_{\mathcal Q}$ converge to
those from $\bs\Sigma_{\mathcal Q}^*$. Neither the full elementary covariance
nor the full transformed covariance is required to be nonsingular.
The separate scalar variance formulas in this section alone do not recover
the cross-covariances needed for simultaneous calibration.
\par}

\section{Numerical Optimization of Unequal Alpha Allocations}
\label{app:numerical-optimization}

{
This section details the Gaussian-reference calibration and the numerical
optimization of the three single-step planning allocations in Section~5.6 of
the main manuscript. We also give the corresponding recalibration for the
optional closed-testing procedure of Section~5.4, illustrated in Section~5.5. Here
$\mathcal Q=\{1,\ldots,q\}$ indexes the prespecified selected hypotheses,
$\alpha_{\mathrm{fam}}\in(0,1)$ is the family level, and
$\bm w=(w_1,\ldots,w_q)^\top\in\Delta_{q-1}$ is a vector of nonnegative
alpha-allocation weights with $\sum_k w_k=1$. These weights are distinct
from the subject-specific weights in Sections~2--3. Write
$\mathbf R_{\mathrm{cal}}$ for the Gaussian-reference correlation matrix,
which is positive semidefinite with unit diagonal, and
$\mathbf R_{\mathrm{alt}}$ for the planning-alternative correlation matrix.
The former may be the consistently estimated selected-family correlation
$\widehat{\mathbf R}_{\mathcal Q}$ from Section~3.4; the latter need not equal it.

\subsection{Calibrating the one-sided frontier}\label{app:one-sided-frontier}

For fixed $\bm w$, let $s=s_{\mathcal Q}$ be the scale of its local levels,
$\alpha_k=sw_k$. Use $c_k(s)=z_{1-sw_k}$, with $c_k=+\infty$
if $w_k=0$, meaning that coordinate is not tested. The full-family
calibration root is
\begin{equation}
\label{eq:S_root_solve}
\mathcal G_{\mathcal Q}(s;\bm w)
=1-\Phi_q\!\left(c_1(s),\ldots,c_q(s);\mathbf R_{\mathrm{cal}}\right)
-\alpha_{\mathrm{fam}}=0.
\end{equation}
Denote its solution by $s_{\mathcal Q}^*(\bm w)$, with dependence
on $\mathbf R_{\mathrm{cal}}$ implicit as in Section~5.6; then
$\bm\alpha(\bm w)=s_{\mathcal Q}^*(\bm w)\bm w$.

\paragraph{Existence, uniqueness and bounds.}
Let $\mathbf G\sim\mathcal N_q(\mathbf0,\mathbf R_{\mathrm{cal}})$ and define
$P_k^+=1-\Phi(G_k)$. Each $P_k^+$ is marginally uniform on $(0,1)$, including
when the joint Gaussian law is singular. The family rejection probability
is $\Pr(V<s)$ for
\[
V=\min_{k:w_k>0}\frac{P_k^+}{w_k}.
\]
Each ratio is continuously distributed and $V$ has no atoms because
$\{V=t\}$ is contained in the union of finitely many events
$\{P_k^+=tw_k\}$ of probability zero. The support of the centered Gaussian
law is a linear subspace, which is connected; $V$ is a continuous
function on this subspace, so its support is the closure of an interval.
Every open subinterval within that interval has positive probability
because its preimage contains a nonempty relatively open set in the
Gaussian support. Thus the distribution of $V$ is continuous and strictly
increasing in the interior of its support. These facts also hold when
$\mathbf R_{\mathrm{cal}}$ is singular.

At $s=\alpha_{\mathrm{fam}}$, the union bound gives reference FWER
at most $\alpha_{\mathrm{fam}}$. At $s=\alpha_{\mathrm{fam}}/\max_k w_k$,
the largest marginal rejection probability alone equals
$\alpha_{\mathrm{fam}}$, so the reference FWER is at least that level.
Continuity and strict increase at its interior quantiles imply existence
and uniqueness of the target root, with
\begin{equation}
\label{eq:S_root_bracket}
\alpha_{\mathrm{fam}}\le s_{\mathcal Q}^*(\bm w)
\le \frac{\alpha_{\mathrm{fam}}}{\max_k w_k}.
\end{equation}
The endpoints can themselves be solutions. All trial marginal significance
levels within the bracket belong to $[0,\alpha_{\mathrm{fam}}]$.
In particular the upper bound involves the \emph{maximum}, not the minimum,
positive weight: the latter can produce local levels greater than one.
Nor need the scalar $s$ be constrained to be at most one for large $q$.

The reference rejection probability is continuous jointly in $s$,
$\bm w$ and the correlation matrix, also on the closed simplex and for
singular Gaussian limits. For example, write it as the probability of
$\bigcup_k\{P_k^+<sw_k\}$; every equality boundary has probability zero,
including at $sw_k=0$. Gaussian weak convergence when the correlation
matrix converges then proves continuity, with the same conclusion for
varying cutoffs. Because the roots are uniformly bounded by
$q\alpha_{\mathrm{fam}}$, taking convergent subsequences and using uniqueness
establishes continuity of $s_{\mathcal Q}^*(\bm w)$ and $\bm\alpha(\bm w)$.
For fixed prospective strictly positive weights and actual-law consistent
correlation estimation this also yields convergence of the exact critical
vector required in Theorem~6. Fixed zero-weight hypotheses may be omitted.
The equal-weight case $w_k=1/q$ recovers the equal-cutoff rule.
Useful analytic checks are: a singleton receives $\alpha_{\mathrm{fam}}$;
under independence and equal weights,
$\alpha_k=1-(1-\alpha_{\mathrm{fam}})^{1/q}$; when all standardized
statistics are identical, $s_{\mathcal Q}^*=\alpha_{\mathrm{fam}}/\max_k w_k$.

\paragraph{Numerical solution and error assessment.}
For a candidate weight vector, compute the upper-tail normal quantiles
(e.g., \texttt{qnorm(local\_alpha, lower.tail=FALSE)} in R) on the
positive-weight coordinates only. Drop zero-weight coordinates and use the
corresponding principal sub-correlation matrix. Evaluate the multivariate
normal acceptance probability in \eqref{eq:S_root_solve}, using an
integration method suitable for the correlation matrix (including a
lower-dimensional singular Gaussian representation if needed).
Check both endpoints in \eqref{eq:S_root_bracket} before applying Brent's
method (\texttt{uniroot}); a singleton or an endpoint solution requires no
interior root search. A reproducible numerical target is an absolute
root-solver tolerance of $10^{-12}$ in the scale $s$, but this is
\emph{not} a bound on the FWER error. Integration error and root error
must be assessed separately. Use sufficiently accurate, reproducible
integration (e.g., fixed randomization for randomized quadrature within
the search), refine ambiguous endpoint signs rather than extending to an
invalid bracket, and independently reevaluate the final allocation at a
tighter integration tolerance. Report the reference FWER discrepancy,
integration error estimate, root-search status and any fallback.
Estimated integration errors should not be presented as rigorous upper
bounds unless the numerical method supplies such bounds.

Exact reference calibration is a mathematical equality; a numerical result
within a tolerance is only approximate. For conservative calibration one
can select a slightly smaller scale for which a validated upper bound
on the reference FWER is at most $\alpha_{\mathrm{fam}}$. Alternatively,
for asymptotic use, numerical errors must vanish sufficiently that
the computed cutoffs converge to the limiting calibrated cutoffs.
A fixed positive integration discrepancy by itself does not establish
the exact or asymptotic guarantees of Theorems~5--6. If integration or
root-finding fails, the weighted-Bonferroni fallback
$\alpha_k=\alpha_{\mathrm{fam}}w_k$ controls the family error whenever
the marginal tests are valid, regardless of dependence. It need not be
on the exact frontier, so it must be flagged and not described as an
exact reference-calibrated allocation. For example, if an optimization
uses this fallback for a candidate, its planning powers must be evaluated
at the actual fallback levels. Comparisons intended to be on the exact
frontier should be restricted to successfully calibrated candidates; if
the fallback is used for the final design, recheck its power constraint
and report any loss of power.

In the three-endpoint planning calculation, two perfectly negatively correlated Gaussian scores have disjoint upper rejection events at positive cutoffs. Their union probability is the sum of their marginal levels. With a third score, add its marginal level and subtract its two pairwise overlap probabilities. The triple overlap is zero. This check preserves the designated priority endpoint.

We used \texttt{pnGPC} 0.6.17 in R \citep{supp-RCore2025}. For regular bivariate and trivariate Gaussian and Student-$t$ probabilities, the default engine uses native C++ quadrature. The R reference engine uses TVPACK in \texttt{mvtnorm} \citep{supp-GenzBretz2009}. The planning and calibration functions signal an error if numerical verification fails. They do not automatically substitute Bonferroni levels. When all three absolute pairwise correlations exceed $0.9999$, we integrate the derivative of the Gaussian or Student-$t$ probability along the path $(1-t^2)ss^\top+t^2\mathbf R$, $0\le t\le1$, where $s_j=\operatorname{sign}(R_{1j})$. For the Student-$t$ reference we average the Gaussian derivative over the common random scale. For these triples and other three-score matrices with determinant below $10^{-7}$, we check finite critical values by conditioning on one score and splitting the integral near the conditional transitions. A discrepancy above $10^{-6}$ in the reference probability stops calibration. Exact duplicates and opposites admit direct lower-dimensional reduction. The feasible maximum-mean-power candidate retained in the clinical search addresses a different problem, namely failure to find a better feasible priority allocation. Section~S5 describes how we handled failed calibrations in the simulations.

\paragraph{Numerical rank.}
Three distinct scores can lie in a plane even when no two scores coincide. For a valid three-score correlation matrix, we treat eigenvalues within $8\epsilon_{\rm mach}\|\mathbf R\|_2$ of zero as numerical zeros, where $\epsilon_{\rm mach}$ denotes machine precision. This rank check precedes the full-rank integration described above. It preserves the hypothesis labels and adds no positive eigenvalue floor. Exact copies and opposites still admit direct reduction.

At rank two, normalize the rows of the two-column spectral factor to unit length. After rotation, write the scores as $X$ and $a_jX+b_jY$ for $j=2,3$, where $(X,Y)$ is a spherical Gaussian or bivariate Student-$t$ vector with identity scale. Conditional on $X=x$, the two remaining inequalities bound $Y$ by straight lines. Split the range $x\le c_1$ at their intersection when it lies in that range. On each interval the active bounds are fixed, so differences of bivariate probabilities give the acceptance probability. At rank one a single common variate suffices.

For an independent check at positive finite cutoffs, let $d_j$ be the unit directions of the scores and $e(\phi)=(\cos\phi,\sin\phi)^\top$. Set
\[
 m(\phi)=\max\left\{0,\max_j d_j^\top e(\phi)/c_j\right\}.
\]
For two-sided tests include both signs of each direction. Average the radial survival probability at $1/m(\phi)$ over the uniform angle, taking the contribution as zero when $m(\phi)=0$. At radius $r$ the survival probability is $\exp(-r^2/2)$ for the Gaussian reference and $(1+r^2/\nu)^{-\nu/2}$ for the Student-$t$ reference with $\nu$ degrees of freedom. The same $10^{-6}$ probability tolerance applies. This numerical reduction is distinct from the optional shrinkage in Section~5.2.

\subsection{Recalibration within a closed-testing intersection}\label{app:intersection-recalibration} Under closure, rejection of an elementary hypothesis requires rejection of every intersection containing it \citep{supp-Marcus1976}.

The preceding argument extends to a nonempty intersection
$\mathcal I\subseteq\mathcal Q$ in Section~5.5. Retain the full-family
relative weights $w_k$ without renormalizing, define
$W_{\mathcal I}=\sum_{k\in\mathcal I}w_k$ and
$M_{\mathcal I}=\max_{k\in\mathcal I}w_k$, and use the principal
sub-correlation matrix $\mathbf R_{\mathrm{cal},\mathcal I}$.
If $W_{\mathcal I}>0$, the root $s_{\mathcal I}^*$ solves
\[
1-\Phi_{|\mathcal I|}\!\left(
\{z_{1-s_{\mathcal I}^*w_k}\}_{k\in\mathcal I};
\mathbf R_{\mathrm{cal},\mathcal I}\right)=\alpha_{\mathrm{fam}},
\]
with inactive coordinates omitted. The correct bracket in the original
weight scale is
\begin{equation*}
\frac{\alpha_{\mathrm{fam}}}{W_{\mathcal I}}
\le s_{\mathcal I}^*(\bm w)
\le\frac{\alpha_{\mathrm{fam}}}{M_{\mathcal I}}.
\end{equation*}
This follows from the same union and largest-marginal bounds. For a
positive-weight singleton both endpoints are equal and its local level is
$\alpha_{\mathrm{fam}}$. If $W_{\mathcal I}=0$ there can be no rejection
at any scale, so there is no positive-level calibration root; the
protocol should omit any hypothesis for which a confirmatory claim is ruled out in advance.
For $W_{\mathcal I}>0$, the weighted-Bonferroni intersection fallback is
$\alpha_k(\mathcal I)=\alpha_{\mathrm{fam}}w_k/W_{\mathcal I}$.

The implementation in S5.3 uses normalized restricted weights $w_{k,\mathcal I}=w_k/W_{\mathcal I}$ when $W_{\mathcal I}>0$. Its scale is $W_{\mathcal I}s_{\mathcal I}^*$, giving exactly the same local levels and reducing the bracket to $[\alpha_{\rm fam},\alpha_{\rm fam}/\max_k w_{k,\mathcal I}]$. For an all-zero intersection the study specifies a separate equal allocation. This convention does not solve the zero-weight equation. A zero-weight hypothesis cannot itself trigger the full-family test. Such a hypothesis can nevertheless be rejected under closure. For example, with relative weights $(1,0,0)$, success on the first endpoint can reject all intersections containing it. Under the equal-allocation rule, the second endpoint can then be rejected if the tests of $H_2\cap H_3$ and $H_2$ both reject.

For two-sided calibration, substitute $P_k^{\pm}=2\{1-\Phi(|G_k|)\}$
for $P_k^+$ and use both sides of the centered Gaussian rectangle with
critical value $z_{1-sw_k/2}$. The $P_k^{\pm}$ are marginally uniform,
so the same proof of uniqueness and brackets applies. The planning
objectives below remain one-sided, as in Section~5.6.

When the same Gaussian law and its submatrices are used and all
calibrations are exact, at the full-family scale the subfamily rejection
event is contained in the full-family rejection event.
Therefore $s_{\mathcal I}^*(\bm w)\ge s_{\mathcal Q}^*(\bm w)$
and every local level for a retained hypothesis is at least as large as
its full-family level, as in Section~5.5. This proves the stated weak
dominance of the exact closed-testing procedure over the corresponding
single-step rule; it does not necessarily extend to a mixture of exact
calibrations and fallbacks. To evaluate closed-testing planning power,
apply all the local intersection tests and the closure rule to the
\emph{same} simulated alternative Gaussian vector, or integrate the resulting
joint rejection regions. The single-step power formulas below must not
be substituted for probabilities of closed-testing elementary rejections.

\subsection{Planning objectives and numerical searches}\label{app:planning-objectives}

For a prespecified planning alternative, define the signed effects
$\delta_k=\sqrt N(\psi_{k,A}-\psi_{0,k})/\sigma_{k,A}^*$ as in Section~5.6,
using the limiting marginal standard deviation under $A$. The working
alternative distribution is $\mathbf Z^{\mathrm{alt}}\sim
\mathcal N_q(\bs\delta,\mathbf R_{\mathrm{alt}})$.
For $0<\alpha_k<1$, write $c_k=z_{1-\alpha_k}$.
The one-sided marginal and mean planning rejection probabilities are
\[
\pi_k(\alpha_k)=\Phi(\delta_k-c_k),\qquad
\bar\pi(\bm\alpha)=q^{-1}\sum_{k=1}^q\pi_k(\alpha_k),
\]
with $\pi_k(0)=0$. The disjunctive criterion is
\begin{equation}
\label{eq:S_disjunctive}
\pi_{\mathrm{any}}(\bm\alpha)
=1-\Phi_q\!\left(c_1-\delta_1,\ldots,c_q-\delta_q;\mathbf R_{\mathrm{alt}}\right).
\end{equation}
The mean criterion is the expected proportion of rejections and does not
require $\mathbf R_{\mathrm{alt}}$ except through any effect specification;
the disjunctive criterion does depend on the alternative correlation.
If the planning scenario includes true nulls, these criteria describe
rejections rather than necessarily correct rejections. To assess rejection
of at least one truly false hypothesis, restrict the disjunctive event to
the false-null subset. The empirical application uses the exploratory
truncated observed effects $\max(Z_k,0)$ and the empirical correlation
as specified in the main manuscript; these are not the general prospective
planning parameters.

All three exact-frontier objectives are continuous on the closed simplex,
including zero-weight faces, because the calibrated allocation is continuous
and Gaussian-reference probabilities are continuous at the limiting cutoffs.
Consequently the two unconstrained objective maxima exist on this compact
domain. The clinically constrained feasible set is also closed and nonempty
(it contains a maximum-mean-power solution for any $0<\eta\le1$);
hence its maximum exists, though maximizers need not be unique.

For numerical interior search use $\vartheta_q=0$ and the softmax map
\begin{equation*}
w_k(\bs\vartheta)=\frac{\exp(\vartheta_k-t)}
{\sum_{j=1}^q\exp(\vartheta_j-t)},\qquad
t=\max_{1\le j\le q}\vartheta_j .
\end{equation*}
Subtracting $t$ is algebraically immaterial and avoids exponential
overflow. The map covers the open simplex when $q>1$, not its boundary;
for $q=1$ the unique allocation is trivial. In a search for the
closed-simplex optimum, include faces (particularly the vertices and,
for small families, searches on lower-dimensional faces) separately.
Alternatively, a positive lower bound $w_k\ge\varepsilon$ with
$q\varepsilon\le1$ restricts the search to a compact interior domain,
but changes the optimization problem. Interior softmax searches alone
are approximations to the closed-simplex problem and do not certify an optimum.

\paragraph{Allocation 1: maximum mean planning power.}
Use a derivative-free algorithm such as Nelder--Mead to minimize
$-\bar\pi(\bm\alpha(\bm w(\bs\vartheta)))$, recalibrating every candidate via
\eqref{eq:S_root_solve}. Use reproducible multiple starts, including
the equal-weight start and dispersed or priority-favoring weights;
retain the best successfully recalibrated candidate, including eligible
boundary candidates. Denote its weight vector by $\bm w_{\mathrm{num}}^{\mathrm{pow}}$
and its mean power by
\[
\bar\pi_{\mathrm{num}}^{\max}=\bar\pi(\bm\alpha(\bm w_{\mathrm{num}}^{\mathrm{pow}})).
\]
This is a numerical reference for the second allocation, not a certificate
of the theoretical maximum $\bar\pi^{\max}$.

\paragraph{Allocation 2: clinically prioritized, power-retaining.}
For a prespecified priority coordinate $p$ and retention fraction
$\eta\in(0,1]$, solve the calibrated problem in Section~5.6,
\[
\max_{\bm w\in\Delta_{q-1}}\alpha_p(\bm w)
\quad\text{subject to}\quad
\bar\pi(\bm\alpha(\bm w))\ge\eta\,\bar\pi^{\max}.
\]
In the numerical search, using the best mean-power reference, set
$T_\eta=\eta\bar\pi_{\mathrm{num}}^{\max}$ and minimize the
quadratic exterior-penalty objective
\begin{equation*}
\mathcal L_\kappa(\bs\vartheta)=
-s_{\mathcal Q}^*(\bm w(\bs\vartheta))w_p(\bs\vartheta)
+\kappa\bigl[ T_\eta-\bar\pi(\bm\alpha(\bm w(\bs\vartheta)))\bigr]_+^2,
\end{equation*}
where $[x]_+=\max(x,0)$ and $\kappa>0$ is a finite penalty
(e.g., $10^6$). The application targets $\eta=0.99$.
Use multiple starts, including the numerical mean-power solution,
and check explicitly the feasible faces when zero weights are permitted.
A finite penalty allows a positive shortfall and minimizing its value
does not certify feasibility or global optimality. Accordingly, after
recalibrating the candidates at the final numerical accuracy, screen
them for the actual mean-power retention condition and choose the
largest $\alpha_p$ among the feasible candidates, rather than selecting
solely by the penalized objective value. If using a prescribed
feasibility tolerance $\epsilon_{\mathrm{pow}}\ge0$, report both the
shortfall and the tolerance:
\[
d_{\mathrm{pow}}=\bigl[T_\eta-\bar\pi(\bm\alpha)\bigr]_+,
\qquad
r_{\mathrm{pow}}=\frac{\bar\pi(\bm\alpha)}{\bar\pi_{\mathrm{num}}^{\max}}.
\]
A candidate with $0<d_{\mathrm{pow}}\le\epsilon_{\mathrm{pow}}$
is only approximately feasible, not an exact retention of fraction $\eta$.
Keep the numerical mean-power solution itself as a feasible candidate
(at a common verified calibration accuracy); if no other candidate
passes the constraint, return that solution. An equal-weight fallback is
not necessarily feasible for the power constraint.
If tighter numerical recalibration changes the reference power,
recompute $T_\eta$ and check the constraint again. In all cases,
retention relative to the numerical reference does not certify retention
relative to the true global maximum if it has not been attained.

\paragraph{Allocation 3: maximum disjunctive planning power.}
Use the same recalibration and multistart or face-search procedure as
Allocation~1, replacing its objective by
$-\pi_{\mathrm{any}}(\bm\alpha(\bm w))$ from \eqref{eq:S_disjunctive}.
Evaluate the alternative Gaussian probability under $\mathbf R_{\mathrm{alt}}$
at the cutoffs determined using $\mathbf R_{\mathrm{cal}}$; calibrating
against the alternative instead would generally change the family error
budget. As with mean power, an optimum may allocate all alpha to a subset
of the hypotheses, and a numerical solution is not a global certificate.

\paragraph{Optional interior stationarity diagnostics.}
At a positive, interior allocation with a positive-definite reference
matrix, let $F(\bm\alpha)=1-\Phi_q(\mathbf c;\mathbf R_{\mathrm{cal}})$.
Differentiating the Gaussian rectangle probability gives
\begin{align*}
\frac{\partial F}{\partial\alpha_k}
&=\Pr(\mathbf G_{-k}\le\mathbf c_{-k}\mid G_k=c_k)>0,\\
\pi_k'(\alpha_k)&=\frac{\phi(c_k-\delta_k)}{\phi(c_k)}
=\exp(\delta_k c_k-\delta_k^2/2).
\end{align*}
Here $\phi$ denotes the standard normal density and inequalities in
vectors are componentwise. The first derivative results from the
boundary density $\phi(c_k)$ times a conditional probability and
$dc_k/d\alpha_k=-1/\phi(c_k)$. Any positive-level allocation on
$F(\bm\alpha)=\alpha_{\mathrm{fam}}$ is represented by
$\bm w=\bm\alpha/\sum_k\alpha_k$. Therefore an interior mean-power
local maximizer obeys the necessary Lagrange-multiplier condition
\[
\frac{\pi_k'(\alpha_k)}{q}
=\nu\frac{\partial F}{\partial\alpha_k},\qquad k=1,\ldots,q,
\]
for a common multiplier $\nu$. For a positive-definite
$\mathbf R_{\mathrm{alt}}$, the analogous disjunctive derivative is
\[
\frac{\partial\pi_{\mathrm{any}}}{\partial\alpha_k}
=\frac{\phi(c_k-\delta_k)}{\phi(c_k)}
\Pr\!\left(\mathbf Z_{-k}^{\mathrm{alt}}\le\mathbf c_{-k}
\mid Z_k^{\mathrm{alt}}=c_k\right).
\]
Replacing $\pi_k'/q$ by that derivative yields the corresponding
necessary condition for an interior disjunctive optimum. These are
optional numerical diagnostics, not sufficient global optimality
conditions, and must not be imposed where a face or singular correlation
makes the objective nondifferentiable.

\subsection{Reporting, implementation and confirmatory interpretation}\label{app:reporting}

Report the achieved local levels, reference FWER and numerical calibration
diagnostics, mean and (if optimized) disjunctive planning probabilities,
clinical power-retention ratio and absolute shortfall, convergence codes,
the optimization starts and any boundary search, and whether a fallback
was used. Section~S5.3 describes the search used for the simulation study. The synthetic application uses the constrained search over local levels described below.

Finally, successful exact Gaussian-reference calibration of each candidate
does not establish the FWER of a selection rule that chooses among
candidates using observed unblinded test statistics. Confirmatory use
requires prospective weights (including design or independent pilot
information) or another rule justified by the cutoff convergence and
actual-law correlation assumptions in Theorem~6. The exploratory application
weights estimated from the same outcomes do not acquire confirmatory
validity from numerical calibration alone.

\paragraph{Reproducing Section~7 in R.}
With \texttt{pnGPC} 0.6.17 and the packages \texttt{mvtnorm}, \texttt{nloptr} and \texttt{survival} installed, the following commands reproduce Tables~7--13 and Figures~3--8 from the bundled synthetic cohort.
\begin{lstlisting}
library(pnGPC)
data(synthetic_attribute)
fit7 <- gpc_application(synthetic_attribute)
tables <- gpc_application_tables(fit7)
paths <- gpc_application_figures(fit7, directory = "section7-figures")
\end{lstlisting}
Each element of \texttt{tables} corresponds to one printed table. Use \texttt{formatted = FALSE} in the table function for unrounded numerical results. The figure function writes six PDF files and returns their paths. To repeat the example, choose a fresh directory or specify \texttt{overwrite = TRUE} to replace existing figures. These functions use deterministic integration. The separate 500,000-draw check reported in Section~7.6 uses \texttt{application/analysis.R} in the Supplementary Reproducibility Materials. The companion Shiny application uses these functions for the same fixed cohort. This analysis uses unweighted first-order covariance and retains the Gaussian integration and constrained optimization described below.

\paragraph{Checks for the synthetic application.}
For a fixed priority hypothesis with one-sided Gaussian $p$-value $p_p$, the planning convention in Section~7 gives $\delta_p=\max\{0,\Phi^{-1}(1-p_p)\}$. Its marginal power at level $a$ is $\Phi(\delta_p-z_{1-a})$, strictly increasing in $a$ for a finite mean. Dunnett and equal Gaussian calibration agreed for identical inputs and common draws. We used the same planning law and counting of repeated endpoints for both optimized allocations.

We used the 611 rows of \texttt{synthetic\_attribute\_subject\_level.csv}. All 414 participants without a first hospitalization were followed for that outcome until death or month 30. For earlier observed deaths the earlier death loses. Resolve surviving pairs by lower \texttt{cvh\_count}, lower \texttt{ntprobnp} or higher \texttt{sixmwd} in the order specified. The 25,136 unresolved pairs entering NT had no NT ties. The identical scores of C and C$^+$ reduce the integration dimension to three in Strategy~1 and two in Strategy~2. They share a cutoff and enter both the ordered tests and mean power twice. For a sensitivity analysis we used one copy in each family. These calculations condition on the observed score equality.

Let $x_i,y_j$ be the centered row and column averages of the vector score and $r_{ij}$ the doubly centered residual. The projection covariance is $\sum_i x_ix_i^\top/[m(m-1)]+\sum_j y_jy_j^\top/[n(n-1)]$. Under independent empirical resampling of subjects within each arm, the exact conditional bootstrap covariance is
\[
 m^{-2}\sum_i x_ix_i^\top+n^{-2}\sum_j y_jy_j^\top+
 (mn)^{-2}\sum_{ij}r_{ij}r_{ij}^\top .
\]
This follows from the unweighted projection identity in S1 with both empirical arm laws fixed. The bootstrap covariance is a diagnostic. Only the projection estimate enters calibration.

For the synthetic application in Section~7, we used the TVPACK bivariate and trivariate normal integrals in \texttt{mvtnorm}. We maximized weighted mean marginal power over local levels scaled by $0.025$ using sequential quadratic programming with analytic gradients. The weights in this mean are the label multiplicities divided by $q$. For $d$ active coordinates we used the equal start and $2d$ starts proportional to $e_j+c\mathbf 1$ with $c=0.1,0.7$, calibrated to the frontier. We checked all faces and vertices. For CPU, starts included the mean-power candidates and perturbed boundary solutions. On each proper face even the upper bound obtained by giving each retained coordinate the full family level fell below the retention target. We recalibrated candidates by a common scale, checked feasibility to $10^{-10}$ in mean power and verified the interior stationarity equations. These are numerical solutions. Conditioning on one normal coordinate independently verified the reference probabilities. The simulation study instead supplemented the multistart Nelder--Mead search with a boundary profile (S5).

For Holm and truncated Hochberg, partition each distinct marginal $p$-value axis at all critical levels of the procedure. Within a resulting cell, each coordinate has a fixed comparison against every critical level. Coordinates in the same interval are interchangeable in the ordered tests, so one interior representative determines the rejection set. We replicated duplicate coordinates before testing and summed the corresponding cell probabilities by inclusion--exclusion of Gaussian rectangle probabilities. Boundaries have zero marginal probability. We checked Table~11 with 500,000 common four-dimensional standard-normal vectors transformed by the Cholesky factor of the common correlation matrix (Mersenne--Twister, seed 20261114). The same centered vectors also checked the fixed-cutoff global-null reference. A simulated probability has Monte Carlo standard error at most $0.00071$. We applied each threshold to its own column.

For Table~13, shrink the correlation on the distinct coordinates, retain the original relative CPU levels and duplicate each repeated coordinate after recalibration. Thus independence at $\lambda=1$ refers to distinct scores only.

Let $q$ count the original hypothesis labels and $d$ the distinct score vectors in a strategy. Write $a_j$ for the local level shared by all labels with score $j$. Under the Gaussian reference, these labels have the same rejection event. On the path $\mathbf R_d(\lambda)=(1-\lambda)\widehat{\mathbf R}_d+\lambda\mathbf I_d$, the probability of no rejection at $\lambda=1$ therefore factors over the $d$ distinct scores. For fixed relative CPU levels $w_j$ and common scale $s$, solve
\[
 \prod_{j=1}^{d}(1-s w_j)=1-\alpha_{\rm fam},
 \qquad a_j=s w_j .
\]
Each factor occurs once, even when its score enters the mean planning power twice. Equal levels give $a_j=1-(1-\alpha_{\rm fam})^{1/d}$. The exponent is $1/q$ when all $q$ Gaussian coordinates are independent. This product formula does not apply to a multivariate Student-$t$ reference with a shared random denominator. Table~13 uses the unequal CPU levels and reports $\alpha_{\rm fam}/q$ separately for Bonferroni over the original labels. For sensitivity analysis, freeze the relative weights and recalibrate the common scale at each grid point. Report the first loss of rejection and any subsequent reversals separately for each path, including any reoptimized path. Theorem~4 holds one local level fixed in a two-endpoint family and does not establish monotonicity for general matrix paths.
\par}

\section{Blinded Relabeling and EM Mixture Sensitivity}
\label{app:blinded-em}

\subsection{Blinded relabeling algorithm for Procedure B}\label{app:relabel-algorithm}
For Procedure B in Section~8 of the main manuscript, proceed as follows.

\begin{enumerate}
\item Create a pooled analysis dataset containing all outcomes, censoring indicators, baseline covariates required by the endpoint kernels, and design strata, but remove the actual treatment labels.
\item Draw pseudo-treatment labels according to the trial randomization design, preserving the applicable block and stratum restrictions and any fixed arm counts.
\item Keep the endpoint definitions, tie margins and censoring rules fixed. For assignment $b$, refit the analysis weights, recompute the $K$ elementary estimates and apply the prespecified transformations and selection. Recompute the standard errors for the $q$ tested effects and form $Z_k^{(b)}=(\widehat\psi_k^{(b)}-\psi_{0,k})/\widehat\sigma_k^{(b)}$ for $k=1,\ldots,q$.
\item Repeat Steps 2--3 for a total of $B\geq 2$ independent draws from the randomization design. Estimate $\widehat{\mathbf R}_{\mathrm{relab}}$ by correlating the $q$ columns of the $B\times q$ matrix $(Z_k^{(b)})_{b,k}$ across assignments. If a fit fails, a statistic is undefined, a standard error is nonpositive or a column is constant, report the failure and use the prespecified fallback, such as Bonferroni testing of valid marginal tests. Do not discard assignments or hypotheses.
\item Project the estimate to the nearest positive-semidefinite correlation matrix when numerical rounding or redundant hypotheses produce a small negative eigenvalue. Record the minimum eigenvalue and the magnitude of the repair.
\item Apply any prospectively specified sensitivity shrinkage, $\mathbf R^{\mathrm{use}}=(1-\lambda)\widehat{\mathbf R}_{\mathrm{relab}}+\lambda\mathbf I$, and freeze $\mathbf R^{\mathrm{use}}$ before treatment unblinding.
\item Calibrate local intersection tests and alpha allocations from the frozen matrix using the prespecified Gaussian or working Student-$t$ reference in Remark~3 of the main manuscript. If numerical boundary shrinkage is required, specify and apply it before freezing the calibration matrix. Distinguish this numerical adjustment from the blinded-correlation sensitivity shrinkage. No correlation tuning is permitted after reviewing treatment-specific effects.
\end{enumerate}

The number of replicates $B$, random-number seed, stratification variables, positive-semidefinite repair, shrinkage rule, and freezing time point should be specified in the statistical analysis plan.

\subsection{Conditional covariance of blinded relabeling}\label{app:relabel-covariance}
Condition on the complete label-stripped records $z_1,\ldots,z_N$, including covariates and censoring indicators. Write $\E_\pi$ and $\Cov_\pi$ for moments over the assignments. For complete randomization, let $D_i^\pi$ indicate membership in a uniform subset of size $m$, let $n=N-m$, and set $p_N=m/N$, $q_N=1-p_N$. Suppose $p_N\to p\in(0,1)$. Sampling without replacement makes the two pseudo-arms complementary. Their common marginal record law is the pooled empirical distribution $H_N$. Under independent sampling from arm laws $F,G$, its population limit is the pooled mixture $H=pF+(1-p)G$.

\paragraph{The two projections.}
First consider the unweighted statistic for a bounded vector kernel $\mathbf h$ of fixed dimension. Put $h_{ij}=\mathbf h(z_i,z_j)$, assigning bounded values on the unused diagonal. Define
\[
 \theta_N=N^{-2}\sum_{i,j}h_{ij},\qquad
 x_i=N^{-1}\sum_j h_{ij}-\theta_N,\qquad
 y_i=N^{-1}\sum_j h_{ji}-\theta_N .
\]
Let $r_{ij}=h_{ij}-\theta_N-x_i-y_j$, $u_i=D_i^\pi-p_N$ and
$b_i=q_Nx_i-p_Ny_i$. Both the row and column sums of $r$ vanish. Expanding the two arm indicators gives the exact identity
\[
 \begin{aligned}
 U^\pi&=\frac1{mn}\sum_{ij}D_i^\pi(1-D_j^\pi)h_{ij}\\
 &=\theta_N+\frac1{Np_Nq_N}\sum_i u_i b_i
       -\frac1{mn}\sum_{ij}u_i u_j r_{ij}.
 \end{aligned}
\]
The last term need not be centered. Its conditional second moment is $O(N^{-2})$. To see this, expand the squared norm of the double sum and group the four indices by their pattern of equalities. For each pattern the expectation of the product of the four $u$'s is constant by exchangeability and bounded by one. By inclusion--exclusion the sum of the inner products $r_{ij}^\top r_{kl}$ for each pattern is a finite linear combination of unrestricted sums with specified indices identified. Any index appearing only once sums out by the zero row or column sums. All surviving sums have at most two free indices and are $O(N^2)$ by boundedness. Division by $m^2n^2$ gives the claim.

Since $\Var_\pi(D_i^\pi)=p_Nq_N$ and $\Cov_\pi(D_i^\pi,D_j^\pi)=-p_Nq_N/(N-1)$ for $i\ne j$, the linear term and Cauchy--Schwarz give
\begin{equation*}
 N\Cov_\pi(U^\pi)=
 \frac{1}{p_Nq_N}\frac1{N-1}\sum_i b_i b_i^\top+O(N^{-1/2}).
\end{equation*}
Here $\sum_i b_i=0$. Write $g_X(z)=\int\mathbf h(z,u)\,dH(u)$ and $g_Y(z)=\int\mathbf h(u,z)\,dH(u)$. With independent records from the two arm laws, the empirical projection moments converge in probability to their pooled counterparts. Indeed, expanding them gives averages of bounded products over at most three record indices. Repeated indices contribute $O(N^{-1})$, terms on disjoint index sets are independent, and the fractions of the distinct-index arm patterns converge to the corresponding mixture probabilities. Hence
\[
 \bs\Sigma_{\rm relab}^*
 =\frac{\Cov_{Z\sim H}\{(1-p)g_X(Z)-p g_Y(Z)\}}{p(1-p)} .
\]
For antisymmetric scores $g_Y=-g_X$, recovering $\Cov_H(g_X)/\{p(1-p)\}$. For $\mathbf h(z,u)=z$ with bounded scalar records, the statistic is the pseudo-treated mean and the limit is $(1-p)\Var_H(Z)/p$. The first projection alone with the antisymmetric scaling would give the wrong answer.

For $g=(1-p)g_X-pg_Y$ the mixture identity remains useful,
\[
 \Cov_H(g)=p\Cov_F(g)+(1-p)\Cov_G(g)
   +p(1-p)(\E_F g-\E_G g)(\E_F g-\E_G g)^\top .
\]
The shift term is positive semidefinite. Its off-diagonal entries can have either sign, and standardization changes their denominators. Even the within-component terms evaluate projections against $H$.

\paragraph{Strata, refitting and transformed statistics.}
For independent complete randomizations within a fixed number of strata $s$, let $N_s$ denote stratum size and $p_s$ the fixed treated fraction. Suppose the actual vector $T^\pi$ of refitted estimates admits the conditional expansion
\[
 T^\pi=t_N+N^{-1}\sum_s\sum_{i\in s}(D_i^\pi-p_s)c_i+e^\pi,
 \qquad N\E_\pi\|e^\pi\|^2=o_p(1),
\]
where $t_N,c_i$ are fixed given the records and $N^{-1}\sum_i\|c_i\|^2=O_p(1)$. Write $S_{c,s}$ for the finite-population covariance of the $c_i$ within stratum $s$, with divisor $N_s-1$. The same indicator covariance calculation within each stratum gives
\[
 N\Cov_\pi(T^\pi)=
 \sum_s (N_s/N)p_s(1-p_s)S_{c,s}+o_p(1).
\]
For the preceding single-stratum calculation $c_i=b_i/(p_Nq_N)$. For other assignment schemes the linear contribution is $N^{-1}\sum_{ij}\Cov_\pi(D_i^\pi,D_j^\pi)c_i c_j^\top$ with the design's own assignment probabilities and centering.

For example, expand a smooth functional of the labeled empirical law about the law assigning masses $p_s/N$ and $(1-p_s)/N$ to the two labeled versions of record $i\in s$. The perturbation of that law is $N^{-1}\sum_{s,i\in s}(D_i^\pi-p_s)(\delta_{(1,z_i)}-\delta_{(0,z_i)})$. Thus $c_i$ is the difference of the two labeled derivatives. If a nuisance root solves $Q S_\beta=0$, its contribution to this difference is
\[
 -(\partial_\beta T)(Q\partial_\beta S_\beta)^{-1}
       \{S_\beta(1,z_i)-S_\beta(0,z_i)\},
\]
evaluated at the expansion law and its regular root, with $\partial_\beta T$ taken before refitting. Include derivatives of both normalizing denominators. A smooth transformation premultiplies these columns by its Jacobian. These formulas identify the candidate linear part. Applying the covariance result requires verifying the conditional remainder bound for the fit, including exceptional samples. The independent-record expansion in S1 alone does not supply it. For studentized statistics one must also control the random standard errors. For example, positive deterministic rescaling of the centered linear part preserves its correlation if the resulting approximation error vanishes in conditional mean square on the standardized scale and the marginal variances stay bounded away from zero.

\paragraph{Interpretation and Monte Carlo error.} For each independent design assignment, refit the nuisance parameters and compute the selected transformed effects and their standard errors. Write $Z_{bk}=(\widehat\psi_k^{(b)}-\psi_{0,k})/\widehat\sigma_k^{(b)}$ and $\bar Z_k=B^{-1}\sum_b Z_{bk}$. For $j,k=1,\ldots,q$ the estimator is
\[
 \widehat R_{{\rm relab},jk}=
 \frac{\sum_b(Z_{bj}-\bar Z_j)(Z_{bk}-\bar Z_k)}
 {\{\sum_b(Z_{bj}-\bar Z_j)^2\sum_b(Z_{bk}-\bar Z_k)^2\}^{1/2}}.
\]
Nine win, loss and uninformative probabilities for three hierarchies can thus yield a $3\times3$ correlation for three log win odds. The calculation requires finite statistics, positive standard errors and nonconstant columns. On failure use the prespecified fallback in Step~4 of Section~\ref{app:relabel-algorithm}. Deleting assignments can change the conditional law.

The function \texttt{gpc\_relabel\_correlation} in \texttt{pnGPC} 0.6.17 takes the two aligned $B\times q$ matrices and the named null vector. It computes the raw correlation only. The caller supplies the design assignments and refits.

With $B$ independent assignments conditional on the data, the empirical correlation estimates the conditional correlation of the recomputed statistics. If $B\to\infty$, conditionally centered and standardized coordinates have bounded conditional fourth moments in probability, and the variances are positive, conditional Chebyshev bounds on the means and cross-products give error $O_p(B^{-1/2})$ for fixed dimension. Fixed $B$ leaves Monte Carlo error. Under a sharp null leaving complete records invariant under assignment, or when labels conditional on the records have the design law by exchangeability, a randomization test using that law can be justified. Equality of selected effects alone does not imply this property. Estimating a correlation by relabeling and then using Gaussian cutoffs is a different procedure. Under partial nulls, relabeling need not recover the actual-law correlation required by Theorem~6.

\subsection{Blinded two-component EM sensitivity analysis}\label{app:em-sensitivity}
As an exploratory assessment of a between-component shift, take pooled projection vectors $\hat{\bs g}_i$ (for example, $b_i$ above) and fit the working model
\begin{equation*}
 \hat{\bs g}_i\sim p_N\,\mathcal N_K(\bs\mu_1,\bs\Omega)
     +(1-p_N)\,\mathcal N_K(\bs\mu_0,\bs\Omega).
\end{equation*}
With fixed mixing weight $p_N=m/N$, the EM steps \citep{supp-Dempster1977} are
\begin{enumerate}
\item \textbf{E-step.} For subject $i=1,\ldots,N$, compute the fitted component membership probability
\[
 \tau_i=\frac{p_N\phi_K(\hat{\bs g}_i;\hat{\bs\mu}_1,\hat{\bs\Omega})}
 {p_N\phi_K(\hat{\bs g}_i;\hat{\bs\mu}_1,\hat{\bs\Omega})+
 (1-p_N)\phi_K(\hat{\bs g}_i;\hat{\bs\mu}_0,\hat{\bs\Omega})}.
\]
\item \textbf{M-step.} Update the component centroids
$\hat{\bs\mu}_1=\sum_i\tau_i\hat{\bs g}_i/\sum_i\tau_i$ and
$\hat{\bs\mu}_0=\sum_i(1-\tau_i)\hat{\bs g}_i/\sum_i(1-\tau_i)$.
For $v_{id}=\hat{\bs g}_i-\hat{\bs\mu}_d$, update the pooled within-component covariance
\begin{equation*}
 \hat{\bs\Omega}=N^{-1}\sum_i
 [\tau_i v_{i1}v_{i1}^\top+(1-\tau_i)v_{i0}v_{i0}^\top].
\end{equation*}
\end{enumerate}
Use only regular fits with positive definite covariance and nonempty components. Report the initialization and convergence diagnostics. For the diagonal matrix $D_\Omega$ of fitted variances, $\widehat{\mathbf R}_{\rm EM}=D_\Omega^{-1/2}\hat{\bs\Omega}D_\Omega^{-1/2}$ describes within-component association under the working model. The pooled projections share observations and the fitted components need not identify treatment arms. Even exact recovery of within-component covariance would not replace the two actual arm projections or their nuisance adjustments. This sensitivity analysis supplies no guarantee of strong FWER control. Procedure A does not rely on the mixture fit.

\section{\texorpdfstring{Proofs of the Hierarchy Redundancy Propositions and Simulation Methods and Results}{Proofs of the Hierarchy Redundancy Propositions and Simulation Methods and Results}}
\label{app:simulation-details}

\subsection{\texorpdfstring{Proofs of the Exact and Near-Redundancy Propositions}{Proofs of the Exact and Near-Redundancy Propositions}}
\label{app:proof_prop1_2}

This subsection proves the exact redundancy and covariance singularity proposition and the quantitative near-redundancy bound under common weights in Section~4 of the main manuscript (Propositions~2 and~3). The notation below follows Sections~2--4 of the main manuscript, including the full subject records $O_X=(\mathbf X,Z_X)$ and $O_Y=(\mathbf Y,Z_Y)$, common population weights $W_X=w_X(O_X;\bs\eta_0)$, $W_Y=w_Y(O_Y;\bs\eta_0)$, and $\mu_a=\E(W_a)$ for $a=X,Y$. The pair law underlying the weighted population estimand is the product of the weighted arm-specific record laws; write
\begin{equation*}
\E_w[f(O_X,O_Y)]=
\E\left[\frac{W_XW_Y}{\mu_X\mu_Y}f(O_X,O_Y)\right].
\end{equation*}
The corresponding outcome marginal laws are $F_w,G_w$. All unmarked expectations below use the original arm-specific laws.

\paragraph{Exact redundancy and covariance singularity.}
By the zero-score continuation rule, at each tier $s$ the resolution indicator is $D_s=R_s I(h^{(s)}\ne0)$ and the reach indicator at the next tier is $R_{s+1}=R_s-D_s$. These identities are pointwise, and hence valid under either the original or the weighted pair distribution. Under $\mathcal R_{l+1}=0$ we have $R_{l+1}=0$ almost surely. If instead $\mathcal R_{l+1}^{w}=0$, the same conclusion holds under the original law because the population weights are strictly positive almost surely. Since $R_s\le R_{l+1}$ for all $s>l$, for every $1\le r\le L-l$,
\begin{equation*}
H^{(l+r)}(\mathbf X,\mathbf Y)-H^{(l)}(\mathbf X,\mathbf Y)
=\sum_{s=l+1}^{l+r}R_sh^{(s)}(\mathbf X,\mathbf Y)=0
\quad\text{almost surely}.
\end{equation*}
Taking weighted expectations proves equality of the two elementary net-benefit estimands. For fixed finite $m,n$, a finite union of probability-zero exceptional events has probability zero, so the kernel equality holds simultaneously for every observed pair almost surely. Evaluating both kernels with the same normalized subject weights, possibly estimated using the entire sample, therefore gives exactly equal statistics, provided the normalizing denominators are positive:
\begin{equation*}
U^{(l+r)}-U^{(l)}
=\sum_{i=1}^{m}\sum_{j=1}^{n}\tilde w_{Xi}\tilde w_{Yj}
\{H^{(l+r)}(\mathbf X_i,\mathbf Y_j)-H^{(l)}(\mathbf X_i,\mathbf Y_j)\}=0.
\end{equation*}
For the asymptotic covariance, let $\mathbf e_l,\mathbf e_{l+r}$ denote the coordinate unit vectors corresponding to the two kernel components in the joint estimator. The centered, scaled difference is identically zero. Its limiting variance under the joint central limit theorem of Section~3 is therefore $(\mathbf e_{l+r}-\mathbf e_l)^\top\bs\Sigma^*(\mathbf e_{l+r}-\mathbf e_l)=0$. Since $\bs\Sigma^*$ is positive semidefinite, $\bs\Sigma^*(\mathbf e_{l+r}-\mathbf e_l)=\mathbf 0$. This establishes singularity, whether or not the common variance is positive. If the common variance is strictly positive, standardization is defined and $\rho_{l,l+r}^*=1$; any well-defined joint correlation matrix containing the two components is also singular. The actual finite-sample covariance is singular whenever it exists, by the same identity of the statistics. \hfill $\blacksquare$

\paragraph{Quantitative near-redundancy: incremental resolution.}
Let $\Delta=H^{(l+r)}-H^{(l)}$ and let $d_w=\mathcal R_{l+1}^w-\mathcal R_{l+r+1}^w$. Since a nonzero decision ends continuation, at most one among $D_{l+1},\ldots,D_{l+r}$ can be one. Further, $h^{(s)}\in\{-1,0,1\}$ implies $(R_sh^{(s)})^2=D_s$. Cross products for distinct tiers vanish identically. Hence
\begin{equation*}
\Delta^2=
\left\{\sum_{s=l+1}^{l+r}R_sh^{(s)}\right\}^2
=\sum_{s=l+1}^{l+r}D_s
=R_{l+1}-R_{l+r+1}.
\end{equation*}
Taking unweighted and weighted expectations yields, respectively, $\E[\Delta^2]=\mathcal R_{l+1}-\mathcal R_{l+r+1}$ and $\E_w[\Delta^2]=d_w\le\epsilon_w$, where $\epsilon_w=\mathcal R_{l+1}^w$. Also $\Delta\in\{-1,0,1\}$, so $\E_w|\Delta|=\E_w(\Delta^2)=d_w$. The difference of the population estimands is $\Delta\theta=\E_w[\Delta]$, satisfying $|\Delta\theta|\le d_w$.

\paragraph{Weighted projections.}
Under the population weight rule, define the differences of the weighted kernel averages as
\begin{equation*}
\Delta g_X(\mathbf X)=\int\Delta(\mathbf X,\mathbf y)\,dG_w(\mathbf y),
\qquad
\Delta g_Y(\mathbf Y)=\int\Delta(\mathbf x,\mathbf Y)\,dF_w(\mathbf x).
\end{equation*}
Their expectations under $F_w$ and $G_w$ both equal $\Delta\theta$. Conditional Jensen's inequality under the weighted product law, followed by integration over the other weighted marginal law, gives
\begin{equation*}
\begin{aligned}
\Var_{F_w}(\Delta g_X)&\le \E_{F_w}[(\Delta g_X)^2]\le \E_w[\Delta^2]=d_w,\\
\Var_{G_w}(\Delta g_Y)&\le \E_{G_w}[(\Delta g_Y)^2]\le \E_w[\Delta^2]=d_w .
\end{aligned}
\end{equation*}
For the normalized weighted statistic, the difference of the treatment-arm kernel contributions in the main manuscript is $\Delta\phi_X=(W_X/\mu_X)(\Delta g_X-\Delta\theta)$. Since $W_X/\mu_X\le M_X$ uniformly, and similarly $W_Y/\mu_Y\le M_Y$,
\begin{equation*}
\begin{aligned}
\E[(\Delta\phi_X)^2]
&=\E\left[\frac{W_X^2}{\mu_X^2}(\Delta g_X-\Delta\theta)^2\right]\\
&\le M_X\E\left[\frac{W_X}{\mu_X}(\Delta g_X-\Delta\theta)^2\right]
=M_X\Var_{F_w}(\Delta g_X)\le M_Xd_w,\\
\E[(\Delta\phi_Y)^2]
&\le M_Y\Var_{G_w}(\Delta g_Y)\le M_Yd_w .
\end{aligned}
\end{equation*}
The last expectations in the weighting step use the full records, and the equality to a weighted outcome variance follows because $\Delta g_X$ or $\Delta g_Y$ is a function of the corresponding outcome record. The two projection differences have mean zero under the original full-record distributions. This argument does not require the weight to be a function of the outcome alone.

\paragraph{Estimated-nuisance contribution.}
For estimated weights, let $\dot W_a=\partial w_a(O_a;\bs\eta)/\partial\bs\eta|_{\bs\eta_0}$ be column vectors for $a=X,Y$. Because the common nuisance parameters enter both comparison statistics through their shared normalized product weights, differentiating the difference functional at $\bs\eta_0$ yields the row vector
\begin{equation*}
\begin{aligned}
\Delta\mathbf D_{\bs\eta}
&=\frac{1}{\mu_X}\E[(\Delta g_X-\Delta\theta)\dot W_X^\top]
+\frac{1}{\mu_Y}\E[(\Delta g_Y-\Delta\theta)\dot W_Y^\top]\\
&=\E_w\left[
(\Delta-\Delta\theta)\left\{\frac{\dot W_X}{W_X}+
\frac{\dot W_Y}{W_Y}\right\}^{\top}\right].
\end{aligned}
\end{equation*}
The second equality follows by independence of the arm records and integration over the opposite record under its weighted distribution, or directly by differentiating the normalized product law. Uniform positivity and the assumed uniform derivative bounds imply that $\|\dot W_X/W_X+\dot W_Y/W_Y\|\le B$ for a finite constant $B$ independent of $\epsilon_w$. Consequently,
\begin{equation*}
\|\Delta\mathbf D_{\bs\eta}\|
\le B\,\E_w|\Delta-\Delta\theta|
\le 2B d_w=O(d_w).
\end{equation*}
Let $\bs\psi_{\eta,X}(O_X),\bs\psi_{\eta,Y}(O_Y)$ be the mean-zero arm contributions in the pooled asymptotically linear nuisance representation of Section~3 of the main manuscript. The adjusted differences are
\begin{equation*}
\begin{aligned}
\Delta\tilde g_X&=\Delta\phi_X+\lambda\Delta\mathbf D_{\bs\eta}\bs\psi_{\eta,X}(O_X),\\
\Delta\tilde g_Y&=\Delta\phi_Y+(1-\lambda)\Delta\mathbf D_{\bs\eta}\bs\psi_{\eta,Y}(O_Y).
\end{aligned}
\end{equation*}
For prespecified weights, omit their second terms. Uniform boundedness of the nuisance second moments gives, with $a=X,Y$ and $\lambda_X=\lambda,\lambda_Y=1-\lambda$,
\begin{equation*}
\begin{aligned}
\E[(\Delta\tilde g_a)^2]
&\le 2\E[(\Delta\phi_a)^2]+2\lambda_a^2
\|\Delta\mathbf D_{\bs\eta}\|^2\,\E\|\bs\psi_{\eta,a}(O_a)\|^2\\
&\le 2M_a d_w+O(d_w^2)=O(d_w).
\end{aligned}
\end{equation*}
Taking the variance of the sum of independent arm-specific first-order contributions in Section~3, with $\lambda$ bounded away from zero and one, gives the asymptotic variance of the difference:
\begin{equation*}
V_\Delta^*
=\lambda^{-1}\Var(\Delta\tilde g_X)+(1-\lambda)^{-1}\Var(\Delta\tilde g_Y)
=\sigma_{ll}^*+\sigma_{l+r,l+r}^*-2\sigma_{l,l+r}^*
=O(d_w).
\end{equation*}
All bounds are uniform under the stated family-wise regularity conditions, and no independence between the kernel and nuisance influence components within a subject is assumed.

\paragraph{Asymptotic correlation and eigenvalue bound.}

Instead, set $s_A=\sqrt{\sigma_{ll}^*}$ and $s_B=\sqrt{\sigma_{l+r,l+r}^*}$. Positive semidefiniteness of $\bs\Sigma^*$ gives $|s_A-s_B|\le\sqrt{V_\Delta^*}$ by Cauchy--Schwarz. Thus, under the uniform lower bound $s_A^2\ge v_0>0$, $s_B\ge\sqrt{v_0}/2$ for all sufficiently small $\epsilon_w$ because $d_w\le\epsilon_w\to0$. The asymptotic correlation is then well defined, and the exact identity
\begin{equation*}
V_\Delta^*=(s_A-s_B)^2+2s_As_B(1-\rho_{l,l+r}^*)
\end{equation*}
implies
\begin{equation*}
0\le 1-\rho_{l,l+r}^*
\le\frac{V_\Delta^*}{2s_As_B}
=O(d_w),\qquad\text{hence }1-\rho_{l,l+r}^*=O(\epsilon_w).
\end{equation*}
When the diagonal variances are positive so that the elementary asymptotic correlation matrix (or submatrix) $\mathbf R_U$ is defined, apply the Rayleigh quotient with $\mathbf v=(\mathbf e_l-\mathbf e_{l+r})/\sqrt2$. Then
\begin{equation*}
0\le\lambda_{\min}(\mathbf R_U)\le\mathbf v^\top\mathbf R_U\mathbf v
=1-\rho_{l,l+r}^*=O(\epsilon_w).
\end{equation*}
Finally, bounded normalized weights give $\epsilon_w=\E[W_XW_YR_{l+1}]/(\mu_X\mu_Y)\le M_XM_Y\mathcal R_{l+1}$, establishing the same upper rate in terms of unweighted reach under those uniform bounds. These are statements about the asymptotic covariance and correlation defined in Section~3. A limit for the actual scaled finite-sample covariance or correlation requires the stronger second-moment remainder control described there. \hfill $\blacksquare$

\paragraph{Counterexample illustrating the uniform lower variance condition.}
Consider unit weights, a control outcome record with both tier values zero, and treated outcome records $(1,1)$, $(0,1)$ and $(0,-1)$ with respective probabilities $1-\epsilon$, $\epsilon/2$ and $\epsilon/2$, where each tier uses the sign of its treated--control outcome difference. The first-tier score is one with probability $1-\epsilon$ and zero otherwise. The two-tier score is minus one with probability $\epsilon/2$ and one otherwise. Therefore $\mathcal R_2=\epsilon$, $\E[(H^{(2)}-H^{(1)})^2]=\epsilon$, and
\begin{equation*}
\begin{aligned}
\Var(H^{(1)})&=\epsilon(1-\epsilon),&
\Var(H^{(2)})&=\epsilon(2-\epsilon),\\
\Cov(H^{(1)},H^{(2)})&=\epsilon(1-\epsilon). &&
\end{aligned}
\end{equation*}
Both statistics reduce to treatment-arm sample means. Their population-scaled asymptotic variances are positive for every $0<\epsilon<1$, but their common order is $O(\epsilon)$, so the upstream variance is not uniformly bounded away from zero. Their finite-sample and asymptotic correlation is
\begin{equation*}
\rho^*=\sqrt{\frac{1-\epsilon}{2-\epsilon}}\longrightarrow\frac{1}{\sqrt2}
\quad\text{as }\epsilon\to0.
\end{equation*}
Thus pointwise positive variances and vanishing reach are insufficient to conclude that correlation converges to one.

\begingroup
\subsection{Clinical study specification}\label{app:extended-sim-fixes}
The clinical experiments cross the four scenarios S1--S4 in Section~6 with three cohort sizes and three latent correlations (36 settings). Each setting has 10,000 independent cohorts. Use the same records for all fitted methods, transformations and calibration variants. Draw treatment once per patient. Flag cohorts with fewer than five patients in either arm. Do not replace failed replicates. For the effect-size sensitivity analysis, generate separate cohorts at $N=200$ for each correlation using $(2.4,2.8,2.2)$ in S2, $(0,2.5,2)$ in S3 and $(-0.5,2.8,2.2)$ in S4. Only S2 and S4 change the treatment effects. The three additional S3 settings independently replicate the primary S3 settings at this size. For these nine additional settings we used fitted Gaussian calibration with equal cutoffs. We reported them separately and excluded them from the primary comparisons of calibration strategies. Report error rates when all three nulls hold and leave power undefined in that case.
\paragraph{Generating a clinical record.}
All draws are independent across patients. Generate $Z_1,Z_3$ as independent standard normals and $Z_2$ independently as Bernoulli$(0.4)$. Given these covariates use
$\operatorname{logit}e=0.1+0.4Z_1-0.3Z_2+0.5Z_3$
and draw $A\sim\mathrm{Bernoulli}(e)$. Independently draw a centered normal triple with unit variances and all pairwise correlations equal to $\rho_{\rm lat}\in\{0,0.6,0.9\}$. For $U_j=\Phi(L_j)$, the conditional cumulative hazards and inverse transforms are
\[
\begin{aligned}
 \Lambda_D(t)&=e^{-1.5-0.3Z_1+0.4Z_2-b_D A}t^{1.2},&
 T_D&=\Lambda_D^{-1}[-\log(1-U_1)],\\
 \Lambda_H(t)&=e^{-0.8-0.4Z_1+0.5Z_2-b_H A}t^{1.1},&
 T_H&=\Lambda_H^{-1}[-\log(1-U_2)].
\end{aligned}
\]
The inverse is with respect to time. For numerical stability, the clinical code replaces $1-U_j$ by $\max(1-U_j,10^{-10})$ inside the logarithm for both event times. Set $Y_W=350+25Z_1-30Z_2+20b_W A+40L_3$ for $T_D\ge1$ and $Y_W=-\infty$ otherwise. The third latent variable must be shared with the copula draw. For an independent $C\sim\mathrm{Uniform}(1.5,4)$ and cap $u$, let $C^*=\min(C,u)$. Use $u=\infty$ except for the shortened S5 regime. Record
\[
 \begin{aligned}
 (X_D,\Delta_D)&=(\min(T_D,C^*),I[T_D\le C^*]),\\
 (X_H,\Delta_H)&=(\min(T_H,B_H),I[T_H\le B_H]),\quad B_H=\min(T_D,C^*).
 \end{aligned}
\]
For both planning and evaluation, use the following coefficients in the order death, hospitalization and walking, at every latent correlation.
\[
 b(N)=\begin{cases}
 (0,0,0) & \text{S1 and S5},\\
 (0.40,0.50,1.00) & \text{S2},\\
 \sqrt{200/N}\,(0,2.50,2.00) & \text{S3},\\
 (-0.05,1.50,2.00) & \text{S4}.
 \end{cases}
\]
Apply the S3 factor once, before generating the clinical records. At $N=100,200,500$ the respective S3 multipliers are $\sqrt{2}$, $1$ and $\sqrt{0.4}$. Compute the S3 reference net benefits separately for each sample size and correlation. The mortality target stays zero. Keep the 10~m walking margin fixed in primary S1--S4. S5 varies it as specified below. This scaling applies only to clinical S3 and leaves the Gaussian experiment unchanged.

\paragraph{Pair scores and weighted estimands.}
Let $i$ index a treated record and $j$ a control. For $a=D,H$ define
\[
 h_a(i,j)=I(X_{ai}>X_{aj})\Delta_{aj}-I(X_{ai}<X_{aj})\Delta_{ai}.
\]
A shorter follow-up ending without an event cannot determine a loss. For finite margin $m_W$ use
\[
 h_W(i,j)=I(Y_{Wi}>Y_{Wj}+m_W)-I(Y_{Wj}>Y_{Wi}+m_W).
\]
The strict comparisons handle equality at the margin and two penalized values. When disabled, set $h_W=0$ directly. Starting from $H^{(0)}=0$, set $H^{(k)}=H^{(k-1)}+I(H^{(k-1)}=0)h_k$, with $(h_1,h_2,h_3)=(h_D,h_H,h_W)$.

Write $p_i=\widehat e_i^{-1}/\sum_{a:A_a=1}\widehat e_a^{-1}$ and
$q_j=(1-\widehat e_j)^{-1}/\sum_{a:A_a=0}(1-\widehat e_a)^{-1}$. The weighted masses at $+1,-1,0$ are the sums of $p_iq_j$ over the corresponding scores. Their first two masses give the win and loss probabilities. The difference gives net benefit. For this study the endpoint rule classifies all terminal zeros as ties, so there is no separate uninformative mass. Splitting the zero mass equally between wins and losses gives win odds $(1+\theta)/(1-\theta)$. These calculations use observed outcomes, including censoring. The only fitted weights in this design are for treatment assignment.

\paragraph{Reference values.}
Under S1 use exact zero net benefits. Otherwise draw independent pairs of records from the baseline covariate law, assigning one subject to each treatment and generating outcomes as in Section~6. Average scores over independent pairs, applying the log win odds transformation to the resulting mean. For effect-size sensitivity checks use the same precision target as the corresponding primary scenario. Use separate batches of $10^6$ pairs, starting with ten, until each reference standard error is below 1\% of the smallest primary trial standard error for that endpoint. Determine that scale from independent planning cohorts. Record reference uncertainty and propagate it to coverage by recomputing at both ends of the reference interval. If an interval straddles zero, mark the corresponding null classification uncertain and omit that configuration from confirmatory error summaries until resolved. Keep structural zeros exact. Define true nulls by $\psi_k\le0$ and active endpoints by $\psi_k>0$.
For $M$ independent standardized pairs let $h_{rk}$ be the cumulative score of pair $r$ at depth $k$. With $\widetilde\theta_k=M^{-1}\sum_r h_{rk}$ the estimated reference variance is
\[
 \widehat{\mathrm{Var}}(\widetilde\theta_k)=
 \frac{\sum_r h_{rk}^2-M\widetilde\theta_k^2}{M(M-1)} .
\]
Use the reference estimate plus or minus 1.96 reference standard errors for the sign check and transform both limits for log win odds where finite. Under S3 set the mortality target and its reference uncertainty to zero by symmetry. Independent pairs integrate over the covariate distribution separately in each arm. Counting all comparisons from the same trial as independent would understate uncertainty.

For each size, correlation and primary clinical scenario, use 50,000 independent planning cohorts to estimate the correlation of the estimators and their sampling standard deviations. These provide a numerical population benchmark with its own Monte Carlo uncertainty. Use only the S2 planning values for clinical allocation, with planning effects equal to the reference net benefits divided by the corresponding sampling standard deviations. Use S1 for the frozen-null comparison. Archive estimates before generating evaluation trials. Do not select the covariance method or relative allocation using evaluation results.
\paragraph{Implementation of the covariance comparison.}
Stack the three cumulative scores in $H_{ij}$. Write $\widehat\theta=\sum_{ij}p_iq_jH_{ij}$, $g_i=\sum_j q_jH_{ij}$, $f_j=\sum_i p_iH_{ij}$ and
$r_{ij}=H_{ij}-g_i-f_j+\widehat\theta$. Both weighted conditional means of $r_{ij}$ vanish. Let $m,n$ denote the realized arm sizes. For a matrix $U$ of $s$ subject rows define $C_s(U)=U_c^\top U_c/\{s(s-1)\}$, where $U_c$ subtracts the column means. With $U_X,U_Y$ the nuisance-adjusted arm contributions in Section~3, the first two estimates are
\[
 \widehat V_1=C_m(U_X)+C_n(U_Y),\qquad
 \widehat V_2=\widehat V_1+\sum_{ij}p_i^2q_j^2r_{ij}r_{ij}^{\top}.
\]
For example, the direct treated contribution is $mp_i(g_i-\widehat\theta)$. Add $(m/N)\widehat D\widehat\psi_{\eta i}$, using the common derivative $\widehat D$ of the three weighted means and the pooled logistic influence vector. Use $nq_j(f_j-\widehat\theta)$ and $n/N$ in the control arm. The derivative includes the normalization of the weights in both arms. Treating the weights as fixed would omit the fitted-score term. The primary comparison keeps that term in both estimates.

The prespecified benchmark for these simulations was the nuisance-adjusted arm-centered first-order fit. For marginal inference with random counts, Section~3.5 recommends pooled first order under Theorem~3U. We also report a naive benchmark that treats fitted weights as fixed and omits both the propensity derivative and the residual-pair term.

For the unconditional correction in Section~3.5 let $A$ have the $N$ centered first derivatives as rows under contamination of the pooled empirical law of treatment and records. Let $B_{ij}$ be the three-vector of second derivatives in the directions of observations $i,j$, each centered against this same law. These derivatives include re-estimation of the logistic coefficients. With $\operatorname{sym}(M)=(M+M^\top)/2$, the implementation computes
\[
 \widehat V_{\rm UBC}= C_N(A)
 -N^{-3}\operatorname{sym}\!\left(\sum_{i=1}^N A_{i\cdot}^{\top}B_{ii}^{\top}\right)
 -\frac{1}{2N^4}\sum_{i,j=1}^N B_{ij}B_{ij}^{\top}.
\]
Here $A_{i\cdot}$ is a row and $B_{ij}$ a column. The last sum includes both orders of between-arm pairs. Theorem~3U in Section~3.5 and its proof in Web Appendix~S1 give the exact-root bias expansion. We used the numerical logistic fit and propagated the elementary covariance with the fitted Jacobian for log win odds. We excluded the separate fixed-count bias correction.

In Tables~S1 and S2, first order denotes the arm-centered $\widehat V_1$, and second order denotes the residual-pair augmentation $\widehat V_2$. The UBC calculation starts from the pooled $C_N(A)$. As shown in S1, these first-order baselines can differ on the $N$ scale. The reported differences between $\widehat V_1$ and UBC compare complete procedures. The study did not separately tabulate $C_N(A)$.

\paragraph{Estimation diagnostics.}
Fit logistic treatment assignment including the intercept and all three baseline covariates. Use untruncated inverse probabilities with common normalized weights and the fitted-score nuisance correction. For each method, let $V$ be the empirical covariance of trial estimates over the same successful trials and let $\bar V$ be the mean estimated covariance. Report
\[
100(\bar V_{kk}/V_{kk}-1),\qquad
\|\bar V-V\|_F/\|V\|_F,\qquad
\left\{B^{-1}\sum_b\|\widehat V_b-V\|_F^2\right\}^{1/2}.
\]
Here $B$ is the number of contributing trials. Also report estimation bias, mean estimated and empirical standard errors, condition numbers, minimum eigenvalues, extreme weights, effective sample sizes and coverage. Apply the delta method with derivative $2/(1-\theta^2)$ for log win odds. Flag estimates on the boundary. Report the first-order, residual-augmented and experimental UBC results separately. For UBC retain the implementation version, information threshold and frequency of failed corrections. No automatic substitution is allowed.
For the vector of log win odds use $J\widehat VJ^\top$ with $J_{kk}=2/(1-\widehat\theta_k^2)$ and off-diagonal entries zero. For either scale, form the correlation by dividing each covariance by the two corresponding standard errors. Marginal intervals use the univariate quantile. Simultaneous intervals use the 0.95 quantile of the maximum absolute coordinate of the fitted Gaussian or working Student reference. Count a joint success only when all three component intervals cover. Compute the empirical covariance of the transformed estimates on the trials contributing to each comparison. Retain failed fits in the failure denominator.

For a valid correlation matrix with positive smallest eigenvalue report $\kappa=\lambda_{\max}/\lambda_{\min}$. A singular matrix has infinite condition number. Record nonpositive variances and indefinite estimates separately. The UBC calculation rejects a logistic information matrix whose smallest eigenvalue is below $N^{-2}$. Also report the maximum unnormalized weight across both arms and arm-specific effective sample sizes $1/\sum_i p_i^2$ or $1/\sum_j q_j^2$, as appropriate.

\paragraph{Resolution experiment.}
For S5 use full follow-up and a common administrative cap at 1.25 years for both time comparisons, keeping one-year walk eligibility unchanged. At each cap cross all seven margins in Section~6. For each tier report weighted reach, resolution and their ratio (undefined at zero reach). Verify the reach recursion in Section~4. For exact duplicates the contrast variance is zero and the correlation matrix is singular if the individual variances are positive. With positive pair weights, zero incremental walking resolution implies identical second- and third-tier scores in that sample. We assigned a minimum eigenvalue of zero and an infinite condition number in such cases, even when numerical eigendecomposition returned a small positive value. We report the fraction of infinite condition numbers among evaluable trials and compute the mean, Monte Carlo standard error and maximum over finite values only. When all values are infinite, the finite summaries are undefined. Compare the common cutoff after collapsing duplicates with its two-dimensional reference. Never use a sample correlation threshold to remove a distinct population hypothesis.
In each of the 14 rescoring conditions compute
\[
 \widehat{\mathcal R}_k^w=\sum_{ij}p_iq_j I(H^{(k-1)}_{ij}=0),\qquad
 \widehat{\mathcal D}_k^w=\sum_{ij}p_iq_j I(H^{(k-1)}_{ij}=0,\ H^{(k)}_{ij}\ne0).
\]
Check $\widehat{\mathcal R}_{k+1}^w=\widehat{\mathcal R}_k^w-\widehat{\mathcal D}_k^w$ and $\widehat{\mathcal D}_3^w=\sum_{ij}p_iq_j(H_{ij}^{(3)}-H_{ij}^{(2)})^2$. Compare the empirical variability of the contrast against the first-order estimate $\widehat V_{33}+\widehat V_{22}-2\widehat V_{23}$. A disabled walk tier supplies the exact check even when no participant has a finite walk comparison.

The squared-score identity is algebraic for common normalized weights. The uniform rate in Proposition~3 additionally requires the bounds on weights, their derivatives and nuisance contributions, and an upstream variance bounded away from zero for the correlation conclusion. Untruncated inverse logistic probabilities in this design need not satisfy the uniform weight bounds. The S5 correlation trends therefore describe the simulated settings. Zero empirical reach alone establishes equality of the realized scores only.

\subsection{Decision experiments and sensitivity analyses}\label{app:adversarial-simulations}
For each Gaussian trial generate $\xi\sim N_3(0,I)$ and set $Z=\sqrt{N/200}\,d+L\xi$ with $LL^\top=R_{\rm alt}$. The same vector enters every procedure. The four exchangeable designs use $R_{\rm alt}=R_{\rm cal}$ with off-diagonal correlation $0,0.6,0.9$ or $0.99$. In the clinical experiment dependence among test statistics instead arises from shared comparisons, allocation and fitted weights.

These experiments evaluate separate claims. A family-wise error is rejection of at least one true null, and detection is rejection of at least one false null. Both events can occur in one trial. Rejection of all active hypotheses need not imply rejection of all hypotheses. The full-level intersection--union test for a sole joint claim was not evaluated.
\begin{center}\small
\begin{tabular}{@{}lll@{}}\toprule
Case & Standardized vector at $N=200$ & Purpose\\\midrule
M1 & $(0,0,0)$ & Global error\\
M2 & $(2.4,2.8,2.2)$ & Planning alternative\\
M3 & $(0,2.5,2.0)$ & Null priority endpoint\\
M4 & $(2.4,0,0)$ & Priority alone active\\
M5 & $(-0.5,2.8,2.2)$ & Adverse priority effect\\
M6 & $(2.4,2.4,2.4)$ & Symmetry\\
M7 & $(1.5,3.0,3.5)$ & Unequal benefits\\\bottomrule
\end{tabular}
\end{center}
For each of the six nonempty proper null subsets, also set the corresponding coordinates to zero and all remaining coordinates to $a=1,2.5,4$ in turn. Together with M1 these span all seven nonempty null sets. Cross the resulting 25 vectors (including M1--M7) with all 12 size and correlation settings, using 50,000 vectors per cell. Scale the entire vector by $\sqrt{N/200}$. Use common draws across procedures within a cell.
For reproducible indexing, represent a true-null set by a mask $m=\sum_{k\in\mathcal I_0}2^{k-1}$. Cases M8--M25 traverse masks 1 through 6 in increasing order and, within a mask, the three ascending values of $a$. The mask is 7 in M1. Thus every nonempty true-null subset is examined. M5 also probes a strict negative effect on the priority endpoint.

\paragraph{Planning and decisions.}
Use the numerical search in S3, including checks on faces and vertices. Recompute achieved family error independently to absolute tolerance $10^{-6}$ and check feasibility at each $\eta=0.90,0.95,0.99,1$. Keep the feasible maximum-power candidate as fallback and flag its use. The planning mean includes all three endpoints. Freeze the relative weights before evaluation. Recalibrate only their common scale when the reference correlation changes. For an all-zero-weight intersection use a prespecified equal split for that intersection. Check that individual decisions from closure require rejection of every containing intersection. Report closure separately from single-step tests.
For relative weights $w$ on the unit simplex and a nonempty intersection $I$, normalize the restricted weights to sum to one. With marginal reference CDF $F$, solve
\[
 \Pr_{R_I}\{\exists k\in I\colon G_k>F^{-1}(1-sw_{k,I})\}=0.025,
 \qquad 0.025\le s\le 0.025/\max_{k\in I} w_{k,I}.
\]
The random vector has the selected joint reference distribution. Zero weights give infinite cutoffs unless the entire restricted vector is zero, in which case use the equal split. The lower bound follows from the union bound and the upper bound from the largest marginal probability. A single-step test uses the full family. Closure tests each of the seven nonempty intersections. The relative weights are never reoptimized using trial statistics. This equal split allows a hypothesis with zero full-family weight to be rejected under closure if every intersection containing it rejects.

For the Gaussian design we used $\mu=\sqrt{N/200}(2.4,2.8,2.2)^\top$ and averaged the three marginal planning powers, including the priority endpoint. We searched the interior from dispersed log-weight ratios and profiled the calibrated boundary over the priority level and the remaining split. We rechecked the three edges and all vertices. For each retention fraction we selected the largest feasible first level found after recalibration. The numerical shortfall tolerance is $10^{-10}$. We verified the achieved planning family error independently by conditioning on one normal coordinate. We recorded the achieved levels, starts, convergence codes, mean power, retention and fallback indicator. The searches approximate the optima within the single-step family.

We used ordered one-sided marginal probabilities $p_{(i)}$ and family level $\alpha=0.025$. The procedure of \citet{supp-Holm1979} stops at the first failure of $p_{(i)}\le\alpha/(4-i)$. Our truncated version of the step-up rule of \citet{supp-Hochberg1988} rejects through the largest passing rank at thresholds $\min\{\alpha/(4-i),0.5\alpha\}$, with no rejection if none passes. We evaluated this comparator empirically without assuming validity under arbitrary dependence. We compared the common maximum-statistic cutoff with the independently computed equal allocation. We call this single-step rule Dunnett by analogy with the common-control comparison of \citet{supp-Dunnett1955}. Here the correlation comes from the full vector of test statistics \citep{supp-Hothorn2008}. We checked agreement of marginal levels and trial decisions. For three independent Gaussian scores we verified the common level $1-(1-\alpha)^{1/3}$. This product formula does not generally apply to a multivariate Student-$t$ reference with diagonal scale because the scores share a random denominator.

\paragraph{Planning sensitivity.}
At $N=200$ we added $\mathbf R_{ij}=0.8^{|i-j|}$ for all 25 vectors. We compared correct planning with weights designed at exchangeable correlation 0.6, recalibrating the common scale under the actual correlation. We also evaluated a deliberately frozen scale calibrated at 0.6 as a misspecification diagnostic. For M2--M7 we compared the fixed planning vector with optimizations using the actual vector as an oracle sensitivity. We reported deviations from planned retention separately from the primary design.

\paragraph{Patient-level calibration.}
We used net benefit and arm-centered first-order studentization for the primary simulation comparison and repeated the comparison with the other two primary covariance methods and the naive benchmark. For each fitted method we compared Gaussian critical values based on the independent scenario-specific correlation, fitted correlation and frozen S1 correlation. We used $\nu=N-5$ as a working approximation motivated by the four fitted propensity coefficients. We evaluated multivariate Student-$t$ critical values with fitted correlation and with
\[
 (1-\epsilon_N)\Pi_{\rm corr}(\widehat{\mathbf R})+\epsilon_N I_q,
 \qquad\epsilon_N=\min(q/N,0.15).
\]
We applied this rule to the selected family before extracting submatrices. We used the corresponding marginal tails for each reference. Holm and truncated Hochberg depend only on marginal probabilities. We recorded projections and integration errors, preserved valid singular matrices where supported and reported unresolved integration failures separately. The regularization changes the matrix, not the critical value directly.
The scenario-specific benchmark uses the empirical correlation of estimates from 50,000 independent planning cohorts at the same $N$, clinical configuration and latent correlation. The frozen comparator uses S1 planning cohorts at that $N$ and latent correlation throughout. In the other three analyses estimate the correlation within the evaluation trial. The positive-semidefinite projection and shrinkage act only in the regularized Student analysis. Invalid unregularized fits remain recorded failures. A valid singular matrix can arise from identical endpoints and requires no automatic correction for estimation bias.

\paragraph{Reporting and precision.}
We distinguish the variability of an estimator across trials from the Monte Carlo uncertainty in its estimated performance \citep{supp-Morris2019}.
We estimated family error as the probability of at least one rejection among true nulls. For the active set, we reported the mean and minimum of marginal rejection rates and the probabilities of at least one and all rejections. We left empty-set metrics undefined and reported priority rejection by null status and the absolute gain over equal calibration. For each allocation we divided realized mean active power by that of the maximum-power allocation under the same planning design. In Gaussian settings we also divided by that of the primary allocation optimized for M2 at the actual correlation. For each ratio we matched the trials and closure rule. We left the ratio undefined when there are no active endpoints, no matched trials or zero reference power. For numerator and reference batch means $U_b,V_b$ over 100 equal complete batches, we estimated $r=\bar U/\bar V$ with paired Monte Carlo standard error $\operatorname{sd}_b(U_b-rV_b)/(10\bar V)$.
For trial $b$ let $J_{bk}$ indicate rejection, $\mathcal I_0$ contain true nulls and $\mathcal A$ contain active endpoints. On the evaluable trials define $\widehat p_k=B^{-1}\sum_b J_{bk}$. The key summaries are
\[
\begin{aligned}
 \widehat{\mathrm{FWER}}&=B^{-1}\sum_b I\{\textstyle\sum_{k\in\mathcal I_0} J_{bk}>0\},\\
 \widehat\pi_{\rm any}&=B^{-1}\sum_b I\{\textstyle\sum_{k\in\mathcal A}J_{bk}>0\},&
 \widehat\pi_{\rm all}&=B^{-1}\sum_b\prod_{k\in\mathcal A}J_{bk},\\
 \widehat\pi_{\rm mean}&=|\mathcal A|^{-1}\sum_{k\in\mathcal A}\widehat p_k,&
 \widehat\pi_{\min}&=\min_{k\in\mathcal A}\widehat p_k .
\end{aligned}
\]
The priority rate $\widehat p_1$ estimates power only for $1\in\mathcal A$. Empirical mean power uses active endpoints, whereas the planning criterion averages all three planned marginal powers. On a partial null the probability of any rejection across all three can exceed $\widehat\pi_{\rm any}$ because a true null may be the only rejection.

Provide counts, denominators, Monte Carlo standard errors and 95\% Wilson intervals for binary rates. At a rate of 0.025 the anticipated standard errors are 0.00156 and 0.00070 for 10,000 and 50,000 trials. Estimate paired differences using the empirical standard deviation of within-trial differences divided by the square root of the matched count. Use 100 independent batches for uncertainty in nonlinear summaries. Report failures by cause, conditional rates among evaluable trials, matched comparisons and worst-case bounds assigning all failures first zero and then one. Keep numerical error distinct from Monte Carlo error.
\paragraph{Scope of the robustness experiments.}
In the primary study, S4, M5 and S5 examined discordance and sparse resolution with three endpoints. The frozen S1 matrix provides an independent planning benchmark. We evaluated Clayton dependence and propensity-score misspecification in separate trials (Section~\ref{app:fullsens}). Neither the primary study nor these supplementary experiments evaluated blinded permutations.

\paragraph{Study size.}
The full design contains 36 planning rows, 36 primary clinical rows, nine effect-size sensitivity rows and 325 Gaussian rows. The latter comprise 300 exchangeable and 25 autoregressive settings. These 406 rows specify 18,500,000 trials plus independent reference pairs. Rescoring, alternative covariance estimates and alternative decisions reuse trial data.

\paragraph{Execution and validation.}
We ran the primary simulations with \texttt{pnGPC} 0.6.17, using the same treatment coefficients for planning and evaluation within each scenario. S3 reference values were computed separately for each size and correlation. The 36 planning settings contributed 50,000 valid cohorts each. The 24 nonstructural reference calculations used 10 million independent pairs each. The largest primary reference standard error was below 0.000314. All primary signs were resolved. In S4 the reference net benefits averaged $(-0.0183,0.0875,0.1225)$ over correlations. Only the first hierarchy was null for benefit.

We used ten workers and L'Ecuyer-CMRG streams from seed 2026. After skipping the 41,006 streams reserved for pilot studies, we used the next 41,006 streams to supply 100 batch streams and one reference stream per row. Independent reference batches used substreams. Reproduction requires this offset in addition to the seed. We used the default C++ engine for Gaussian and Student-$t$ integration, with a scalar root tolerance of $10^{-12}$ and a probability residual tolerance of $10^{-6}$. We compared serial and parallel results on the first two batches of a designated row at each trial stage.

We verified the identifiers, seeds and replicate counts for all 40,600 batches. All evaluation settings had their intended denominators. We recomputed 145,944 decision estimates from rejection indicators and checked 720 net-benefit variance-bias and joint-coverage summaries against the trial estimates. All agreed. For scenario S5, we computed the singularity and condition number diagnostics from the saved trial records independently of the testing decisions.

\subsubsection{Clinical results by sample size and calibration}
The following tables use equal weights across settings. For covariance summaries, each sample size contributes 12 settings. For a given clinical scenario and size we average over three correlations. An individual setting has 10,000 evaluation cohorts. We summarize the three primary estimators and the naive benchmark on common cohorts.
\begin{table}[H]\centering\footnotesize\setlength{\tabcolsep}{3pt}\renewcommand{\arraystretch}{1.08}
\caption{Net-benefit covariance and coverage by size. Absolute RVB, relative matrix bias and coverage are percentages. RMSE uses the Frobenius norm on the covariance scale. Marginal coverage averages Gaussian intervals over depths. Joint intervals use fitted correlation.}\label{tab:ressize}
\begin{tabular*}{\linewidth}{@{\extracolsep{\fill}}lrrrrrrr@{}}\toprule
$N$ & Estimator & Abs. RVB & Matrix & RMSE & Marginal & Joint $Z$ & Joint $t$\\\midrule
100 & Naive & $7.49$ & $7.83$ & 0.0088 & $95.07$ & $94.85$ & $95.17$\\
100 & First order & $7.38$ & $7.47$ & 0.0073 & $93.27$ & $92.94$ & $93.29$\\
100 & Second order & $6.40$ & $6.58$ & 0.0072 & $93.41$ & $93.10$ & $93.47$\\
100 & UBC & $3.66$ & $3.69$ & 0.0076 & $93.67$ & $93.32$ & $93.68$\\
200 & Naive & $9.52$ & $9.91$ & 0.0032 & $95.60$ & $95.53$ & $95.67$\\
200 & First order & $2.69$ & $2.74$ & 0.0023 & $94.26$ & $94.11$ & $94.30$\\
200 & Second order & $2.19$ & $2.30$ & 0.0023 & $94.32$ & $94.20$ & $94.38$\\
200 & UBC & $0.99$ & $1.02$ & 0.0025 & $94.51$ & $94.38$ & $94.56$\\
500 & Naive & $9.16$ & $9.55$ & 0.0009 & $95.77$ & $95.81$ & $95.86$\\
500 & First order & $1.60$ & $1.63$ & 0.0005 & $94.67$ & $94.66$ & $94.72$\\
500 & Second order & $1.48$ & $1.52$ & 0.0005 & $94.69$ & $94.68$ & $94.76$\\
500 & UBC & $1.19$ & $1.24$ & 0.0005 & $94.78$ & $94.78$ & $94.84$\\
\bottomrule\end{tabular*}\end{table}
On the log win odds scale, mean absolute relative variance biases were 8.64\% (naive), 3.92\% (first order), 3.38\% (second order) and 1.96\% (UBC). The corresponding Gaussian simultaneous coverages were 95.96\%, 94.49\%, 94.60\% and 94.77\%. Table~\ref{tab:rescal} holds the allocation rule fixed when comparing one-sided testing procedures. Regularization shrinks the estimated correlation towards independence. The working $t$ reference also changes the marginal tails.
\begin{table}[H]\centering\footnotesize\setlength{\tabcolsep}{3pt}\renewcommand{\arraystretch}{1.08}
\caption{Clinical calibration with equal allocation (\%). The first three numeric columns give S1 family-wise error. The last three give S2 power to detect at least one benefit. Planning, fitted and frozen rows use Gaussian calibration. Reg.\ $t$ uses the regularized correlation.}\label{tab:rescal}
\begin{tabular*}{\linewidth}{@{\extracolsep{\fill}}lrrrrrrr@{}}\toprule
Covariance & Reference & S1 100 & 200 & 500 & S2 100 & 200 & 500\\\midrule
Naive & Planning & $2.53$ & $2.24$ & $2.03$ & $31.61$ & $55.52$ & $93.23$\\
Naive & Fitted & $2.58$ & $2.24$ & $2.04$ & $31.74$ & $55.69$ & $93.30$\\
Naive & Frozen S1 & $2.53$ & $2.24$ & $2.03$ & $32.61$ & $56.69$ & $93.62$\\
Naive & $t$ & $2.38$ & $2.16$ & $2.00$ & $30.73$ & $55.13$ & $93.25$\\
Naive & Reg. $t$ & $2.12$ & $2.02$ & $1.95$ & $29.27$ & $54.16$ & $93.09$\\
First order & Planning & $3.39$ & $2.81$ & $2.53$ & $37.19$ & $61.30$ & $95.14$\\
First order & Fitted & $3.41$ & $2.84$ & $2.53$ & $37.16$ & $61.33$ & $95.17$\\
First order & Frozen S1 & $3.39$ & $2.81$ & $2.53$ & $38.08$ & $62.36$ & $95.41$\\
First order & $t$ & $3.21$ & $2.76$ & $2.51$ & $36.13$ & $60.81$ & $95.11$\\
First order & Reg. $t$ & $2.84$ & $2.59$ & $2.43$ & $34.66$ & $59.95$ & $95.00$\\
Second order & Planning & $3.31$ & $2.80$ & $2.52$ & $36.76$ & $60.98$ & $95.12$\\
Second order & Fitted & $3.31$ & $2.80$ & $2.52$ & $36.65$ & $61.06$ & $95.12$\\
Second order & Frozen S1 & $3.31$ & $2.80$ & $2.52$ & $37.66$ & $62.11$ & $95.36$\\
Second order & $t$ & $3.12$ & $2.71$ & $2.50$ & $35.58$ & $60.52$ & $95.07$\\
Second order & Reg. $t$ & $2.74$ & $2.54$ & $2.40$ & $34.16$ & $59.67$ & $94.96$\\
UBC & Planning & $3.13$ & $2.66$ & $2.49$ & $35.77$ & $60.33$ & $95.04$\\
UBC & Fitted & $3.16$ & $2.69$ & $2.48$ & $35.87$ & $60.50$ & $95.05$\\
UBC & Frozen S1 & $3.13$ & $2.66$ & $2.49$ & $36.76$ & $61.39$ & $95.31$\\
UBC & $t$ & $2.95$ & $2.60$ & $2.45$ & $34.80$ & $59.90$ & $95.00$\\
UBC & Reg. $t$ & $2.59$ & $2.44$ & $2.34$ & $33.45$ & $59.02$ & $94.91$\\
\bottomrule\end{tabular*}\end{table}
The 95\% Wilson intervals under S1 at $N=100$ with first-order Gaussian calibration were $[3.11,3.83]$, $[3.17,3.89]$ and $[2.94,3.64]$ in percent for latent correlations 0, 0.6 and 0.9. With regularized $t$ calibration and UBC, the corresponding point estimates were 2.54\%, 2.68\% and 2.56\%. Table~\ref{tab:respairedcal} shows the paired changes in error and power. Even when error moves closer to the target, some of the apparent gain in power under Gaussian calibration is lost.

\begin{table}[H]\centering\small\setlength{\tabcolsep}{3pt}\renewcommand{\arraystretch}{1.08}
\caption{Changes with regularized $t$ calibration relative to fitted Gaussian first-order inference, in percentage points (paired Monte Carlo standard errors). Both analyses use equal allocation. The UBC rows change both covariance and calibration.}\label{tab:respairedcal}
\begin{tabular*}{\linewidth}{@{\extracolsep{\fill}}lrrr@{}}\toprule
$N$ & Covariance & S1 error & S2 any power\\\midrule
100 & First order & $-0.57\ (0.043)$ & $-2.50\ (0.090)$\\
100 & UBC & $-0.82\ (0.052)$ & $-3.71\ (0.109)$\\
200 & First order & $-0.24\ (0.028)$ & $-1.39\ (0.068)$\\
200 & UBC & $-0.40\ (0.036)$ & $-2.31\ (0.087)$\\
500 & First order & $-0.10\ (0.019)$ & $-0.16\ (0.023)$\\
500 & UBC & $-0.19\ (0.025)$ & $-0.26\ (0.029)$\\
\bottomrule\end{tabular*}\end{table}
\paragraph{Clinical decisions and effect-size sensitivity.}
Table~\ref{tab:resprocedure} uses the same S2 planning allocation across S1--S4 at each size and correlation. Under the alternative S2 effects at $N=200$, the first-order fitted Gaussian rule with equal allocation detected at least one benefit in every trial. The independent S3 repeat gave 43.59\% detection versus 43.53\% in the primary analysis. All three hierarchies under the alternative S4 effects were null for benefit, with family-wise error 0.18\%. We excluded these nine settings from the primary summaries.
\begin{table}[H]\centering\small\setlength{\tabcolsep}{3pt}\renewcommand{\arraystretch}{1.08}
\caption{Clinical procedures with first-order covariance and fitted Gaussian calibration (\%). Each column averages nine settings. Mean power uses only active hierarchies. S2 first is mortality power.}\label{tab:resprocedure}
\begin{tabular*}{\linewidth}{@{\extracolsep{\fill}}lrrrrrr@{}}\toprule
Procedure & S1 FWER & S2 first & S2 mean & S2 any & S3 mean & S4 mean\\\midrule
Holm & $1.46$ & $46.83$ & $52.95$ & $57.14$ & $32.48$ & $22.02$\\
Trunc. Hochberg & $1.68$ & $40.30$ & $51.33$ & $58.23$ & $32.92$ & $22.16$\\
Dunnett & $2.93$ & $44.03$ & $55.65$ & $64.55$ & $39.41$ & $27.67$\\
Equal & $2.93$ & $44.03$ & $55.65$ & $64.55$ & $39.41$ & $27.67$\\
Max. power & $2.90$ & $42.84$ & $55.88$ & $65.16$ & $39.68$ & $27.74$\\
Priority & $2.91$ & $45.57$ & $55.39$ & $63.44$ & $36.35$ & $24.77$\\
\bottomrule\end{tabular*}\end{table}
\paragraph{Resolution checks.}
At 10~m the empirical variance of the contrast between depths three and two averaged $1.143\times10^{-4}$ under standard follow-up and $6.336\times10^{-4}$ under capped follow-up. Mean first-order estimates were $1.157\times10^{-4}$ and $6.127\times10^{-4}$, respectively. The reach recursion held across all 14 rescoring rules. With walking disabled, the estimated contrast variance was zero to numerical precision under both follow-up regimes.

\subsubsection{Allocation, closure and sensitivity to the planning alternative}
For each contrast in Table~\ref{tab:respair} we compared decisions on the same trials. For $J$ independent settings with estimated paired standard errors $s_j$, the standard error of the equal-weight average was $(\sum_j s_j^2)^{1/2}/J$. The intervals use a normal approximation and condition on the frozen allocations.
\begin{table}[H]\centering\small\setlength{\tabcolsep}{3pt}\renewcommand{\arraystretch}{1.08}
\caption{Paired changes in percentage points for clinical priority minus maximum power. Intervals quantify simulation uncertainty. S2 uses fitted first-order Gaussian inference. M2 excludes autoregressive settings.}\label{tab:respair}
\begin{tabular*}{\linewidth}{@{\extracolsep{\fill}}lrrrr@{}}\toprule
Scenario & Measure & Difference & MCSE & 95\% MC interval\\\midrule
M2 & Any & $-0.59$ & 0.018 & $[-0.63,-0.56]$\\
M2 & Mean & $-0.61$ & 0.012 & $[-0.64,-0.59]$\\
M2 & Priority & $2.89$ & 0.022 & $[2.85,2.93]$\\
S2 & Any & $-1.73$ & 0.047 & $[-1.82,-1.63]$\\
S2 & Mean & $-0.49$ & 0.030 & $[-0.55,-0.43]$\\
S2 & Priority & $2.73$ & 0.054 & $[2.62,2.84]$\\
\bottomrule\end{tabular*}\end{table}
\begin{figure}[H]\centering
\includegraphics[width=.98\linewidth]{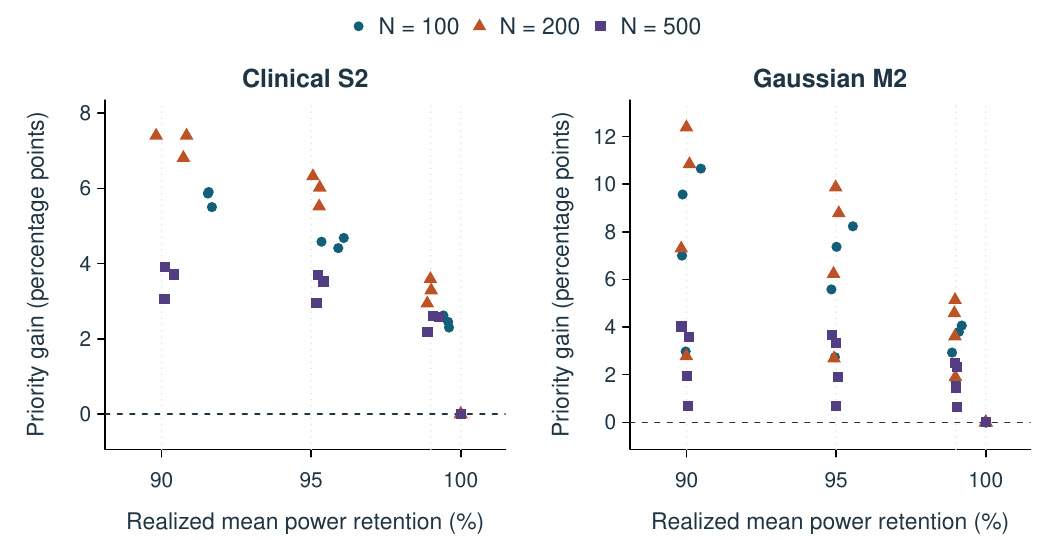}
\caption{Realized power relative to the maximum-power allocation. Each point represents one setting and one planned retention target (vertical guides at 90, 95, 99 and 100\%). The ordinate is the change in first-endpoint power. S2 uses first-order covariance and fitted Gaussian calibration. M2 uses exchangeable correlation. Overlapping symbols indicate similar results.}\label{fig:resretention}\end{figure}
The 99\% rule retained between 98.88\% and 99.61\% of realized mean power over S2 settings and between 98.87\% and 99.20\% over M2 settings. In S3 mean active power fell from 39.68\% to 36.35\% with prioritization. In S4 it fell from 27.74\% to 24.77\%. Figure~\ref{fig:resretention} shows how the priority gain changed across prespecified targets.

Table~\ref{tab:resclosed} shows that closure raised M2 mean power from 60.90\% to 64.63\% under clinical priority. The global-null rejection rate was unchanged. To see both inclusions, any closed rejection requires rejection of the full intersection. Conversely, if that intersection rejects, some positive-weight coordinate crosses its full-family cutoff. In every intersection containing it, restriction of the same reference law and weights can only decrease the union probability at the original scale. Exact recalibration therefore weakly increases the retained local level, as shown in S3. The triggering coordinate passes every containing intersection and is rejected by closure. Thus the events of at least one rejection coincide, although additional individual hypotheses may be rejected. This argument assumes a common reference with consistent submatrices and exact recalibration, and need not hold for mixed fallback rules.
\begin{table}[H]\centering\footnotesize\setlength{\tabcolsep}{3pt}\renewcommand{\arraystretch}{1.08}
\caption{Gaussian single-step and closed testing (\%). Closure uses the same relative weights in each intersection. M3 mean excludes the null priority endpoint. Each entry averages the 12 primary settings.}\label{tab:resclosed}
\begin{tabular*}{\linewidth}{@{\extracolsep{\fill}}lrrrrrrr@{}}\toprule
Allocation & Rule & M1 FWER & M2 first & M2 mean & M2 all & M3 FWER & M3 mean\\\midrule
Equal & Single & $2.52$ & $60.04$ & $61.39$ & $46.26$ & $1.34$ & $55.29$\\
Equal & Closed & $2.52$ & $63.45$ & $64.71$ & $53.43$ & $2.23$ & $56.68$\\
Max. power & Single & $2.52$ & $60.15$ & $61.52$ & $46.65$ & $1.36$ & $55.36$\\
Max. power & Closed & $2.52$ & $63.47$ & $64.71$ & $53.43$ & $2.23$ & $56.58$\\
Priority & Single & $2.50$ & $63.04$ & $60.90$ & $45.19$ & $1.77$ & $52.62$\\
Priority & Closed & $2.50$ & $64.88$ & $64.63$ & $53.51$ & $2.28$ & $53.42$\\
\bottomrule\end{tabular*}\end{table}
\paragraph{Correlation and optimization checks.}
At $N=200$ under autoregressive M1, priority testing gave 2.49\% family-wise error under correct planning and 2.50\% when we planned at exchangeable correlation 0.6 and recalibrated under the actual correlation. Freezing the misspecified scale gave 2.25\%. The corresponding equal-allocation rates were 2.47\%, 2.47\% and 2.18\%.

For all 235 allocation entries, the checked planning error differed from 0.025 by less than $10^{-6}$ and the retention shortfall was below $10^{-10}$. Four fallback indicators corresponded to the same M4 oracle comparison at $N=200$ under independence. The unconstrained optimum already assigned the entire level to endpoint one. Each retention constraint returned that same allocation. The primary clinical optimizations required no fallback.

Table~\ref{tab:resmask} uses the fixed M2 planning alternative across the remaining Gaussian configurations. The denominators for mean power include active endpoints only. Table~\ref{tab:oracleRetention} compares the two references separately for exchangeable and autoregressive settings.
\begin{table}[H]\centering\footnotesize\setlength{\tabcolsep}{3pt}\renewcommand{\arraystretch}{1.08}
\caption{Additional Gaussian configurations (\%). Columns 3--5 give family-wise error and columns 6--8 give mean active power. Each entry averages the 12 exchangeable settings. A dash denotes no true nulls. Negative means count as null for benefit.}\label{tab:resmask}
\begin{tabular*}{\linewidth}{@{\extracolsep{\fill}}lrrrrrrr@{}}\toprule
Case & $d$ & Equal & Max. & Priority & Equal & Max. & Priority\\\midrule
M4 & $(2.4,0,0)$ & $1.96$ & $1.93$ & $1.51$ & $59.98$ & $60.10$ & $62.97$\\
M5 & $(-0.5,2.8,2.2)$ & $0.33$ & $0.33$ & $0.44$ & $62.13$ & $62.28$ & $59.93$\\
M6 & $(2.4,2.4,2.4)$ & -- & -- & -- & $59.92$ & $59.76$ & $59.08$\\
M7 & $(1.5,3,3.5)$ & -- & -- & -- & $62.47$ & $62.43$ & $62.65$\\
M8 & $(0,1,1)$ & $1.32$ & $1.33$ & $1.76$ & $14.44$ & $14.09$ & $11.71$\\
M9 & $(0,2.5,2.5)$ & $1.33$ & $1.34$ & $1.75$ & $62.65$ & $62.39$ & $60.08$\\
M10 & $(0,4,4)$ & $1.34$ & $1.35$ & $1.78$ & $89.45$ & $89.40$ & $88.47$\\
M11 & $(1,0,1)$ & $1.35$ & $1.23$ & $0.99$ & $14.43$ & $14.96$ & $14.98$\\
M12 & $(2.5,0,2.5)$ & $1.32$ & $1.20$ & $0.96$ & $62.68$ & $62.71$ & $62.90$\\
M13 & $(4,0,4)$ & $1.33$ & $1.21$ & $0.97$ & $89.39$ & $89.17$ & $89.28$\\
M14 & $(0,0,1)$ & $1.99$ & $1.91$ & $2.14$ & $14.44$ & $15.36$ & $12.63$\\
M15 & $(0,0,2.5)$ & $1.98$ & $1.90$ & $2.14$ & $62.61$ & $62.59$ & $60.22$\\
M16 & $(0,0,4)$ & $1.97$ & $1.90$ & $2.14$ & $89.39$ & $88.96$ & $87.93$\\
M17 & $(1,1,0)$ & $1.35$ & $1.44$ & $1.09$ & $14.41$ & $13.66$ & $14.04$\\
M18 & $(2.5,2.5,0)$ & $1.33$ & $1.41$ & $1.06$ & $62.63$ & $62.45$ & $62.68$\\
M19 & $(4,4,0)$ & $1.35$ & $1.42$ & $1.08$ & $89.33$ & $89.50$ & $89.71$\\
M20 & $(0,1,0)$ & $1.99$ & $2.06$ & $2.20$ & $14.49$ & $12.87$ & $10.85$\\
M21 & $(0,2.5,0)$ & $1.98$ & $2.07$ & $2.19$ & $62.63$ & $62.12$ & $59.85$\\
M22 & $(0,4,0)$ & $1.98$ & $2.05$ & $2.18$ & $89.39$ & $89.76$ & $88.90$\\
M23 & $(1,0,0)$ & $1.97$ & $1.95$ & $1.50$ & $14.44$ & $14.58$ & $17.37$\\
M24 & $(2.5,0,0)$ & $1.96$ & $1.94$ & $1.52$ & $62.69$ & $62.80$ & $65.55$\\
M25 & $(4,0,0)$ & $1.97$ & $1.96$ & $1.50$ & $89.44$ & $89.42$ & $90.68$\\
\bottomrule\end{tabular*}\end{table}

\begin{table}[H]\centering\small
\caption{Realized mean active power of the single-step oracle clinical allocation at the $99\%$ planning target, as a percentage of each maximum-power reference ($N=200$). Exchangeable columns average the four setting-specific ratios equally. The last two columns use autoregressive correlation $0.8^{|i-j|}$. Each setting uses the same 50,000 trials for all allocations.}\label{tab:oracleRetention}
\begin{tabular*}{.94\linewidth}{@{\extracolsep{\fill}}lrrrr@{}}
\toprule
&\multicolumn{2}{c}{Exchangeable}&\multicolumn{2}{c}{Autoregressive}\\
Case & Oracle & Fixed M2 & Oracle & Fixed M2\\
\midrule
M2 & $98.97$ & $98.97$ & $99.14$ & $99.14$\\
M3 & $98.64$ & $106.71$ & $98.67$ & $107.93$\\
M4 & $100.32$ & $119.19$ & $100.06$ & $122.47$\\
M5 & $98.91$ & $105.40$ & $98.96$ & $106.27$\\
M6 & $98.96$ & $98.98$ & $98.94$ & $98.98$\\
M7 & $98.98$ & $99.30$ & $98.97$ & $99.38$\\
\bottomrule\end{tabular*}\end{table}
In M2 the two planning vectors coincide. In M4 the oracle prioritizes the only active endpoint. A ratio above $100\%$ is possible because planning averages all three coordinates whereas realized power averages active endpoints only. Sampling variation also affects the ratios. The fixed reference additionally uses a different alternative outside M2. We evaluated the individual ratios, their paired Monte Carlo standard errors and the departures of the within-design ratio from the $99\%$ target.

\endgroup

\subsection{Bivariate frontier code}\label{app:reproducible-r-code}
The R code below reproduces Table~1 in Section~5.3 of the main manuscript. It evaluates the bivariate normal probabilities with \texttt{mvtnorm::pmvnorm} and solves for the equal-split and fixed-primary levels with \texttt{uniroot}. For the Šidák benchmark, it evaluates the FWER directly at the unrounded heuristic level. At strongly negative correlations, adjacent computed levels may coincide at numerical precision. The strict derivative inequality follows from Theorem~4. The study implementation described in S5.2--S5.3 is distributed separately in the package. Running the frontier calculation does not generate clinical cohorts or Gaussian trial vectors.
\begin{lstlisting}

################################################################################
## MODULE:       admissible_alpha_frontier.R
## MANUSCRIPT:   Gamalo et al. (2026), Section 5.3
## REPRODUCES:   Table 1 (Bivariate Multiplicity Frontier)
##
## DESCRIPTION:  Solves for the exact one-sided bivariate FWER root solutions on
##               the multiplicity boundary using multivariate normal integrals
##               (mvtnorm::pmvnorm) and numerically verifies the analytical
##               monotonicity guarantee: d(alpha_2^max) / d(rho) > 0.
##
## INPUTS:       None (autonomous numerical root solver)
## DELIVERABLES: - Table 1 numerical boundaries across rho in [0.00, 0.98]
##               - Monotonicity gradient verification
##
## AUTHORS:      Margaret Gamalo, Yuxi Zhao, Linxi Han, Guoqing Diao (2026)
################################################################################

suppressPackageStartupMessages({
  library(mvtnorm)
})

# ==============================================================================
# 1. PARAMETERS
# ==============================================================================
alpha_fam <- 0.050   # Overall family-wise error rate (one-sided)
alpha_1   <- 0.025   # Fixed primary significance level
z_1       <- qnorm(1 - alpha_1) # Primary critical cutoff = 1.959964
rho_grid  <- c(0.00, 0.50, 0.80, 0.90, 0.95, 0.98)

# ==============================================================================
# 2. CALIBRATION SOLVERS
# ==============================================================================

# Function to solve for Equal Split level 'a':
# FWER = 1 - Phi_2(z_{1-a}, z_{1-a}; rho) = alpha_fam
solve_equal_split <- function(rho, alpha_fam = 0.05) {
  sigma_mat <- matrix(c(1, rho, rho, 1), nrow = 2)
  
  target_fun <- function(c_val) {
    # Joint acceptance probability P(Z_1 <= c, Z_2 <= c; rho)
    prob_acc <- pmvnorm(lower = c(-Inf, -Inf), upper = c(c_val, c_val), 
                        mean = c(0, 0), corr = sigma_mat)[1]
    return(prob_acc - (1 - alpha_fam))
  }
  
  sol <- uniroot(target_fun, interval = c(1.645, 2.576), tol = 1e-12)
  c_crit <- sol$root
  a_level <- 1 - pnorm(c_crit)
  return(a_level)
}

# Function to solve for Fixed Primary secondary level 'alpha_2_max':
# FWER = 1 - Phi_2(z_1, z_{1-alpha_2}; rho) = alpha_fam
solve_fixed_primary <- function(rho, alpha_1 = 0.025, alpha_fam = 0.05) {
  z_1 <- qnorm(1 - alpha_1)
  sigma_mat <- matrix(c(1, rho, rho, 1), nrow = 2)
  
  target_fun <- function(c_2) {
    # Joint acceptance probability P(Z_1 <= z_1, Z_2 <= c_2; rho)
    prob_acc <- pmvnorm(lower = c(-Inf, -Inf), upper = c(z_1, c_2), 
                        mean = c(0, 0), corr = sigma_mat)[1]
    return(prob_acc - (1 - alpha_fam))
  }
  
  sol <- uniroot(target_fun, interval = c(1.282, 2.576), tol = 1e-12)
  c_2_crit <- sol$root
  alpha_2_max <- 1 - pnorm(c_2_crit)
  return(alpha_2_max)
}

# ==============================================================================
# 3. COMPUTE CONSOLIDATED TABLE MAPPING
# ==============================================================================
frontier_table <- data.frame(
  Correlation = rho_grid,
  M_eff       = 2 - rho_grid,
  Heuristic   = 1 - (1 - alpha_fam)^(1 / (2 - rho_grid)),
  # Evaluate FWER at the unrounded heuristic level for both tests.
  Heuristic_FWER = sapply(rho_grid, function(rho) {
    a_eff <- 1 - (1 - alpha_fam)^(1 / (2 - rho))
    c_eff <- qnorm(1 - a_eff)
    R_eff <- matrix(c(1, rho, rho, 1), nrow = 2)
    1 - pmvnorm(lower = c(-Inf, -Inf),
                upper = rep(c_eff, 2), corr = R_eff)[1]
  }),
  Equal_Split = sapply(rho_grid, solve_equal_split, alpha_fam = alpha_fam),
  Alpha2_Max  = sapply(rho_grid, solve_fixed_primary, alpha_1 = alpha_1, alpha_fam = alpha_fam)
)

cat("=====================================================================\n")
cat("REPRODUCED BIVARIATE MULTIPLICITY FRONTIER (Table 1)\n")
cat("=====================================================================\n")
print(format(round(frontier_table, 4), nsmall = 4), row.names = FALSE)
cat("=====================================================================\n\n")

# ==============================================================================
# 4. NUMERICAL VERIFICATION OF THE MONOTONICITY THEOREM (Theorem 4)
# Plackett Derivative: d(alpha_2^max) / d(rho) = phi_2(c1, c2; rho) / Phi(...) > 0
# ==============================================================================
cat("Checking Theorem 4 on the grid [-0.90, 0.98]\n")
rho_test <- seq(-0.90, 0.98, by = 0.02)
alpha2_vals <- sapply(rho_test, solve_fixed_primary,
                      alpha_1 = alpha_1, alpha_fam = alpha_fam)
# Analytical slope from S1. Work on the log scale in the tails.
c1 <- qnorm(1 - alpha_1)
c2 <- qnorm(1 - alpha2_vals)
s <- sqrt(1 - rho_test^2)
u <- (c1 - rho_test * c2) / s
log_slope <- dnorm(c2, log = TRUE) + dnorm(u, log = TRUE) -
  log(s) - pnorm(u, log.p = TRUE)
slope <- exp(log_slope)
stopifnot(all(is.finite(slope)), all(slope > 0))
# Root differences may round to zero even with a positive slope.
tol <- 1e-11
stopifnot(all(diff(alpha2_vals) >= -tol))
cat(sprintf("Analytical slope range on grid: %.4e to %.4e\n",
            min(slope), max(slope)))
cat(sprintf("No decrease greater than %.1e on grid.\n", tol))
\end{lstlisting}

\subsection{Supplementary sensitivity analyses}\label{app:fullsens}
\setstretch{1.12}
We investigated three questions. How does outcome dependence affect detection when the margins and latent rank correlations are held fixed? What happens when the fitted propensity model omits nonlinear predictors? How much of the change in covariance performance is attributable to the unconditional bias correction itself?

\paragraph{Design.}
The 51 settings comprised 36 clinical settings, 12 further global-null settings and three stress tests. We generated 10,000 independent trials per setting. Fitting two models to each of the 30 nonlinear clinical settings yielded 81 analyses in total across the 51 settings. The 36 clinical settings crossed S1--S3, $N=100,200,500$, two copulas and two treatment laws. We retained the covariates, event-time margins, censoring, treatment effects and cumulative comparisons in Section~S5.2, including the 10\,m walking margin. All treatment counts were random.

For Clayton dependence \citep{supp-Clayton1978}, we used the mixture construction of \citet{supp-MarshallOlkin1988}. We drew an independent frailty $V\sim\mathrm{Gamma}(1/\theta,1)$ for each patient and three independent unit exponential variables $E_j$, independent of $V$. We set
\[
 U_j=(1+E_j/V)^{-1/\theta},\qquad
 \theta=-\log(2)/\log(0.60),\qquad \tau=\theta/(\theta+2).
\]
For Gaussian dependence we used exchangeable correlation $\sin(\pi\tau/2)=0.59313$ to match Kendall's $\tau$. In both cases $-\log(1-U_j)$ generated the two event times by inverse cumulative hazards and $\Phi^{-1}(U_3)$ supplied the walking residual before scaling. Small uniforms thus correspond to early events and poorer walking performance. The supplementary clinical generator used the same lower bound on the logarithm arguments as in Section~S5.2 and restricted $U_3$ to $[10^{-15},1-10^{-15}]$ before applying $\Phi^{-1}$. These safeguards apply only to outcome generation.

Under law L we fitted the logistic model of Section~S5.2 with linear predictor $\ell$. Under law Q the true predictor was
\[
 \ell+0.5x^2-\sin(1.5y)+0.4xy,\qquad x=\tanh Z_1,\quad y=\tanh Z_3 .
\]
We fitted both the expanded model with all three additional terms and the main-effects model on each Q cohort. All coefficients were estimated. We used arm-normalized inverse treatment weights without truncation. Comparing fits within Q holds the cohort fixed. Changing L to Q also changes overlap.

\paragraph{Outcomes and comparisons.}
We used one-sided equal-cutoff tests for separate claims at family level 0.025 and two-sided simultaneous intervals at level 0.95. Error means rejection of any true null, and detection means rejection of any false null. S2 has no true null. In S3 only mortality is null. Unless otherwise indicated, we used UBC with regularized Student-$t$ calibration. The degrees of freedom were $N-d-1$ for $d$ fitted coefficients including the intercept, and the shrinkage toward independence was $\min(q/N,0.15)$. Changing the fitted model also changes the degrees of freedom. In the primary study (Section~S5.2), only the regularized procedure used positive semidefinite projection. In the supplementary study, when all estimated marginal variances were positive and the smallest eigenvalue of the fitted correlation matrix was below $-10^{-10}$, we projected it onto the set of positive semidefinite correlation matrices before computing any of the three calibrations. Only regularized Student-$t$ calibration then applied shrinkage toward independence.

Each average gives equal weight to its settings. For independent settings we summed the estimated variances of the individual rates and divided by the squared number of settings. Within a trial we compared procedures on the common testable records using the sample variance of paired decision differences divided by their number. We combined these variances across independent settings in the same way. Intervals for differences use $\pm1.96$ Monte Carlo standard errors and are pointwise.

\paragraph{Outcome dependence.}
Averaged over the three latent pairs and the 36 clinical settings, empirical Kendall's $\tau$ was 0.404 under each copula. The finite-threshold measure $\Pr(U_j<0.05,U_k<0.05)/0.05$ rose from 0.306 to 0.605. With correctly fitted propensities, the mean S1 correlation between the estimated mortality and full-hierarchy net benefits was 0.936 under both laws. Thus stronger clustering of adverse outcomes need not appreciably change the dependence of these two estimators.
\begin{table}[H]\centering\small
\caption{Error and detection rates (\%) by treatment law and fitted propensity model, averaged over the three sample sizes. Differences are Clayton minus Gaussian in percentage points. Intervals quantify pointwise Monte Carlo uncertainty.}\label{tab:suppCopula}
\begin{tabular*}{\linewidth}{@{\extracolsep{\fill}}lrrrr@{}}\toprule
Outcome and fit & Gaussian & Clayton & Difference & 95\% interval\\\midrule
S1 error, L & $2.61$ & $2.48$ & $-0.13$ & $(-0.38, 0.12)$\\
S1 error, Q expanded & $2.71$ & $2.47$ & $-0.24$ & $(-0.49, 0.02)$\\
S1 error, Q main effects & $2.35$ & $2.28$ & $-0.07$ & $(-0.31, 0.17)$\\
S2 detection, L & $61.86$ & $65.63$ & $3.77$ & $(3.11, 4.42)$\\
S2 detection, Q expanded & $62.82$ & $66.35$ & $3.53$ & $(2.87, 4.19)$\\
S2 detection, Q main effects & $63.55$ & $67.57$ & $4.02$ & $(3.38, 4.67)$\\
S3 error, L & $1.60$ & $1.79$ & $0.19$ & $(-0.02, 0.40)$\\
S3 error, Q expanded & $1.99$ & $1.76$ & $-0.23$ & $(-0.45, -0.02)$\\
S3 error, Q main effects & $1.66$ & $1.58$ & $-0.08$ & $(-0.28, 0.13)$\\
S3 detection, L & $42.39$ & $47.71$ & $5.32$ & $(4.57, 6.08)$\\
S3 detection, Q expanded & $44.40$ & $49.41$ & $5.01$ & $(4.25, 5.77)$\\
S3 detection, Q main effects & $45.89$ & $51.04$ & $5.14$ & $(4.39, 5.90)$\\
\bottomrule\end{tabular*}
\end{table}

Averaging the two correctly specified fits in Table~\ref{tab:suppCopula}, we found that Clayton dependence increased mean detection by 3.65 percentage points in S2 (95\% Monte Carlo interval 3.18 to 4.11) and 5.17 in S3 (4.63 to 5.70). At $N=200$, the standardized full-hierarchy net benefit rose from 0.189 to 0.200 in S2 and from 0.157 to 0.166 in S3. The comparison changes the entire copula and, for these alternatives, the effect being detected. It cannot isolate a contribution of lower-tail dependence alone.

\paragraph{Residual confounding.}
Write $\Delta$ for a standardized population net benefit and $\Delta^*$ for the limit of the weighted contrast under the fitted treatment model. We distinguish sampling error $\widehat\Delta-\Delta^*$ from the population shift $\Delta^*-\Delta$. Under omission in the Q settings with $\gamma=0$, all estimated absolute shifts were below 0.002. On the same testable trials, omission changed mean S1 FWER from 2.59\% to 2.32\%. In S2 and S3, detection increased by 0.97 and 1.56 percentage points, respectively. A change in the population contrast complicates the interpretation of these apparent gains.

The additional 12 settings retained law Q and S1 at all three sizes and both copulas. We added $\gamma\{x^2-E(x^2)\}$ to the mortality log rate in both arms, where $E(x^2)=0.39429449$ and $\gamma=\pm0.5$. This changes the prognostic importance of an omitted predictor while leaving the assignment mechanism and the standardized global null intact.
\begin{table}[H]\centering\small
\caption{Global-null FWER (\%) on common testable trials under nonlinear treatment assignment. Each row averages both copulas. Differences are main effects minus expanded in percentage points with paired Monte Carlo intervals.}\label{tab:suppOmit}
\begin{tabular*}{\linewidth}{@{\extracolsep{\fill}}lrrrrr@{}}\toprule
Mortality model & $N$ & Expanded & Main effects & Difference & 95\% interval\\\midrule
$\gamma=0$ & $100$ & $3.03$ & $2.34$ & $-0.69$ & $(-0.87, -0.51)$\\
$\gamma=0$ & $200$ & $2.48$ & $2.37$ & $-0.11$ & $(-0.26, 0.04)$\\
$\gamma=0$ & $500$ & $2.27$ & $2.25$ & $-0.02$ & $(-0.14, 0.10)$\\
$\gamma=-0.5$ & $100$ & $3.09$ & $3.02$ & $-0.08$ & $(-0.27, 0.12)$\\
$\gamma=-0.5$ & $200$ & $2.59$ & $3.01$ & $0.43$ & $(0.27, 0.58)$\\
$\gamma=-0.5$ & $500$ & $2.21$ & $3.25$ & $1.04$ & $(0.88, 1.20)$\\
$\gamma=+0.5$ & $100$ & $3.05$ & $2.03$ & $-1.03$ & $(-1.21, -0.84)$\\
$\gamma=+0.5$ & $200$ & $2.51$ & $1.84$ & $-0.67$ & $(-0.83, -0.51)$\\
$\gamma=+0.5$ & $500$ & $2.35$ & $1.60$ & $-0.75$ & $(-0.89, -0.61)$\\
\bottomrule\end{tabular*}
\end{table}

In Table~\ref{tab:suppOmit}, the two nonzero coefficients gave opposite patterns. At $\gamma=-0.5$ and $+0.5$, respectively, the estimated mortality shifts under omission averaged $+0.00825$ and $-0.00908$ over the two copulas. The corresponding mean FWERs over sizes and copulas were 3.09\% and 1.82\%. Centering each estimate at its working target $\Delta^*$ gave rejection rates of 2.41\% and 2.31\%. For a fixed nonzero shift, the standardized contribution of the shift grows at rate $\sqrt N$ when the standard error is of order $N^{-1/2}$. This explains why the direction of residual confounding matters for one-sided claims.

The difference between the Clayton and Gaussian omission effects on FWER, averaged over sizes, was 0.01 percentage points (95\% Monte Carlo interval $-0.18$ to $0.21$) for $\gamma=-0.5$ and $-0.05$ ($-0.24$ to $0.14$) for $\gamma=+0.5$. These contrasts provide little evidence that the effect of omission differed between the two copulas in this experiment.

\paragraph{Covariance and calibration.}
We added the pooled first-order estimate of Section~3.5 to the four methods in Section~S5.2. All five methods used the same point estimates within a fit. We evaluated Gaussian and Student-$t$ calibration using fitted correlations and the regularized Student-$t$ procedure above. Table~\ref{tab:suppCov} averages the 12 correctly specified S1 settings in the clinical grid (three sizes, two copulas and two treatment laws).
\begin{table}[H]\centering\small
\caption{Supplementary clinical S1 settings with correctly specified propensities. Absolute relative variance bias averages absolute percentage biases over endpoints and settings. The next three columns give FWER (\%) by calibration. Coverage is simultaneous (\%) with regularized Student calibration.}\label{tab:suppCov}
\begin{tabular*}{\linewidth}{@{\extracolsep{\fill}}lrrrrr@{}}\toprule
Estimator & Bias & Gaussian & Student & Reg.\ $t$ & Coverage\\\midrule
Naive & $9.80$ & $2.33$ & $2.22$ & $2.06$ & $96.01$\\
Arm first order & $4.85$ & $3.04$ & $2.93$ & $2.75$ & $94.33$\\
Residual augmentation & $4.30$ & $2.99$ & $2.87$ & $2.71$ & $94.43$\\
Pooled first order & $5.24$ & $3.07$ & $2.96$ & $2.77$ & $94.28$\\
UBC & $3.06$ & $2.85$ & $2.76$ & $2.57$ & $94.58$\\
\bottomrule\end{tabular*}
\end{table}

With the same regularized calibration, UBC reduced FWER by 0.20 percentage points relative to pooled first order (paired 95\% Monte Carlo interval 0.17 to 0.23). Mean relative matrix bias fell from 5.28\% to 3.12\%. The naive estimator yielded lower rejection rates but had the largest absolute variance bias. We favor UBC with regularized Student-$t$ calibration for comparable random-count designs and recommend checking small-sample performance prospectively. The result concerns the tested designs and does not imply exact error control.

\paragraph{Additional stress tests.}
In design A we assigned each of 200 participants independently to treatment with probability 0.5 and used unit weights. We generated $20(-\log U_1)^{2/3}$ with independent uniform censoring on $[5,35]$, a count with structural zero probability 0.30 and otherwise a negative binomial distribution with size 2 and probability 0.40, and a marker $500(1-U_3)^{-1/1.5}$. The count used the mixture quantile at $U_2$. In the code, we bounded $U_1$ below by $10^{-10}$ in the survival transform. We restricted both the negative binomial quantile argument $(U_2-0.30)/0.70$ for $U_2\ge0.30$ and the marker uniform $U_3$ to $[10^{-6},1-10^{-6}]$. The resulting upper bound on the marker was approximately $5\times10^6$. We tested the three individual comparisons, favoring longer survival, lower counts and lower marker values, under the two matched copulas.

Design B used independent $Z_1\sim N(0,1)$ and $Z_2\sim\mathrm{Uniform}(-1.5,1.5)$, the nonlinear treatment log odds in Section~S5.3 and a main-effects fit at $N=200$. Its two outcomes had means $1.5Z_1+1.2Z_2^2$ and $-1.2Z_1^2+1.5Z_2$ with independent standard normal errors. Larger values were favorable. Neither design included a treatment effect.
\clearpage
\begin{table}[H]\centering\small
\caption{Additional stress tests (\%). The first two columns of rates use standardized targets. The last two use the working targets for centered testing and simultaneous coverage.}\label{tab:suppStress}
\begin{tabular*}{\linewidth}{@{\extracolsep{\fill}}lrrrr@{}}\toprule
Design & FWER & Coverage & Centered error & Coverage at $\Delta^*$\\\midrule
A, Gaussian & $2.38$ & $95.09$ & $2.38$ & $95.09$\\
A, Clayton & $2.42$ & $95.17$ & $2.42$ & $95.17$\\
B, nonlinear & $1.05$ & $39.64$ & $3.33$ & $94.25$\\
\bottomrule\end{tabular*}
\end{table}

In B (Table~\ref{tab:suppStress}) the second contrast had an estimated shift of $-0.172$. The low one-sided FWER coexisted with poor simultaneous coverage of the standardized targets. Coverage rose to 94.25\% for the working targets. This example illustrates why covariance calibration alone cannot resolve residual confounding.

\paragraph{Reproducibility and numerical checks.}
We ran the supplementary study in R~4.5.2 with \texttt{pnGPC} 0.6.17 and \texttt{mvtnorm} 1.3-5 using the default C++ engine on ten workers with seed 202613 and L'Ecuyer-CMRG streams. We used zero-based odd stream offsets. For the 36 clinical settings and three stress tests, offsets 1--77 indexed trials and 79--103 indexed references. For the 12 additional global-null settings, offsets 105--127 indexed trials and 129--135 indexed references. Even offsets were reserved for pilots. Each trial setting used 100 substreams of 100 replicates. The 41,006-stream offset in Section~S5.3 applies only to the primary study.

Null standardized effects were zero by symmetry. We solved the population logistic score for the main-effects limit by quadrature. Independent pairs from the two potential arm distributions gave standardized comparisons and, for misspecified fits, comparisons reweighted by the true-to-fitted assignment probability ratios and normalized by the total pair weight. Starting with two million pairs per simulated reference law, we doubled the sample up to 32 million until each reference standard error was at most 1\% of the smallest corresponding trial standard deviation. We reused targets for identical laws. All 17 reference configurations met the criterion with 74 million pairs in total, including two configurations requiring only exact nulls. No standardized sign was ambiguous at the 95\% Monte Carlo limits.

We verified all 5,100 trial batches. Among 510,000 trials we recorded 21 extreme-propensity warnings and 51 invalid UBC marginal variances, all in expanded fits at $N=100$. We retained warnings and treated a family with an invalid variance as untestable for that method. A further 77 expanded-model UBC fits had positive marginal variances and required projection (76 at $N=100$ and one at $N=200$). All 77 yielded test cutoffs for all three calibrations. Each setting retained at least 9,993 tests per analysis. In the additional global-null settings at $N=100$, counting every untestable expanded-model UBC analysis first as a nonrejection and then as a rejection gave mean FWER bounds of 3.07\% and 3.12\%. This small-sample excess persisted under either convention.

\setstretch{1.2}

\end{document}